\documentclass[a4paper, 11pt, DIV=14, numbers=noendperiod, bibliography=totoc]{scrartcl}
\usepackage[utf8]{inputenc}
\usepackage{authblk}

\usepackage{amsmath,amssymb,amsthm,mathtools}
\usepackage[thmtools-compat]{keytheorems}
\usepackage{dsfont}
\usepackage{enumitem}
\usepackage{booktabs}
\usepackage{csquotes}
\usepackage{tikz}
\usepackage[backend=biber, style=alphabetic, maxalphanames=5, maxbibnames=99, giveninits=true, url=false]{biblatex}

\AtEveryBibitem{
	\clearfield{note}\clearfield{issn}\clearfield{urlyear}\clearfield{urlmonth}\clearfield{pubstate}\clearfield{eprintclass}
	\iffieldundef{journaltitle}{}{\clearfield{version}}
    \ifentrytype{online}{
	\iffieldundef{journaltitle}{\iffieldundef{booktitle}{\iffieldundef{university}{\iffieldundef{eventtitle}{\iffieldundef{eprint}{}{\clearfield{doi}}}{}}{}}{}}{}}{}
}

\DeclareSourcemap{
    \maps[datatype=bibtex]{
        \map[overwrite]{
            \step[fieldsource=eprint, match=\regexp{\A([0-9.v]+)\s*\[.*?\].*\Z}, replace={$1}]
        }
        \map[overwrite]{
            \step[fieldsource=isbn, match=\regexp{\A\s*(\S+)\s.*\Z}, replace={$1}]
        }
    }
}

\renewbibmacro*{url}{%
	\iffieldundef{doi}{\iffieldundef{eprint}{%
			\printfield{url}%
		}{}}{}
}

\usepackage[colorlinks=true,linkcolor=blue,citecolor=blue,urlcolor=blue]{hyperref}
\usepackage{zref-clever}
\zcsetup{cap, comp=false, sort=false}

\numberwithin{equation}{section}
\newtheorem{theorem}{Theorem}[section]
\newtheorem{proposition}[theorem]{Proposition}
\newtheorem{lemma}[theorem]{Lemma}
\newtheorem{corollary}[theorem]{Corollary}
\theoremstyle{definition}
\newtheorem{definition}[theorem]{Definition}
\theoremstyle{remark}
\newtheorem{remark}[theorem]{Remark}
\newtheorem{example}[theorem]{Example}
\AddToHook{env/proposition/begin}{\zcsetup{countertype={theorem=proposition}}}
\AddToHook{env/lemma/begin}{\zcsetup{countertype={theorem=lemma}}}
\AddToHook{env/corollary/begin}{\zcsetup{countertype={theorem=corollary}}}
\AddToHook{env/definition/begin}{\zcsetup{countertype={theorem=definition}}}
\AddToHook{env/remark/begin}{\zcsetup{countertype={theorem=remark}}}
\AddToHook{env/example/begin}{\zcsetup{countertype={theorem=example}}}

\newcommand{\1}{\mathds{1}}
\newcommand{\Tr}{\operatorname{Tr}}
\newcommand{\cH}{\mathcal{H}}
\newcommand{\cD}{\mathcal{D}}
\newcommand{\cK}{\mathcal{K}}
\newcommand{\cA}{\mathcal{A}}
\newcommand{\cL}{\mathcal{L}}
\newcommand{\cP}{\mathcal{P}}
\newcommand{\cC}{\mathcal{C}}
\newcommand{\cM}{\mathcal{M}}
\newcommand{\cN}{\mathcal{N}}
\newcommand{\cG}{\mathcal{G}}
\newcommand{\cE}{\mathcal{E}}
\newcommand{\cV}{\mathcal{V}}
\newcommand{\cB}{\mathcal{B}}
\newcommand{\cF}{\mathcal{F}}
\newcommand{\cR}{\mathcal{R}}

\newcommand{\sfull}{\sigma_{\mathrm{full}}}
\newcommand{\Simp}{\mathcal{S}^\downarrow}
\newcommand{\Herm}{\mathrm{Herm}}
\newcommand{\Tw}{\mathcal{T}}
\newcommand{\Y}{\mathbb{Y}}
\newcommand{\Prob}{\mathbb{P}}
\newcommand{\E}{\mathbb{E}}
\newcommand{\fS}{\mathfrak{S}}
\newcommand{\fM}{\mathfrak{M}}
\newcommand{\bom}{\bar\omega}
\newcommand{\ket}[1]{|#1\rangle}
\newcommand{\bra}[1]{\langle #1|}
\newcommand{\proj}[1]{|#1\rangle\langle #1|}
\newcommand{\norm}[1]{\left\lVert #1\right\rVert}
\DeclareMathOperator{\spec}{spec}
\DeclareMathOperator{\aff}{aff}
\DeclareMathOperator{\alg}{alg}
\DeclareMathOperator{\Ran}{Ran}
\DeclareMathOperator{\supp}{supp}
\newcommand{\fI}{\mathfrak{I}}
\newcommand{\Rs}{R^{*}}
\newcommand{\Rid}[1]{R^{*}(\fI[\{#1\}])}
\newcommand{\Kst}{\cK^{*}}

\newcommand{\Enc}{\mathrm{Enc}}
\newcommand{\Dec}{\mathrm{Dec}}

\usepackage{newunicodechar}
\newunicodechar{ρ}{\rho}
\newunicodechar{β}{\beta}
\newunicodechar{σ}{\sigma}
\newunicodechar{λ}{\lambda}
\newunicodechar{Λ}{\Lambda}
\newunicodechar{μ}{\mu}
\newunicodechar{ν}{\nu}
\newunicodechar{ψ}{\psi}
\newunicodechar{ϕ}{\varphi}
\newunicodechar{Φ}{\Phi}
\newunicodechar{φ}{\phi}
\newunicodechar{π}{\pi}
\newunicodechar{α}{\alpha}
\newunicodechar{ϵ}{\epsilon}
\newunicodechar{ε}{\varepsilon}
\newunicodechar{δ}{\delta}
\newunicodechar{ω}{\omega}
\newunicodechar{Δ}{\Delta}
\newunicodechar{Σ}{\Sigma}

\title{Maximally universal quantum protocols}
\author{Bjarne Bergh}
\affil{Department of Applied Mathematics and Theoretical Physics \& Department of Pure Mathematics and Mathematical Statistics, University of Cambridge, United Kingdom}
\author{Nicholas LaRacuente}
\affil{Department of Mathematics and Statistics, University of Calgary, Alberta, Canada}
\date{December 2026}

\begin{document}
\maketitle

\begin{abstract}
Asymptotic rates in quantum information theory are usually derived for i.i.d.\ sources $\rho^{\otimes n}$ of a known state $\rho$, but protocols can often be made robust either against uncertainty in $ρ$, or a relaxation of the i.i.d.\ assumption. We ask, for a given task and rate: What is the largest class of sources (with the only assumption on the class being that it is closed under permutations of the sites), on which a single universal protocol succeeds? For many tasks this has a surprisingly simple answer: It contains all (possibly non-i.i.d.) sources whose de Finetti measure after a random permutation is asymptotically supported on states for which the task is possible at the given rate in the i.i.d.\ setting. In particular, we show that an optimal universal protocol exists on this entire class that cannot be beaten by any protocol fine-tuned to individual sources, as long as one requires protocols to succeed equally on all permutations of a source. These results apply to: quantum data compression, purity distillation, quantum state merging (for classes closed under random permutations), classical compression with quantum side information, quantum hypothesis testing (also against composite alternative hypotheses, as in the generalised quantum Stein's lemma) and, under a measure-and-prepare condition, the distillation of golden units in a general resource theory. The main idea is a general relation between the de Finetti support of a source, and the tails of the statistics of weak Schur sampling, and these tails turn out to control the success probability of the above-mentioned quantum protocols. The outcome of weak Schur sampling is the quantum analogue of the type (the empirical distribution) of a classical sequence, and the condition on a source is thus a one-sided form of typicality: only one tail has to vanish, and neither concentration nor an asymptotic equipartition property is needed. We additionally study truly universal variable-rate protocols, which need no rate input at all, but perform a measurement first and subsequently determine their own rate at which they then succeed. For all of the above tasks, we establish either the existence or impossibility of such an optimal variable-rate protocol. 
\end{abstract}
\clearpage
\tableofcontents
\clearpage
\section{Introduction and main results}

Asymptotic rates in quantum Shannon theory are usually derived for i.i.d.\ sources $\rho^{\otimes n}$, and the protocols that attain them are built for the state $\rho$. In practice the state is rarely known exactly, and the copies need not be independent or identically prepared. To address this, \emph{universal} protocols have generally been studied in a setting where one assumes a given source to be i.i.d.\ (i.e.\ $ρ^{\otimes n}$), but without knowing $ρ$, for example universal compression \cite{jozsa_universal_1998}. \emph{Almost i.i.d.}\ sources relax the product structure itself \cite{mazzola_almost-iid_2026,girardi_new_2026}; the broadest such notion, that of \emph{weakly almost i.i.d.}\ sources, only asks that the average $k$-site marginals converge to $\rho^{\otimes k}$ \cite{girardi_new_2026}. For these sources, universal compression at rate $S(\rho)$ and the Stein exponent $D(\rho\|\sigma)$ were obtained in \cite[Thms.~13 and~22]{girardi_quantum_2026} and \cite[Thms.~6 and~7]{datta_entropy_2026}, and universal state merging at cost $S(A|B)_\rho$ in \cite[Thm.~3]{datta_universal_2026}.

This raises a natural question: for a given task and rate, what is the largest class of sources on which a single protocol attains that rate? To make this question interesting, we will restrict to classes that are closed under permutations (to see why this is a sensible restriction, note that every fixed string of zeros and ones can be compressed at cost $0$ by a code that knows the exact string, but a sensible code should probably compress all such strings with a certain frequency of zeros and ones). This might seem like a very hard question, but it turns out that for many tasks it has a surprisingly simple answer, whereas for other tasks, such as one-way entanglement distillation, we prove that no such largest class can exist.

To define these classes, we look at the asymptotic de Finetti measures of a source. For a source $(\omega_n \in \cD(\cH^{\otimes n}))_n$, we average $\omega_n$ over all permutations of the $n$ sites and obtain a permutation-invariant state $\bar\omega_n$. By the quantum de Finetti theorem, its marginals on $k\ll n$ sites are close to mixtures $\int\vartheta^{\otimes k}d\mu_n(\vartheta)$ of i.i.d.\ states. Our classes are defined by requiring the measures $\mu_n$ to be asymptotically supported on a certain closed set $\cK\subseteq\cD(\cH)$ of single-site states; we call the class of all such sources for $\cK$ the \emph{de Finetti class} $\fS[\cK]$ (\zcref{def:Kdf}). 

Equivalently, and without reference to the de Finetti theorem, the permutation-averaged marginals of the source have to be asymptotically mixtures of i.i.d.\ states from $\cK$ (\zcref{lem:convhull}):
\begin{equation}\label{eq:intro:dF}
(\omega_n)_n\in\fS[\cK]\quad\Longleftrightarrow\quad\min_{\sigma_k\in\operatorname{conv}\{\vartheta^{\otimes k}:\,\vartheta\in\cK\}}\norm{\bar\omega_{n,[k]}-\sigma_k}_1\xrightarrow[n\to\infty]{}0\quad\text{for every }k\ge1,
\end{equation}
where $\bar\omega_{n,[k]}$ is the marginal of $\bar\omega_n$ on $k$ sites and $\operatorname{conv}$ denotes the convex hull. For example, for $\cK=\{\rho\}$ we obtain the sources whose permutation average is weakly almost i.i.d.\ along $\rho$.

The general intuition behind our work is then that for many tasks in quantum information theory, universal protocols exist on the de Finetti classes $\fS[\cK]$, and their rate is determined by the worst i.i.d.\ rate among the states $\vartheta \in \cK$. Conversely, fixing a certain rate $R$ gives rise to a set $\Kst_R$ of single-site states (those for which an i.i.d.\ protocol at rate $R$ exists), and we show that for these tasks a universal protocol exists for all of $\fS[\Kst_R]$. Moreover, this class of sources is maximal: it contains every other class of sources for which a universal protocol at rate $R$ exists, as long as that class is closed under permutations (for the task of state merging: closed under permutation twirling).

For most tasks of this paper, namely those which we call \enquote{controlled by a statistic} (\zcref{sec:general,sec:tasks}), these de Finetti classes can also be described quite differently, by requiring that the outcomes of certain permutation-invariant measurements are asymptotically bounded (\zcref{tab:statistics}), where in all these examples the measurements are built from weak Schur sampling.  The outcome of weak Schur sampling is the quantum counterpart of the \emph{type} of a classical sequence, i.e.\ its empirical distribution, on which the universal codes and tests of classical information theory are built \cite{csiszar_method_1998}. For example, for compression, the universal protocol is a projection onto the subspace corresponding to outcomes that satisfy the bound, and the intuition is that the protocol succeeds on exactly those sources that have no asymptotic mass outside of that space. We call such sources \emph{subtypical}, since only one of the two tails that typicality controls has to vanish. Classical universal coding uses typicality in the same way: a universal code keeps not the sequences that are typical for one distribution, but all sequences whose type has entropy below a threshold, a condition on the sequence that names no distribution. In the quantum case one may be tempted to fix a basis in order to speak of types, as the typical subspace of $\rho^{\otimes n}$ does with the eigenbasis of $\rho$; weak Schur sampling shows that this is not necessary. In this sense subtypicality is the quantum form of the universal classical notion of typicality. Our results say that for these tasks subtypicality is all that a protocol needs, and that for classes of sources closed under permutations (for state merging: under permutation twirling) nothing less is sufficient.

In the rest of this introduction we explain the ideas step by step, first on compression (\zcref{sec:intro:compression}), then in general (\zcref{sec:intro:picture}), and then state the results (\zcref{sec:intro:results}), which are summarised in \zcref{tab:results}. This section is somewhat informal; precise statements follow in the rest of the paper.

\subsection{A guiding example: universal compression}\label{sec:intro:compression}

\paragraph{I.i.d.\ sources.} Schumacher compression of $\vartheta^{\otimes n}$ projects onto the typical subspace of $\vartheta$, which has dimension about $2^{nS(\vartheta)}$. Naively, this needs knowledge of the eigenbasis of $\vartheta$, but Jozsa, M.~Horodecki, P.~Horodecki and R.~Horodecki \cite{jozsa_universal_1998} found a protocol that achieves the same rate without such knowledge. One way to do this is to use weak Schur sampling, a measurement on $n$ sites whose outcome is a Young diagram $\lambda=(\lambda_1\ge\lambda_2\ge\dots\ge\lambda_d)$ with $n$ boxes. On $\vartheta^{\otimes n}$, the normalised diagram $\lambda/n$ is close to the sorted spectrum of $\vartheta$, so the \emph{Schur entropy} $H(\lambda/n)$ estimates $S(\vartheta)$. The universal code at cost $s$ projects onto the span of the Schur blocks with $H(\lambda/n)\le s$. This subspace has dimension $\mathrm{poly}(n)\,2^{ns}$, and it contains almost all of $\vartheta^{\otimes n}$ whenever $S(\vartheta)<s$. So this one code ends up compressing every i.i.d.\ source of entropy below $s$, without knowing anything about the source. It is the quantum version of the classical universal code mentioned above, which keeps the sequences whose type has entropy at most $s$ \cite[Thm.~III.1]{csiszar_method_1998}.

\paragraph{Beyond i.i.d.\ sources.} The universal code never requires that the source is i.i.d.: all that it needs from a source is that asymptotically no weight sits on the Schur blocks that it discards. The code succeeds at every cost above $s$ exactly when the probability $\mathbb{P}[H(λ/n) > s + δ]$ vanishes asymptotically for every $δ>0$, i.e.\ on the sources that are subtypical for the bound $H(\lambda/n)\le s$. For this, we will say that the task is \emph{controlled by the statistic} $H(\lambda/n)$ (details are in \zcref{sec:stat}). Correlations between the sites, or sites in different states, do no harm in themselves; they matter only if they move weight to blocks of larger Schur entropy. Whether they do is recorded by the de Finetti measures $\mu_n$ of the source. Weak Schur sampling does not see the order of the sites, so its outcome has the same distribution on a source as on its average over all permutations, and for the latter the normalised diagram $\lambda/n$ is distributed approximately as the sorted spectrum of $\vartheta$ with $\vartheta\sim\mu_n$ (\zcref{lem:localmoments,lem:schur}). So the universal code succeeds at every cost above $s$ exactly on the sources whose de Finetti measures asymptotically live in $\cK=\{\vartheta:S(\vartheta)\le s\}$, i.e.\ on the de Finetti class $\fS[\cK]$.
Crucially, the universal code cannot be improved on: one can show that no code of cost $s$ succeeds on a source outside $\fS[\cK]$ together with all its permutations (\zcref{cor:comp}). So $\fS[\cK]$ is the largest class, closed under permutations, on which compression at cost $s$ is possible, and it is possible with a single universal code.

\paragraph{The classical case.} For classical sources, i.e.\ sources that are diagonal in a fixed product basis, all of this is elementary. Such a source is a probability distribution on sequences of length $n$. Averaging it over the permutations of the sites does not change the law of the type of the sequence, and it makes the distribution constant on every \emph{type class}, the set of all sequences of a given type. The averaged source is thus the mixture of the uniform distributions on the type classes, weighted by the law of the type. On $k\ll n$ sites, the uniform distribution on the type class of $t$ is close to the i.i.d.\ distribution $t^{\otimes k}$, because drawing without replacement from an urn is almost the same as drawing with replacement \cite[Thm.~(4)]{diaconis_finite_1980}. So the law of the type is a de Finetti measure of the source, and the source lies in $\fS[\cK]$ iff its type lies in every neighbourhood of $\cK$ with probability tending to $1$. For classical codes, i.e.\ sets of sequences, this gives both halves of the result above by counting. The type classes of entropy at most $s$ contain at most $\mathrm{poly}(n)\,2^{ns}$ sequences together, and the code that keeps them looks only at the type, so the averaging is free: the code succeeds with the same probability on a source and on its average, namely the probability that the type has entropy at most $s$. In the other direction the averaging sets the limit: a code that succeeds on a source together with all its permutations also succeeds on their average, which is uniform on every type class, and a set of $2^{ns}$ sequences holds only an exponentially small fraction of a type class of entropy above $s+\delta$ \cite[Lemmas~II.1 and~II.2]{csiszar_method_1998}, so the type has entropy at most $s+\delta$ with probability tending to $1$.
% diaconis_finite_1980: Thm. (4) (k draws without and with replacement from an urn of n balls marked with c symbols differ by at most 2ck/n in variation distance, which is defined there as 2 sup_A |P(A)-Q(A)|) checked in the published version, the PDF in references-pdf. The paper numbers its theorems in parentheses, together with its equations.

\paragraph{The quantum case.} For quantum sources there is no preferred basis in which to take the type: the Dicke state $\ket{D_{n,n/2}}$, the uniform superposition of all qubit strings with $n/2$ zeros, has type $(\frac12,\frac12)$ in the computational basis, but its Young diagram is $(n,0)$ (\zcref{sec:SW}). That the normalised Young diagram follows the de Finetti measures, as stated above, is therefore no longer elementary. The two counting arguments remain, with Schur blocks in place of type classes: the blocks with $H(\lambda/n)\le s$ have total dimension at most $\mathrm{poly}(n)\,2^{ns}$, and on the block of $\lambda$ no eigenvalue of a permutation-invariant state exceeds $\mathrm{poly}(n)\,2^{-nH(\lambda/n)}$ times its weight on the block. The asymptotic equipartition property of $\vartheta^{\otimes n}$ \cite{schumacher_quantum_1995,bjelakovic_shannon-mcmillan_2003,tomamichel_fully_2009} says that the state lives on a subspace of dimension about $2^{nS(\vartheta)}$ and that its eigenvalues there are about $2^{-nS(\vartheta)}$. For a general permutation-invariant state, the upper bound on the eigenvalues thus survives block by block, while the concentration at one value of the entropy is lost. In its place, the condition on a source is a one-sided bound on the Schur entropy.

\subsection{The general picture}\label{sec:intro:picture}

We now describe how features of this example carry over to other tasks.

\paragraph{Tasks, classes and optimal rates.} A task (\zcref{def:task}) gives, for each $n$, a set of protocols, each with a fixed rate and a success function, which gives a success probability or a fidelity for every input state. To build a uniform framework, we generally say that a larger rate is \enquote{better}. For tasks like compression, where the relevant quantity is a cost that we are trying to minimise (the compression rate), we choose the rate as minus the cost. For a class $\cC$ of sources, $\Rs(\cC)$ is the best rate that a single protocol, which does not know the source, achieves on all of $\cC$ with success function tending to $1$ (\zcref{def:achieve}). For a closed set $\cK$ of single-site states, three classes of sources are natural: the i.i.d.\ sources $\vartheta^{\otimes n}$ with $\vartheta\in\cK$, each taken alone; the \emph{compound-i.i.d.\ class} $\fI[\cK]$ of sources $\vartheta_n^{\otimes n}$ with $\vartheta_n\in\cK$ unknown; and the de Finetti class $\fS[\cK]$. Each is contained in the next, so the rates satisfy
\[
\Rs(\fS[\cK])\ \le\ \Rs(\fI[\cK])\ \le\ \inf_{\vartheta\in\cK}\Rid{\vartheta}
\]
(\zcref{lem:compound}). The first inequality compares correlated sources with unknown i.i.d.\ sources; if it is an equality for every $\cK$, we call the task \emph{de Finetti-tight}: correlations cost nothing. The second compares unknown i.i.d.\ sources with known ones; if it is an equality, we call the task \emph{compound-tight}: not knowing the state costs nothing (\zcref{def:ce}). If both equalities hold, and the i.i.d.\ rate is upper semicontinuous, then for every rate $R$, the set $\Kst_R=\{\vartheta\in\cD(\cH):\Rid{\vartheta}\ge R\}$ is the largest possible set $\cK$ such that $\Rs(\fS[\cK])\ge R$.

What about classes of sources which are not of the form $\fS[\cK]$ for some set $\cK$?
For a source $\omega=(\omega_n)_n$, let $\bar\omega=(\bar\omega_n)_n$ be its average over all permutations of the sites, and let $\cK_\omega$ be the smallest closed set such that $\omega\in\fS[\cK_\omega]$, i.e.\ the set of the i.i.d.\ states that the source locally looks like (\zcref{def:components}). Since $\omega$ and $\bar\omega$ both lie in $\fS[\cK_\omega]$, the rates satisfy
\[
\Rs(\fS[\cK_\omega])\ \le\ \Rs(\{\omega,\bar\omega\})\ \le\ \Rs(\{\bar\omega\})
\]
(\zcref{lem:compound}). In the middle, a single protocol has to serve both $\omega$ and $\bar\omega$; on the right, it has to serve only $\bar\omega$. In both cases it may depend on $\omega$. If both inequalities are equalities for every source $\omega$, we call the task \emph{source-tight}: once the order of the sites is forgotten, knowing the source gains nothing (\zcref{def:ce}). The average $\bar\omega$ is needed here: a code that knows the fixed string $\ket0^{\otimes n/2}\otimes\ket1^{\otimes n/2}$ compresses it at cost $0$, whereas its average over permutations has cost $1$, the same as the de Finetti class $\fS[\cK_\omega]$ with $\cK_\omega=\{\1/2\}$ (\zcref{sec:dF}).

If the task is also source-tight, in addition to the assumptions above, then for every rate $R$ there is a largest class of sources that is achievable at rate $R$, i.e.\ on which, for every rate below $R$, a single protocol attains this rate on all of its sources, and this class is the de Finetti class $\fS[\cK^*_R]$ (\zcref{thm:largest}). Here ``largest'' really refers to classes of arbitrary sources, not only to de Finetti classes: $\fS[\cK^*_R]$ contains every class that is achievable at rate $R$ and closed under permutation twirling, i.e.\ that contains with every source also its average over all permutations of the sites. For tasks with linear success functions, it also contains every such class that is closed only under individual permutations. Conversely, if one of these assumptions fails, then for some rate $R$ either there is no largest class among those closed under permutation twirling, or there is one, but it is not of the form $\fS[\cK]$ (\zcref{thm:largest}). One-way entanglement distillation is an example of the first case, because it is not compound-tight; see below.

So the questions for each task are: is it de Finetti-tight, is it compound-tight, and is it source-tight? We identify a mechanism that answers all three questions.

\paragraph{Tasks controlled by a statistic.} The compression example rests on two inequalities between the protocols and the Schur entropy. First, the universal code at cost $s$ fails only on the part of the input where the Schur entropy exceeds $s$, on \emph{every} input state. Second, no code of cost $s$ can hold much of a permutation-invariant state on the Schur blocks with entropy above $s+\delta$, because on the block of $\lambda$ the eigenvalues of such a state are at most $\mathrm{poly}(n)\,2^{-nH(\lambda/n)}$ times its weight on the block. In \zcref{sec:general} we turn these two observations into a definition. A \emph{de Finetti statistic} is a permutation-invariant measurement with outcome $Y_n$ and a continuous function $h$ of single-site states, such that $Y_n$ is asymptotically at least $r$ exactly on the sources in $\fS[\{\vartheta: h(\vartheta) \ge r\}]$ (\zcref{def:dfstat}); we say that these sources are subtypical at level $r$ for the statistic. A task is \emph{controlled} by this statistic if its success function is (asymptotically) a function of the probability that $Y_n$ is at least $r$ (\zcref{def:stat}). One theorem then gives everything at once (\zcref{thm:stat}): the i.i.d.\ rate is $h$, the task is de Finetti-tight, compound-tight and source-tight, the sources that are subtypical at level $r$, i.e.\ the de Finetti class $\fS[\{\vartheta: h(\vartheta) \ge r\}]$, form the largest class of sources achievable at rate $r$, among all classes closed under permutation twirling (for linear success functions: under permutations), and a permutation-invariant source has optimal rate equal to its \emph{de Finetti level}, the largest $r$ at which it is subtypical. For each task in \zcref{sec:tasks}, what remains is to check the two inequalities, which are a universal achievability statement and a converse in terms of the statistic.

\paragraph{Not every task has a largest class.} For entanglement distillation we know of no statistic that controls the task: its i.i.d.\ rate, the distillable entanglement $E_D$, is not a single-letter quantity. With one-way communication there are two states, each distillable at rate $1$, such that no single one-way protocol distils from both at any positive rate (\zcref{prop:nolargest}): Alice can learn only her own marginal, which is the same for both states. So one-way distillation is not compound-tight, and no largest class closed under permutations exists.

\paragraph{Variable-rate protocols.} The protocols above are built for a fixed rate. A more ambitious, \emph{variable-rate} protocol would measure the source and then choose its rate, achieving on every source the best rate for that source. For i.i.d.\ sources such protocols exist for compression \cite{hayashi_quantum_2002} and for entanglement distillation \cite{tirone_universal_2026,takagi_universal_2026}. Whether they can exist depends first of all on whether the success function is linear in the state, because such a protocol has to measure its rate. For hypothesis testing this is harmless, since the success function is linear and the outcome of a measurement can be averaged over. For compression the success function is the entanglement fidelity, which is not linear. Consider the mixture $\frac12\vartheta_1^{\otimes n}+\frac12\vartheta_2^{\otimes n}$ with $S(\vartheta_1)<S(\vartheta_2)$ and a purification in which a reference holds a coherent copy of the label $i\in\{1,2\}$. A code whose cost depends on the measured entropy learns $i$ and destroys the coherence between the two branches, so its entanglement fidelity is at most about $\frac12$. In \zcref{sec:ratefree} we make this precise. For every task whose success function is coherent in this sense, a protocol that succeeds on a mixture must have nearly the same law of the rate on all components (\zcref{lem:decoherence}). For compression and state merging it follows that a variable rate gains nothing over a fixed one, already on mixtures of two i.i.d.\ sources (\zcref{cor:nogocm}). For Stein's lemma and purity distillation it suffices to measure the statistic and to report its value, and a similar protocol works for the distillation of golden units under the conditions of \zcref{thm:report}. A linear success function alone is not enough, however: in a one-way protocol the rate is announced by Alice, who sees only her own marginal. For this reason, classical compression with quantum side information has no protocols that achieve on every source the best rate for that source (\zcref{cor:onesided}).

\subsection{Results}\label{sec:intro:results}

Our main results are summarised in \zcref{tab:results}: for each task except one-way entanglement distillation, we identify a set $\cK\subseteq\cD(\cH)$ of single-site states such that the task is solved universally at the given rate on every source in the de Finetti class $\fS[\cK]$, and $\fS[\cK]$ is the largest class of sources for which this is possible, in the sense of \zcref{sec:intro:picture}. For the tasks controlled by a statistic, \zcref{tab:statistics} describes membership in these classes by the outcome of a measurement.

\begin{table}[!t]
\centering
\captionabove{Overview of the results. For each task, a single protocol performs the task at the stated rate on every source in the \emph{de Finetti class} $\fS[\cK]$ of the set $\cK$ in the third column. This is the class of all sources $(\omega_n)_n$ whose permutation-averaged marginals on $k$ sites are, for every fixed $k$ and as $n\to\infty$, arbitrarily close to mixtures of i.i.d.\ states $\vartheta^{\otimes k}$ with $\vartheta\in\cK$, see \eqref{eq:intro:dF}. It contains every other class of the kind named in the fourth column on which a single protocol performs the task at this rate.}
\label{tab:results}
\footnotesize
\renewcommand{\arraystretch}{1.1}
\setlength{\tabcolsep}{5pt}
\newcommand{\tablehead}[2][l]{\begin{tabular}[b]{@{}#1@{}}#2\end{tabular}}
\newcommand{\twolines}[1]{\begin{tabular}[t]{@{}l@{}}#1\end{tabular}}
% A thin grey line between rows, so that a row with two lines is not mistaken for two rows.
\newcommand{\rowrule}{\noalign{\vskip1.5pt{\color{black!25}\hrule height0.3pt}\vskip1.5pt}}
\begin{tabular}{@{}lllcc@{}}
\toprule
Task & \tablehead{Rate or cost\\per site} & \tablehead{Largest class of sources\\served by a single protocol:\\de Finetti class $\fS[\cK]$ of $\cK=$} & \tablehead[c]{Largest\\among} & \tablehead[c]{Rate can\\adapt}\\
\midrule
Data compression & rate $s$ & \hyperref[cor:compression]{$\{\vartheta:S(\vartheta)\le s\}$} & \hyperref[cor:comp]{perm} & \hyperref[cor:nogocm]{$\times$}\rlap{\hyperref[thm:coarsecode]{$^{\,a}$}}\\
\rowrule
Purity distillation & rate $r$ & \hyperref[prop:purity]{$\{\vartheta:S(\vartheta)\le\log d-r\}$} & \hyperref[prop:purity]{perm} & \hyperref[thm:report]{\checkmark}\\
\rowrule
State merging & entanglement cost $s$ & \hyperref[thm:merging]{$\{\vartheta:S(A|B)_\vartheta\le s\}$} & \hyperref[cor:merge]{twirl} & \hyperref[cor:nogocm]{$\times$}\\
\rowrule
\twolines{Classical compression with\\quantum side information$^{\,b}$} & rate $s$ & \hyperref[cor:cqsw]{$\{\vartheta:H(X|B)_\vartheta\le s\}$} & \hyperref[cor:cqsw]{perm} & \hyperref[cor:onesided]{$\times$}\\
\rowrule
Quantum Stein's lemma against $\sigma^{\otimes n}$ & error exponent $r$ & \hyperref[thm:stein]{$\{\vartheta:D(\vartheta\|\sigma)\ge r\}$} & \hyperref[cor:stein]{perm} & \hyperref[thm:report]{\checkmark}\\
\rowrule
Composite Stein's lemma against $\cF$ & error exponent $r$ & \hyperref[thm:compositestein]{$\{\vartheta:D^\infty(\vartheta\|\cF)\ge r\}$} & \hyperref[cor:compositestat]{perm} & \hyperref[thm:report]{\checkmark}\\
\rowrule
\twolines{Resource distillation under\\resource non-generating maps$^{\,c}$} & rate $r$ & \hyperref[prop:golden]{$\{\vartheta:D^\infty(\vartheta\|\cF)\ge r\}$} & \hyperref[prop:golden]{perm} & \hyperref[thm:report]{\checkmark}\\
\rowrule
One-way entanglement distillation & rate $r$ & \hyperref[prop:nolargest]{no largest class exists$^{\,d}$} & -- & --\\
\bottomrule
\end{tabular}

\smallskip
\begin{minipage}{\textwidth}
\footnotesize
Entries link to the results that prove them; in the last row, a dash means that the question does not apply or is not treated in this paper.
\emph{Rate or cost.} ``Error exponent $r$'' and ``rate $r$'' stand for every value below $r$, and ``rate $s$'' and ``cost $s$'' for every value above $s$, with an error that tends to $0$ as $n\to\infty$.
\emph{Notation.} $\sigma$ has full rank; $\cF=(\cF_n)_n$ is a composite alternative hypothesis, respectively the set of free states of a resource theory, satisfying \zcref[noname]{F1}--\zcref[noname]{F5} of \zcref{def:alternative}, and $D^\infty(\vartheta\|\cF)=\lim_n\frac1n\min_{\sigma\in\cF_n}D(\vartheta^{\otimes n}\|\sigma)$; for compression with side information $\vartheta$ ranges over the classical-quantum states on $XB$.
\emph{Largest among.} The comparison is with all classes of sources that are closed under permutations (perm), i.e.\ contain, with every source, all sources obtained from it by permuting the sites, or with all classes that are closed under permutation twirling (twirl), i.e.\ contain, with every source, its average over all permutations of the sites.
\emph{Rate can adapt.} There is (\checkmark) or is no ($\times$) single protocol that measures the source, then chooses its rate, and achieves on every source the rate of the smallest de Finetti class containing it (\zcref{def:adaptive}).
$^{a}$\,Such codes exist for sources that locally look like mixtures of i.i.d.\ states of equal entropy (\zcref{def:singlerate}); for the other tasks marked $\times$ there are no such protocols even for i.i.d.\ sources (\zcref{cor:singleno}).
$^{b}$\,The encoder may use private randomness; with deterministic encoders, a single protocol cannot in general serve the de Finetti class at this rate (\zcref{ex:cqdet}).
$^{c}$\,With $\cF$ the free states, under a measure-and-prepare condition (\zcref{def:MP,lem:MP}) that holds for entanglement, coherence and thermodynamics.
$^{d}$\,No largest class closed under permutations exists: there are two states such that the i.i.d.\ sources of each are served at rate $1$, while no single protocol serves both at any positive rate.
\end{minipage}
\end{table}

\begin{table}[!t]
\centering
\captionabove{Deciding membership in a de Finetti class by a measurement. For each set $\cK$ of single-site states in the first column, a source $(\omega_n)_n$ lies in the de Finetti class $\fS[\cK]$ (defined in \eqref{eq:intro:dF} and in the caption of \zcref{tab:results}) if and only if the condition in the second column holds for every $\delta>0$. Here $\Prob$ is the probability of the stated event when the measurement described below the table is performed on $\omega_n$. The measurements are invariant under permutations of the sites and do not depend on the source.}
\label{tab:statistics}
\footnotesize
\renewcommand{\arraystretch}{1.1}
\setlength{\tabcolsep}{5pt}
\newcommand{\tablehead}[2][l]{\begin{tabular}[b]{@{}#1@{}}#2\end{tabular}}
\newcommand{\twolines}[1]{\begin{tabular}[t]{@{}l@{}}#1\end{tabular}}
\newcommand{\rowrule}{\noalign{\vskip1.5pt{\color{black!25}\hrule height0.3pt}\vskip1.5pt}}
\begin{tabular}{@{}lll@{}}
\toprule
\tablehead{Set $\cK$ of single-site states} & \tablehead{$(\omega_n)_n\in\fS[\cK]$ if and only if,\\as $n\to\infty$} & \tablehead{Task in \zcref{tab:results}}\\
\midrule
$\{\vartheta:S(\vartheta)\le s\}$ & \hyperref[cor:taskstats]{$\Prob\bigl[H(\Lambda_n/n)>s+\delta\bigr]\to0$} & \twolines{data compression,\\purity distillation ($s=\log d-r$)}\\
\rowrule
$\{\vartheta:S(A|B)_\vartheta\le s\}$ & \hyperref[cor:taskstats]{$\Prob\bigl[H(\Lambda^{AB}_n/n)-H(\Lambda^{B}_n/n)>s+\delta\bigr]\to0$} & state merging\\
\rowrule
$\{\vartheta:H(X|B)_\vartheta\le s\}$ & \hyperref[cor:cqsw]{$\Prob\bigl[H(\Lambda^{XB}_n/n)-H(\Lambda^{B}_n/n)>s+\delta\bigr]\to0$} & \twolines{classical compression with\\quantum side information}\\
\rowrule
$\{\vartheta:D(\vartheta\|\sigma)\ge r\}$ & \hyperref[cor:taskstats]{$\Prob\bigl[-\tfrac1n\log\sigma^{\otimes n}-H(\Lambda_n/n)<r-\delta\bigr]\to0$} & Stein's lemma\\
\rowrule
$\{\vartheta:D^\infty(\vartheta\|\cF)\ge r\}$ & \hyperref[thm:compositetest]{$\Prob\bigl[-\tfrac1n\log\sigma^*_n-H(\Lambda_n/n)<r-\delta\bigr]\to0$} & \twolines{composite Stein's lemma,\\resource distillation}\\
\bottomrule
\end{tabular}

\smallskip
\begin{minipage}{\textwidth}
\footnotesize
\emph{The measurements.} $\Lambda_n$ is the outcome of \emph{weak Schur sampling} on the $n$ sites, a Young diagram with $n$ boxes (\zcref{sec:SW}). On an i.i.d.\ state $\vartheta^{\otimes n}$, the normalised diagram $\Lambda_n/n$ is close to the sorted spectrum of $\vartheta$, so its Shannon entropy $H(\Lambda_n/n)$ estimates $S(\vartheta)$; a superscript names the subsystems of the sites on which weak Schur sampling is performed. An operator inside a probability stands for the outcome of measuring it: $-\frac1n\log\sigma^{\otimes n}$ commutes with weak Schur sampling, and so does $-\frac1n\log\sigma^*_n$, where $\sigma^*_n$ is a suitable permutation-invariant state of $\cF_n$ (\zcref{prop:universal}). Quantities inside one probability are measured jointly. As in \zcref{tab:results}, $\sigma$ has full rank, $\cF$ satisfies \zcref[noname]{F1}--\zcref[noname]{F5}, and for $H(X|B)$ the states and sources are classical-quantum (\zcref{sec:cqsw}).
\end{minipage}
\end{table}

Since the de Finetti measures of a given source might be hard to evaluate, we give various conditions that certify membership in $\fS[\cK]$.
In particular, for a state $ρ$ and the set $\cK$ that belongs to the optimal rate of $ρ$ (for compression, $\cK=\{\vartheta:S(\vartheta)\le S(ρ)\}$), we identify \emph{certifying channels} $\Phi$ that have the property that if $\Phi^{\otimes n}(\bar{ω}_n)$ is weakly almost i.i.d.\ along $ρ$, then $ω \in \fS[\cK]$ (see \zcref{sec:channels} for more details). For example for compression, the dephasing channel in an eigenbasis of $ρ$ is a certifying channel, i.e.\ it is sufficient for the dephased source to be weakly almost i.i.d.\ along $ρ$ for there to be a universal compression algorithm at rate $S(ρ)$. However, we show that such channels certify in general only a subset of the largest class $\fS[\cK]$. Further conditions are what we call $K$-typicality and $K$-subtypicality (\zcref{sec:ktyp}), where $K$ is an operator depending on the task and on $ρ$ (and for Stein's lemma also on $\sigma$).

For full-rank $\rho$, each task, and every certifying channel $\Phi$ with $\Phi(\rho)=\rho$, the classes are nested as
\[
\text{weakly almost i.i.d.\ along $ρ$}\ \subseteq\ \fS[\{\rho\}]\ \subseteq\ \fS[\Phi^{-1}(\rho)]\ \subseteq\ \fS[\cL_K]\ \subseteq\ \fS[\cL_K^{\pm}]\ \subseteq\ \fS[\cK].
\]
Here $\fS[\{\rho\}]$ consists of the sources whose permutation average is weakly almost i.i.d.\ along $ρ$, and $\fS[\cL_K]$ and $\fS[\cL_K^\pm]$ are the classes of $K$-typical and of $K$-subtypical sources. The third inclusion is an equality for a suitable $\Phi$ (\zcref{cor:Kchannel}). For compression with $\Phi$ the dephasing in an eigenbasis of $\rho$, \zcref{sec:examples} gives examples showing that each inclusion can be strict (for the third one, $d\ge3$ is needed unless $\rho$ is maximally mixed).

For compression, the last four classes are successively weaker forms of typicality with respect to $\rho$. With this dephasing as $\Phi$, a source in $\fS[\Phi^{-1}(\rho)]$ is strongly typical for $\rho$: its type in this basis converges in probability to the spectrum of $\rho$ (\zcref{prop:dephasing}). A source in $\fS[\cL_K]$ is weakly typical for $\rho$: the outcome of measuring $-\frac1n\log\rho^{\otimes n}$ concentrates at $S(\rho)$ (\zcref{cor:ktyp}). For a $K$-subtypical source only one side remains: for every $\delta>0$, its weight outside the span of the eigenvectors of $\rho^{\otimes n}$ with eigenvalue at least $2^{-n(S(\rho)+\delta)}$ tends to $0$. This is the concentration that \cite[Lemma~3]{datta_entropy_2026} proves for weakly almost i.i.d.\ sources, in place of the asymptotic equipartition property (there with a regularisation of $\rho$ that is not needed for full rank). A source in $\fS[\cK]$ is only subtypical for the bound $S(\rho)$ on the Schur entropy, a condition in which $\rho$ enters only through the number $S(\rho)$.

\paragraph{Relation to other work.} Universal protocols for i.i.d.\ sources with unknown state are well known: universal compression \cite{jozsa_universal_1998}, a measurement for Stein's lemma that does not depend on the null hypothesis \cite[Thm.~3]{hayashi_optimal_2002}, and universal state merging for compound sources \cite[Thm.~1]{bjelakovic_universal_2013}.
Robustness under almost i.i.d.\ deviations was studied in \cite{mazzola_almost-iid_2026,girardi_new_2026,girardi_quantum_2026,datta_entropy_2026,datta_universal_2026,rizzo_universal_2026}. The classes $\fS[\cK]$ combine both lines. As with compound sources, the de Finetti components of a source, i.e.\ the states in the supports of its asymptotic de Finetti measures (\zcref{def:components}), range over the whole set $\cK$. As with weakly almost i.i.d.\ sources, only the marginals of the permutation-averaged source are constrained, so long-range correlations are unrestricted. The observation that permutation averaging suffices for state merging is already in \cite[Remark~5]{datta_universal_2026}.
The universal code and the test for Stein's lemma have classical ancestors in the method of types: the classical universal code recalled in \zcref{sec:intro:compression}, and Hoeffding's test, which rejects a hypothesis $\sigma$ when the relative entropy of the type with respect to $\sigma$ is at least a threshold \cite[Thm.~III.2]{csiszar_method_1998}, as the test of \zcref{thm:stein} does with the empirical relative entropy. That Schur--Weyl duality provides a quantum method of types, with Young diagrams in the place of types, is a standard point of view; see \cite[Ch.~6, in particular Secs.~6.1 and~6.2]{harrow_applications_2005} and the references given there, among them \cite{keyl_estimating_2001,hayashi_optimal_2002,hayashi_quantum_2002}. A different quantum analogue of the type, which also estimates the eigenbasis, is in \cite[Thm.~1]{grootveld_quantum_2026}, with an application to composite hypothesis testing in \cite[Thm.~3]{grootveld_quantum_2026}. In these works the source is i.i.d. An exception is \cite{notzel_hypothesis_2014}, where the null hypothesis is an arbitrarily varying source, i.e.\ a product state whose sites may be in different states from a given set: it is tested against $\sigma^{\otimes n}$ with tests built from projections onto permutation-invariant subspaces \cite[Thm.~1 and Remark~1]{notzel_hypothesis_2014}, and for a finite set the normalised Young diagram concentrates at the spectrum of the average of the single-site states \cite[Lemma~2]{notzel_hypothesis_2014}.
For general sequences of states, the optimal compression rate is the spectral sup-entropy rate \cite[Thm.~1]{bowen_quantum_2006}, the quantum version of the classical formula \cite[Thm.~3]{han_approximation_1993} of the information-spectrum approach. This approach also needs no equipartition property, but its typical subspaces are built from the source itself. For a permutation-invariant source, \zcref{cor:comp}(b) evaluates this rate as the largest entropy of a de Finetti component, in agreement with the formula for a mixture of two sources in \cite[Thm.~3]{bowen_quantum_2006}.
% han_approximation_1993: Thm. 3 in Sec. III (the minimum achievable fixed-length source coding rate of an arbitrary finite-alphabet source is its sup-entropy rate) and the term ``information spectrum'' (Sec. II) checked in the published version, the PDF in references-pdf.
For entanglement distillation, the one-shot rate is governed by smooth zero-coherent informations \cite{buscemi_distilling_2010}. Universal one-way distillation for compound-i.i.d.\ sources is in \cite[Thm.~8]{bjelakovic_universal_2013} and \cite[Cor.~19(1)]{boche_resource_2014}. Universal two-way distillation of i.i.d.\ sources at the distillable entanglement was obtained recently in \cite[Thm.~3]{tirone_universal_2026} and \cite[Thm.~4]{takagi_universal_2026}, and \cite[Thm.~4]{tirone_universal_2026} also determines the best worst-case rate for a family of states. For almost i.i.d.\ sources in the sense of \cite[Def.~2.1]{mazzola_almost-iid_2026} along a known state $\rho$, \cite[Thm.~23]{datta_robustness_2026} achieves every rate below $E_D(\rho)$ with one protocol for all such sources. Universal distillation under non-entangling operations, based on a composite generalised quantum Stein's lemma, is in \cite[Thm.~2]{lami_universal_2026}. The generalised quantum Stein's lemma itself, with a composite alternative hypothesis and an i.i.d.\ null hypothesis, was proved in \cite[Thm.~1]{hayashi_generalized_2025} and \cite[Thm.~1]{lami_solution_2025}. It was extended to almost i.i.d.\ null hypotheses in \cite[Thm.~4.3]{mazzola_robust_2026} and \cite[Thm.~11]{girardi_generalised_2026}. \zcref{sec:composite} extends it to de Finetti classes; from these two works it uses a stability condition on the alternative hypothesis and the continuity of the regularised relative entropy. Closest to the present approach, \cite{rizzo_universal_2026} construct explicit Schur--Weyl codes for universal distillation and quantum communication. They also average over a common random permutation, use that a permutation-invariant state is maximally mixed on each $S_n$-irreducible carrier, and certify the hashing rate through the empirical conditional entropy of the Schur labels. For i.i.d.\ sources they obtain explicit error exponents and second-order rates, which are optimal for maximally correlated states. We do not study error exponents or second-order rates. Their robustness result for almost i.i.d.\ sources concerns de Finetti measures concentrated at a single state, i.e.\ the class $\fS[\{\rho\}]$ (\zcref{lem:twosite}).

\paragraph{Structure of the paper.} \zcref{sec:setting} defines sources, de Finetti classes, tasks and optimal universal rates, and proves the chain of inequalities and the theorem on largest achievable classes of sources; it ends with one-way entanglement distillation as an example without a largest class. \zcref{sec:general} introduces weak Schur sampling, with examples, defines de Finetti statistics, and proves the general theorem for tasks controlled by a statistic. \zcref{sec:tasks} applies the general theorem to compression, purity distillation, state merging, classical compression with quantum side information, Stein's lemma (also against composite alternative hypotheses) and the distillation of golden units under resource non-generating maps. \zcref{sec:channels} gives sufficient conditions for membership in a de Finetti class, with examples. \zcref{sec:ratefree} treats variable-rate protocols, whose rate depends on the source. \zcref{sec:open} collects open questions. \zcref{App:Proof:dFclasses} contains proofs for de Finetti classes, and \zcref{App:Proof:allsites} a de Finetti theorem on all sites, in Wasserstein distance, which is used for composite alternative hypotheses.
\section{Sources, protocols and optimal rates}\label{sec:setting}

This section sets up the language of the paper. We first introduce sources and their de Finetti measures, which define the classes $\fS[\cK]$ (\zcref{sec:dF}). We then abstract from the familiar example of Schumacher compression the notion of a task, a protocol and an optimal universal rate (\zcref{sec:protocols}). Finally we compare three kinds of source classes and introduce three properties, de Finetti-tightness, compound-tightness and source-tightness. The first two give achievability results for every class of sources, the third gives a converse for classes with a permutation symmetry, and together they yield a largest achievable class of sources if the i.i.d.\ rate is upper semicontinuous (\zcref{sec:chain}). We show with one-way entanglement distillation that in general a largest class need not exist (\zcref{sec:nolargest}).

\subsection{Notation}

Throughout, $\cH$ is a Hilbert space of dimension $d<\infty$, $\cD(\cH)$ is the set of states, $\Herm(\cH)$ is the real vector space of Hermitian operators with the Hilbert--Schmidt inner product $\langle X,Y\rangle=\Tr XY$, and logarithms are to base $2$. We write $S(\vartheta)=-\Tr\vartheta\log\vartheta$, $D(\vartheta\|\sigma)=\Tr\vartheta(\log\vartheta-\log\sigma)$, $H(t)$ for the Shannon entropy of a probability vector $t$, $h_2(x):=H(x,1-x)$ for the binary entropy, $\norm{\cdot}_1$ for the trace norm and $\norm{\cdot}_\infty$ for the operator norm. $L(\cH)$ is the set of linear operators on $\cH$, $[n]:=\{1,\dots,n\}$, and $\spec^\downarrow\vartheta\in\mathbb R^d$ is the spectrum of $\vartheta$ sorted in non-increasing order.

A \emph{source} is a sequence $\omega=(\omega_n)_{n\ge1}$ with $\omega_n\in\cD(\cH^{\otimes n})$. For $\pi\in S_n$, $W_\pi$ is the unitary on $\cH^{\otimes n}$ that permutes the tensor factors, $W_\pi(\psi_1\otimes\cdots\otimes\psi_n)=\psi_{\pi^{-1}(1)}\otimes\cdots\otimes\psi_{\pi^{-1}(n)}$. The permutation twirl is $\Tw_n(X):=\frac1{n!}\sum_\pi W_\pi XW_\pi^\dagger$, and we write
\[
\bom_n:=\Tw_n(\omega_n)
\]
for the permutation-averaged source. For an operator $X$ on $\cH^{\otimes n}$ and $I\subseteq[n]$, $X_I$ is its marginal on the sites in $I$, taken in increasing order, and $X_{[k]}:=X_{\{1,\dots,k\}}$. An operator $X$ on $\cH^{\otimes n}$ is \emph{permutation invariant} if $W_\pi XW_\pi^\dagger=X$ for all $\pi\in S_n$; then $X_I=X_{[k]}$ for every $|I|=k$. The notation of this subsection is used throughout without further reference. 

We use the following nomenclature for sources which are weakly almost i.i.d.\ along a reference state:
\begin{definition}[Weakly almost i.i.d.\ sources]\label{def:waiid}
Let $\rho\in\cD(\cH)$. Given a source $\omega$:
\begin{enumerate}[label=(\alph*)]
\item $\omega$ is \emph{weakly almost i.i.d.\ along $\rho$} if $\E_{I\subseteq[n],|I|=k}\norm{(\omega_n)_I-\rho^{\otimes k}}_1\to0$ for every $k$ \cite[Def.~11]{girardi_new_2026}, \cite[Def.~1]{datta_entropy_2026};
\item $\omega$ is \emph{permuted weakly almost i.i.d.\ along $\rho$} if $(\bom_n)_n$ is weakly almost i.i.d.\ along $\rho$, i.e.\ $\norm{\bom_{n,[k]}-\rho^{\otimes k}}_1\to0$ for every $k$. It suffices to check this for $k=2$ (\zcref{lem:twosite}).
\end{enumerate}
\end{definition}

Since $\bom_{n,[k]}$ is an average of permuted marginals $(\omega_n)_I$ and $\rho^{\otimes k}$ is permutation invariant, (a) implies (b) by convexity of the trace norm.

\subsection{De Finetti measures and de Finetti classes}\label{sec:dF}

Our sources are arbitrary sequences of states, so we need a way to say which single-site states a source is ``made of''. The answer comes from the quantum de Finetti theorem. Consider first a source that is a mixture of i.i.d.\ states, $\omega_n=\int\vartheta^{\otimes n}\,d\mu(\vartheta)$ for a probability measure $\mu$ on $\cD(\cH)$. Such a source is made of the states in the support of $\mu$: a protocol that works for each $\vartheta^{\otimes n}$ with $\vartheta$ in the support, uniformly, also works for $\omega_n$ if its success function is linear in the state, because its value on $\omega_n$ is then an average. (For the entanglement fidelity this fails, as we will see in \zcref{sec:ratefree}; for such tasks the de Finetti classes are still the right notion, for the reasons given in \zcref{sec:stat}.) The de Finetti theorem says that every permutation-invariant state looks like such a mixture on few sites. More precisely, if we average a general state $\omega_n$ over all permutations of the $n$ sites, the marginals of the result on $k\ll n$ sites are close to $\int\vartheta^{\otimes k}d\mu_n(\vartheta)$ for some measure $\mu_n$. Many protocols in quantum Shannon theory start by permuting the sites at random (or are invariant under permutations anyway), and for them only the permutation-averaged state matters. This motivates the following definitions.

As an example, consider the fixed string $\omega_n=\proj{0}^{\otimes\lfloor n/2\rfloor}\otimes\proj1^{\otimes\lceil n/2\rceil}$. Its permutation average is the uniform mixture of all strings with $n/2$ zeros. One finds that its marginals on few sites are close to $\vartheta^{\otimes k}$ with $\vartheta=\frac12(\proj0+\proj1)$, and so $\mu_n\to\delta_\vartheta$, although the source is pure and has no randomness at all. The de Finetti measures therefore see only the local statistics of the source after averaging over the order of the sites. Long-range correlations are invisible to them. Whether this is the right notion in general depends on the task, although we find that many tasks which have a characterisation via an entropic quantity are what we call \enquote{controlled by a statistic} (\zcref{sec:stat}). For such tasks, the protocols can afford to forget the order, and the classes defined below are then the largest classes closed under permutation twirling on which universal protocols exist (\zcref{thm:stat}). It is not the right notion for classical compression with quantum side information with deterministic encoders, nor for randomness extraction: there a fixed string behaves differently from the random string that it resembles locally (\zcref{sec:cqsw}).

\begin{definition}[De Finetti sequences]\label{def:dFmeasures}
Let $\omega$ be a source on $\cH$. A sequence $(\mu_n)_n$ of Borel probability measures on $\cD(\cH)$ is a \emph{de Finetti sequence} for $\omega$ if its errors
\[
\varepsilon_k(n):=\norm{\bom_{n,[k]}-\int\vartheta^{\otimes k}\,d\mu_n(\vartheta)}_1
\]
tend to $0$ as $n\to\infty$, for every $k\ge1$. This is a property of the sequence, not of the single measures: changing finitely many $\mu_n$ does not affect it. Informally, we still speak of the \emph{de Finetti measures} $\mu_n$ of $\omega$.
\end{definition}

\begin{lemma}[Existence and uniqueness of de Finetti sequences]\label{lem:definetti}
Every source $\omega$ on $\cH$ has a de Finetti sequence (\zcref{def:dFmeasures}) with errors
\begin{equation}\label{eq:dF}
\varepsilon_k(n)\le\frac{4d^2k}{n}\qquad(k\le n).
\end{equation}
If $(\mu_n)$ and $(\mu'_n)$ are two de Finetti sequences for $\omega$, then $\int g\,d\mu_n-\int g\,d\mu'_n\to0$ for every continuous $g$ on $\cD(\cH)$. In particular $(\mu_n)$ and $(\mu'_n)$ have the same weak limit points.
\end{lemma}

\begin{proof}
Existence is the de Finetti theorem for permutation-invariant states \cite[Thm.~II.7 and its proof]{christandl_one-and--half_2007}; the measure constructed there depends only on the $n$-site state, not on $k$, and gives trace distance $\frac12\norm{\cdot}_1$ at most $2d^2k/n$. For the second claim, the functions $\vartheta\mapsto\Tr(\vartheta^{\otimes k}Y)$, with $k\ge0$ and $Y\in L(\cH^{\otimes k})$, form a $*$-algebra of continuous functions. It contains the constants, and it is closed under products, since $\Tr(\vartheta^{\otimes k}Y)\Tr(\vartheta^{\otimes k'}Y')=\Tr(\vartheta^{\otimes(k+k')}Y\otimes Y')$, under complex conjugation, and under sums, since $\Tr(\vartheta^{\otimes k}Y)=\Tr(\vartheta^{\otimes k'}Y\otimes\1^{\otimes(k'-k)})$ for $k'\ge k$ because $\Tr\vartheta=1$. It separates points (take $k=1$). By Stone--Weierstrass it is dense in $C(\cD(\cH))$. On such a function,
\[
\Big|\int\Tr(\vartheta^{\otimes k}Y)\,d\mu_n-\int\Tr(\vartheta^{\otimes k}Y)\,d\mu'_n\Big|\le\norm{Y}_\infty\Big(\norm{\bom_{n,[k]}-\textstyle\int\vartheta^{\otimes k}d\mu_n}_1+\norm{\bom_{n,[k]}-\textstyle\int\vartheta^{\otimes k}d\mu'_n}_1\Big)\to0.
\]
Uniform approximation extends this to every continuous $g$, because both integrals are taken with respect to probability measures. If $\mu_{n_j}\to\nu$ weakly, pass to a further subsequence with $\mu'_{n_j}\to\nu'$ (the probability measures on a compact metric space are weakly sequentially compact); then $\int g\,d\nu=\int g\,d\nu'$ for all $g$, so $\nu=\nu'$.
\end{proof}

For a de Finetti sequence $(\mu_n)$ for $\omega$, we write $\fM(\omega)$ for the set of its weak limit points, which by \zcref{lem:definetti} does not depend on the choice. We call $\fM(\omega)$ the \emph{asymptotic de Finetti measures} of $\omega$; it is used throughout without further reference, as is the class $\fS[\cK]$ defined next.

\begin{definition}[De Finetti classes]\label{def:Kdf}
Let $\cK\subseteq\cD(\cH)$ be closed. A source $\omega$ is \emph{$\cK$-de Finetti} if $\nu(\cK)=1$ for every $\nu\in\fM(\omega)$. We write $\fS[\cK]$ for the class of such sources and call it the \emph{de Finetti class} of $\cK$.
\end{definition}

\begin{lemma}[Basic properties of de Finetti classes]\label{lem:basic}
Let $\cK,\cK'\subseteq\cD(\cH)$ be closed.
\begin{enumerate}[label=(\alph*)]
\item If $\cK\subseteq\cK'$, then $\fS[\cK]\subseteq\fS[\cK']$.
\item $\fS[\{\rho\}]$ is the class of permuted weakly almost i.i.d.\ sources along $\rho$ (\zcref{def:waiid}(b)).
\item For $\vartheta\in\cD(\cH)$, the i.i.d.\ source $(\vartheta^{\otimes n})_n$ lies in $\fS[\cK]$ if and only if $\vartheta\in\cK$.
\item $\fS[\cK]$ is closed under permutations: if $\omega\in\fS[\cK]$ and $(\pi_n)$ is any sequence with $\pi_n\in S_n$, then $(W_{\pi_n}\omega_nW_{\pi_n}^\dagger)_n\in\fS[\cK]$.
\item $\fS[\cK\cap\cK']=\fS[\cK]\cap\fS[\cK']$.
\end{enumerate}
\end{lemma}

\begin{proof}
(a) is immediate. (b) If $\bom_{n,[k]}\to\rho^{\otimes k}$ for all $k$, then $\mu_n=\delta_\rho$ is a de Finetti sequence, so $\fM(\omega)=\{\delta_\rho\}$. Conversely, if every limit point of $(\mu_n)$ is $\delta_\rho$, then $\mu_n\to\delta_\rho$ weakly by compactness, so $\int\vartheta^{\otimes k}d\mu_n\to\rho^{\otimes k}$, and since $\varepsilon_k(n)\to0$ also $\bom_{n,[k]}\to\rho^{\otimes k}$. (c) Take $\mu_n=\delta_\vartheta$. (d) The permuted source has the same $\bom_n$. (e) A measure gives full weight to $\cK\cap\cK'$ iff it gives full weight to both sets.
\end{proof}

Every source has a smallest de Finetti class that contains it:

\begin{definition}[De Finetti components of a source]\label{def:components}
For a source $\omega$, let $\cK_\omega\subseteq\cD(\cH)$ be the closure of the union of the supports of all asymptotic de Finetti measures $\nu\in\fM(\omega)$. We call the states in $\cK_\omega$ the \emph{de Finetti components} of $\omega$.
\end{definition}

For closed $\cK$, $\nu(\cK)=1$ holds iff $\supp\nu\subseteq\cK$. So $\omega\in\fS[\cK]$ iff $\cK_\omega\subseteq\cK$, and $\fS[\cK_\omega]$ is indeed the smallest de Finetti class containing $\omega$. The set $\cK_\omega$ is nonempty, and it depends on $\omega$ only through the permutation averages $\bom_n$, because the same is true for $\fM(\omega)$. For example, $\cK_\omega=\{\vartheta\}$ for the i.i.d.\ source $\omega_n=\vartheta^{\otimes n}$.

The definition of $\fS[\cK]$ goes through the de Finetti measures, but membership can also be read off from the marginals directly: they have to be asymptotically mixtures of i.i.d.\ states from $\cK$.

\begin{lemma}[De Finetti classes through marginals]\label{lem:convhull}
Let $\cK\subseteq\cD(\cH)$ be nonempty and closed, for $k\ge1$ let $\cK^{(k)}:=\{\vartheta^{\otimes k}:\vartheta\in\cK\}$, and let $\operatorname{conv}\cK^{(k)}$ be its convex hull. A source $\omega$ lies in the de Finetti class $\fS[\cK]$ (\zcref{def:Kdf}) if and only if, for every $k\ge1$,
\[
\min_{\sigma_k\in\operatorname{conv}\cK^{(k)}}\norm{\bom_{n,[k]}-\sigma_k}_1\xrightarrow[n\to\infty]{}0 ,
\]
where $\bom_{n,[k]}$ is the marginal on $k$ sites of the permutation-averaged state $\bom_n$.
\end{lemma}

The proof is given in \zcref{App:Proof:dFclasses}.

\begin{remark}[Two sites do not suffice in general]\label{rem:twosites}
For $\cK=\{\rho\}$, \zcref{lem:convhull} reduces to \zcref{lem:basic}(b), and the condition for $k=2$ implies the one for all $k$ (\zcref{lem:twosite}). For larger sets $\cK$ this fails in general, so membership in $\fS[\cK]$ cannot always be decided from the marginals on two sites. These determine only the first two moments $\int\vartheta\,d\nu$ and $\int\vartheta^{\otimes2}d\nu$ of an asymptotic de Finetti measure $\nu$. If these are the moments of the point mass at $\rho$, then $\nu$ has no variance and is this point mass, but in general they do not determine $\nu$. For example, let $\vartheta_q:=(1-q)\proj0+q\proj1$. The sources
\[
\tfrac12\vartheta_{1/4}^{\otimes n}+\tfrac12\vartheta_{3/4}^{\otimes n}\qquad\text{and}\qquad\tfrac18\vartheta_0^{\otimes n}+\tfrac34\vartheta_{1/2}^{\otimes n}+\tfrac18\vartheta_1^{\otimes n}
\]
have the same marginals on two sites, because $q$ has mean $\frac12$ and variance $\frac1{16}$ in both cases. So for $\cK=\{\vartheta_{1/4},\vartheta_{3/4}\}$ both satisfy the condition of \zcref{lem:convhull} for $k=2$, but only the first one lies in $\fS[\cK]$.
\end{remark}

\subsection{Protocols and optimal universal rates}\label{sec:protocols}

All tasks in this paper fit one pattern, which we first describe for compression. Schumacher's protocol for an i.i.d.\ source $\rho^{\otimes n}$ projects onto the typical subspace of $\rho$, of dimension about $2^{nS(\rho)}$ \cite{schumacher_quantum_1995}. However, as described in \zcref{sec:intro:compression}, there exists a protocol that does not need to know $\rho$: at cost $s$, it projects onto the span of the Schur blocks whose Young diagram $\lambda$ has $H(\lambda/n)\le s$ (\zcref{sec:SW}), a subspace of dimension at most $\mathrm{poly}(n)\,2^{ns}$ that carries almost all of $\vartheta^{\otimes n}$ whenever $S(\vartheta)<s$.

The features of this example will be captured by the definitions below:
\begin{itemize}
\item For each $n$ there is a set of allowed protocols (here: codes), and each protocol comes with a \emph{rate} fixed in advance (here: $-\frac1n\log$ of the dimension of the code space, with a minus sign so that larger rates are better) and a \emph{success function} on each input state (here: the entanglement fidelity of the projected state).
\item A protocol is \emph{universal} for a class of sources if it does not depend on the source and its success function tends to $1$ on every source of the class. The Schur projector is universal for the class of all $\vartheta^{\otimes n}$ with $S(\vartheta)<s$, and also for the sources $\omega_n=\vartheta_n^{\otimes n}$ whose state may change with $n$, as long as $S(\vartheta_n)\le s-\delta$ for all $n$.
\end{itemize}

\begin{definition}[Tasks, protocols and success functions]\label{def:task}
Fix a finite-dimensional site space $\cH$.
\begin{enumerate}[label=(\alph*)]
\item A \emph{protocol} $P$ on $n$ sites has a \emph{rate} $r_P\in\mathbb R$ and a \emph{success function} $s_P$, which assigns to every state $\xi$ on $\cH^{\otimes n}$ a number $s_P(\xi)\in[0,1]$. Larger rates are better; for tasks with a cost, such as compression and state merging, the rate is minus the cost per site.
\item A \emph{task} on $\cH$ assigns to every $n\ge1$ a set $\cP_n$ of protocols on $n$ sites.
\item The success function is \emph{linear} if $s_P(\xi)=\Tr(E_P\xi)$ for an operator $0\le E_P\le\1$.
\end{enumerate}
\end{definition}

As another example, for Stein's lemma against $\sigma$, the protocols are tests $0\le T\le\1$, with rate $-\frac1n\log\Tr(T\sigma^{\otimes n})$ and linear success function $\xi\mapsto\Tr(T\xi)$. For compression they are codes with rate $-\frac1n\log M$ for $M$ the dimension of the code space and success function the entanglement fidelity, which is not linear. The tasks are defined precisely in \zcref{sec:tasks}. In each case the success function is chosen so that $s_{P_n}(\omega_n)\to1$ is equivalent to the error criterion that is usual for the task. Throughout, the rate of a protocol is fixed in advance; variable-rate protocols, whose rate depends on a measurement outcome, are the subject of \zcref{sec:ratefree}.

\begin{definition}[Optimal universal rate, compound-i.i.d.\ class, achievable classes]\label{def:achieve}
Consider a task on $\cH$ (\zcref{def:task}).
\begin{enumerate}[label=(\alph*)]
\item A rate $R\in\mathbb R$ is \emph{universally achievable} on a class $\cC$ of sources if there are protocols $P_n\in\cP_n$, defined for all large $n$ and independent of the source, with $r_{P_n}\ge R$ and $s_{P_n}(\omega_n)\to1$ for every $\omega\in\cC$. The \emph{optimal universal rate} $\Rs(\cC)$ is the supremum of these $R$, with $\sup\emptyset=-\infty$ and $\Rs(\emptyset):=+\infty$.
\item The \emph{compound-i.i.d.\ class} of a set $\cK\subseteq\cD(\cH)$ is
\[
\fI[\cK]:=\big\{\omega:\ \omega_n=\vartheta_n^{\otimes n}\text{ with }\vartheta_n\in\cK\text{ for every }n\big\}.
\]
For a single state, $\fI[\{\vartheta\}]$ is the \emph{i.i.d.\ class} of $\vartheta$; it contains only the source $(\vartheta^{\otimes n})_n$. We call $\Rs(\fI[\cK])$ the \emph{compound rate} of $\cK$ and $\Rid{\vartheta}$ the \emph{i.i.d.\ rate} of $\vartheta$.
\item A class $\cC$ of sources is \emph{achievable at rate $R$} if $\Rs(\cC)\ge R$, i.e.\ if every $R'<R$ is universally achievable on $\cC$. For tasks with a cost, \emph{achievable at cost $s$} means achievable at rate $-s$.
\end{enumerate}
\end{definition}

The notation $\fI[\cK]$ and $\Rs$ is used throughout without further reference. For compression, $\Rid{\vartheta}=-S(\vartheta)$ by Schumacher's theorem, and for $0\le s\le\log d$ the example above, together with the converse of Schumacher's theorem for a state with $S(\vartheta)=s$, shows that $\cK=\{\vartheta:S(\vartheta)\le s\}$ has compound rate $-s$. We will see in \zcref{sec:stat} that even the de Finetti class $\fS[\cK]$ is achievable at rate $-s$: the Schur projector works on this whole class, not only on the compound-i.i.d.\ class.

The state of a source in $\fI[\cK]$ may change with $n$. This is what makes $\Rs(\fI[\cK])$ the compound rate in the usual sense: for protocols $P_n$ and nonempty $\cK$,
\begin{equation}\label{eq:uniform}
s_{P_n}(\omega_n)\to1\ \text{ for every }\omega\in\fI[\cK]\quad\Longleftrightarrow\quad\inf_{\vartheta\in\cK}s_{P_n}(\vartheta^{\otimes n})\to1 .
\end{equation}
The implication from right to left is immediate. Conversely, if the infimum does not tend to $1$, there are $c>0$, a subsequence $(n_j)$ and states $\vartheta_j\in\cK$ with $s_{P_{n_j}}(\vartheta_j^{\otimes n_j})\le1-c$. Then the source with $\omega_{n_j}=\vartheta_j^{\otimes n_j}$ and $\omega_n=\vartheta_0^{\otimes n}$ otherwise, for some $\vartheta_0\in\cK$, lies in $\fI[\cK]$, but the success function does not tend to $1$ on it.

The optimal rate $\Rs$ decreases as the class grows. So every subclass of a class achievable at rate $R$ is achievable at rate $R$; in particular, if $\fS[\cK']$ is achievable at rate $R$ and $\cK\subseteq\cK'$, then so is $\fS[\cK]$, by \zcref{lem:basic}(a). The class $\fS[\emptyset]=\emptyset$ is achievable at every rate.

\subsection{The basic chain and three kinds of tightness}\label{sec:chain}

For a closed set $\cK$ of single-site states we now have three classes of sources, ordered by inclusion: the i.i.d.\ classes $\fI[\{\vartheta\}]$ of the states $\vartheta\in\cK$, the compound-i.i.d.\ class $\fI[\cK]$, and the de Finetti class $\fS[\cK]$. Going from the first to the second, the protocol no longer knows the state. Going from the second to the third, the source need no longer be a product state: it may be a mixture of product states, or carry correlations between distant sites, or be a permutation of such a state. The optimal rates are ordered accordingly.

\begin{lemma}[The basic chain]\label{lem:compound}
Let $\cK\subseteq\cD(\cH)$ be closed, and consider a task on $\cH$ with optimal universal rates $\Rs$ (\zcref{def:achieve}).
\begin{enumerate}[label=(\alph*)]
\item $\fI[\cK]\subseteq\fS[\cK]$. In particular, if $\cK\ne\emptyset$, protocols with $s_{P_n}(\omega_n)\to1$ for every $\omega\in\fS[\cK]$ satisfy $\inf_{\vartheta\in\cK}s_{P_n}(\vartheta^{\otimes n})\to1$.
\item $\Rs(\fS[\cK])\le\Rs(\fI[\cK])\le\inf_{\vartheta\in\cK}\Rid{\vartheta}$.
\item If the de Finetti class $\fS[\cK]$ is achievable at rate $R$, then every $\vartheta\in\cK$ has i.i.d.\ rate $\Rid{\vartheta}\ge R$.
\item For every source $\omega$, with permutation average $\bom:=(\bom_n)_n$ and de Finetti components $\cK_\omega$ (\zcref{def:components}), $\Rs(\fS[\cK_\omega])\le\Rs(\{\omega,\bom\})\le\Rs(\{\bom\})$.
\end{enumerate}
\end{lemma}

\begin{proof}
(a) Let $\omega\in\fI[\cK]$, with $\omega_n=\vartheta_n^{\otimes n}$. The point masses at $\vartheta_n$ form a de Finetti sequence for $\omega$ with zero errors, and their weak limit points are point masses at points of the closed set $\cK$. So $\omega\in\fS[\cK]$. For the second statement, let $P_n$ be protocols whose success function tends to $1$ on every source in $\fS[\cK]$. By the inclusion just shown, it tends to $1$ on every source in $\fI[\cK]$, and by \eqref{eq:uniform} this means that $\inf_{\vartheta\in\cK}s_{P_n}(\vartheta^{\otimes n})\to1$.

(b) $\Rs$ decreases as the class grows, and $\fI[\{\vartheta\}]\subseteq\fI[\cK]$ for $\vartheta\in\cK$. Use (a). (For $\cK=\emptyset$ all three terms are $+\infty$.)

(c) By (b), $\Rid{\vartheta}\ge\Rs(\fS[\cK])\ge R$ for every $\vartheta\in\cK$.

(d) The source $\bom$ has the same permutation average as $\omega$, so $\cK_{\bom}=\cK_\omega$, and $\{\bom\}\subseteq\{\omega,\bom\}\subseteq\fS[\cK_\omega]$. Again, $\Rs$ decreases as the class grows.
\end{proof}

The two inequalities in (b) and those in (d) have different meanings, and they are strict for different reasons. We give names to the cases of equality.

\begin{definition}[De Finetti-tight, compound-tight, source-tight]\label{def:ce}
A task on $\cH$ (\zcref{def:task}), with optimal universal rates $\Rs$, compound-i.i.d.\ classes $\fI[\cK]$ and de Finetti classes $\fS[\cK]$ (\zcref{def:achieve,def:Kdf}), is
\begin{enumerate}[label=(\alph*)]
\item \emph{de Finetti-tight} if $\Rs(\fS[\cK])=\Rs(\fI[\cK])$ for every closed $\cK\subseteq\cD(\cH)$;
\item \emph{compound-tight} if $\Rs(\fI[\cK])=\inf_{\vartheta\in\cK}\Rid{\vartheta}$ for every closed $\cK$;
\item \emph{source-tight} if $\Rs(\{\bom\})=\Rs(\fS[\cK_\omega])$ for every source $\omega$, where $\bom=(\bom_n)_n$ is its permutation average and $\cK_\omega$ the set of its de Finetti components (\zcref{def:components}).
\end{enumerate}
\end{definition}

De Finetti-tightness says that correlations cost nothing: the de Finetti class, whose states are controlled only through their marginals on few sites and may carry long-range correlations, is no harder than the compound-i.i.d.\ class. Compound-tightness says that not knowing the state costs nothing: the compound source is no harder than its worst state. Compression is both (\zcref{sec:compression}). One-way entanglement distillation is not compound-tight: two states can each be distilled at rate $1$, while no single one-way protocol distils from both at any positive rate (\zcref{prop:nolargest}). The reason is that Alice has to process her half without knowing which state she holds, and she can learn only her own marginal. All tasks in \zcref{tab:results} except one-way distillation, for which we do not decide this, are de Finetti-tight, and we obtain this property from statistics (\zcref{sec:stat}). Not every task has it: classical compression with quantum side information and deterministic encoders, and randomness extraction, are compound-tight but not de Finetti-tight (\zcref{sec:cqsw}).

By \zcref{lem:compound}(b), a task is both de Finetti-tight and compound-tight if and only if
\begin{equation}\label{eq:worstcase}
\Rs(\fS[\cK])=\inf_{\vartheta\in\cK}\Rid{\vartheta}\qquad\text{for every closed }\cK\subseteq\cD(\cH),
\end{equation}
i.e.\ iff the universal rate on every de Finetti class is the i.i.d.\ rate of its worst state. This can also be phrased in terms of the sets $\cK$: \eqref{eq:worstcase} holds if and only if, for every $R\in\mathbb R$ and every closed $\cK\subseteq\cD(\cH)$,
\begin{equation}\label{eq:achievableK}
\fS[\cK]\text{ is achievable at rate }R\quad\Longleftrightarrow\quad\cK\subseteq\Kst_R:=\{\vartheta\in\cD(\cH):\Rid{\vartheta}\ge R\}.
\end{equation}
Indeed, if \eqref{eq:worstcase} holds, $\fS[\cK]$ is achievable at rate $R$ iff $\inf_{\vartheta\in\cK}\Rid{\vartheta}\ge R$ iff $\cK\subseteq\Kst_R$. Conversely, if \eqref{eq:achievableK} holds, then for closed $\cK$ the class $\fS[\cK]$ is achievable at every real $R\le\inf_{\vartheta\in\cK}\Rid{\vartheta}$, because $\cK\subseteq\Kst_R$ for these $R$. So $\Rs(\fS[\cK])\ge\inf_{\vartheta\in\cK}\Rid{\vartheta}$, and the chain gives equality.

So far we have compared only de Finetti classes with each other. The question of this paper is a stronger one: among \emph{all} classes of sources that are achievable at a given rate, is there a largest one? As explained in the introduction, we have to restrict to classes with some symmetry. We consider classes $\cC$ that are closed under permutations (\zcref{lem:basic}(d)), and classes that are \emph{closed under permutation twirling}, i.e.\ $(\bom_n)_n\in\cC$ whenever $\omega\in\cC$. De Finetti classes have both properties, because membership depends only on $\bom_n$.

This question has an achievability part and a converse part, and the three kinds of tightness divide the work between them. De Finetti-tightness and compound-tightness give the achievability part, for every class of sources and without any symmetry, because every source lies in the de Finetti class of its components (\zcref{prop:rates}(a) below). In particular, if $\Kst_R$ is closed, then $\fS[\Kst_R]$ is achievable at rate $R$ by \eqref{eq:achievableK}. But they give no upper bound on the optimal rate of a class that is not a de Finetti class, so they cannot exclude that a larger class is achievable at rate $R$ as well. This converse is what source-tightness is for. A protocol for the single source $\bom$ may depend on $\bom$, including its correlations, whereas a protocol for $\fS[\cK_\omega]$ knows only which i.i.d.\ states the source locally looks like. Source-tightness says that this additional knowledge gains nothing. If the task is also de Finetti-tight and compound-tight, then by \eqref{eq:worstcase} it takes the form
\[
\Rs(\{\bom\})=\inf_{\vartheta\in\cK_\omega}\Rid{\vartheta}\qquad\text{for every source }\omega,
\]
i.e.\ a permutation-averaged source is neither harder nor easier than the worst of its de Finetti components.

The permutation average in the definition cannot be omitted. For compression, the fixed string $\omega_n=\proj{0}^{\otimes\lfloor n/2\rfloor}\otimes\proj1^{\otimes\lceil n/2\rceil}$ of \zcref{sec:dF} has $\cK_\omega=\{\1/2\}$, so $\Rs(\fS[\cK_\omega])\le\Rid{\1/2}=-1$, but $\Rs(\{\omega\})=0$, because a code that knows the string needs only a one-dimensional code space. Equivalently, one can replace $\{\bom\}$ in the definition by $\{\omega,\bom\}$, the smallest class closed under permutation twirling that contains $\omega$. Indeed, if the task is source-tight, all three terms in \zcref{lem:compound}(d) are equal. Conversely, if the first two are equal for every source, apply this to $\bom$ in place of $\omega$; then both classes are $\{\bom\}$.

For a class closed under permutation twirling, source-tightness gives the converse one source at a time: with each of its sources $\omega$ the class contains $\bom$, so it is at least as hard as $\{\bom\}$ and, by source-tightness, as $\fS[\cK_\omega]$. Together with the achievability part, this determines the optimal rate of every such class:

\begin{proposition}[Optimal rates of classes of sources]\label{prop:rates}
Consider a task on $\cH$ (\zcref{def:task}). For a class $\cC$ of sources, let $\cK_\cC$ be the closure of $\bigcup_{\omega\in\cC}\cK_\omega$, where $\cK_\omega$ is the set of de Finetti components of $\omega$ (\zcref{def:components}), and let
\[
R_{\mathrm{iid}}(\cC):=\inf_{\omega\in\cC}\ \inf_{\vartheta\in\cK_\omega}\Rid{\vartheta}
\]
be the worst i.i.d.\ rate of a de Finetti component of a source in $\cC$.
\begin{enumerate}[label=(\alph*)]
\item \emph{Achievability.} If the task is de Finetti-tight and compound-tight (\zcref{def:ce}), then $\Rs(\cC)\ge\inf_{\vartheta\in\cK_\cC}\Rid{\vartheta}$ for every class $\cC$ of sources. If moreover $\vartheta\mapsto\Rid{\vartheta}$ is upper semicontinuous, then $\Rs(\cC)\ge R_{\mathrm{iid}}(\cC)$.
\item \emph{Converse.} Suppose that the task is source-tight (\zcref{def:ce}), and let $\cC$ be a class of sources that is closed under permutation twirling, i.e.\ $(\bom_n)_n\in\cC$ whenever $\omega\in\cC$, or, if the success functions are linear (\zcref{def:task}), closed under permutations, i.e.\ $(W_{\pi_n}\omega_nW_{\pi_n}^\dagger)_n\in\cC$ whenever $\omega\in\cC$ and $\pi_n\in S_n$ for all $n$. Then
\[
\Rs(\cC)\le\inf_{\omega\in\cC}\Rs(\fS[\cK_\omega])\le R_{\mathrm{iid}}(\cC).
\]
Moreover, $\Rs(\fS[\{\vartheta\}])=\Rid{\vartheta}$ for every $\vartheta\in\cD(\cH)$, i.e.\ a source-tight task is de Finetti-tight on single states.
\item \emph{Optimal rates.} If the task is de Finetti-tight, compound-tight and source-tight, and its i.i.d.\ rate is upper semicontinuous, then $\Rs(\cC)=R_{\mathrm{iid}}(\cC)$ for every class $\cC$ as in (b).
\end{enumerate}
\end{proposition}

\begin{proof}
(a) Every $\omega\in\cC$ lies in $\fS[\cK_\omega]$ (\zcref{def:components} and the remark after it), and $\fS[\cK_\omega]\subseteq\fS[\cK_\cC]$ by \zcref{lem:basic}(a). So $\cC\subseteq\fS[\cK_\cC]$, and since $\Rs$ decreases as the class grows, \eqref{eq:worstcase} gives $\Rs(\cC)\ge\Rs(\fS[\cK_\cC])=\inf_{\vartheta\in\cK_\cC}\Rid{\vartheta}$. For the second claim, note that the infimum of an upper semicontinuous function $f$ over the closure of a set $A$ equals its infimum over $A$: every $\vartheta\in\overline A$ is a limit of points $\vartheta_k\in A$, and $f(\vartheta)\ge\limsup_kf(\vartheta_k)\ge\inf_Af$. Apply this to $A=\bigcup_{\omega\in\cC}\cK_\omega$.

(b) Let $\omega\in\cC$. We first show that every rate $R$ that is universally achievable on $\cC$ is universally achievable on $\{\bom\}$. If $\cC$ is closed under permutation twirling, this holds because $\bom\in\cC$. Now let the success functions be linear and $\cC$ closed under permutations, let $P_n$ be protocols of rate at least $R$ whose success function tends to $1$ on every source in $\cC$, and choose for each $n$ a permutation $\pi_n$ that minimises $s_{P_n}(W_\pi\omega_nW_\pi^\dagger)$ over $\pi\in S_n$. The source $(W_{\pi_n}\omega_nW_{\pi_n}^\dagger)_n$ lies in $\cC$, so this minimum tends to $1$. By linearity, $s_{P_n}(\bom_n)$ is the average of $s_{P_n}(W_\pi\omega_nW_\pi^\dagger)$ over all $\pi$, so it is at least the minimum and also tends to $1$. In both cases, source-tightness and \zcref{lem:compound}(b) give
\[
\Rs(\cC)\le\Rs(\{\bom\})=\Rs(\fS[\cK_\omega])\le\inf_{\vartheta\in\cK_\omega}\Rid{\vartheta}.
\]
Taking the infimum over $\omega\in\cC$ gives the claim. For the last statement, apply source-tightness to the i.i.d.\ source $(\vartheta^{\otimes n})_n$: it is its own permutation average, its only de Finetti component is $\vartheta$, and its optimal rate is $\Rid{\vartheta}$ by \zcref{def:achieve}(b).

(c) Combine (a) and (b).
\end{proof}

Without source-tightness, only the lower bound of (a) remains, and it can be strict. For example, Stein's lemma against an alternative hypothesis $\sigma$ without full rank is de Finetti-tight and compound-tight, but not source-tight: a test can detect a single site outside the support of $\sigma$, which the de Finetti measures do not see (\zcref{rem:fullrank}). The last statement of (b) gives a simple test for source-tightness: a task with $\Rs(\fS[\{\vartheta\}])<\Rid{\vartheta}$ for some state $\vartheta$ is not source-tight. This applies to classical compression with quantum side information and deterministic encoders, and to randomness extraction, which are compound-tight but fail de Finetti-tightness already for single states (\zcref{sec:cqsw}).

\begin{theorem}[Largest achievable classes of sources]\label{thm:largest}
Consider a task on $\cH$. Recall that a class of sources is achievable at rate $R$ if every rate below $R$ is universally achievable on it (\zcref{def:achieve}), and let $\Kst_R=\{\vartheta\in\cD(\cH):\Rid{\vartheta}\ge R\}$ be the set of states whose i.i.d.\ rate is at least $R$.
\begin{enumerate}[label=(\alph*)]
\item Suppose that the task is de Finetti-tight, compound-tight and source-tight (\zcref{def:ce}), and that $\vartheta\mapsto\Rid{\vartheta}$ is upper semicontinuous. Then for every $R\in\mathbb R$ the de Finetti class $\fS[\Kst_R]$ is the largest class of sources achievable at rate $R$ among all classes closed under permutation twirling: it is achievable at rate $R$, and it contains every class of sources that is closed under permutation twirling and achievable at rate $R$. If the success functions of the task are linear (\zcref{def:task}), it is also the largest among all classes closed under permutations.
\item Conversely, suppose that for every $R\in\mathbb R$ there is a largest class of sources achievable at rate $R$ among all classes closed under permutation twirling, and that it is the de Finetti class of some closed set. Then this set is $\Kst_R$, and all hypotheses of (a) hold.
\item If $\vartheta_1,\vartheta_2\in\cD(\cH)$ satisfy
\[
\Rs(\fI[\{\vartheta_1,\vartheta_2\}])<R\le\min\{\Rid{\vartheta_1},\Rid{\vartheta_2}\},
\]
then there is no largest class of sources achievable at rate $R$, neither among the classes closed under permutations nor among the classes closed under permutation twirling.
\end{enumerate}
\end{theorem}

\begin{proof}
(a) By upper semicontinuity, $\Kst_R$ is closed. So $\fS[\Kst_R]$ is defined, and it is achievable at rate $R$ by \eqref{eq:achievableK}, which holds because the task is de Finetti-tight and compound-tight. It is closed under permutations and under permutation twirling, because the permuted and the twirled source have the same permutation average as the original one.

For the maximality, let $\cC$ be a class of sources that is achievable at rate $R$ and closed under permutation twirling, or, if the success functions are linear, closed under permutations. By \zcref{prop:rates}(b), $R_{\mathrm{iid}}(\cC)\ge\Rs(\cC)\ge R$, i.e.\ $\Rid{\vartheta}\ge R$ for every de Finetti component $\vartheta\in\cK_\omega$ of every source $\omega\in\cC$. So $\cK_\omega\subseteq\Kst_R$, and $\omega\in\fS[\cK_\omega]\subseteq\fS[\Kst_R]$.

(b) Let $\fS[\cM_R]$, with $\cM_R$ closed, be the largest class at rate $R$. If $\vartheta\in\cM_R$, then $\Rid{\vartheta}\ge R$ by \zcref{lem:compound}(c). Conversely, if $\Rid{\vartheta}\ge R$, then the i.i.d.\ class $\fI[\{\vartheta\}]$ is achievable at rate $R$. It consists of one permutation-invariant source, so it is closed under permutation twirling and contained in $\fS[\cM_R]$, and $\vartheta\in\cM_R$ by \zcref{lem:basic}(c). Hence $\cM_R=\Kst_R$. So every $\Kst_R$ is closed, i.e.\ the i.i.d.\ rate is upper semicontinuous. Since $\fS[\Kst_R]$ is achievable at rate $R$, so is $\fS[\cK]$ for every closed $\cK\subseteq\Kst_R$. Together with \zcref{lem:compound}(c) this is \eqref{eq:achievableK}, so the task is de Finetti-tight and compound-tight. Finally, let $\omega$ be a source and let $R\in\mathbb R$ with $R\le\Rs(\{\bom\})$. The class $\{\bom\}$ is closed under permutation twirling and achievable at rate $R$, so $\bom\in\fS[\Kst_R]$, i.e.\ $\cK_\omega=\cK_{\bom}\subseteq\Kst_R$. By \eqref{eq:achievableK}, $\Rs(\fS[\cK_\omega])\ge R$. Since this holds for all such $R$, $\Rs(\fS[\cK_\omega])\ge\Rs(\{\bom\})$, and with \zcref{lem:compound}(d) the task is source-tight.

(c) Each class $\fI[\{\vartheta_i\}]$ is achievable at rate $R$. It consists of one permutation-invariant source, so it is closed under permutations and under permutation twirling. A largest class, of either kind, would contain both i.i.d.\ sources. So for every $R'<R$ there would be protocols $P_n$ of rate at least $R'$ with $\min_is_{P_n}(\vartheta_i^{\otimes n})\to1$, and these succeed on every source in $\fI[\{\vartheta_1,\vartheta_2\}]$ by \eqref{eq:uniform}. Hence $\Rs(\fI[\{\vartheta_1,\vartheta_2\}])\ge R$, a contradiction.
\end{proof}

So all the content lies in the three kinds of tightness and in the semicontinuity of the i.i.d.\ rate. \zcref{sec:stat} obtains all of them at once from a statistic, and \zcref{sec:tasks} applies this to compression, purity distillation, state merging, classical compression with quantum side information, Stein's lemma and the distillation of golden units.

\subsection{A task without a largest class}\label{sec:nolargest}

In general one can construct tasks and protocols where any one of the three kinds of tightness fails, and if this is the case then, for some rate $R$, either there is no largest class achievable at rate $R$ among the classes of sources closed under permutation twirling, or there is one, but it is not a de Finetti class (\zcref{thm:largest}(b)). We take here the example of one-way entanglement distillation, where compound-tightness fails, and in this case no largest class exists.

\begin{definition}[One-way distillation protocols]\label{def:distillation}
Let $\cH=\cH_A\otimes\cH_B$, where the sites are the pairs $A_iB_i$. A \emph{one-way distillation protocol} $\Upsilon$ on $n$ sites consists of an instrument $\{\mathcal A_j\}_{j\in J}$ of Alice, with a finite set $J$ of messages, from her systems $A^n$ to a system $A_1$, and for each $j$ a channel $\mathcal B_j$ of Bob from his systems $B^n$ to a system $B_1$, where $\dim A_1=\dim B_1=L$. Alice sends $j$ to Bob, so that $\Upsilon=\sum_j\mathcal A_j\otimes\mathcal B_j$; no entanglement is supplied. The target is the maximally entangled state $\Phi_L$ of Schmidt rank $L$ on $A_1B_1$. The \emph{yield} is $\log L$, and the \emph{error} on a state $\xi$ on $A^nB^n$ is $\varepsilon_\Upsilon(\xi):=\frac12\norm{\Upsilon(\xi)-\Phi_L}_1$. As a task in the sense of \zcref{def:task}, the rate of $\Upsilon$ is $\frac1n\log L$ and its success function is $s_\Upsilon(\xi):=\bra{\Phi_L}\Upsilon(\xi)\ket{\Phi_L}$.
\end{definition}

The success function is linear. Since $\Phi_L$ is pure, $1-s_\Upsilon\le\varepsilon_\Upsilon\le(1-s_\Upsilon)^{1/2}$, so $s_\Upsilon\to1$ iff $\varepsilon_\Upsilon\to0$.

\begin{proposition}[No largest class for one-way distillation]\label{prop:nolargest}
Let $\cH_A=\cH_{A'}\otimes\cH_{A''}$ and $\cH_B=\cH_{B'}\otimes\cH_{B''}$ with all four factors $\mathbb C^2$. Let $\Phi_2$ be a two-qubit maximally entangled state and $\tau:=\frac{\1}{2}\otimes\frac{\1}{2}$ the maximally mixed product state of two qubits. Put
\[
\rho_1:=(\Phi_2)_{A'B'}\otimes\tau_{A''B''},\qquad\rho_2:=\tau_{A'B'}\otimes(\Phi_2)_{A''B''}.
\]
\begin{enumerate}[label=(\alph*)]
\item For $i=1,2$ and every $n$ there is a one-way distillation protocol (\zcref{def:distillation}) on $n$ sites with yield $n$ and error $0$ on $\rho_i^{\otimes n}$. In particular, $\Rid{\rho_i}\ge1$.
\item Every one-way distillation protocol $\Upsilon$ on $n$ sites with yield $\log L$ satisfies $s_\Upsilon(\rho_1^{\otimes n})+s_\Upsilon(\rho_2^{\otimes n})\le1+\frac1L$. In particular, if $L\ge2$, the success function is at most $\frac34$ on one of the two sources.
\end{enumerate}
Consequently, one-way distillation is not compound-tight (\zcref{def:ce}): $\Rs(\fI[\{\rho_1,\rho_2\}])\le0<1\le\min_i\Rid{\rho_i}$. Moreover, for every $R\in(0,1]$ there is no largest class of sources on which every rate below $R$ is universally achievable for one-way distillation (\zcref{def:achieve}), neither among the classes closed under permutations in the sense of \zcref{lem:basic}(d) nor among the classes $\cC$ closed under permutation twirling, i.e.\ with $(\bom_n)_n\in\cC$ whenever $\omega\in\cC$. This is the situation of \zcref{thm:largest}(c).
\end{proposition}

\begin{proof}
(a) By symmetry, consider $\rho_1$. Alice discards $A''$ and Bob discards $B''$ on every site, and no message is sent. This leaves $\Phi_2^{\otimes n}$ on $(A')^n(B')^n$, which is a maximally entangled state of Schmidt rank $2^n$, i.e.\ $\Phi_{2^n}$ after identifying $(\mathbb C^2)^{\otimes n}$ with $\mathbb C^{2^n}$ on both sides.

(b) Write $\Upsilon=\sum_j\mathcal A_j\otimes\mathcal B_j$ as in \zcref{def:distillation}. The idea is that Bob's processing depends on Alice's half only through the message $j$. So, given $j$, a copy of Bob that holds the partner of $(A')^n$ and a copy that holds the partner of $(A'')^n$ can both run Bob's part, and Alice's output cannot be maximally entangled with both copies.

Let $E_1,E_2,X_1,X_2$ be $n$-qubit systems, let $\pi_{X_i}$ be the maximally mixed state of $X_i$, and
\[
\Psi:=\Phi_2^{\otimes n}{}_{(A')^nE_1}\otimes\Phi_2^{\otimes n}{}_{(A'')^nE_2} .
\]
Let $\mathcal B^{(1)}_j$ be the channel $\mathcal B_j$ applied to $E_1X_1$ in place of Bob's $(B')^n(B'')^n$, with output $B_1$, and let $\mathcal B^{(2)}_j$ be $\mathcal B_j$ applied to $X_2E_2$ in place of $(B')^n(B'')^n$, with output a copy $B_2$ of $B_1$. Put
\[
\chi:=\sum_j\big(\mathcal A_j\otimes\mathcal B^{(1)}_j\otimes\mathcal B^{(2)}_j\big)\big(\Psi\otimes\pi_{X_1}\otimes\pi_{X_2}\big),
\]
a state on $A_1B_1B_2$. Tracing out $E_2$ from $\Psi$ leaves $\Phi_2^{\otimes n}$ on $(A')^nE_1$ and the maximally mixed state on $(A'')^n$. Together with $\pi_{X_1}$ this is $\rho_1^{\otimes n}$, with $E_1$ and $X_1$ in the roles of $(B')^n$ and $(B'')^n$. The channels $\mathcal B^{(2)}_j$ are trace preserving, so $\chi_{A_1B_1}=\Upsilon(\rho_1^{\otimes n})$, and in the same way $\chi_{A_1B_2}=\Upsilon(\rho_2^{\otimes n})$.

Let $P$ be the projector $\Phi_L$ on $A_1B_1$ and $Q$ the projector $\Phi_L$ on $A_1B_2$, each tensored with the identity on the third system. Then
\[
s_\Upsilon(\rho_1^{\otimes n})+s_\Upsilon(\rho_2^{\otimes n})=\Tr\big((P+Q)\,\chi\big)\le\norm{P+Q}_\infty .
\]
With $\ket{\Phi_L}=L^{-1/2}\sum_{a=1}^L\ket{aa}$, a direct computation gives $(\bra{\Phi_L}_{A_1B_1}\otimes\1_{B_2})\,Q\,(\ket{\Phi_L}_{A_1B_1}\otimes\1_{B_2})=L^{-1}\Tr_{A_1}(\Phi_L)_{A_1B_2}=L^{-2}\1_{B_2}$, i.e.\ $PQP=L^{-2}P$. Hence $\norm{PQ}_\infty^2=\norm{PQP}_\infty=L^{-2}$. Now let $x$ be a unit vector and $t:=\langle x,(P+Q)x\rangle=\norm{Px}^2+\norm{Qx}^2$. Since $\langle Px,Qx\rangle=\langle Px,PQ\,Qx\rangle$ has modulus at most $\norm{PQ}_\infty\norm{Px}\norm{Qx}\le\frac12\norm{PQ}_\infty t$, the Cauchy--Schwarz inequality gives
\[
t\le\norm{(P+Q)x}=\big(t+2\operatorname{Re}\langle Px,Qx\rangle\big)^{1/2}\le\big((1+\norm{PQ}_\infty)\,t\big)^{1/2},
\]
so $t\le1+\norm{PQ}_\infty=1+\frac1L$. Since $P+Q\ge0$, this shows $\norm{P+Q}_\infty\le1+\frac1L$.

For the consequences, let $R>0$ and suppose that protocols $\Upsilon_n$ of rate at least $R$ have success functions tending to $1$ on both i.i.d.\ sources $(\rho_1^{\otimes n})_n$ and $(\rho_2^{\otimes n})_n$. Their yield is at least $nR>0$, so $L\ge2$, and by (b) the success function is at most $\frac34$ on one of the two sources, for all large $n$; a contradiction. Since $\fI[\{\rho_1,\rho_2\}]$ contains both sources, $\Rs(\fI[\{\rho_1,\rho_2\}])\le0$, and $\Rid{\rho_i}\ge1$ by (a). For the last claim, let $R\in(0,1]$. Each i.i.d.\ class $\fI[\{\rho_i\}]$ consists of the single source $(\rho_i^{\otimes n})_n$, which is invariant under permutations of the sites, so the class is closed under permutations and under permutation twirling, and every rate below $R$ is universally achievable on it by (a). A largest class of either kind would contain both sources, and protocols for a rate in $(0,R)$ that are universal on it would succeed on both, which we have just excluded.
\end{proof}

In \zcref{prop:nolargest}, the two states have the same marginal on Alice's side, so she cannot find out which register to keep. The obstruction is specific to one-way communication. With two-way communication, Alice can measure a small sample and send the outcomes, and Bob can compare them with his own outcomes and tell Alice which register to keep; this distils at rate $1$ from both states. In the language of compound sources, \zcref{prop:nolargest} shows that the one-way capacity of $\{\rho_1,\rho_2\}$ is $0$, while each $\rho_i$ has one-way distillable entanglement $1$: at least $1$ by (a), and at most $1$ because $\rho_i$ and $\Phi_2$ can be converted into each other by local operations. This is an explicit example for \cite[Remark~3]{bjelakovic_universal_2013}, which states that the one-way capacity of a compound source can be strictly smaller than the minimum of the individual ones.

\section{The general theory: Weak Schur sampling and de Finetti statistics}\label{sec:general}

For the tasks of \zcref{sec:tasks}, membership in a de Finetti class can be read off from a measurement on the $n$ sites, the \emph{statistic} of the task, and the same statistic controls when protocols succeed and when they fail. This section introduces the measurement behind all our statistics, weak Schur sampling (\zcref{sec:SW}), then defines de Finetti statistics in general (\zcref{sec:dFstat}), and then proves one theorem that derives all properties of a task from two inequalities relating its protocols to its statistic (\zcref{sec:stat}).

\subsection{Weak Schur sampling: a primer}\label{sec:SW}

Readers familiar with Schur--Weyl duality can skip to the paragraph ``The precise statements'' below, which fixes the notation.

\paragraph{Two sites.} On $\cH\otimes\cH$, the swap $F$ has eigenvalues $\pm1$, and $\cH\otimes\cH$ splits into the symmetric subspace, with projector $P_{\mathrm{sym}}=\frac12(\1+F)$, and the antisymmetric subspace, with projector $P_{\mathrm{anti}}=\frac12(\1-F)$. Measuring $\{P_{\mathrm{sym}},P_{\mathrm{anti}}\}$ is the swap test. On a product state $\vartheta\otimes\vartheta$ it gives ``antisymmetric'' with probability $\frac12(1-\Tr\vartheta^2)$, so it estimates the purity of $\vartheta$, without any knowledge of the eigenbasis of $\vartheta$. Both projectors commute with $U\otimes U$ for every unitary $U$ and with the swap. They are the only nontrivial projectors with these two properties.

\paragraph{$n$ sites.} Weak Schur sampling is the analogue of the swap test on $n$ sites: the finest projective measurement on $\cH^{\otimes n}$ whose projectors commute with all permutations $W_\pi$ of the sites and with all $U^{\otimes n}$. Its outcomes are Young diagrams, i.e.\ vectors of $d$ integers $\lambda=(\lambda_1\ge\lambda_2\ge\dots\ge\lambda_d\ge0)$ with $\sum_i\lambda_i=n$; for $n=2$, $\lambda=(2,0,\dots)$ is the symmetric and $\lambda=(1,1,0,\dots)$ the antisymmetric subspace. We write $\Lambda_n$ for the random outcome. The basic fact, which makes it useful for us, is \cite{keyl_estimating_2001}:
\begin{quote}
\emph{On an i.i.d.\ state $\vartheta^{\otimes n}$, the normalised outcome $\lambda/n$ is close to the spectrum of $\vartheta$, sorted in non-increasing order, with high probability.}
\end{quote}
So weak Schur sampling acts as if it measured each site in the eigenbasis of $\vartheta$, which need not be known, and returned the frequencies of the eigenvectors. Heuristically, the probability of outcome $\lambda$ on $\vartheta^{\otimes n}$ is about $2^{-nD(\lambda/n\|p)}$, where $p$ is the sorted spectrum of $\vartheta$: the block of $\lambda$ has dimension about $2^{nH(\lambda/n)}$ (see \zcref[noname]{SW3}), and on it the eigenvalues of $\vartheta^{\otimes n}$ are at most about $\prod_ip_i^{\lambda_i}=2^{-n(H(\lambda/n)+D(\lambda/n\|p))}$. This heuristic is made precise in \cite[Theorem]{keyl_estimating_2001} and \cite[Thm.~1]{christandl_spectra_2006}. In \zcref{lem:localmoments,lem:schur} we prove a weaker, qualitative version of the fact, which suffices for our purposes. It holds for every source and is stated in terms of its de Finetti measures. On a general state the outcome is still well defined, and its law depends only on the permutation-averaged state. Some examples:
\begin{itemize}
\item A pure product state $\psi^{\otimes n}$ lies in the symmetric subspace, which is the block of the one-row diagram $\lambda=(n,0,\dots,0)$. So $\Lambda_n=(n,0,\dots)$ with certainty, and $\lambda/n=(1,0,\dots)$ is the spectrum of $\psi$.
\item More generally, every state supported in the symmetric subspace, such as a Dicke state $\ket{D_{n,k}}$ (the uniform superposition of all strings with $k$ zeros), gives $\lambda=(n,0,\dots)$, although its one-site marginal may be maximally mixed. This is consistent with the fact above: by the de Finetti theorem, such a state looks locally like a mixture of pure product states (\zcref{ex:dicke}).
\item For qubits, $\lambda=(\frac n2+J,\frac n2-J)$, where $J$ is the total spin of $n$ spin-$\frac12$ particles. Weak Schur sampling measures the total angular momentum $\mathbf J^2$. On $\vartheta^{\otimes n}$ with eigenvalues $p\ge\frac12\ge1-p$ the total spin is about $n(p-\frac12)$, i.e.\ $n/2$ times the length of the Bloch vector.
\item For the fixed string $\proj{0}^{\otimes n/2}\otimes\proj{1}^{\otimes n/2}$ of \zcref{sec:dF}, the outcome is concentrated near $\lambda/n=(\frac12,\frac12)$. Although the source is pure, it is distributed over many blocks, and weak Schur sampling sees the same entropy as on $(\1/2)^{\otimes n}$. This reflects that its only asymptotic de Finetti measure is the point mass at $\1/2$.
\end{itemize}
The empirical quantities of this paper are functions of $\lambda/n$: the \emph{Schur entropy} $H(\Lambda_n/n)$ estimates $S(\vartheta)$, and for a bipartite site space the difference $H(\Lambda^{AB}_n/n)-H(\Lambda^B_n/n)$ of the Schur entropies of $AB$ and of $B$ (measured jointly, as explained below) estimates $S(A|B)_\vartheta$. Since the projectors commute with every $U^{\otimes n}$, they also commute with observables such as $A^{\otimes n}$ for some Hermitian matrix $A$, and with sums of one-site observables, which can therefore be measured jointly with $\lambda$.

\paragraph{The precise statements.} We now state what we use.
A \emph{partition} $\kappa$ of $k$ is a non-increasing sequence $\kappa_1\ge\kappa_2\ge\dots\ge\kappa_\ell$ of positive integers with $|\kappa|:=\sum_j\kappa_j=k$; its entries are its \emph{parts}. For partitions $\kappa,\kappa'$, the partition $\kappa\cup\kappa'$ has as parts those of $\kappa$ and of $\kappa'$ together, and $\kappa\cup1^{m}$ is $\kappa$ with $m$ parts equal to $1$ appended. Every $\pi\in S_n$ decomposes uniquely into disjoint cycles. The lengths of these cycles, with fixed points counted as cycles of length $1$ and sorted non-increasingly, form a partition of $n$, the \emph{cycle type} of $\pi$. Two permutations are conjugate in $S_n$ iff they have the same cycle type.

Let $\Y_{n,d}$ be the set of Young diagrams with $n$ boxes and at most $d$ rows, i.e.\ the partitions $\lambda$ of $n$ with at most $d$ parts, written $\lambda=(\lambda_1,\dots,\lambda_d)$ with trailing zeros. Schur--Weyl duality gives a unitary isomorphism
\[
\cH^{\otimes n}\cong\bigoplus_{\lambda\in\Y_{n,d}}U_\lambda\otimes V_\lambda .
\]
Under it, $X^{\otimes n}$ ($X\in GL(d)$) acts on each summand as $q_\lambda(X)\otimes\1_{V_\lambda}$, where $q_\lambda$ is an irreducible representation of $GL(d)$ on $U_\lambda$. Likewise $W_\pi$ acts as $\1_{U_\lambda}\otimes[\pi]_\lambda$, where $\pi\mapsto[\pi]_\lambda$ is the irreducible representation of $S_n$ on $V_\lambda$ labelled by $\lambda$. Its \emph{character} is $\chi_\lambda(\pi):=\Tr[\pi]_\lambda$. It is real-valued and depends only on the cycle type of $\pi$. Let $P_\lambda$ be the projector onto the $\lambda$-summand. We use:
\begin{enumerate}[label=(SW\arabic*)]
\item\label{SW1} $P_\lambda=\frac{\dim V_\lambda}{n!}\sum_\pi\chi_\lambda(\pi)W_\pi$. Hence $P_\lambda$ commutes with every operator that commutes with all $W_\pi$, such as $X^{\otimes n}$ and $\frac1n\sum_iA^{(i)}$, where $A^{(i)}:=\1^{\otimes(i-1)}\otimes A\otimes\1^{\otimes(n-i)}$ is an operator $A$ on $\cH$ acting on site $i$.
\item\label{SW2} An operator commuting with all $W_\pi$ has the form $\bigoplus_\lambda M_\lambda\otimes\1_{V_\lambda}$. An operator commuting with all $W_\pi$ and all $U^{\otimes n}$, $U\in U(d)$, is a linear combination of the $P_\lambda$.
\item\label{SW3} $|\Y_{n,d}|\le(n+1)^d$ and $\dim U_\lambda\le(n+1)^{d(d-1)/2}$ \cite[Eq.~(7)]{christandl_spectra_2006} (there the roles of the letters $U_\lambda$ and $V_\lambda$ are interchanged). Moreover
\[
(n+d)^{-c_d}\,2^{nH(\lambda/n)}\le\dim V_\lambda\le2^{nH(\lambda/n)},\qquad c_d:=\tfrac{(d-1)(d+2)}2 .
\]
The upper bound holds because $V_\lambda$ is contained in the permutation module of dimension $\binom{n}{\lambda}$. The lower bound is \cite[Lemma~17]{rizzo_universal_2026}; see also \cite[Eq.~(13)]{datta_universal_2026}.
\item\label{SW4} If $X\ge0$ commutes with all $W_\pi$, then $\norm{XP_\lambda}_\infty\le\Tr(XP_\lambda)/\dim V_\lambda$. Indeed $XP_\lambda=M_\lambda\otimes\1_{V_\lambda}$ with $M_\lambda\ge0$ by \zcref[noname]{SW2}, and $\norm{M_\lambda}_\infty\le\Tr M_\lambda$.
\end{enumerate}

\emph{Weak Schur sampling} is the measurement $\{P_\lambda\}_\lambda$; its outcome is denoted $\Lambda_n$, which is used throughout without further reference. We view $\Lambda_n/n$ as an element of $\Simp_d$, the set of probability vectors on $d$ letters sorted in non-increasing order. Since $P_\lambda$ is permutation invariant, the law of $\Lambda_n$ is the same under $\omega_n$ and $\bom_n$.

For a Hermitian $A$ on $\cH$, put $\bar A_n:=\frac1n\sum_{i=1}^nA^{(i)}$. By \zcref[noname]{SW1}, $\bar A_n$ commutes with all $P_\lambda$, so $\Lambda_n$ and $\bar A_n$ can be measured jointly. For a function $g$ on $\Simp_d\times\mathbb R$, we write $\E[g(\Lambda_n/n,\bar A_n)]:=\sum_\lambda\Tr\big(\omega_nP_\lambda\,g(\lambda/n,\bar A_n)\big)$.

For a bipartite space $\cH=\cH_A\otimes\cH_B$, where the sites are the pairs $A_iB_i$, let $W^A_\pi$ and $W^B_\pi$ be the permutations of the $A$ and of the $B$ systems, so that $W_\pi=W^A_\pi\otimes W^B_\pi$. Let $P^{AB}_\lambda$ ($\lambda\in\Y_{n,d_Ad_B}$) be the projectors above, and let $P^B_\gamma:=\1_{A^n}\otimes P_\gamma$ ($\gamma\in\Y_{n,d_B}$), where $P_\gamma$ is the Schur--Weyl projector of $\cH_B^{\otimes n}$. $P^B_\gamma$ is a linear combination of the operators $\1\otimes W^B_\tau$ and is central among them. It therefore commutes with each $W^A_\pi\otimes W^B_\pi$, hence with $P^{AB}_\lambda$ by \zcref[noname]{SW1}. The joint outcome is denoted $(\Lambda^{AB}_n,\Lambda^B_n)$.

\begin{lemma}[Normalised characters]\label{lem:characters}
Let $\kappa$ be a partition of $k$, let $c_\kappa\in S_n$ ($n\ge k$) have cycle type $\kappa\cup1^{n-k}$ (\zcref{sec:SW}), and put $p_\kappa(x):=\prod_j\sum_ix_i^{\kappa_j}$. There is $C_{k,d}$ such that for all $n\ge k$ and $\lambda\in\Y_{n,d}$,
\[
\Big|\frac{\chi_\lambda(c_\kappa)}{\dim V_\lambda}-p_\kappa(\lambda/n)\Big|\le\frac{C_{k,d}}n .
\]
\end{lemma}

\begin{proof}
Let $\mathbf p_j(\lambda):=\sum_{i\ge1}\big[(\lambda_i-i+\frac12)^j-(-i+\frac12)^j\big]$ and $\mathbf p_\kappa:=\prod_j\mathbf p_{\kappa_j}$ \cite[Prop.~1.4]{ivanov_kerovs_2003}. By Kerov--Olshanski \cite[Thm.~5]{kerov_polynomial_1994}, see also \cite[Def.~4.1, Prop.~4.2]{ivanov_kerovs_2003}, the function $n(n-1)\cdots(n-k+1)\,\chi_\lambda(c_\kappa)/\dim V_\lambda$ is a polynomial in $\mathbf p_1,\mathbf p_2,\dots$ whose component of top degree (with $\deg\mathbf p_j=j$) is $\mathbf p_\kappa$; the other components have degree at most $k-1$. For $\lambda\in\Y_{n,d}$ the sum defining $\mathbf p_j$ has at most $d$ nonzero terms, so $\mathbf p_j(\lambda)=\sum_{i=1}^d\lambda_i^j+O_{j,d}(n^{j-1})$, and every monomial of degree at most $k-1$ is $O_{k,d}(n^{k-1})$. Hence the polynomial equals $n^kp_\kappa(\lambda/n)+O_{k,d}(n^{k-1})$. Dividing by $n(n-1)\cdots(n-k+1)=n^k(1+O(k^2/n))$ and using $|p_\kappa(\lambda/n)|\le1$ gives the claim.
\end{proof}

\subsection{De Finetti statistics}\label{sec:dFstat}

The basic fact of \zcref{sec:SW} says that $H(\Lambda_n/n)$ concentrates around $S(\vartheta)$ on $\vartheta^{\otimes n}$. What we need is a statement for every source. Here the de Finetti measures enter: on a source in $\fS[\cK]$, the statistic should behave like a mixture over $\vartheta\in\cK$. This leads to the following definition.

\begin{definition}[De Finetti statistic]\label{def:dfstat}
A \emph{de Finetti statistic} $(Y_n,h)$ on $\cH$ consists of a projective measurement on $\cH^{\otimes n}$ for each $n$, with finitely many real outcomes $Y_n$ and projectors that commute with all permutations $W_\pi$ of the sites, and a continuous function $h:\cD(\cH)\to\mathbb R$, its \emph{symbol}. The symbol gives the value around which the statistic concentrates if the state is i.i.d.: on $\vartheta^{\otimes n}$, $Y_n$ is close to $h(\vartheta)$ for large $n$, as made precise in \zcref[noname]{dfC}. We require:
\begin{enumerate}[label=(M)]
\item\label{dfM} \emph{(Membership.)} For every $r\in\mathbb R$, a source $\omega$ lies in the de Finetti class $\fS[\{h\ge r\}]$ (\zcref{def:Kdf}) iff $\Prob_{\omega_n}[Y_n<r-\delta]\to0$ for every $\delta>0$;
\end{enumerate}
\begin{enumerate}[label=(C)]
\item\label{dfC} \emph{(Concentration.)} For every $\vartheta\in\cD(\cH)$, $Y_n\to h(\vartheta)$ in probability under $\vartheta^{\otimes n}$.
\end{enumerate}
We write $\cK^h_r:=\{\vartheta\in\cD(\cH):h(\vartheta)\ge r\}$, a closed set, and $\Prob_\xi$ for the law of $Y_n$ in a state $\xi$, which is the same for $\xi$ and its permutation average $\Tw_n(\xi)$. A source $\omega$ is \emph{subtypical at level $r$} for the statistic if $\Prob_{\omega_n}[Y_n<r-\delta]\to0$ for every $\delta>0$; by \zcref[noname]{dfM}, these are the sources in $\fS[\cK^h_r]$.
\end{definition}

Condition \zcref[noname]{dfM} is a law of large numbers that holds on every source: the statistic is asymptotically at least $r$ exactly on the sources whose asymptotic de Finetti measures are supported where the symbol is at least $r$. By \zcref[noname]{dfM} and \zcref{lem:basic}(c), the i.i.d.\ source $\vartheta^{\otimes n}$ is subtypical at level $h(\vartheta)$, which gives one half of \zcref[noname]{dfC}. The other half says that the statistic does not overshoot on i.i.d.\ states. By \zcref[noname]{dfC}, the symbol is determined by the statistic. The examples are the Schur statistics, for which both properties follow from \zcref{lem:localmoments,lem:schur} below, and the empirical relative entropy against a composite alternative hypothesis (\zcref{lem:dstar}).

\subsubsection*{Statistics with local moments}

Why should the Schur entropy satisfy \zcref[noname]{dfM}? Consider the swap test again. On a permutation-invariant state $\xi$ on $n$ sites, the probability of the antisymmetric outcome on the first two sites is $\frac12(1-\Tr(\xi_{[2]}F))$, a linear function of the two-site marginal. Similarly, every moment of $\Lambda_n/n$, such as the expectation of $\sum_i(\lambda_i/n)^2$, is up to $O(1/n)$ the expectation of a fixed operator on a few sites; for this moment the operator is the swap of two sites, whose expectation on $\vartheta\otimes\vartheta$ is $\Tr\vartheta^2$. Expectations on few sites are exactly what the de Finetti theorem controls. So the law of the statistic follows the de Finetti measures. The following definition isolates this property.

\begin{definition}[Local moments]\label{def:local}
Let $\Omega$ be a compact metric space and $z:\cD(\cH)\to\Omega$ continuous. A \emph{statistic with values in $\Omega$} is a sequence of projective measurements $\{\Pi_n(x)\}_{x\in\Omega_n}$ on $\cH^{\otimes n}$, with finite sets of outcomes $\Omega_n\subseteq\Omega$ and projectors that commute with all permutations $W_\pi$; its outcome is denoted $Z_n$. For $g:\Omega\to\mathbb R$ put $g(Z_n):=\sum_xg(x)\Pi_n(x)$ and $\E_\xi[g(Z_n)]:=\Tr(\xi\,g(Z_n))$ for a state $\xi$ on $\cH^{\otimes n}$. The statistic has \emph{local moments with symbol $z$} if there is a set $\cG$ of continuous real functions on $\Omega$ that contains the constant $1$, is closed under products and separates the points of $\Omega$, and, for every $g\in\cG$, an integer $k_g\ge0$ and an operator $O_g$ on $\cH^{\otimes k_g}$ (a number if $k_g=0$) such that:
\begin{enumerate}[label=(L\arabic*)]
\item\label{L1} $\Tr(\vartheta^{\otimes k_g}O_g)=g(z(\vartheta))$ for every $\vartheta\in\cD(\cH)$;
\item\label{L2} $c_g(n):=\sup_\xi\big|\Tr\big(\xi\,g(Z_n)\big)-\Tr\big(\xi_{[k_g]}O_g\big)\big|\to0$ as $n\to\infty$, where the supremum runs over all permutation-invariant states $\xi$ on $\cH^{\otimes n}$.
\end{enumerate}
\end{definition}

The results below use the local moments only through one consequence, which makes precise that the law of the statistic follows the de Finetti measures. In \zcref{sec:composite} we meet a de Finetti statistic that is not known to have local moments, the empirical relative entropy against a composite alternative hypothesis. For this statistic the consequence holds for a different reason: it concentrates on i.i.d.\ states, and no single site matters much for it. So we give the consequence a name.

\begin{definition}[Transfer property]\label{def:transfer}
Let $\Omega$ be a compact metric space and $z:\cD(\cH)\to\Omega$ continuous. A statistic $Z_n$ with values in $\Omega$ (\zcref{def:local}) has the \emph{transfer property with symbol $z$} if for every source $\omega$, every de Finetti sequence $(\mu_n)$ for $\omega$ (\zcref{def:dFmeasures}) and every continuous $g:\Omega\to\mathbb R$,
\[
\E_{\omega_n}[g(Z_n)]-\int g(z(\vartheta))\,d\mu_n(\vartheta)\xrightarrow[n\to\infty]{}0 .
\]
\end{definition}

\begin{lemma}[Local moments give de Finetti statistics]\label{lem:localmoments}
Let $\Omega$ be a compact metric space, $z:\cD(\cH)\to\Omega$ continuous, and $Z_n$ a statistic with values in $\Omega$ (\zcref{def:local}).
\begin{enumerate}[label=(\alph*)]
\item \emph{Transfer.} If $Z_n$ has local moments with symbol $z$, then it has the transfer property with symbol $z$ (\zcref{def:transfer}). If $Z_n$ has the transfer property with symbol $z$ and $\omega$ is a source with de Finetti sequence $(\mu_n)$ (\zcref{def:dFmeasures}), then the laws of $Z_n$ under $\omega_n$ and the image measures $z_*\mu_n$ have the same weak limit points; in particular, the law of $Z_n$ under $\vartheta^{\otimes n}$ converges weakly to the point mass at $z(\vartheta)$ for every $\vartheta\in\cD(\cH)$.
\end{enumerate}
In (b) and (c), $Z_n$ has the transfer property with symbol $z$, and $\omega$ is a source.
\begin{enumerate}[label=(\alph*),resume]
\item \emph{Membership.} For every continuous $f:\Omega\to\mathbb R$, with $\cK:=\{\vartheta:f(z(\vartheta))\le0\}$,
\[
\omega\in\fS[\cK]\iff\Prob_{\omega_n}\big[f(Z_n)>\delta\big]\to0\ \text{ for every }\delta>0 .
\]
\item For every continuous $f:\Omega\to\mathbb R$, $(f(Z_n),f\circ z)$ is a de Finetti statistic (\zcref{def:dfstat}).
\end{enumerate}
\end{lemma}

\begin{proof}
(a) Let $\omega$ be a source with de Finetti sequence $(\mu_n)$, with errors $\varepsilon_k(n)$. Let first $g\in\cG$ and $k:=k_g$. Since the $\Pi_n(x)$ commute with all $W_\pi$, $\E_{\omega_n}[g(Z_n)]=\E_{\bom_n}[g(Z_n)]$, and by \zcref[noname]{L2} this differs by at most $c_g(n)$ from $\Tr(\bom_{n,[k]}O_g)$. By \zcref[noname]{L1},
\[
\Big|\Tr\big(\bom_{n,[k]}O_g\big)-\int g(z(\vartheta))\,d\mu_n(\vartheta)\Big|=\Big|\Tr\Big(\big(\bom_{n,[k]}-\textstyle\int\vartheta^{\otimes k}d\mu_n(\vartheta)\big)O_g\Big)\Big|\le\norm{O_g}_\infty\,\varepsilon_k(n)\to0 .
\]
So $\E_{\omega_n}[g(Z_n)]-\int g(z(\vartheta))\,d\mu_n(\vartheta)\to0$ for $g\in\cG$. Both terms are linear in $g$ and are expectations with respect to probability measures on $\Omega$, the law of $Z_n$ and $z_*\mu_n$. The linear span of $\cG$ is an algebra that contains the constants and separates the points of $\Omega$. So the Stone--Weierstrass argument in the proof of \zcref{lem:definetti}, with $\Omega$ in place of $\cD(\cH)$, extends the convergence to every continuous $g$. This is the transfer property.

\emph{Limit points.} From now on $Z_n$ has the transfer property. Then the integrals of every continuous $g$ against the law of $Z_n$ under $\omega_n$ and against $z_*\mu_n$ differ by $o(1)$. So if one of the two sequences of measures converges weakly along a subsequence, the other converges along the same subsequence to the same limit. For the i.i.d.\ source take $\omega_n=\vartheta^{\otimes n}$ and $\mu_n$ the point mass at $\vartheta$.

(b) ($\Rightarrow$) Suppose $\Prob[f(Z_{n_j})>\delta]\ge c>0$ along a subsequence. Pass to a further subsequence with $\mu_{n_j}\to\nu\in\fM(\omega)$. Then $z_*\mu_{n_j}\to z_*\nu$, since $z$ is continuous, so the law of $Z_{n_j}$ converges to $z_*\nu$. The set $F:=\{f\ge\delta\}$ is closed, so by the portmanteau theorem $z_*\nu(F)\ge c$. But $\nu(\cK)=1$ gives $z_*\nu(\{f\le0\})=1$, hence $z_*\nu(F)=0$, a contradiction.

($\Leftarrow$) Let $\nu\in\fM(\omega)$ be the limit of $\mu_{n_j}$. As before, the law of $Z_{n_j}$ converges to $z_*\nu$. The set $O_\delta:=\{f>\delta\}$ is open, so $z_*\nu(O_\delta)\le\liminf_j\Prob[f(Z_{n_j})>\delta]=0$. Letting $\delta\downarrow0$ gives $z_*\nu(\{f>0\})=0$, i.e.\ $\nu(\cK)=1$.

(c) The outcome $f(Z_n)$ comes from a coarse-graining of the measurement $\{\Pi_n(x)\}$, so it is projective, has finitely many outcomes, and commutes with all $W_\pi$; the symbol $f\circ z$ is continuous. \zcref[noname]{dfM} is (b) applied to the continuous function $r-f$, since $\{\vartheta:r-f(z(\vartheta))\le0\}=\{f\circ z\ge r\}$. For \zcref[noname]{dfC}, the law of $Z_n$ under $\vartheta^{\otimes n}$ converges weakly to the point mass at $z(\vartheta)$, and the open set $\{x\in\Omega:|f(x)-f(z(\vartheta))|<\delta\}$ contains $z(\vartheta)$, so its probability tends to $1$ by the portmanteau theorem.
\end{proof}

Applied to $-f$, (c) shows that both tails decide membership: the lower tail of $f(Z_n)$ in the sets $\{f\circ z\ge r\}$, and its upper tail in the sets $\{f\circ z\le s\}$. The Schur statistics have local moments.

\begin{lemma}[Schur statistics have local moments]\label{lem:schur}
The following statistics have local moments with the given symbols (\zcref{def:local}), and for the set $\cG$ of functions constructed in the proof the errors in \zcref[noname]{L2} satisfy $c_g(n)=O(1/n)$:
\begin{enumerate}[label=(\alph*)]
\item $Z_n=(\Lambda_n/n,\ \bar A_n)$ for a Hermitian $A$ on $\cH$, measured jointly as in \zcref{sec:SW}, with $z(\vartheta)=(\spec^\downarrow\vartheta,\ \Tr\vartheta A)$ and $\Omega=\Simp_d\times[-\norm A_\infty,\norm A_\infty]$; more generally, $Z_n=(\Lambda_n/n,\ (\bar{A_1})_n,\dots,(\bar{A_q})_n)$ for commuting Hermitian $A_1,\dots,A_q$ on $\cH$, with $z(\vartheta)=(\spec^\downarrow\vartheta,\ \Tr\vartheta A_1,\dots,\Tr\vartheta A_q)$ and $\Omega=\Simp_d\times\prod_{j=1}^q[-\norm{A_j}_\infty,\norm{A_j}_\infty]$;
\item for $\cH=\cH_A\otimes\cH_B$, $Z_n=(\Lambda^{AB}_n/n,\ \Lambda^B_n/n)$, with $z(\vartheta)=(\spec^\downarrow\vartheta,\ \spec^\downarrow\vartheta_B)$ and $\Omega=\Simp_{d_Ad_B}\times\Simp_{d_B}$.
\end{enumerate}
Taking $A=0$ in (a) covers $Z_n=\Lambda_n/n$ alone. In the general form of (a), the operators $(\bar{A_j})_n$ commute with each other and, by \zcref[noname]{SW1}, with every $P_\lambda$, so the outcome is well defined. Consequently, by \zcref{lem:localmoments}(c), $(f(Z_n),f\circ z)$ is a de Finetti statistic for every continuous $f$ on $\Omega$. It suffices that $f$ is continuous on a closed subset of $\Omega$ that contains all values of $Z_n$ and $z$, since such an $f$ extends continuously to $\Omega$ by the Tietze extension theorem.
\end{lemma}

\begin{proof}
Throughout, $\kappa$ and $\kappa'$ are partitions with all parts at least $2$, or empty, with $p_\emptyset:=1$, $k:=|\kappa|$ and $k':=|\kappa'|$; $c_\kappa\in S_n$ has cycle type $\kappa\cup1^{n-k}$ and moves exactly the first $k$ sites, and $p_\kappa$ is as in \zcref{lem:characters}. Let $\xi$ be a permutation-invariant state on $\cH^{\otimes n}$.

(a) We give the proof for one observable $A$; for several commuting ones, replace $e^m$ by monomials $\prod_je_j^{m_j}$ with $m=\sum_jm_j$, $A^{\otimes m}$ by $\bigotimes_jA_j^{\otimes m_j}$, $\bar A_n^m$ by $\prod_j(\bar{A_j})_n^{m_j}$ and $\norm A_\infty^m$ by $\prod_j\norm{A_j}_\infty^{m_j}$; nothing else changes. Let $\cG$ consist of the functions $g(x,e)=p_\kappa(x)e^m$ with $\kappa$ as above and $m\ge0$, and let $O_g:=W_{c_\kappa}\otimes A^{\otimes m}$ on $k+m$ sites. $\cG$ contains $1$ and is closed under products, since $p_\kappa p_{\kappa'}=p_{\kappa\cup\kappa'}$. It separates the points of $\Omega$: the function $e$ lies in $\cG$, and a sorted probability vector $x$ is determined by $p_{(2)}(x),\dots,p_{(d)}(x)$ together with $\sum_ix_i=1$, by Newton's identities.

\zcref[noname]{L1}: $\Tr(\vartheta^{\otimes k}W_{c_\kappa})=p_\kappa(\spec\vartheta)$, because a cycle of length $\ell$ contributes $\Tr\vartheta^\ell$, and $\Tr(\vartheta^{\otimes m}A^{\otimes m})=(\Tr\vartheta A)^m$.

\zcref[noname]{L2}: let $n\ge k+m$, and let $\bar W_\kappa$ be the uniform average of $W_\pi$ over the conjugacy class of $c_\kappa$ in $S_n$. It is central, so $\bar W_\kappa=\sum_\lambda\frac{\chi_\lambda(c_\kappa)}{\dim V_\lambda}P_\lambda$. By \zcref{lem:characters},
\[
\big|\Tr\big(\xi\,p_\kappa(\Lambda_n/n)\,\bar A_n^m\big)-\Tr(\xi\bar W_\kappa\bar A_n^m)\big|\le C_{k,d}\norm A_\infty^m/n .
\]
Expand $\Tr(\xi\bar W_\kappa\bar A_n^m)$ as an average over $\pi$ in the class and $n^{-m}\sum_{i\in[n]^m}$ of $\Tr(\xi W_\pi A^{(i_1)}\cdots A^{(i_m)})$. Call $(\pi,i)$ \emph{good} if $i_1,\dots,i_m$ are distinct and not moved by $\pi$. For fixed $\pi$, at most a fraction $\binom m2/n+mk/n\le m(m+k)/n$ of the tuples $i$ are not good. For good $(\pi,i)$ there is $\tau\in S_n$ with $\tau\pi\tau^{-1}=c_\kappa$ and $\tau(i_j)=k+j$, and permutation invariance of $\xi$ gives $\Tr(\xi W_\pi A^{(i_1)}\cdots A^{(i_m)})=\Tr\big(\xi_{[k+m]}(W_{c_\kappa}\otimes A^{\otimes m})\big)$. Hence
\[
\Big|\Tr\big(\xi\,p_\kappa(\Lambda_n/n)\,\bar A_n^m\big)-\Tr\big(\xi_{[k+m]}O_g\big)\Big|\le\frac{\big(C_{k,d}+2m(m+k)\big)\norm A_\infty^m}n .
\]

(b) Let $\cG$ consist of the functions $g(x,y)=p_\kappa(x)p_{\kappa'}(y)$, and let $O_g:=W^{AB}_{c_\kappa}\otimes(\1_A\otimes W^B_{c_{\kappa'}})$ on $k+k'$ sites, where $W^{AB}$ permutes the pairs $A_iB_i$ and $W^B$ permutes the $B$ systems only. As in (a), $\cG$ contains $1$, is closed under products and separates points, now by Newton's identities in both arguments. \zcref[noname]{L1}: $\Tr(\vartheta^{\otimes k}W^{AB}_{c_\kappa})=p_\kappa(\spec\vartheta)$ and $\Tr(\vartheta^{\otimes k'}(\1_A\otimes W^B_{c_{\kappa'}}))=\Tr(\vartheta_B^{\otimes k'}W^B_{c_{\kappa'}})=p_{\kappa'}(\spec\vartheta_B)$.

\zcref[noname]{L2}: let $n\ge k+k'$. Let $\bar W^{AB}_\kappa$ be the class average of $W^A_\pi\otimes W^B_\pi$, and $\bar W^B_{\kappa'}$ the class average of $\1\otimes W^B_{\pi'}$. They commute and are diagonal in the joint outcome. \zcref{lem:characters}, applied in dimensions $d_Ad_B$ and $d_B$, together with $|p_\kappa|\le1$ and $|\chi_\lambda/\dim V_\lambda|\le1$, shows that $\Tr\big(\xi\,p_\kappa(\Lambda^{AB}_n/n)p_{\kappa'}(\Lambda^B_n/n)\big)$ equals $\Tr(\xi\bar W^{AB}_\kappa\bar W^B_{\kappa'})$ up to $O(1/n)$. The product $\bar W^{AB}_\kappa\bar W^B_{\kappa'}$ is the average of $(W^A_\pi\otimes W^B_\pi)(\1\otimes W^B_{\pi'})$ over independent uniform $\pi,\pi'$ in the two classes. The support of $\pi'$ is a uniformly random $k'$-subset, so it meets the support of $\pi$ with probability at most $kk'/n$. For disjoint supports, relabelling by a permutation of the sites, under which $\xi$ is invariant, gives $\Tr(\xi_{[k+k']}O_g)$. So $c_g(n)=O(1/n)$.

The last statement is \zcref{lem:localmoments}(c).
\end{proof}

Three empirical quantities are continuous functions of these statistics: the Schur entropy $H(\Lambda_n/n)$, with symbol $S$; the empirical relative entropy $\bar E_n-H(\Lambda_n/n)$, where $\bar E_n:=\bar A_n$ for $A=-\log\sigma$ with $\sigma$ of full rank, with symbol $\Tr\vartheta(-\log\sigma)-S(\vartheta)=D(\vartheta\|\sigma)$; and the empirical conditional entropy $H(\Lambda^{AB}_n/n)-H(\Lambda^B_n/n)$, with symbol $S(A|B)$. So they and their negatives are de Finetti statistics.

\subsection{The general theorem for tasks controlled by a statistic}\label{sec:stat}

How does a statistic control a task? For compression, the universal code of \zcref{sec:protocols} at cost $s$ projects onto the event $\{H(\Lambda_n/n)\le s\}$ of weak Schur sampling, so it fails only where the Schur entropy is too large, on every input state. Conversely, a code of dimension $2^{ns}$ cannot hold much of a permutation-invariant state on the Schur blocks with $H(\lambda/n)>s+\delta$: by \zcref[noname]{SW4}, such a state is spread evenly over subspaces of dimension $\dim V_\lambda\approx2^{nH(\lambda/n)}$, so each of its eigenvalues there is at most about $2^{-n(s+\delta)}$ times its weight on the block. The next definition abstracts these two observations. Recall that larger rates are better; for compression the rate is $-\frac1n\log M$, the statistic is $-H(\Lambda_n/n)$ and its symbol is $-S$.

\begin{definition}[Controlled by a statistic]\label{def:stat}
Let $(Y_n,h)$ be a de Finetti statistic on $\cH$ (\zcref{def:dfstat}), with $\cK^h_r=\{h\ge r\}$. A task on $\cH$ (\zcref{def:task}) is \emph{controlled by $Y_n$} if there is a constant $c\ge1$ such that:
\begin{enumerate}[label=(St\arabic*)]
\item\label{St1} \emph{(Achievability on every state.)} For every $r$ with $\cK^h_r\ne\emptyset$ and every $\delta>0$ there are protocols $P_n\in\cP_n$, for all large $n$, with $r_{P_n}\ge r-\delta$, and numbers $\eta_n\to0$, such that for every state $\xi$ on $\cH^{\otimes n}$
\[
1-s_{P_n}(\xi)\le c\,\Prob_\xi\big[Y_n<r\big]^{1/2}+\eta_n .
\]
\item\label{St2} \emph{(Converse on symmetric states.)} For every $R\in\mathbb R$ and $\delta>0$ there are numbers $\eta'_n\to0$ such that for every $n$, every $P\in\cP_n$ with $r_P\ge R$ and every permutation-invariant state $\xi$ on $\cH^{\otimes n}$
\[
\Prob_\xi\big[Y_n<R-\delta\big]\le c\,\big(1-s_P(\xi)\big)^{1/2}+\eta'_n .
\]
\end{enumerate}
The task satisfies the \emph{robust converse} if moreover:
\begin{enumerate}[label=(St\arabic*),start=3]
\item\label{St3} the inequality of \zcref[noname]{St2} holds for every state $\xi$, with $s_P(\xi)$ replaced by the smallest value of the success function over permutations of the sites, $\check s_P(\xi):=\min_{\pi\in S_n}s_P(W_\pi\xi W_\pi^\dagger)$.
\end{enumerate}
\end{definition}

\zcref[noname]{St1} says that the protocol for level $r$ fails only on the part of the state where the statistic is below the level, at the price of a small loss $\delta$ in the rate, and that this holds for every state, not only for states of a given class. \zcref[noname]{St2} says that no protocol of rate $R$ succeeds on the part of a symmetric state where the statistic is below $R$. The square roots and the constant $c$ absorb the conversions between trace distance and fidelity; for \zcref{thm:stat}, any modulus that is continuous at $0$ would do (\zcref{sec:ratefree} needs a sharper form of \zcref[noname]{St2}). The loss $\delta$ in the rate cannot be dropped. For Stein's lemma against $\sigma=\1/d$ at the level $r=\log d$ (\zcref{sec:stein}), the statistic is $\log d-H(\Lambda_n/n)$, and the event that it is at least $\log d$ is the symmetric subspace, of dimension at least $n+1$; with $\delta=0$ the test would have to accept all of it, but a test of rate at least $\log d$ has $\Tr T\le1$. \zcref[noname]{St2} cannot hold for all states: a code designed for the fixed string of \zcref{sec:dF} compresses it to a single dimension, although its Schur entropy is $1$. \zcref[noname]{St3} repairs this by letting the state be permuted adversarially. For linear success functions it is automatic:

\begin{lemma}[Linear success functions give the robust converse]\label{lem:linrobust}
Consider a task controlled by a de Finetti statistic $Y_n$ (\zcref{def:stat}). If the success function of every protocol is linear (\zcref{def:task}), then \zcref[noname]{St2} implies \zcref[noname]{St3}.
\end{lemma}

\begin{proof}
For a linear success function, $\check s_P(\xi)\le\frac1{n!}\sum_\pi\Tr(E_PW_\pi\xi W_\pi^\dagger)=s_P(\Tw_n(\xi))$. The state $\Tw_n(\xi)$ is permutation invariant, and the law of $Y_n$ is the same under $\xi$ and $\Tw_n(\xi)$. Now apply \zcref[noname]{St2} to $\Tw_n(\xi)$ and use $1-s_P(\Tw_n(\xi))\le1-\check s_P(\xi)$.
\end{proof}

The two inequalities are the two halves of a coding theorem, written in terms of the statistic. \zcref[noname]{St1} is the task's universal achievability theorem and gives lower bounds on optimal rates. \zcref[noname]{St2} is a converse; it holds for all protocols, but only on symmetric states, and gives upper bounds. Together they determine everything:

\begin{theorem}[Tasks controlled by a statistic]\label{thm:stat}
Let a task on $\cH$ be controlled by a de Finetti statistic $(Y_n,h)$ (\zcref{def:dfstat,def:stat}), with $\cK^h_r=\{h\ge r\}$, and let $\Rs$, $\fI[\cdot]$ and $\fS[\cdot]$ be its optimal universal rates, compound-i.i.d.\ classes and de Finetti classes (\zcref{def:achieve,def:Kdf}).
\begin{enumerate}[label=(\alph*)]
\item \emph{Universality.} If $\cK^h_r\ne\emptyset$, every $R<r$ is universally achievable on $\fS[\cK^h_r]$, by protocols that depend only on $r$ and $R$.
\item \emph{Rates.} $\Rid{\vartheta}=h(\vartheta)$ for every $\vartheta$, and $\Rs(\fS[\cK])=\Rs(\fI[\cK])=\min_{\vartheta\in\cK}h(\vartheta)$ for every nonempty closed $\cK$. In particular, the task is de Finetti-tight and compound-tight (\zcref{def:ce}), and its i.i.d.\ rate is continuous.
\item \emph{Achievable de Finetti classes.} For every $r$ and every closed $\cK\subseteq\cD(\cH)$, the de Finetti class $\fS[\cK]$ is achievable at rate $r$ (\zcref{def:achieve}) iff $\cK\subseteq\cK^h_r$.
\item \emph{A single symmetric source.} Let $\omega$ be permutation invariant, i.e.\ $\omega_n=\bom_n$ for all $n$, and let $\Rs(\{\omega\})$ be its optimal rate, i.e.\ the supremum of all $R$ for which there are protocols $P_n$, which may depend on $\omega$, with $r_{P_n}\ge R$ for large $n$ and $s_{P_n}(\omega_n)\to1$. Then
\[
\Rs(\{\omega\})=r^*(\omega):=\max\{r:\omega\in\fS[\cK^h_r]\}=\inf_{\nu\in\fM(\omega)}\ \min_{\vartheta\in\supp\nu}h(\vartheta),
\]
where $\fM(\omega)$ is the set of asymptotic de Finetti measures of $\omega$. In particular, the task is source-tight (\zcref{def:ce}). We call $r^*(\omega)$, which is defined by this formula for every source $\omega$, the \emph{de Finetti level} of $\omega$ for the statistic.
\item \emph{Largest achievable class of sources.} For every $r$, the de Finetti class $\fS[\cK^h_r]$ is the largest class of sources achievable at rate $r$ among all classes closed under permutation twirling: it is achievable at rate $r$, and if $\cC$ is any class of sources that is closed under permutation twirling, i.e.\ $(\bom_n)_n\in\cC$ whenever $\omega\in\cC$, and on which every $R<r$ is universally achievable, then $\cC\subseteq\fS[\cK^h_r]$. If the task satisfies \zcref[noname]{St3}, in particular if its success function is linear (\zcref{lem:linrobust}), then $\fS[\cK^h_r]$ is also the largest among all classes closed under permutations (\zcref{lem:basic}(d)).
\end{enumerate}
\end{theorem}

\begin{proof}
(a) Let $R<r$, and apply \zcref[noname]{St1} at the level $r':=\frac12(R+r)$, which has $\cK^h_{r'}\supseteq\cK^h_r\neq\emptyset$, with $\delta:=r'-R$. The resulting protocols have rate at least $R$, and for $\omega\in\fS[\cK^h_r]$ their failure is at most $c\,\Prob[Y_n<r']^{1/2}+\eta_n=c\,\Prob[Y_n<r-(r-r')]^{1/2}+\eta_n\to0$ by \zcref[noname]{dfM}.

(b) Let $\vartheta\in\cD(\cH)$. Since $(\vartheta^{\otimes n})_n\in\fS[\cK^h_{h(\vartheta)}]$ by \zcref{lem:basic}(c), (a) gives $\Rid{\vartheta}\ge h(\vartheta)$. Suppose some $R>h(\vartheta)$ were achievable for $\vartheta^{\otimes n}$ by protocols $P_n$, and let $\delta:=(R-h(\vartheta))/2$. By \zcref[noname]{dfC}, $\Prob_{\vartheta^{\otimes n}}[Y_n<R-\delta]\to1$. But \zcref[noname]{St2}, applied to the permutation-invariant states $\vartheta^{\otimes n}$, bounds this probability by $c(1-s_{P_n}(\vartheta^{\otimes n}))^{1/2}+\eta'_n\to0$, a contradiction. Hence $\Rid{\vartheta}=h(\vartheta)$.

For nonempty closed $\cK$ let $m:=\min_\cK h$, which exists because $h$ is continuous. Then $\cK\subseteq\cK^h_m$, so for $R<m$ the protocols of (a) are universal on $\fS[\cK^h_m]\supseteq\fS[\cK]$. So $\Rs(\fS[\cK])\ge m$, and \zcref{lem:compound}(b) gives $m\le\Rs(\fS[\cK])\le\Rs(\fI[\cK])\le\min_\cK h=m$.

(c) By (b), the task is de Finetti-tight and compound-tight, so \eqref{eq:achievableK} holds, and the set $\Kst_r$ in it is $\cK^h_r$.

(d) The set $I:=\{r:\omega\in\fS[\cK^h_r]\}$ contains $\min h$, because $\cK^h_{\min h}=\cD(\cH)$, and is bounded above, because $\cK^h_r=\emptyset$ for $r>\max h$. It is a down-set by \zcref{lem:basic}(a), and it is closed: if $r_j\uparrow r$ with $r_j\in I$, then $\nu(\cK^h_r)=\lim_j\nu(\cK^h_{r_j})=1$ for every $\nu\in\fM(\omega)$. So the maximum $r^*(\omega)$ exists. Since $\cK^h_r$ is closed, $\nu(\cK^h_r)=1$ iff $\supp\nu\subseteq\cK^h_r$ iff $\min_{\supp\nu}h\ge r$, which gives the second formula. By (a), every $R<r^*(\omega)$ is achievable for $\omega$. Conversely, if $R$ is achievable for $\omega$ by protocols $P_n$, then \zcref[noname]{St2} applied to the permutation-invariant states $\omega_n$ gives $\Prob[Y_n<R-\delta]\le c(1-s_{P_n}(\omega_n))^{1/2}+\eta'_n\to0$ for every $\delta>0$, so $R\in I$ by \zcref[noname]{dfM}. For the last statement, let $\omega$ be any source. Its permutation average $\bom=(\bom_n)_n$ has the same asymptotic de Finetti measures, so the formula just shown gives $\Rs(\{\bom\})=\min_{\vartheta\in\cK_\omega}h(\vartheta)$, by continuity of $h$, with $\cK_\omega$ as in \zcref{def:components}. By (b) this is $\Rs(\fS[\cK_\omega])$.

(e) The class $\fS[\cK^h_r]$ is achievable at rate $r$ by (c), and it is closed under permutations and under permutation twirling, because membership depends only on the permutation average. For the maximality, let $\cC$ be a class on which every $R<r$ is universally achievable. Let $\omega\in\cC$, $R<r$ and $\delta>0$, and let $P_n$ be universal protocols on $\cC$ of rate at least $R$. If $\cC$ is closed under twirling, then $s_{P_n}(\bom_n)\to1$, and \zcref[noname]{St2} applied to $\bom_n$ gives $\Prob_{\bom_n}[Y_n<R-\delta]\to0$; this probability is the same under $\omega_n$. If $\cC$ is closed under permutations and \zcref[noname]{St3} holds, choose for each $n$ a permutation $\pi_n$ that minimises $s_{P_n}(W_\pi\omega_nW_\pi^\dagger)$. The permuted source $(W_{\pi_n}\omega_nW_{\pi_n}^\dagger)_n$ lies in $\cC$, so $\check s_{P_n}(\omega_n)\to1$, and \zcref[noname]{St3} gives $\Prob[Y_n<R-\delta]\to0$. In both cases this holds for all $R<r$ and $\delta>0$, so $\omega\in\fS[\cK^h_r]$ by \zcref[noname]{dfM}.
\end{proof}

Part (d) says that the de Finetti level $r^*(\omega)$ is the optimal rate of a permutation-invariant source even for protocols that know the source. For example, for compression of $\omega_n=\frac12\vartheta_1^{\otimes n}+\frac12\vartheta_2^{\otimes n}$ it gives the larger of the two entropies, and for a Dicke state it gives $0$.

\paragraph{Where the two inequalities come from.} In all examples below, the two inequalities rest on two tools:
\begin{itemize}
\item \emph{Counting on the Schur blocks} (\zcref{lem:counting}). This gives \zcref[noname]{St2} for all tasks except state merging, where a variant of the same idea is used (\zcref{lem:mergeconv}). It also gives \zcref[noname]{St1} if the protocol itself may measure the statistic (compression, purity distillation, hypothesis testing and resource distillation). The protocol then simply accepts the good event that $Y_n$ is at least $r$, up to a small slack. By construction, it fails only where the statistic is too small, and the counting argument shows that its rate is large enough.
\item \emph{Post-selection} (\zcref{lem:postselection}). This gives \zcref[noname]{St1} for the two remaining tasks, state merging and classical compression with quantum side information. There, the statistic is a joint property of the systems of Alice and Bob, so neither of them can measure it. Instead, the protocol is a random permutation followed by a one-shot protocol for a single state: the \emph{post-selection state}, which dominates every permutation-invariant state up to a polynomial factor, or its restriction to the good event.
\end{itemize}
We now explain the two tools in turn.

\paragraph{Counting on the Schur blocks.} By \zcref[noname]{SW4}, a permutation-invariant state is spread out on each Schur block $\lambda$: its eigenvalues there are at most $1/\dim V_\lambda\approx2^{-nH(\lambda/n)}$ times its weight on the block. A protocol of rate $R$ can accept only a subspace of limited size (Stein, compression, purity distillation) or of limited Schmidt rank (state merging), and therefore accepts little of the state where $H(\lambda/n)$ is on the wrong side of $R$. This is the idea behind \zcref[noname]{St2}. For \zcref[noname]{St1} we need the opposite: the blocks on the right side of $R$ are small enough together that a protocol of rate about $R$ can accept all of them.

The following lemma makes both statements precise. To cover several tasks at once, it measures size by an operator $\tau$ that describes what limits the protocols of the task. For example, $\tau=\1$ if this is the dimension of a code, and $\tau=\sigma^{\otimes n}$ if it is the probability that a test accepts the alternative hypothesis $\sigma^{\otimes n}$.

\begin{lemma}[Counting on the Schur blocks]\label{lem:counting}
Let $\tau>0$ be an operator on $\cH^{\otimes n}$ that commutes with $W_\pi$ for all $\pi\in S_n$; it need not have trace one. Let $P_\lambda$ be the projectors of weak Schur sampling (\zcref{sec:SW}) and $Q_e$ the spectral projectors of $-\frac1n\log\tau$, which commute with the $P_\lambda$ by \zcref[noname]{SW1}. Let
\[
\hat D_\tau:=-\tfrac1n\log\tau-H(\Lambda_n/n)
\]
be the statistic measured by the projectors $P_\lambda Q_e$ with outcome $e-H(\lambda/n)$. Let $a\in\mathbb R$, $d=\dim\cH$, $c_d=\frac{(d-1)(d+2)}2$ and $N_n:=\sum_{\lambda\in\Y_{n,d}}\dim U_\lambda$ with $U_\lambda$ as in \zcref{sec:SW}. Then $N_n\le(n+1)^{d(d+1)/2}$, and:
\begin{enumerate}[label=(\alph*)]
\item \emph{Counting.} The projector $T$ of the event $\{\hat D_\tau\ge a\}$ satisfies $\Tr(T\tau)\le N_n\,2^{-na}$.
\item \emph{Flatness.} The projector $P$ of the event $\{\hat D_\tau\le a\}$ satisfies
\[
P\,\xi\,P\le(n+d)^{c_d}\,2^{na}\,\Tr(\xi)\,\tau
\]
for every operator $\xi\ge0$ on $\cH^{\otimes n}$ that commutes with $W_\pi$ for all $\pi\in S_n$.
\item \emph{Tests.} For every operator $0\le X\le\1$ and every permutation-invariant state $\xi$ on $\cH^{\otimes n}$,
\[
\Prob_\xi\big[\hat D_\tau\le a\big]\le1-\Tr(X\xi)+2t,\qquad t:=\big((n+d)^{c_d}\,2^{na}\,\Tr(X\tau)\big)^{1/2}.
\]
\end{enumerate}
\end{lemma}

The proof uses two elementary estimates, which we will need again later.

\begin{lemma}[Two elementary estimates]\label{lem:elementary}
\begin{enumerate}[label=(\alph*)]
\item Let $\xi$ be a state, $P$ a projector and $0\le X\le c\1$ on the same finite-dimensional Hilbert space. Then $\sqrt{\Tr(X\xi)}\le\sqrt{\Tr(XP\xi P)}+\sqrt{c\Tr((\1-P)\xi)}$.
\item Let $\varepsilon,p\in[0,1]$ and $t\ge0$. If $\sqrt{1-\varepsilon}\le t+\sqrt{1-p}$, then $p\le\varepsilon+2t$.
\end{enumerate}
\end{lemma}

\begin{proof}
(a) Let $\chi$ be a purification of $\xi$. Then $\sqrt{\Tr(X\xi)}=\norm{(X^{1/2}\otimes\1)\chi}$. Split $\chi=(P\otimes\1)\chi+((\1-P)\otimes\1)\chi$ and use the triangle inequality. The first term gives $\sqrt{\Tr(XP\xi P)}$, and the second is at most $\sqrt c\,\norm{((\1-P)\otimes\1)\chi}=\sqrt{c\Tr((\1-P)\xi)}$.

(b) Put $u:=\sqrt{1-\varepsilon}\in[0,1]$. If $u\ge t$, squaring $u-t\le\sqrt{1-p}$ gives $1-p\ge u^2-2tu+t^2\ge1-\varepsilon-2t$. If $u<t$, then $\varepsilon+2t>1-u^2+2u\ge1\ge p$.
\end{proof}

\begin{proof}[Proof of \zcref{lem:counting}]
By \zcref[noname]{SW3}, there are at most $(n+1)^d$ diagrams and $\dim U_\lambda\le(n+1)^{d(d-1)/2}$ for each, so $N_n\le(n+1)^{d(d+1)/2}$.

(a) On the range of $Q_e$ we have $\tau=2^{-ne}$. Summing first over $e$ for fixed $\lambda$,
\[
\Tr(T\tau)=\sum_\lambda\ \sum_{e\ge a+H(\lambda/n)}2^{-ne}\,\Tr(P_\lambda Q_e)\le\sum_\lambda2^{-n(a+H(\lambda/n))}\,\Tr P_\lambda\le N_n\,2^{-na},
\]
because $\sum_eQ_e=\1$, $\Tr P_\lambda=\dim U_\lambda\dim V_\lambda$ and $\dim V_\lambda\le2^{nH(\lambda/n)}$ by \zcref[noname]{SW3}.

(b) The operator $\xi$ commutes with the $P_\lambda$, but in general not with $\tau$, so we treat all values of $-\frac1n\log\tau$ below the threshold at once. For each $\lambda$ let $P^{(\lambda)}:=\sum_{e:\,e-H(\lambda/n)\le a}P_\lambda Q_e$, so that $P=\sum_\lambda P^{(\lambda)}$. Each $P^{(\lambda)}$ is a projector with $P^{(\lambda)}\le P_\lambda$ that commutes with $\tau$ and with all $W_\pi$. We bound $\xi$ from above and $\tau$ from below on its range.

The operator $P^{(\lambda)}\xi P^{(\lambda)}\ge0$ commutes with all $W_\pi$ and is supported in the range of $P_\lambda$. By \zcref[noname]{SW4}, its norm is at most its trace divided by $\dim V_\lambda$. Its trace is at most $\Tr\xi$, so with the lower bound on $\dim V_\lambda$ in \zcref[noname]{SW3},
\[
P^{(\lambda)}\xi P^{(\lambda)}\le\frac{\Tr\xi}{\dim V_\lambda}\,P^{(\lambda)}\le(n+d)^{c_d}\,2^{-nH(\lambda/n)}\,\Tr(\xi)\,P^{(\lambda)} .
\]
On the range of $P^{(\lambda)}$ we have $-\frac1n\log\tau\le a+H(\lambda/n)$, so $\tau\ge2^{-n(a+H(\lambda/n))}$ there, i.e.\ $P^{(\lambda)}\le2^{n(a+H(\lambda/n))}\,\tau P^{(\lambda)}$. The two bounds together give
\[
P^{(\lambda)}\xi P^{(\lambda)}\le(n+d)^{c_d}\,2^{na}\,\Tr(\xi)\,\tau P^{(\lambda)} .
\]
Since $\xi$ commutes with every $P_\lambda$ by \zcref[noname]{SW1}, $P^{(\lambda)}\xi P^{(\lambda')}=0$ for $\lambda\ne\lambda'$, so $P\xi P=\sum_\lambda P^{(\lambda)}\xi P^{(\lambda)}$. Summing over $\lambda$ gives $P\xi P\le(n+d)^{c_d}\,2^{na}\,\Tr(\xi)\,\tau P$, and $\tau P\le\tau$ because $P$ commutes with $\tau$.

(c) By (b), $\Tr(XP\xi P)\le t^2$. So \zcref{lem:elementary}(a) gives $\sqrt{\Tr(X\xi)}\le t+\sqrt{1-\Tr(P\xi)}$, and \zcref{lem:elementary}(b) with $\varepsilon:=1-\Tr(X\xi)$ and $p:=\Tr(P\xi)=\Prob_\xi[\hat D_\tau\le a]$ gives the claim.
\end{proof}

Part (a) is used for achievability: a protocol that accepts the event $\{\hat D_\tau\ge a\}$ accepts little of $\tau$. Part (c) is used for converses of tasks with a linear success function: a test $X$ that accepts little of $\tau$ cannot accept much of a permutation-invariant state where $\hat D_\tau$ is small. It follows from part (b), which says that on the event $\{\hat D_\tau\le a\}$ a permutation-invariant state is dominated by a multiple of $\tau$.

\paragraph{Post-selection.} The second tool is a de Finetti reduction, also called the post-selection technique. It provides the post-selection state $\varpi_n$, a single state that dominates every permutation-invariant state up to a polynomial factor. In general, a protocol of the given rate cannot work well on all of this state, but it suffices to consider the part on the good event: if the error there is exponentially small, then it is also small for the corresponding part of every permutation-invariant state. The random permutation reduces every other state to this case. The precise argument depends on the success function and is given for each of the two tasks in \zcref{sec:merging,sec:cqsw}.

\begin{lemma}[{Post-selection domination, cf.\ \cite[Lemma~2]{christandl_postselection_2009}}]\label{lem:postselection}
Let $\varpi_n:=\int\vartheta^{\otimes n}d\nu_0(\vartheta)$, where $\nu_0$ is the law of $\Tr_{\cH'}\phi$ for a Haar-random pure state $\phi$ on $\cH\otimes\cH'$ with $\cH'\cong\cH$. Then every permutation-invariant state $\xi$ on $\cH^{\otimes n}$ satisfies $\xi\le g_n\varpi_n$, where $g_n:=\binom{n+d^2-1}{n}\le(n+1)^{d^2-1}$.
\end{lemma}

\begin{proof}
Let $\ket\Phi:=\sum_{x^n}\ket{x^n}\ket{x^n}$ (unnormalised) and $\ket\Psi:=(\sqrt\xi\otimes\1)\ket\Phi$. Since $\ket\Phi$ is invariant under $W_\pi\otimes W_\pi$ and $\sqrt\xi$ commutes with $W_\pi$, $\ket\Psi$ lies in the symmetric subspace of $(\cH\otimes\cH')^{\otimes n}$. By Schur's lemma the projector onto that subspace equals $g_n\int\proj{\phi}^{\otimes n}d\phi$, and $g_n$ is its dimension. Hence $\proj\Psi\le g_n\int\proj\phi^{\otimes n}d\phi$; tracing out $\cH'^{\otimes n}$ gives the claim.
\end{proof}

\section{The general theory applied to individual tasks}\label{sec:tasks}
In this section we apply the general theory (\zcref{thm:stat}) to many individual tasks in quantum information theory. 
Concretely, we cover quantum data compression, purity distillation, quantum state merging, classical compression with quantum side information, Stein's lemma, its generalisation with a composite alternative hypothesis (and, as a consequence, a composite null hypothesis), and the distillation of golden units under resource non-generating maps. The tasks are grouped by the statistic that controls them: the Schur entropy for compression and purity distillation, the empirical conditional entropy for state merging and classical compression with side information, and the empirical relative entropy for hypothesis testing and resource distillation. For each task we verify \zcref[noname]{St1} and \zcref[noname]{St2}; the rest follows. In most cases \zcref[noname]{St1} is a universal achievability result for compound sources that is well known or related to a well-known one, and \zcref[noname]{St2} is a counting argument, given by \zcref{lem:counting} for all tasks except state merging. This section's subsections are mostly independent of each other and just cover each individual task.

We use the following notation:

\begin{definition}[Entropic sets]\label{def:targets}
For a level $s\in\mathbb R$, a state $\sigma>0$ and a level $r\in\mathbb R$, put
\[
\cK_S^{\le s}:=\{\vartheta:S(\vartheta)\le s\},\qquad
\cK_D^{\ge r}(\sigma):=\{\vartheta:D(\vartheta\|\sigma)\ge r\},\qquad
\cK_{A|B}^{\le s}:=\{\vartheta_{AB}:S(A|B)_\vartheta\le s\},
\]
the last for $\cH=\cH_A\otimes\cH_B$. For a reference state $\rho$ we write $\cK_S(\rho):=\cK_S^{\le S(\rho)}$, $\cK_D(\rho\|\sigma):=\cK_D^{\ge D(\rho\|\sigma)}(\sigma)$ and $\cK_{A|B}(\rho):=\cK_{A|B}^{\le S(A|B)_\rho}$.
\end{definition}

All three sets are closed and contain $\rho$. They depend on $\rho$ only through the number $S(\rho)$, $D(\rho\|\sigma)$ or $S(A|B)_\rho$, respectively. Since $D(\vartheta\|\1/d)=\log d-S(\vartheta)$,
\[
\cK_S^{\le s}=\cK_D^{\ge\log d-s}(\1/d).
\]
We use the three statistics from the end of \zcref{sec:dFstat} and fix notation for them:
\begin{equation}\label{eq:stats}
\hat S_n:=H(\Lambda_n/n),\qquad \hat D_n:=\bar E_n-H(\Lambda_n/n),\qquad \hat S_n(A|B):=H(\Lambda^{AB}_n/n)-H(\Lambda^B_n/n),
\end{equation}
where $\bar E_n=-\frac1n\log\sigma^{\otimes n}$ is the site average of $-\log\sigma$ as before. They are the \emph{Schur entropy}, the \emph{empirical relative entropy} and the \emph{empirical conditional entropy}.

\begin{corollary}[Membership via the three statistics]\label{cor:taskstats}
Let $\omega$ be a source (on $\cH_A\otimes\cH_B$ in case (c)), and $\sigma>0$ in case (b). With the Schur entropy $\hat S_n$, the empirical relative entropy $\hat D_n$ and the empirical conditional entropy $\hat S_n(A|B)$ of \eqref{eq:stats}:
\begin{enumerate}[label=(\alph*)]
\item $\omega\in\fS[\cK_S^{\le s}]$ iff $\Prob[\hat S_n>s+\delta]\to0$ for every $\delta>0$;
\item $\omega\in\fS[\cK_D^{\ge r}(\sigma)]$ iff $\Prob[\hat D_n<r-\delta]\to0$ for every $\delta>0$;
\item $\omega\in\fS[\cK_{A|B}^{\le s}]$ iff $\Prob[\hat S_n(A|B)>s+\delta]\to0$ for every $\delta>0$.
\end{enumerate}
\end{corollary}

\begin{proof}
Apply \zcref{lem:localmoments}(b). In (a) use \zcref{lem:schur}(a) with $A=0$ and $f(x)=H(x)-s$. In (b) use $A=-\log\sigma$, so that $\bar A_n=\bar E_n$, and $f(x,e)=r-e+H(x)$; then $f(z(\vartheta))\le0$ iff $D(\vartheta\|\sigma)=\Tr\vartheta(-\log\sigma)-S(\vartheta)\ge r$. In (c) use \zcref{lem:schur}(b) and $f(x,y)=H(x)-H(y)-s$.
\end{proof}

\subsection{Quantum data compression}\label{sec:compression}

In quantum data compression, a sender holds $n$ sites of a source in the state $\omega_n$ and wants to transmit them to a receiver through as few qubits as possible. The state is encoded into a system of small dimension $M$, which is sent to the receiver and decoded. The decoded state should be close to the original even together with a reference system $R$ that purifies $\omega_n$, so that the code also preserves the entanglement of the sites with the reference system; this is measured by the entanglement fidelity of \zcref{def:codes} below. For an i.i.d.\ source $\rho^{\otimes n}$ the optimal compression rate is $S(\rho)$ qubits per site: Schumacher's code achieves every rate above $S(\rho)$ \cite[Secs.~VI and VII]{schumacher_quantum_1995}, and no code of smaller rate reaches entanglement fidelity tending to $1$ \cite[Thm.~1(ii) and Lemma~3]{bowen_quantum_2006}.
% schumacher_quantum_1995 (the published version, in references-pdf): Sec. VI proves the quantum noiseless coding theorem, Sec. VII extends the achievability to a system that is part of an entangled pure state, i.e. to the entanglement fidelity.

We first fix what a compression code is.

\begin{definition}[Compression codes]\label{def:codes}
For a channel $\cN$ on $\cH^{\otimes n}$ and a state $\xi$ with purification $\psi_\xi$ on $\cH^{\otimes n}\otimes\cH_R$, the \emph{entanglement fidelity} is $F_e(\xi,\cN):=\bra{\psi_\xi}(\cN\otimes\mathrm{id}_R)(\psi_\xi)\ket{\psi_\xi}$. A \emph{code of size $M$} is a pair of channels $\mathrm{Enc}:L(\cH^{\otimes n})\to L(\mathbb C^M)$ and $\mathrm{Dec}:L(\mathbb C^M)\to L(\cH^{\otimes n})$.
\end{definition}

Codes in this sense include those of \cite[Def.~5]{datta_entropy_2026}, where the code space is a subspace of $\cH^{\otimes n}$ of dimension $M$.

\begin{corollary}[Universal compression]\label{cor:compression}
Let $s\ge0$, $\delta>0$, and $\Pi_n:=\sum_{\lambda\in\Y_{n,d}:\,H(\lambda/n)\le s+\delta}P_\lambda$, with $P_\lambda$ as in \zcref{sec:SW}. Then:
\begin{enumerate}[label=(\alph*)]
\item $\Tr\Pi_n\le(n+1)^{d(d+1)/2}\,2^{n(s+\delta)}$;
\item $\Tr(\Pi_n\omega_n)\to1$ for every source $\omega\in\fS[\cK_S^{\le s}]$ (\zcref{def:Kdf,def:targets}).
\end{enumerate}
Consequently, for every $R>s$ there are codes of size $M_n\le2^{nR}$ (for large $n$), depending only on $(d,s,R)$, that compress every source in $\fS[\cK_S^{\le s}]$ with entanglement fidelity tending to $1$; that is, $R$ is a universally achievable compression rate for this class in the sense of \cite[Def.~5]{datta_entropy_2026}. Recall that the rate of a task with a cost is minus the cost per site (\zcref{def:task}), so a code of size $M_n$ has rate $-\frac1n\log M_n$. With this sign, the optimal universal rate (\zcref{def:achieve}) of the class $\fS[\cK_S(\rho)]$ is $\Rs(\fS[\cK_S(\rho)])=-S(\rho)$.
\end{corollary}

\begin{proof}
(a) $\Pi_n$ is the projector of the event $\{-\hat S_n\ge-(s+\delta)\}$, so this is \zcref{lem:counting}(a) with $\tau=\1$ and $a=-(s+\delta)$. (b) $\Tr(\Pi_n\omega_n)=\Prob[\hat S_n\le s+\delta]\to1$ by \zcref{cor:taskstats}(a).

For the coding statement, take $\delta=(R-s)/2$. The encoder projects onto $\Ran\Pi_n$ and otherwise replaces the input by a fixed state in that range; the decoder is the embedding. This is a channel with $\Pi_n$ among its Kraus operators, so its entanglement fidelity is at least $(\Tr\Pi_n\omega_n)^2\to1$, as in the proof of \cite[Thm.~6]{datta_entropy_2026}, Eq.~(46) there. By (a), $\frac1n\log\Tr\Pi_n\le R$ for large $n$. No rate below $S(\rho)$ is achievable for $\fS[\cK_S(\rho)]$, because this class contains the i.i.d.\ source $\rho^{\otimes n}$, and for it no codes of rate $R<S(\rho)$ reach entanglement fidelity tending to $1$: by \cite[Thm.~1(ii)]{bowen_quantum_2006} no rate below the spectral sup-entropy rate is achievable, and for $\rho^{\otimes n}$ this rate is at least $S(\rho)$ \cite[Lemma~3]{bowen_quantum_2006}.
\end{proof}

\begin{lemma}[Fidelity split]\label{lem:fidsplit}
Let $(\mathrm{Enc},\mathrm{Dec})$ be a code of size $M$ on $\cH^{\otimes n}$, $\xi$ a state on $\cH^{\otimes n}$ and $P$ a projector on $\cH^{\otimes n}$. Then
\[
\sqrt{F_e(\xi,\mathrm{Dec}\circ\mathrm{Enc})}\le\sqrt{1-\Tr(P\xi)}+\sqrt{\Tr\big(P\,\mathrm{Dec}(\1_M)\,P\,\xi\big)} ,
\]
where $\mathrm{Dec}(\1_M)\ge0$ has trace $M$.
\end{lemma}

Projector codes as in \zcref{cor:compression} are the special case where $\mathrm{Dec}$ is an embedding, so that $\mathrm{Dec}(\1_M)$ is a projector.

\begin{proof}
Let $\psi=\psi_\xi$ and $\psi_2:=(P\otimes\1_R)\psi$. Let $\tau:=(\mathrm{Enc}\otimes\mathrm{id}_R)(\proj\psi)$, a state on $\mathbb C^M\otimes\cH_R$, and $\varsigma:=(\mathrm{Dec}\otimes\mathrm{id}_R)(\tau)$, so that $F_e=\Tr(\varsigma\proj\psi)$. \zcref{lem:elementary}(a) with $X=\varsigma\le\1$, the state $\proj\psi$ and the projector $P\otimes\1_R$ gives $\sqrt{F_e}\le\sqrt{\bra{\psi_2}\varsigma\ket{\psi_2}}+\sqrt{1-\Tr(P\xi)}$. Moreover
\[
\bra{\psi_2}\varsigma\ket{\psi_2}=\Tr\big[\tau\,(\mathrm{Dec}^*\otimes\mathrm{id}_R)(\proj{\psi_2})\big]\le\Tr\big[(\mathrm{Dec}^*\otimes\mathrm{id}_R)(\proj{\psi_2})\big]=\bra{\psi_2}\mathrm{Dec}(\1_M)\otimes\1_R\ket{\psi_2},
\]
using $\tau\le\1$. The right-hand side equals $\Tr(P\,\mathrm{Dec}(\1_M)P\xi)$, and $\Tr\mathrm{Dec}(\1_M)=M$ because $\mathrm{Dec}$ is trace-preserving.
\end{proof}

\begin{corollary}[Compression is controlled by the Schur entropy]\label{cor:comp}
Compression, with codes of size $M$ as protocols, rate $-\frac1n\log M$ and success function the entanglement fidelity (\zcref{def:codes}), is controlled (\zcref{def:stat}) by minus the Schur entropy $\hat S_n$ of \eqref{eq:stats}, with symbol $-S$ and $c=2$, and it satisfies the robust converse \zcref[noname]{St3}. Hence all conclusions of \zcref{thm:stat} hold, with $\cK^h_{-s}=\cK_S^{\le s}=\{\vartheta:S(\vartheta)\le s\}$. In particular:
\begin{enumerate}[label=(\alph*)]
\item \emph{Maximality.} Let $\cC$ be a class of sources closed under permutations (\zcref{lem:basic}(d)). Suppose that for every $R>s$ there are codes $(\mathrm{Enc}_n,\mathrm{Dec}_n)$ of sizes $M_n$, independent of the source, with $\log M_n\le nR$ for large $n$ and $F_e(\omega_n,\mathrm{Dec}_n\circ\mathrm{Enc}_n)\to1$ for every $\omega\in\cC$. Then $\cC\subseteq\fS[\cK_S^{\le s}]$.
\item \emph{A single source.} Let $\omega$ be a permutation-invariant source, i.e.\ $\omega_n=\bom_n$ for all $n$. Its optimal compression rate, i.e.\ the infimum of all $R$ for which there are codes $(\mathrm{Enc}_n,\mathrm{Dec}_n)$ of sizes $M_n$, possibly depending on $\omega$, with $\log M_n\le nR$ for large $n$ and $F_e(\omega_n,\mathrm{Dec}_n\circ\mathrm{Enc}_n)\to1$, is
\[
\min\{s:\omega\in\fS[\cK_S^{\le s}]\}=\sup_{\nu\in\fM(\omega)}\ \max_{\vartheta\in\supp\nu}S(\vartheta),
\]
where $\fM(\omega)$ is the set of asymptotic de Finetti measures of $\omega$. Every larger rate is achieved by the universal codes of \zcref{cor:compression}.
\end{enumerate}
\end{corollary}

\begin{proof}
$(-\hat S_n,-S)$ is a de Finetti statistic by \zcref{lem:schur}. \zcref[noname]{St1}: let $r\le0$ and $\delta>0$, and put $s:=-r$. \zcref{cor:compression} with slack $\delta/2$ gives codes with $\log M\le n(s+\delta)$ for large $n$ and $F_e(\xi)\ge(\Tr\Pi_n\xi)^2\ge1-2p$ with $p=\Prob_\xi[\hat S_n>s+\delta/2]\le\Prob_\xi[-\hat S_n<r]$, and $2p\le2p^{1/2}$. (For $r>0$ the set $\{-S\ge r\}$ is empty.)

\zcref[noname]{St3}, which implies \zcref[noname]{St2} because $\check s_P(\xi)=s_P(\xi)$ for permutation-invariant $\xi$: let a code have $\log M\le-nR$, let $Y:=\mathrm{Dec}(\1_M)$, which has trace $M\le2^{-nR}$, let $P:=\sum_{H(\lambda/n)\ge-R+\delta}P_\lambda$ be the projector of the event $\{-\hat S_n\le R-\delta\}$, and let $w:=\Tr(P\xi)$. Since $P$ commutes with every $W_\pi$, \zcref{lem:fidsplit} for the state $W_\pi\xi W_\pi^\dagger$ reads $F_e(W_\pi\xi W_\pi^\dagger)^{1/2}\le(1-w)^{1/2}+\Tr(PYP\,W_\pi\xi W_\pi^\dagger)^{1/2}$. The smallest value $\check s$ of the success function over permutations is at most each $F_e(W_\pi\xi W_\pi^\dagger)$, so averaging over $\pi$ and using concavity of the square root gives
\[
\check s^{1/2}\le\frac1{n!}\sum_\pi F_e(W_\pi\xi W_\pi^\dagger)^{1/2}\le(1-w)^{1/2}+\Tr\big(Y\,P\,\Tw_n(\xi)P\big)^{1/2}.
\]
\zcref{lem:counting}(b) with $\tau=\1$ and $a=R-\delta$, applied to the permutation-invariant state $\Tw_n(\xi)$, gives $P\,\Tw_n(\xi)P\le(n+d)^{c_d}2^{n(R-\delta)}\1$, so $\Tr(Y\,P\,\Tw_n(\xi)P)\le(n+d)^{c_d}2^{n(R-\delta)}M\le(n+d)^{c_d}2^{-n\delta}=:t^2$. Hence $\check s^{1/2}\le(1-w)^{1/2}+t$, and \zcref{lem:elementary}(b) with $1-\varepsilon:=\check s$ gives $\Prob_\xi[-\hat S_n<R-\delta]\le w\le1-\check s+2t\le2(1-\check s)^{1/2}+2t$.

Part (a) is \zcref{thm:stat}(e) at the level $r=-s$, and part (b) is \zcref{thm:stat}(d) with $h=-S$, since the optimal compression rate is $-\Rs(\{\omega\})$ and the minimum in (b) is $-r^*(\omega)$; the universal codes are those of \zcref[noname]{St1}.
\end{proof}

Closure under permutations cannot be dropped in (a): a single fixed string whose type tends to a probability vector $p$ is compressible at rate $0$, but lies in $\fS[\cK_S^{\le s}]$ only for $s\ge H(p)$ (\zcref{ex:string}).

\subsection{Purity distillation}\label{sec:purity}

In purity distillation, the task is to turn $n$ sites into as many sites as possible in a fixed pure state $\ket0\in\cH$, using unital channels, which include unitaries and noisy operations. On the i.i.d.\ state $ρ^{\otimes n}$ this is possible at rate $\log d-S(ρ)$ \cite[Sec.~IV]{horodecki_reversible_2003}; we recover this rate in \zcref{prop:purity}. 
% horodecki_reversible_2003: checked in arXiv v2, Eq. (8) with achievability in Sec. IV.A and optimality in Sec. IV.B. Noisy operations there (equal input and output dimension) are unital channels, but not every unital channel is one; the optimal rates for the two classes coincide, and prop:purity proves the rate for unital channels.
We include it because the contrast with compression becomes interesting later: They both are controlled by the same statistic, but the success function of purity distillation is linear and that of compression is not, and this matters once the rate is allowed to depend on the source (\zcref{cor:nogocm,thm:report}).

\begin{definition}[Purity distillation]\label{def:purity}
A \emph{purity-distillation protocol} on $n$ sites is a unital channel $\cN$ on $\cH^{\otimes n}$ (i.e.\ $\cN(\1)=\1$) together with an integer $0\le m\le n$. Its rate is $\frac mn\log d$, and its success function is $s(\xi):=\Tr\big[(\proj0^{\otimes m}\otimes\1)\,\cN(\xi)\big]$, where $\proj0^{\otimes m}$ acts on the first $m$ sites.
\end{definition}

\begin{proposition}[Purity distillation is controlled by the Schur entropy]\label{prop:purity}
Purity distillation (\zcref{def:purity}) is controlled (\zcref{def:stat}) by $\log d-\hat S_n$, where $\hat S_n=H(\Lambda_n/n)$ is the Schur entropy of \eqref{eq:stats}, with symbol $\log d-S$ and $c=1$, and its success function is linear. Hence, by \zcref{thm:stat}: its i.i.d.\ rate is $\log d-S(\vartheta)$; the largest class of sources achievable at rate $r$ (\zcref{def:achieve}), among all classes closed under permutations, is the de Finetti class $\fS[\cK_S^{\le\log d-r}]$ of $\cK_S^{\le\log d-r}=\{\vartheta:S(\vartheta)\le\log d-r\}$, the same class as for compression at cost $\log d-r$; and for a permutation-invariant source $\omega$ the optimal rate is $\log d-\min\{s:\omega\in\fS[\cK_S^{\le s}]\}$.
\end{proposition}

\begin{proof}
We may assume $d\ge2$, since for $d=1$ all rates and the statistic are $0$ and the success function is $1$. $(\log d-\hat S_n,\log d-S)$ is a de Finetti statistic by \zcref{lem:schur}. \zcref[noname]{St1}: let $r\le\log d$, $\delta>0$, $\Pi:=\sum_{H(\lambda/n)\le\log d-r+\delta/2}P_\lambda$, and $m:=\lfloor(n(r-\delta/2)-\frac{d(d+1)}2\log(n+1))/\log d\rfloor$, or $m=0$ if this is negative. By \zcref{lem:counting}(a) with $\tau=\1$, $\Tr\Pi\le(n+1)^{d(d+1)/2}2^{n(\log d-r+\delta/2)}\le d^{n-m}$ (for $m=0$, use $\Tr\Pi\le d^n$ instead), so there is a unitary $U$ that maps $\Ran\Pi$ into $\ket0^{\otimes m}\otimes\cH^{\otimes(n-m)}$. For $\cN:=U\cdot U^\dagger$ the success function is at least $\Tr(\Pi\xi)=1-\Prob_\xi[\log d-\hat S_n<r-\delta/2]\ge1-\Prob_\xi[\log d-\hat S_n<r]$, and the rate $\frac mn\log d$ is at least $r-\delta$ for large $n$ (if $r\le\delta$ the trivial protocol $m=0$ does).

\zcref[noname]{St2}: let $\xi$ be permutation invariant and $(\cN,m)$ a protocol with $\frac mn\log d\ge R$. Put $X:=\cN^*(\proj0^{\otimes m}\otimes\1)$, so $0\le X\le\1$, $s(\xi)=\Tr(X\xi)$, and $\Tr X=d^{n-m}\le2^{n(\log d-R)}$ because $\cN^*$ is trace preserving ($\cN$ is unital). The event $\{\log d-\hat S_n<R-\delta\}$ is contained in $\{-\hat S_n\le a\}$ for $a:=R-\delta-\log d$. So \zcref{lem:counting}(c) with $\tau=\1$ gives
\[
\Prob_\xi\big[\log d-\hat S_n<R-\delta\big]\le1-s(\xi)+2t,\qquad t^2=(n+d)^{c_d}\,2^{na}\,\Tr X\le(n+d)^{c_d}\,2^{-n\delta}.
\]
Since $1-s(\xi)\le(1-s(\xi))^{1/2}$, this is \zcref[noname]{St2} with $c=1$.

The success function is linear, so \zcref{lem:linrobust} applies. The last claim is \zcref{thm:stat}(d) with $r^*(\omega)=\max\{r:\omega\in\fS[\cK_S^{\le\log d-r}]\}=\log d-\min\{s:\omega\in\fS[\cK_S^{\le s}]\}$.
\end{proof}

\subsection{Quantum state merging}\label{sec:merging}

In state merging, Alice and Bob share a state $\rho_{AB}$, and a reference system holds a purification of it. Alice wants to hand her share over to Bob, so that afterwards Bob holds the whole state, with the same correlations with the reference as before. They may use local operations, classical communication and shared maximally entangled states, and the cost is the net number of ebits (maximally entangled qubit pairs) consumed. The cost can be negative: then the protocol merges the state and in addition produces entanglement. For an i.i.d.\ source $\rho_{AB}^{\otimes n}$ the optimal cost per site is the conditional entropy $S(A|B)_\rho=S(AB)_\rho-S(B)_\rho$ \cite[Thm.~2]{horodecki_quantum_2006a}.

\begin{definition}[State merging protocols]\label{def:merging}
Let $\cH=\cH_A\otimes\cH_B$ with $d_{AB}:=d_Ad_B$, where the sites are the pairs $A_iB_i$. For an integer $N\ge1$, $\Phi_N$ denotes a maximally entangled state of Schmidt rank $N$. A \emph{state merging protocol} at blocklength $n$ is a one-way LOCC map $\cM$ from Alice's $A^nA_0$ and Bob's $B^nB_0$ to Alice's $A_1$ and Bob's $\hat A^nB^nB_1$. It is supplied with $\Phi_{N_0}$ on $A_0B_0$, should produce $\Phi_{N_1}$ on $A_1B_1$, and has net cost $\log N_0-\log N_1$ \cite[Sec.~4]{datta_universal_2026}, \cite[Def.~5.1]{dupuis_one-shot_2014}. For a state $\xi$ on $A^nB^n$ with purification $\psi_\xi$ on $A^nB^nZ$, write $\hat\psi_\xi$ for the same vector with $A^n$ relabelled as Bob's $\hat A^n$. The \emph{state merging error} is
\[
\varepsilon_\cM(\xi):=\tfrac12\norm{(\cM\otimes\mathrm{id}_Z)(\psi_\xi\otimes\Phi_{N_0})-\hat\psi_\xi\otimes\Phi_{N_1}}_1 ,
\]
which does not depend on the purification. A cost $R$ is \emph{universally achievable} for a class $\cC$ if there are protocols, independent of the source, with cost at most $nR$ for large $n$ and $\varepsilon_{\cM_n}(\omega_n)\to0$ for every $\omega\in\cC$.
\end{definition}

\begin{theorem}[Universal state merging]\label{thm:merging}
Let $s\in\mathbb R$ with $\cK_{A|B}^{\le s}\neq\emptyset$, and let $\delta>0$. There are one-way LOCC state merging protocols $\cM_n$ (\zcref{def:merging}), depending only on $(d_A,d_B,s,\delta)$, and an $n_0$ depending on the same data, such that for all $n\ge n_0$ the net entanglement cost is at most $n(s+2\delta)$ and
\[
\varepsilon_{\cM_n}(\xi)\le2^{-n\delta/16}+2\sqrt{1-\Tr(P_n\xi)}\qquad\text{for every state $\xi$ on $A^nB^n$,}
\]
where $P_n$ is the projector onto the Schur blocks with $H(\lambda/n)-H(\gamma/n)\le s+\delta$ (\zcref{lem:goodblocks}). In particular, $\varepsilon_{\cM_n}(\omega_n)\to0$ for every source $\omega\in\fS[\cK_{A|B}^{\le s}]$ (\zcref{def:targets}). Consequently, the optimal universal state merging cost of $\fS[\cK_{A|B}(\rho)]$ is $S(A|B)_\rho$.
\end{theorem}

The idea is to build a protocol for one fixed state, the \emph{restricted post-selection state}: the post-selection state $\varpi_n$ of \zcref{lem:postselection}, restricted to the good Schur blocks, where it dominates every permutation-averaged source up to a polynomial factor. A protocol with a small enough error on this state then works for all sources at once. We first construct the state, and then show how errors transfer from it to a source.

\begin{lemma}[Good Schur blocks]\label{lem:goodblocks}
Let $s\in\mathbb R$, $\delta>0$, $\cB_n:=\{(\lambda,\gamma)\in\Y_{n,d_{AB}}\times\Y_{n,d_B}:H(\lambda/n)-H(\gamma/n)\le s+\delta\}$ and $P_n:=\sum_{(\lambda,\gamma)\in\cB_n}P^{AB}_\lambda P^B_\gamma$, with the projectors of \zcref{sec:SW} and $c_d$ as in \zcref[noname]{SW3}. Then $P_n$ is a permutation-invariant projector, $\Tr(P_n\omega_n)=\Prob[\hat S_n(A|B)\le s+\delta]$ for every source, and
\[
\norm{\Tr_{A^n}P_n}_\infty\le p(n)\,2^{n(s+\delta)},\qquad p(n):=(n+1)^{d_{AB}(d_{AB}+1)/2}(n+d_B)^{c_{d_B}}.
\]
\end{lemma}

\begin{proof}
The first two claims follow from \zcref{sec:SW}. Fix $(\lambda,\gamma)$ and set $Y:=\Tr_{A^n}(P^{AB}_\lambda P^B_\gamma)=P_\gamma\Tr_{A^n}(P^{AB}_\lambda)P_\gamma$.

$P^{AB}_\lambda$ is a combination of diagonal permutations by \zcref[noname]{SW1}, so it commutes with $(\1\otimes U_B)^{\otimes n}$. Also $\Tr_{A^n}[(W^A_\pi\otimes W^B_\pi)X(W^A_\pi\otimes W^B_\pi)^\dagger]=W^B_\pi\Tr_{A^n}(X)W^{B\dagger}_\pi$. Hence $\Tr_{A^n}(P^{AB}_\lambda)$ commutes with all $W^B_\pi$ and all $U_B^{\otimes n}$. By \zcref[noname]{SW2} applied to $\cH_B^{\otimes n}$, it is a combination of the $P_{\gamma'}$, so $Y=c\,P_\gamma$ with
\[
c=\frac{\Tr(P^{AB}_\lambda P^B_\gamma)}{\Tr P_\gamma}\le\frac{\Tr P^{AB}_\lambda}{\dim V_\gamma}\le(n+1)^{d_{AB}(d_{AB}-1)/2}(n+d_B)^{c_{d_B}}\,2^{n(H(\lambda/n)-H(\gamma/n))}.
\]
For fixed $\lambda$, the projectors $P_\gamma$ are mutually orthogonal, so $\norm{\sum_\gamma\Tr_{A^n}(P^{AB}_\lambda P^B_\gamma)}_\infty$, the sum over the $\gamma$ with $(\lambda,\gamma)\in\cB_n$, is at most the largest of these constants $c$. Summing over the at most $(n+1)^{d_{AB}}$ diagrams $\lambda$ gives the bound.
\end{proof}

\begin{lemma}[Restricted post-selection state]\label{lem:dominating}
Let $s\in\mathbb R$ with $\cK_{A|B}^{\le s}\ne\emptyset$ and $\delta>0$. Let $P_n$ and $p(n)$ be as in \zcref{lem:goodblocks}, and $\varpi_n$ and $g_n\le(n+1)^{d_{AB}^2-1}$ as in \zcref{lem:postselection} for the site space $\cH_A\otimes\cH_B$. For all large $n$, $P_n\ne0$, and the state $\zeta_n:=P_n\varpi_nP_n/\Tr(P_n\varpi_n)$ satisfies:
\begin{enumerate}[label=(\alph*)]
\item its support projector $\Pi_{\zeta_n}$ obeys $\log\norm{\Tr_{A^n}\Pi_{\zeta_n}}_\infty\le n(s+\delta)+\log p(n)$;
\item $P_n\Tw_n(\xi)P_n\le g_n\zeta_n$ for every state $\xi$ on $A^nB^n$.
\end{enumerate}
\end{lemma}

\begin{proof}
Fix $\vartheta\in\cK_{A|B}^{\le s}$. By \zcref{lem:basic}(c) and \zcref{cor:taskstats}(c), $\Tr(P_n\vartheta^{\otimes n})\to1$, so $P_n\ne0$ for large $n$. Since $\varpi_n>0$, $\zeta_n$ is well defined. (a) follows from $\Pi_{\zeta_n}\le P_n$ and \zcref{lem:goodblocks}. (b) $\Tw_n(\xi)$ is permutation invariant, so \zcref{lem:postselection} gives $P_n\Tw_n(\xi)P_n\le g_nP_n\varpi_nP_n=g_n\Tr(P_n\varpi_n)\,\zeta_n\le g_n\zeta_n$.
\end{proof}

The state merging error is judged with a purification of the input. We collect its properties in a general form.

\begin{lemma}[Errors judged with a purification]\label{lem:purerr}
Let $\Theta_1,\Theta_2$ be channels from $L(\cH_0)$ to $L(\cH_1)$, with $\cH_0,\cH_1$ finite-dimensional. For $X\ge0$ on $\cH_0$ choose a vector $u\in\cH_0\otimes\cH_Z$ with $\Tr_Z\proj u=X$ and put
\[
\varepsilon(X):=\tfrac12\norm{\big((\Theta_1-\Theta_2)\otimes\mathrm{id}_Z\big)(\proj u)}_1 .
\]
\begin{enumerate}[label=(\alph*)]
\item $\varepsilon(X)$ does not depend on the choice of $\cH_Z$ and $u$, and $\varepsilon(tX)=t\,\varepsilon(X)$ for $t\ge0$.
\item \emph{(Extensions.)} If $\phi\ge0$ on $\cH_0\otimes\cH_{Z'}$ has $\Tr_{Z'}\phi=X$, then $\frac12\norm{((\Theta_1-\Theta_2)\otimes\mathrm{id}_{Z'})(\phi)}_1\le\varepsilon(X)$. Consequently $\varepsilon(X_1+X_2)\ge\varepsilon(X_1)+\varepsilon(X_2)$ for $X_1,X_2\ge0$; in particular $\varepsilon$ is concave on states, and $\varepsilon(X)\le g\,\varepsilon(Y)$ whenever $0\le X\le gY$ for a number $g>0$.
\item \emph{(Restriction.)} For a state $\xi$ and a projector $Q$ on $\cH_0$, $\varepsilon(\xi)\le\varepsilon(Q\xi Q)+2\sqrt{1-\Tr(Q\xi)}$.
\end{enumerate}
The state merging error is $\varepsilon_\cM(\xi)=\varepsilon(\xi)$ for $\Theta_1(Y):=\cM(Y\otimes\Phi_{N_0})$ and $\Theta_2(Y):=\hat Y\otimes\Phi_{N_1}$, where $\hat Y$ is $Y$ with $A^n$ relabelled as Bob's $\hat A^n$.
\end{lemma}

\begin{proof}
Write $\Delta:=\Theta_1-\Theta_2$. The maps $\Theta_i\otimes\mathrm{id}$ are positive and trace preserving, so they do not increase the trace norm of Hermitian operators, and $\norm{(\Delta\otimes\mathrm{id})(Y)}_1\le2\norm Y_1$.

(a) Let $u\in\cH_0\otimes\cH_Z$ and $u'\in\cH_0\otimes\cH_{Z'}$ be two vectors with the same reduced state $X$ on $\cH_0$, and let $\cH_u\subseteq\cH_Z$ be the support of the reduced state $\Tr_{\cH_0}\proj u$ of $u$ on its reference system. As one sees from the Schmidt decompositions, $u\in\cH_0\otimes\cH_u$, and there is an isometry $V:\cH_u\to\cH_{Z'}$ with $u'=(\1\otimes V)u$. Conjugation by $\1\otimes V$ preserves the trace norm of operators on $\cH_1\otimes\cH_u$, and $(\Delta\otimes\mathrm{id})(\proj u)$ is such an operator. For homogeneity, $\sqrt t\,u$ has reduced state $tX$.

(b) Let $u'\in\cH_0\otimes\cH_{Z'}\otimes\cH_{Z''}$ purify $\phi$. Then $u'$ has reduced state $X$ on $\cH_0$, and the partial trace over $Z''$ does not increase the trace norm, which gives the first claim. For the second, let $u_i$ have reduced state $X_i$ on $\cH_0$, with the same reference system, and apply the first claim to the extension $\phi:=\proj{u_1}\otimes\proj1+\proj{u_2}\otimes\proj2$ of $X_1+X_2$. The operator $(\Delta\otimes\mathrm{id})(\phi)$ is block diagonal, so its trace norm is $2\varepsilon(X_1)+2\varepsilon(X_2)$. Concavity follows with (a). If $0\le X\le gY$, then $gY=X+(gY-X)$ with both terms positive, so $g\,\varepsilon(Y)\ge\varepsilon(X)$.

(c) Let $u$ purify $\xi$ and $v:=(Q\otimes\1)u$, which has reduced state $Q\xi Q$. From $\proj u-\proj v=\ket u\bra{u-v}+\ket{u-v}\bra v$ and $\norm{u-v}^2=\Tr((\1-Q)\xi)$ we get $\norm{\proj u-\proj v}_1\le2\sqrt{1-\Tr(Q\xi)}$, and the claim follows from $\norm{(\Delta\otimes\mathrm{id})(Y)}_1\le2\norm Y_1$.

The last statement holds because $(\Theta_1\otimes\mathrm{id}_Z)(\psi_\xi)$ and $(\Theta_2\otimes\mathrm{id}_Z)(\psi_\xi)$ are the actual and the ideal output of state merging.
\end{proof}

\begin{proof}[Proof of \zcref{thm:merging}]
Let $\zeta_n$, $P_n$ and $g_n$ be as in \zcref{lem:dominating}, and set $\eta_n:=2^{-n\delta/8}$. For the finitely many $n$ with $P_n=0$ the protocol is arbitrary.

\emph{Max-entropy of the restricted post-selection state.} We use $H_{\max}(A|B)_\zeta:=\max_{\vartheta_B}\log F(\zeta,\1\otimes\vartheta_B)^2$ with $F(\alpha,\beta):=\norm{\sqrt\alpha\sqrt\beta}_1$, and its smoothed version $H_{\max}^{\varepsilon}\le H_{\max}$ (the infimum over states within purified distance $\varepsilon$), as in \cite[Eqs.~(7) and~(12)]{dupuis_one-shot_2014}. For any state $\zeta$ with support projector $\Pi_\zeta$ and any state $\vartheta_B$, H\"older's inequality gives
\[
F(\zeta,\1\otimes\vartheta_B)=\norm{\sqrt\zeta\,\Pi_\zeta\sqrt{\1\otimes\vartheta_B}}_1\le\sqrt{\Tr\big(\Pi_\zeta(\1\otimes\vartheta_B)\big)} .
\]
Hence $H_{\max}(A^n|B^n)_{\zeta_n}\le\log\norm{\Tr_{A^n}\Pi_{\zeta_n}}_\infty\le n(s+\delta)+\log p(n)$ by \zcref{lem:dominating}(a).

\emph{Protocol.} By \cite[Thm.~5.2]{dupuis_one-shot_2014} there is a one-way LOCC protocol $\cM'_n$ merging $\zeta_n$ with purified-distance error at most $\eta_n$, at net cost at most
\[
H_{\max}^{\eta_n^2/13}(A^n|B^n)_{\zeta_n}+4\log(1/\eta_n)+2\log13\le n(s+\delta)+\log p(n)+\tfrac{n\delta}2+2\log13\le n(s+2\delta)
\]
for large $n$. The trace distance is at most the purified distance, so $\varepsilon_{\cM'_n}(\zeta_n)\le\eta_n$.

Let $\cM_n$ be the symmetrised protocol: Alice draws a uniformly random $\pi\in S_n$ and sends it to Bob; both permute their sites by $\pi$; they run $\cM'_n$; Bob applies $\pi^{-1}$ to $\hat A^nB^n$. This is one-way LOCC with the same cost. Un-permuting maps the ideal output for $W_\pi\xi W_\pi^\dagger$ to that for $\xi$, so convexity of the trace norm gives $\varepsilon_{\cM_n}(\xi)\le\frac1{n!}\sum_\pi\varepsilon_{\cM'_n}(W_\pi\xi W_\pi^\dagger)$.

\emph{Error.} Let $\xi$ be a state on $A^nB^n$. By concavity (\zcref{lem:purerr}(b)), the average above is at most $\varepsilon_{\cM'_n}(\Tw_n(\xi))$. Since $P_n$ is permutation invariant, $\Tr(P_n\Tw_n(\xi))=\Tr(P_n\xi)$, and \zcref{lem:purerr}(c) gives
\[
\varepsilon_{\cM'_n}(\Tw_n(\xi))\le\varepsilon_{\cM'_n}\big(P_n\Tw_n(\xi)P_n\big)+2\sqrt{1-\Tr(P_n\xi)}.
\]
By \zcref{lem:dominating}(b), $P_n\Tw_n(\xi)P_n\le g_n\zeta_n$, so the last part of \zcref{lem:purerr}(b) gives $\varepsilon_{\cM'_n}(P_n\Tw_n(\xi)P_n)\le g_n\varepsilon_{\cM'_n}(\zeta_n)\le g_n\eta_n$. Since $g_n$ is polynomial in $n$, $g_n\eta_n\le2^{-n\delta/16}$ for large $n$. This is the claimed bound. For $\omega\in\fS[\cK_{A|B}^{\le s}]$, $1-\Tr(P_n\omega_n)=\Prob[\hat S_n(A|B)>s+\delta]\to0$ by \zcref{lem:goodblocks} and \zcref{cor:taskstats}(c).

\emph{Optimality.} $\rho^{\otimes n}\in\fS[\cK_{A|B}(\rho)]$, and the i.i.d.\ converse \cite[Thm.~2]{horodecki_quantum_2006a}, see also \cite[Thm.~3]{datta_universal_2026} and \zcref{lem:mergeconv}, gives the lower bound $S(A|B)_\rho$.
\end{proof}

\begin{remark}[Comparison with {\cite{datta_universal_2026}}]
In \cite{datta_universal_2026} the sources are weakly almost i.i.d.\ along a state $\rho$, and the state that dominates the permutation-averaged source in the error analysis is a tensor power of a regularised $\rho$. Here it is replaced by the single permutation-invariant state $\zeta_n$, built from the good Schur blocks and the post-selection state, which depends on $\rho$ only through the level $s=S(A|B)_\rho$. This is what allows the de Finetti measures to be spread over the whole set $\cK_{A|B}^{\le s}$. The post-selection factor $g_n$ is only polynomial, so an exponentially small one-shot error absorbs it at the cost of a small part of the slack $\delta$.
\end{remark}

\subsubsection{Converse and maximality for state merging}\label{sec:mergeconv}

\zcref{thm:merging} together with the i.i.d.\ converse \cite[Thm.~2]{horodecki_quantum_2006a} only shows that no larger set $\cK$ works. Here we show more: protocols that merge the permutation-averaged source, even if they are tailored to it, cannot beat the de Finetti level of the source. The cost $\log N_0-\log N_1$ of a protocol and its error $\varepsilon_\cM$ are as in \zcref{def:merging}. The arguments use only that $\cM$ is separable across Alice and Bob, i.e.\ has Kraus operators of the form $X_k\otimes Y_k$ with $X_k$ acting on Alice's and $Y_k$ on Bob's systems; this holds for every LOCC protocol.

\begin{lemma}[Schmidt-rank bound]\label{lem:schmidt}
Let $\cM$ be a state merging protocol (\zcref{def:merging}), supplied with $\Phi_{N_0}$ and with target $\Phi_{N_1}$; more generally, $\cM$ may be any trace-preserving map from $A^nA_0B^nB_0$ to $A_1\hat A^nB^nB_1$ that is separable across Alice and Bob. Let $\xi$ be a state on $A^nB^n$ and $Q_B$ a projector on $B^n$. Then
\[
\sqrt{1-\varepsilon_\cM(\xi)}\le\sqrt{\frac{N_0\,\mathrm{rank}(Q_B)\,\norm\xi_\infty}{N_1}}+\sqrt{\Tr\big((\1_{A^n}\otimes(\1-Q_B))\xi\big)} .
\]
\end{lemma}

\begin{proof}
The idea is that a protocol that merges well produces a state close to the target, whose reduced state on Bob's side is spread over many dimensions. Local operations and classical communication cannot increase the Schmidt rank between Bob and the rest, so this is impossible if the part of the input that $Q_B$ selects has small Schmidt rank and carries most of the weight.

\emph{Notation.} Let $Z$ be the reference system of the purification $\psi_\xi$ of $\xi$ on $A^nB^nZ$, as in \zcref{def:merging}. The input of the protocol is the unit vector $\varphi:=\psi_\xi\otimes\Phi_{N_0}$ on $A^nA_0B^nB_0Z$, and its target is the unit vector $\hat\varphi:=\hat\psi_\xi\otimes\Phi_{N_1}$ on $A_1\hat A^nB^nB_1Z$. Since $\cM$ is separable, it has Kraus operators $X_k\otimes Y_k$, where $X_k$ maps Alice's input systems $A^nA_0$ to her output system $A_1$, and $Y_k$ maps Bob's input systems $B^nB_0$ to his output systems $\hat A^nB^nB_1$. We put $K_k:=X_k\otimes Y_k\otimes\1_Z$. Then $\sum_kK_k^\dagger K_k=\1$, because $\cM$ is trace preserving, and the actual output is $\varsigma:=(\cM\otimes\mathrm{id}_Z)(\proj\varphi)=\sum_kK_k\proj\varphi K_k^\dagger$.

\emph{Step 1: from the error to an overlap.} Let $f:=\bra{\hat\varphi}\varsigma\ket{\hat\varphi}$ be the overlap of the output with the target. Since the target is pure, the Fuchs--van de Graaf inequalities give $1-f\le\varepsilon_\cM(\xi)$.

\emph{Step 2: splitting the input.} Let $\varphi_1:=(Q_B\otimes\1)\varphi$ and $\varphi_2:=\varphi-\varphi_1=((\1-Q_B)\otimes\1)\varphi$, where $Q_B$ acts on $B^n$ and $\1$ on all other systems. Inserting the Kraus operators gives $f=\sum_k|\bra{\hat\varphi}K_k\ket\varphi|^2$, so $\sqrt f$ is the Euclidean norm of the vector with the entries $\bra{\hat\varphi}K_k\ket\varphi=\bra{\hat\varphi}K_k\ket{\varphi_1}+\bra{\hat\varphi}K_k\ket{\varphi_2}$. By the triangle inequality for this norm,
\[
\sqrt f\le\Big(\sum_k|\bra{\hat\varphi}K_k\ket{\varphi_1}|^2\Big)^{1/2}+\Big(\sum_k|\bra{\hat\varphi}K_k\ket{\varphi_2}|^2\Big)^{1/2}.
\]

\emph{Step 3: the second term.} Since $\hat\varphi$ is a unit vector, the Cauchy--Schwarz inequality gives $|\bra{\hat\varphi}K_k\ket{\varphi_2}|\le\norm{K_k\varphi_2}$. Hence
\[
\sum_k|\bra{\hat\varphi}K_k\ket{\varphi_2}|^2\le\sum_k\bra{\varphi_2}K_k^\dagger K_k\ket{\varphi_2}=\norm{\varphi_2}^2=\Tr\big((\1_{A^n}\otimes(\1-Q_B))\xi\big),
\]
where the last equality holds because the reduced state of $\varphi$ on $A^nB^n$ is $\xi$.

\emph{Step 4: the first term.} All Schmidt ranks in this step are across the cut between Bob's systems and the rest, i.e.\ Alice's systems and $Z$. The input systems of Bob are $B^nB_0$. The reduced state of $\varphi_1$ on $B^n$ is supported in the range of $Q_B$, and that of $\Phi_{N_0}$ on $B_0$ has rank $N_0$, so $\varphi_1$ has Schmidt rank at most $r_0:=N_0\,\mathrm{rank}(Q_B)$. The operator $K_k$ is the product of $Y_k$ on Bob's side and $X_k\otimes\1_Z$ on the other side, so it cannot increase the Schmidt rank. So $\chi_k:=K_k\varphi_1$ has Schmidt rank at most $r_0$, now with $\hat A^nB^nB_1$ as Bob's systems.

Such a vector has a small overlap with the target. Let $\Pi_k$ be the projector onto the span of the Schmidt vectors of $\chi_k$ on Bob's side; its rank is at most $r_0$, and $(\1\otimes\Pi_k)\chi_k=\chi_k$, where $\1$ acts on $A_1Z$. Let $\hat\varphi_{\mathrm{Bob}}$ be the reduced state of $\hat\varphi$ on Bob's systems. By the Cauchy--Schwarz inequality,
\[
|\langle\hat\varphi,\chi_k\rangle|^2=|\langle(\1\otimes\Pi_k)\hat\varphi,\chi_k\rangle|^2\le\norm{(\1\otimes\Pi_k)\hat\varphi}^2\norm{\chi_k}^2=\Tr(\Pi_k\hat\varphi_{\mathrm{Bob}})\,\norm{\chi_k}^2\le r_0\,\norm{\hat\varphi_{\mathrm{Bob}}}_\infty\,\norm{\chi_k}^2 .
\]
The state $\hat\varphi_{\mathrm{Bob}}$ is the tensor product of $\xi$, with $A^n$ relabelled as $\hat A^n$, and the reduced state of $\Phi_{N_1}$ on $B_1$, whose nonzero eigenvalues are all $1/N_1$. So $\norm{\hat\varphi_{\mathrm{Bob}}}_\infty=\norm\xi_\infty/N_1$. Moreover, $\sum_k\norm{\chi_k}^2=\sum_k\bra{\varphi_1}K_k^\dagger K_k\ket{\varphi_1}=\norm{\varphi_1}^2\le1$. Summing over $k$, we get
\[
\sum_k|\bra{\hat\varphi}K_k\ket{\varphi_1}|^2\le\frac{r_0\norm\xi_\infty}{N_1}=\frac{N_0\,\mathrm{rank}(Q_B)\,\norm\xi_\infty}{N_1}.
\]

Inserting the bounds of Steps 3 and 4 into Step 2, and using $\sqrt{1-\varepsilon_\cM(\xi)}\le\sqrt f$ from Step 1, gives the claim.
\end{proof}

\begin{lemma}[State merging converse on symmetric states]\label{lem:mergeconv}
Let $\xi$ be a state on $A^nB^n$ that is invariant under all permutations of the pairs $A_iB_i$, let $\cM$ be a state merging protocol of cost at most $nR$ (\zcref{def:merging}), and let $\delta>0$. Then the empirical conditional entropy $\hat S_n(A|B)=H(\Lambda^{AB}_n/n)-H(\Lambda^B_n/n)$ of \eqref{eq:stats} satisfies
\[
\Prob_\xi\big[\hat S_n(A|B)\ge R+\delta\big]\le\varepsilon_\cM(\xi)+2t'_n,\qquad t'_n:=\big((n+1)^{d_B(d_B+1)/2}(n+d_{AB})^{c_{d_{AB}}}2^{-n\delta}\big)^{1/2},
\]
with $d_{AB}=d_Ad_B$ and $c_d=\frac{(d-1)(d+2)}2$ as in \zcref[noname]{SW3}.
\end{lemma}

\begin{proof}
Let $P^{AB}_\lambda$ be the Schur--Weyl projectors of $(\cH_A\otimes\cH_B)^{\otimes n}$ (\zcref{sec:SW}).

\emph{Decomposition.} $\xi$ commutes with every $P^{AB}_\lambda$ by \zcref[noname]{SW1}, so $\xi=\sum_\lambda q_\lambda\rho_\lambda$ with $q_\lambda:=\Tr(P^{AB}_\lambda\xi)$ and $\rho_\lambda:=P^{AB}_\lambda\xi P^{AB}_\lambda/q_\lambda$ for $q_\lambda>0$. By \zcref[noname]{SW4}, $\norm{\rho_\lambda}_\infty\le1/\dim V_\lambda$. The law of $(\Lambda^{AB}_n,\Lambda^B_n)$ under $\xi$ is the mixture of its laws under the $\rho_\lambda$; under $\rho_\lambda$ the law is the conditional law given $\Lambda^{AB}_n=\lambda$.

\emph{One component.} Fix $\lambda$ and let $Q_B:=\sum_\gamma P_\gamma$, the sum over $\gamma\in\Y_{n,d_B}$ with $H(\gamma/n)\le H(\lambda/n)-R-\delta$. Under $\rho_\lambda$ the event $\{\hat S_n(A|B)\ge R+\delta\}$ is $\{H(\Lambda^B_n/n)\le H(\lambda/n)-R-\delta\}$. Let $p_\lambda$ be its probability, so that $\Tr((\1\otimes(\1-Q_B))\rho_\lambda)=1-p_\lambda$. By \zcref[noname]{SW3}, $\mathrm{rank}(Q_B)\le(n+1)^{d_B(d_B+1)/2}2^{n(H(\lambda/n)-R-\delta)}$ (this is $0$ if the exponent is negative) and $\dim V_\lambda\ge(n+d_{AB})^{-c_{d_{AB}}}2^{nH(\lambda/n)}$. Since $N_0/N_1\le2^{nR}$, \zcref{lem:schmidt} gives
\[
\sqrt{1-\varepsilon_{\cM}(\rho_\lambda)}\le t'_n+\sqrt{1-p_\lambda}.
\]
By \zcref{lem:elementary}(b), $p_\lambda\le\varepsilon_{\cM}(\rho_\lambda)+2t'_n$.

\emph{Averaging.} By concavity of the state merging error (\zcref{lem:purerr}(b)),
\[
\Prob_\xi\big[\hat S_n(A|B)\ge R+\delta\big]=\sum_\lambda q_\lambda p_\lambda\le\sum_\lambda q_\lambda\varepsilon_\cM(\rho_\lambda)+2t'_n\le\varepsilon_\cM(\xi)+2t'_n .\qedhere
\]
\end{proof}

\begin{corollary}[State merging is controlled by the empirical conditional entropy]\label{cor:merge}
State merging, with the protocols of \zcref{def:merging}, rate $-\frac1n(\log N_0-\log N_1)$ and success function $s_\cM(\xi):=1-\varepsilon_\cM(\xi)^2$, is controlled (\zcref{def:stat}) by minus the empirical conditional entropy $\hat S_n(A|B)$ of \eqref{eq:stats}, with symbol $-S(A|B)$ and $c=2$. Hence all conclusions of \zcref{thm:stat} hold, with $\cK^h_{-s}=\cK_{A|B}^{\le s}=\{\vartheta_{AB}:S(A|B)_\vartheta\le s\}$. In particular:
\begin{enumerate}[label=(\alph*)]
\item \emph{Maximality.} Let $\cC$ be a class of sources closed under permutation twirling, i.e.\ $(\bom_n)_n\in\cC$ whenever $\omega\in\cC$. If every cost $R>s$ is universally achievable for state merging on $\cC$, then $\cC\subseteq\fS[\cK_{A|B}^{\le s}]$.
\item \emph{A single source.} Let $\omega$ be a source on $\cH_A\otimes\cH_B$. The optimal cost of merging its permutation average $(\bom_n)_n$, i.e.\ the infimum of all $R$ for which there are state merging protocols $\cM_n$, possibly depending on $\omega$, with cost at most $nR$ for large $n$ and $\varepsilon_{\cM_n}(\bom_n)\to0$, is
\[
\min\{s:\omega\in\fS[\cK_{A|B}^{\le s}]\}=\sup_{\nu\in\fM(\omega)}\ \max_{\vartheta\in\supp\nu}S(A|B)_\vartheta,
\]
where $\fM(\omega)$ is the set of asymptotic de Finetti measures of $\omega$. If $\omega$ is permutation invariant, this is the optimal cost of merging $\omega$ itself. Every larger cost is achieved by the universal protocols of \zcref{thm:merging}.
\end{enumerate}
\end{corollary}

\begin{proof}
$(-\hat S_n(A|B),-S(A|B))$ is a de Finetti statistic by \zcref{lem:schur}. Since $0\le\varepsilon_\cM\le1$, $s_\cM\to1$ iff $\varepsilon_\cM\to0$, and $\varepsilon_\cM=(1-s_\cM)^{1/2}$. \zcref[noname]{St1}: \zcref{thm:merging} with level $s:=-r$ and slack $\delta/2$ gives, for large $n$, cost at most $n(s+\delta)$ and $1-s_{\cM_n}(\xi)\le\varepsilon_{\cM_n}(\xi)\le2^{-n\delta/32}+2\Prob_\xi[\hat S_n(A|B)>s+\delta/2]^{1/2}$, and $\{\hat S_n(A|B)>s+\delta/2\}\subseteq\{-\hat S_n(A|B)<r\}$. \zcref[noname]{St2}: by \zcref{lem:mergeconv}, every protocol of cost at most $-nR$ satisfies $\Prob_\xi[-\hat S_n(A|B)\le R-\delta]\le\varepsilon_\cM(\xi)+2t'_n=(1-s_\cM(\xi))^{1/2}+2t'_n$ for every permutation-invariant $\xi$.

(a) is \zcref{thm:stat}(e). (b) is \zcref{thm:stat}(d) with $h=-S(A|B)$ for the permutation-invariant source $(\bom_n)_n$, whose optimal cost is $-\Rs(\{\bom\})$. It has the same asymptotic de Finetti measures as $\omega$, because these depend only on the permutation averages $\bom_n$ (\zcref{def:dFmeasures}), and therefore it lies in the same de Finetti classes (\zcref{def:Kdf}).
\end{proof}

For compression, maximality holds among all classes closed under permutations (\zcref{cor:comp}(a)). In (a) we assume more, namely closure under twirling, and this is necessary: for state merging there are classes that are closed under permutations and achievable at cost $s$, but not contained in $\fS[\cK_{A|B}^{\le s}]$. The reason is that classical communication is free, so that Alice may measure her systems and send Bob the outcome.

For example, let $\cH_A=\mathbb C^2$ and $\cH_B=\mathbb C$, so that $S(A|B)=S(A)$, and let $\omega_n:=\proj0^{\otimes\lfloor n/2\rfloor}\otimes\proj1^{\otimes\lceil n/2\rceil}$. Let $\cC$ be the class of all sources $(W_{\pi_n}\omega_nW_{\pi_n}^\dagger)_n$ with $\pi_n\in S_n$, which is closed under permutations. Consider the protocol in which Alice measures in the computational basis and sends the outcome to Bob, who prepares the string he is told. It uses no entanglement and does not depend on the string, and it merges every source in $\cC$ without error, because a fixed string is a pure product state and has no correlations with the reference that could be damaged. So $\cC$ is achievable at cost $0$. But all sources in $\cC$ have the same twirl $\bom_n$, the uniform mixture of all strings with $\lfloor n/2\rfloor$ zeros. For fixed $k$ and large $n$, any $k$ sites of such a random string are almost independent uniform bits, so the $k$-site marginals of $\bom_n$ converge to $(\1/2)^{\otimes k}$. Hence the only asymptotic de Finetti measure of the sources in $\cC$ is the point mass at $\1/2$, and since $S(\1/2)=1$, they lie in $\fS[\cK_{A|B}^{\le s}]$ only for $s\ge1$.

This does not contradict (a), because $\cC$ does not contain the twirled source $(\bom_n)_n$. On that source the protocol fails: the purification of $\bom_n$ is a superposition of the different strings, each correlated with the reference, and Alice's measurement destroys this superposition. By (b), merging the twirled source costs $1$ ebit per site. For compression there is no such protocol, because there the information sent to Bob is what is being counted: a single code that works for all permutations of $\omega_n$ has to hold $\binom{n}{\lfloor n/2\rfloor}\approx2^n$ orthonormal strings, so it needs about $n$ qubits (\zcref{cor:comp}(a)).

The example also shows that state merging does not satisfy the robust converse \zcref[noname]{St3}, because by \zcref{thm:stat}(e), \zcref[noname]{St3} would imply maximality among all classes closed under permutations. By \zcref{lem:linrobust}, this is only possible because the success function is not linear: for the protocol above, it equals $1$ on every permutation of $\omega_n$, but not on the average of these states.

\subsection{Classical compression with quantum side information}\label{sec:cqsw}

In classical compression with quantum side information, also known as Slepian--Wolf coding with quantum side information or cq Slepian--Wolf coding, Alice holds a classical string $x$, Bob holds a quantum system correlated with it, and Alice sends a classical message from which Bob, using his system, must recover $x$. For i.i.d.\ sources the optimal number of bits per site is the conditional entropy $H(X|B)$ \cite[Thm.~1]{devetak_classical_2003}, and a universal protocol for i.i.d.\ sources with unknown state is in \cite[Thm.~1]{matsuura_asymptotically_2025}. The task is a classical relative of state merging, but since the data is classical, no entanglement with a purifying system needs to be preserved. The success function is therefore usually chosen as the average probability of recovering the data, which is linear in the state. Moreover, sending a random permutation is no longer free, because the size of the classical message is the cost of the protocol. We show that this is not an issue: Alice can instead draw the permutation at random from a small number of fixed ones, and announcing her choice costs only $O(\log n)$ bits.
% matsuura_asymptotically_2025: Thm. 1 is cited by the numbering of arXiv:2504.07356v2 (the PDF in references-pdf).

\paragraph{cq states.} Let $\cH=\cH_X\otimes\cH_B$ with $d_X=\dim\cH_X$, $d_B=\dim\cH_B$ and $d=d_Xd_B$, and let $\{\ket x\}_{x\in\mathcal X}$ be a fixed basis of $\cH_X$. A state on $n$ sites is \emph{cq} if it has the form $\xi=\sum_{x\in\mathcal X^n}\proj x\otimes\xi_x$ with $\xi_x\ge0$ on $\cH_B^{\otimes n}$, and a source is cq if all its states are. Let $\cD_{\mathrm{cq}}\subseteq\cD(\cH)$ be the closed set of cq states on one site. Twirls, permutations, marginals and tensor powers of cq states are cq. For a cq source, every $\nu\in\fM(\omega)$ is supported on $\cD_{\mathrm{cq}}$. Indeed, let $\Delta$ be the dephasing of $\cH_X$ in the basis $\{\ket x\}$. Then $\Delta^{\otimes n}(\omega_n)=\omega_n$, and \zcref{lem:pushforward}(b) with $T=\Delta$ gives that every $\nu\in\fM(\omega)$ is the image of a measure under $\Delta$, which maps into $\cD_{\mathrm{cq}}$. So $\omega\in\fS[\cK]$ iff $\omega\in\fS[\cK\cap\cD_{\mathrm{cq}}]$ for every closed $\cK$.

In this subsection all states and sources are cq. The definitions of \zcref{sec:setting,sec:stat} and \zcref{thm:stat} apply verbatim to a task whose protocols are defined on cq states only, with $\cD(\cH)$ replaced by $\cD_{\mathrm{cq}}$: the sets $\cK$, $\cK^h_r$ and the classes $\fI[\cK]$, $\fS[\cK]$ are taken inside $\cD_{\mathrm{cq}}$ and the cq sources, and \zcref[noname]{St1}, \zcref[noname]{St2} are required only for cq states $\xi$. The proofs use only tensor powers of single-site states, permutations, twirls and marginals, which preserve cq states, and the properties of the statistic on cq sources.

\paragraph{The statistic.} We use the empirical conditional entropy $\hat S_n(X|B)=H(\Lambda^{XB}_n/n)-H(\Lambda^B_n/n)$ of \eqref{eq:stats}. By \zcref{lem:schur}, $(-\hat S_n(X|B),-S(X|B))$ is a de Finetti statistic, and on $\cD_{\mathrm{cq}}$ its symbol is minus the conditional entropy, which for cq states we write $H(X|B)_\vartheta:=S(X|B)_\vartheta\in[0,\log d_X]$. We write $\cK^{\le s}_{X|B}:=\{\vartheta\in\cD_{\mathrm{cq}}:H(X|B)_\vartheta\le s\}$. For $a\in\mathbb R$ let $P^{\le a}_n$ be the sum of the projectors $P^{XB}_\lambda P^B_\gamma$ over the pairs of Young diagrams with $H(\lambda/n)-H(\gamma/n)\le a$. This is a permutation-invariant projector, and $\Tr(P^{\le a}_n\xi)=\Prob_\xi[\hat S_n(X|B)\le a]$ (\zcref{sec:SW}).

\zcref{lem:goodblocks}, with $A=X$ and $s+\delta$ replaced by $a$, says that the good blocks are small as seen from Bob:
\begin{equation}\label{eq:cqsmall}
\norm{\Tr_{X^n}P^{\le a}_n}_\infty\le p(n)\,2^{na},
\end{equation}
with the polynomial $p(n)$ given there.

\begin{definition}[cq Slepian--Wolf protocols]\label{def:cqsw}
A \emph{cq Slepian--Wolf protocol} on $n$ sites with $M$ messages consists of a stochastic encoder $P(m|x)$, $m\in[M]$, $x\in\mathcal X^n$, and for each $m$ a POVM $\{D^m_{\hat x}\}_{\hat x\in\mathcal X^n}$ on $\cH_B^{\otimes n}$. Its rate is $-\frac1n\log M$, minus the cost per site, and its success function assigns to a cq state $\xi$ the probability that Bob's output equals $x$:
\[
s(\xi):=\sum_x\sum_mP(m|x)\Tr\big(D^m_x\xi_x\big)=\Tr(E\xi),\qquad E:=\sum_x\proj x\otimes\sum_mP(m|x)D^m_x .
\]
\end{definition}

The encoder may use private randomness of Alice, but there is no randomness shared with Bob. For every such protocol, the success function is linear, and since $P(m|x)\le1$ and $\sum_xD^m_x=\1$,
\begin{equation}\label{eq:trE}
\Tr_{X^n}E\le\sum_m\sum_xD^m_x=M\cdot\1 .
\end{equation}

\paragraph{A universal protocol.} \zcref{def:cqsw} allows arbitrary encoders and decoders. To show which costs are achievable, we now choose a particular protocol: the one-shot protocol of Renes and Renner \cite[Lemma~1]{renes_one-shot_2012}, in which Alice sends a hash of her string and Bob uses a pretty-good measurement, here built from the good Schur blocks.

The idea behind hashing is the following. By \eqref{eq:cqsmall}, if $\hat S_n(X|B)\le a$, then Bob's system leaves, roughly speaking, only about $2^{na}$ strings that could be Alice's. Alice does not know which strings these are, so she cannot simply tell Bob which of them is hers. Instead, she sends the value $f(x)$ of a \emph{hash function} $f:\mathcal X^n\to[2^b]$, a function known to both parties that maps the strings to a smaller set of labels. Bob then only has to consider the strings with the label he received. If different strings rarely have the same label, about $2^{na-b}$ wrong candidates are left on average. So if $b$ is slightly larger than $na$, typically only the correct string remains. The hash thus supplies the information about $x$ that Bob is missing, and its length $b$ is essentially the cost of the protocol.

We now define the protocol precisely. Fix $a$ and put $\Pi_x:=(\bra x\otimes\1)P^{\le a}_n(\ket x\otimes\1)$, so that $0\le\Pi_x\le\1$, $\sum_x\Pi_x=\Tr_{X^n}P^{\le a}_n$ and $\sum_x\Tr(\Pi_x\xi_x)=\Prob_\xi[\hat S_n(X|B)\le a]$. We think of $\Pi_x$ as a test on Bob's system for whether $x$ could be Alice's string. For a hash function $f:\mathcal X^n\to[2^b]$ with $b\ge1$, Alice sends $f(x)$. On receiving $c$, Bob combines the tests for the strings $x$ with $f(x)=c$ into one measurement, the pretty-good measurement
\begin{equation}\label{eq:pgm}
\Gamma^{f,c}_x:=S_c^{-1/2}\Pi_xS_c^{-1/2}\quad(f(x)=c),\qquad S_c:=\sum_{x':f(x')=c}\Pi_{x'},
\end{equation}
where the inverse is taken on the support, and the remainder $\1-\sum_x\Gamma^{f,c}_x$ is added to one of the outcomes. Call this protocol $P_f$. The operator inequality of Hayashi and Nagaoka \cite[Lemma~2]{hayashi_general_2003}, $\1-(S+T)^{-1/2}S(S+T)^{-1/2}\le2(\1-S)+4T$ for $0\le S\le\1$ and $T\ge0$, with $S=\Pi_x$ and $T=S_{f(x)}-\Pi_x$, gives, summed against $\xi_x$, for every cq state $\xi$
\begin{equation}\label{eq:cqone}
1-s_{P_f}(\xi)\le2\,\Prob_\xi\big[\hat S_n(X|B)>a\big]+4\Tr(C_f\xi),\qquad C_f:=\sum_x\proj x\otimes\sum_{x'\ne x:\,f(x')=f(x)}\Pi_{x'}\ \ge0 .
\end{equation}
The first term accounts for the correct string failing its test, the second for wrong strings with the same hash. To make the second term small, let $f$ be drawn from a two-universal family, i.e.\ a family of functions with $\Prob_f[f(x)=f(x')]\le2^{-b}$ for $x\ne x'$, for example all functions $\mathcal X^n\to[2^b]$. For every state $\rho$ on $\cH^{\otimes n}$, with $\rho_x:=(\bra x\otimes\1)\rho(\ket x\otimes\1)$, \eqref{eq:cqsmall} gives
\begin{equation}\label{eq:collision}
\E_f\Tr(C_f\rho)\le2^{-b}\sum_{x,x'}\Tr(\Pi_{x'}\rho_x)=2^{-b}\Tr\big((\Tr_{X^n}P^{\le a}_n)\,\rho_{B^n}\big)\le p(n)\,2^{na-b}.
\end{equation}
With shared randomness, Alice and Bob could pick $f$ at random and would be done. Without it we first fix one good $f$ for all symmetric states, by post-selection, and then use a random permutation chosen by Alice and announced to Bob. Announcing a uniformly random permutation costs $\log n!$ bits, too many for this task, so we use a few fixed permutations. 

\begin{lemma}[Few permutations suffice]\label{lem:fewperm}
Let $0\le F\le\1$ on $(\mathbb C^D)^{\otimes n}$, $\tau\in(0,1]$ and $L>8n\ln(D)/\tau^2$. There are $\pi_1,\dots,\pi_L\in S_n$ with
\[
\frac1L\sum_{i=1}^LW_{\pi_i}^\dagger FW_{\pi_i}\le\frac1{n!}\sum_{\pi\in S_n}W_\pi^\dagger FW_\pi+\tau\1 .
\]
\end{lemma}

\begin{proof}
Draw $\pi_1,\dots,\pi_L$ independently and uniformly, and let $X_i:=W_{\pi_i}^\dagger FW_{\pi_i}-\frac1{n!}\sum_\pi W_\pi^\dagger FW_\pi$. These are independent Hermitian matrices of dimension $D^n$ with mean $0$ and $X_i^2\le\1$, because both terms lie between $0$ and $\1$. The matrix Hoeffding inequality \cite[Thm.~1.3]{tropp_user-friendly_2011}, with $A_i=\1$, $\sigma^2=L$ and $t=L\tau$, gives $\Prob[\lambda_{\max}(\sum_iX_i)\ge L\tau]\le D^ne^{-L\tau^2/8}<1$. So some choice has $\sum_iX_i<L\tau\1$.
\end{proof}

\begin{proposition}[Universal cq Slepian--Wolf coding on every state]\label{prop:cqach}
Let $a\in\mathbb R$, $b\ge1$, $\tau\in(0,1]$ and $L>8n\ln(d)/\tau^2$, with $d=d_Xd_B$. For a function $f:\mathcal X^n\to[2^b]$ and permutations $\pi_1,\dots,\pi_L\in S_n$, consider the following cq Slepian--Wolf protocol with $M=L\,2^b$ messages. Alice draws $i\in[L]$ uniformly and sends $(i,f(\pi_i\cdot x))$, where $(\pi\cdot x)_j:=x_{\pi^{-1}(j)}$. Bob applies the permutation $\pi_i$ to $B^n$, measures the POVM $\{\Gamma^{f,c}_{\hat y}\}_{\hat y}$ of \eqref{eq:pgm} with $c=f(\pi_i\cdot x)$, which is built from the good Schur blocks $\hat S_n(X|B)\le a$, and outputs $\pi_i^{-1}\cdot\hat y$. There are $f$ and $\pi_1,\dots,\pi_L$, depending only on $d_X,d_B,n,a,b,\tau,L$, such that for every cq state $\xi$ on $\cH^{\otimes n}$
\[
1-s(\xi)\le2\,\Prob_\xi\big[\hat S_n(X|B)>a\big]+4g_n\,p(n)\,2^{na-b}+\tau ,
\]
where $g_n\le(n+1)^{d^2-1}$ is the constant of \zcref{lem:postselection} and $p(n)=(n+1)^{d(d+1)/2}(n+d_B)^{c_{d_B}}$ is the polynomial of \zcref{lem:goodblocks}.
\end{proposition}

\begin{proof}
\emph{A good function for symmetric states.} Let $\varpi_n$ be the state of \zcref{lem:postselection}. By \eqref{eq:collision} there is $f$ with $\Tr(C_f\varpi_n)\le p(n)2^{na-b}$. Every permutation-invariant cq state $\xi$ satisfies $\xi\le g_n\varpi_n$, so $\Tr(C_f\xi)\le g_np(n)2^{na-b}$, and by \eqref{eq:cqone}
\[
1-s_{P_f}(\xi)\le2\,\Prob_\xi\big[\hat S_n(X|B)>a\big]+4g_np(n)2^{na-b}\qquad\text{for permutation-invariant cq }\xi.
\]

\emph{Few permutations.} The state $W_\pi\xi W_\pi^\dagger$ has the blocks $\proj{\pi\cdot x}\otimes W^B_\pi\xi_xW^{B\dagger}_\pi$, and Bob's output is correct iff $\hat y=\pi_i\cdot x$. So the success function of the protocol is $s(\xi)=\frac1L\sum_is_{P_f}(W_{\pi_i}\xi W_{\pi_i}^\dagger)$. Let $G:=\1-E_{P_f}$, with $E_{P_f}$ as in \zcref{def:cqsw}, so $0\le G\le\1$. \zcref{lem:fewperm} with $D=d$ gives permutations with $\frac1L\sum_iW_{\pi_i}^\dagger GW_{\pi_i}\le\frac1{n!}\sum_\pi W_\pi^\dagger GW_\pi+\tau\1$. Hence
\[
1-s(\xi)=\Tr\Big(\frac1L\sum_iW_{\pi_i}^\dagger GW_{\pi_i}\,\xi\Big)\le1-s_{P_f}\big(\Tw_n(\xi)\big)+\tau .
\]
The twirl $\Tw_n(\xi)$ is a permutation-invariant cq state, and $\hat S_n(X|B)$ has the same law under $\xi$ and $\Tw_n(\xi)$. Apply the first step.
\end{proof}

\begin{proposition}[Converse on symmetric states]\label{prop:cqconv}
For every cq Slepian--Wolf protocol with $M$ messages, every permutation-invariant cq state $\xi$ and every $a\in\mathbb R$,
\[
\Prob_\xi\big[\hat S_n(X|B)\ge a\big]\le1-s(\xi)+2\big(q(n)\,M\,2^{-na}\big)^{1/2},\qquad q(n):=(n+1)^{d_B(d_B+1)/2}(n+d)^{c_d},
\]
with $d=d_Xd_B$ and $c_d=\frac{(d-1)(d+2)}2$. The same holds if Alice and Bob share randomness.
\end{proposition}

\begin{proof}
Let $\tau_n:=\1_{X^n}\otimes\sum_{\gamma\in\Y_{n,d_B}}2^{-nH(\gamma/n)}P_\gamma$, where $P_\gamma$ are the projectors of weak Schur sampling on $\cH_B^{\otimes n}$. It is positive definite and commutes with all $W_\pi$. Since $-\frac1n\log\tau_n=H(\Lambda^B_n/n)$, the statistic $\hat D_{\tau_n}$ of \zcref{lem:counting} is $H(\Lambda^B_n/n)-H(\Lambda^{XB}_n/n)=-\hat S_n(X|B)$. The operator $E$ of \zcref{def:cqsw} is a test, i.e.\ $0\le E\le\1$, because $\sum_mP(m|x)D^m_x\le\sum_mP(m|x)\1=\1$ for every $x$. It accepts little of $\tau_n$: by \eqref{eq:trE} and \zcref[noname]{SW3},
\begin{align*}
\Tr(E\tau_n)&=\Tr\Big(\big(\Tr_{X^n}E\big)\sum_\gamma2^{-nH(\gamma/n)}P_\gamma\Big)\le M\sum_\gamma2^{-nH(\gamma/n)}\,\Tr P_\gamma\\
&\le M\sum_\gamma\dim U_\gamma\le M\,(n+1)^{d_B(d_B+1)/2},
\end{align*}
because $\Tr P_\gamma=\dim U_\gamma\dim V_\gamma$ and $\dim V_\gamma\le2^{nH(\gamma/n)}$. Now \zcref{lem:counting}(c) for the test $E$ and the operator $\tau_n$, with $-a$ in place of $a$, is the claim. With shared randomness, $E$ is an average of operators of the same form, and \eqref{eq:trE} still holds.
\end{proof}

\begin{corollary}[cq Slepian--Wolf coding is controlled by the empirical conditional entropy]\label{cor:cqsw}
cq Slepian--Wolf coding (\zcref{def:cqsw}) on cq states is controlled (\zcref{def:stat}) by minus the empirical conditional entropy $\hat S_n(X|B)$ of \eqref{eq:stats}, with symbol $-H(X|B)$ on $\cD_{\mathrm{cq}}$ and $c=2$, and its success function is linear. Hence all conclusions of \zcref{thm:stat} hold for cq sources, with $\cK^h_{-s}=\cK^{\le s}_{X|B}:=\{\vartheta\in\cD_{\mathrm{cq}}:H(X|B)_\vartheta\le s\}$. In particular:
\begin{enumerate}[label=(\alph*)]
\item \emph{I.i.d.\ sources.} The optimal cost of the i.i.d.\ source $\vartheta^{\otimes n}$, $\vartheta\in\cD_{\mathrm{cq}}$, is $H(X|B)_\vartheta$.
\item \emph{Maximality.} For $s\ge0$, the de Finetti class $\fS[\cK^{\le s}_{X|B}]$ is the largest class of cq sources achievable at cost $s$ (\zcref{def:achieve}) among all classes of cq sources closed under permutations. For every $R>s$, the cost $R$ is universally achievable on it by protocols that depend only on $d_X$, $d_B$, $s$ and $R$.
\item \emph{A single source.} Let $\omega$ be a permutation-invariant cq source, i.e.\ $\omega_n=\bom_n$ for all $n$. Its optimal cost, even for protocols that depend on $\omega$, is
\[
\min\{s:\omega\in\fS[\cK^{\le s}_{X|B}]\}=\sup_{\nu\in\fM(\omega)}\ \max_{\vartheta\in\supp\nu}H(X|B)_\vartheta,
\]
where $\fM(\omega)$ is the set of asymptotic de Finetti measures of $\omega$.
\end{enumerate}
\end{corollary}

\begin{proof}
\zcref[noname]{St1}: let $s\ge0$ and $\delta>0$. Apply \zcref{prop:cqach} with $a:=s+\delta/2$, $b:=\lceil n(s+3\delta/4)\rceil$, $\tau:=1/n$ and $L:=\lceil8n^3\ln d\rceil+1$. The failure is at most $2\Prob_\xi[\hat S_n(X|B)>s+\delta/2]+\eta_n$ with $\eta_n:=4g_np(n)2^{-n\delta/4}+1/n\to0$, and $2\Prob\le2\Prob^{1/2}$; the event is contained in $\{-\hat S_n(X|B)<-s\}$. The cost is $\frac1n(b+\log L)\le s+\delta$ for large $n$. \zcref[noname]{St2}: for a protocol of rate at least $R$, i.e.\ $M\le2^{-nR}$, \zcref{prop:cqconv} with $a:=-R+\delta$ gives $\Prob_\xi[-\hat S_n(X|B)<R-\delta]\le\Prob_\xi[\hat S_n(X|B)\ge-R+\delta]\le(1-s(\xi))^{1/2}+2q(n)^{1/2}2^{-n\delta/2}$.

The success function is linear, so \zcref[noname]{St3} holds by \zcref{lem:linrobust}. Now (a) is \zcref{thm:stat}(b), (b) is \zcref{thm:stat}(c) and (e) at the level $r=-s$, with the protocols of \zcref[noname]{St1}, and (c) is \zcref{thm:stat}(d) with $h=-H(X|B)$.
\end{proof}

The i.i.d.\ cost recovers the theorem of Devetak and Winter \cite[Thm.~1]{devetak_classical_2003}, with a converse that follows in a few lines from \zcref{lem:counting}.

The private randomness in \zcref{prop:cqach} cannot be dropped: with deterministic encoders, the task is not de Finetti-tight. The reason is the difference between the average and the worst case. On an i.i.d.\ source, it is enough to recover $x$ on average: the protocol may fail on some strings, as long as they are unlikely. But de Finetti classes also contain fixed strings (as mentioned already in \zcref{sec:dF}), which carry no randomness, and a universal protocol has to work for each of them individually. The following example shows that this can cost more.

\begin{example}[Deterministic encoders]\label{ex:cqdet}
Alice holds a uniformly random bit, and Bob receives it through an erasure channel with erasure probability $0<e<1$, i.e.\
\[
\vartheta_e:=\tfrac12\sum_{x\in\{0,1\}}\proj x\otimes\big((1-e)\proj x+e\proj ?\big),\qquad H(X|B)_{\vartheta_e}=e .
\]
For the i.i.d.\ source $\vartheta_e^{\otimes n}$, deterministic encoders achieve every cost above $e$, by the first step of the proof of \zcref{prop:cqach}.

The class $\fS[\{\vartheta_e\}]$ also contains fixed pairs of strings $(x,y)$, where $y$ is Bob's string: it suffices that $x$ has as many zeros as ones, and that $y$ is $x$ with $en/2$ of the zeros and $en/2$ of the ones erased (up to rounding). After averaging over permutations, such a pair looks locally like $\vartheta_e^{\otimes k}$. Now fix a string $x^0$ with as many zeros as ones, and consider all such strings that differ from $x^0$ in $en/2$ places. There are about $2^{nh_2(e/2)}$ of them. Any two of them, $x$ and $x'$, differ in at most $en$ places, so one can erase these places, and some more if necessary, to get a string $y$ for which both $(x,y)$ and $(x',y)$ are pairs as above. If a deterministic encoder assigns the same message to $x$ and $x'$, then Bob cannot distinguish the two cases, and he errs with probability at least $\frac12$ in one of them. So a protocol that works on all of $\fS[\{\vartheta_e\}]$ needs a different message for each of these strings, and its cost is at least $h_2(e/2)$, which is larger than $e$ because $h_2$ is strictly concave.
\end{example}

Private randomness removes the difference between the average and the worst case. If Alice first applies a random permutation and tells Bob which one, then the probability of failure on a fixed pair $(x,y)$ is the average over all its permutations, so it is again enough that the protocol works on average. By \zcref{lem:fewperm}, a few fixed permutations suffice for this, so that it costs only $O(\log n)$ bits.

On compound sources, deterministic encoders lose nothing: the protocol in the first step of the proof of \zcref{prop:cqach} has a deterministic encoder and works on all permutation-invariant states, in particular on all $\vartheta^{\otimes n}$ with $H(X|B)_\vartheta\le s$, at every cost above $s$. So with deterministic encoders the task is compound-tight, but neither de Finetti-tight nor, by \zcref{prop:rates}(b), source-tight.

\paragraph{Randomness extraction.} The dual task, randomness extraction against quantum side information, is not de Finetti-tight for the same reason. Here Alice wants to turn her string $x$ into a shorter key that is uniform and independent of Bob's system; in quantum key distribution, where $B$ is held by an eavesdropper, this step is called privacy amplification. A \emph{seeded extractor} computes a key $g_u(x)\in\{0,1\}^\ell$ from $x$ and a uniformly random public seed $u$. Its rate is $\ell/n$, and its success function is one minus the trace distance of the joint state of key, Bob's system and seed from that of a uniform key independent of both. No other randomness is allowed, because otherwise Alice could simply output fresh random bits. For i.i.d.\ sources $\vartheta^{\otimes n}$ the optimal rate is $H(X|B)_\vartheta$ \cite[Cor.~16]{tomamichel_hierarchy_2013}.
% tomamichel_hierarchy_2013: Def. 6, Thm. 8, Cor. 16 and footnote 4 checked in arXiv:1208.1478v3; the numbers are the same in the published version (IEEE TIT 59, 2013; the PDF in references-pdf). Their protocols allow a seed with any distribution and any hash functions, so their converse applies to the seeded extractors here; the direct part of their Thm. 8, which Cor. 16 uses, is a uniformly random seed choosing a two-universal hash function, which is a seeded extractor in the sense here.
% Their error criterion is different but equivalent for vanishing errors: they use the purified distance from a uniform key independent of B^n and the seed, minimised over the state of B^n. The seed is independent of B^n and the extractor does not act on B^n, so the state of B^n and the seed is theta_B^n x tau_seed. The purified distance is at least half of the trace distance used here (footnote 4 there), and, taking theta_B^n in the minimum, at most the square root of twice it (Fuchs--van de Graaf).

However, every nonempty de Finetti class contains sources in which Alice's string is deterministic, so that there is no randomness to extract. To see this, write a cq state on one site as $\vartheta=\sum_{x\in\mathcal X}p(x)\proj x\otimes\rho_x$, where $p$ is the probability distribution of Alice's symbol $x$ and $\rho_x$ is Bob's state given $x$. For every $n$, choose a fixed string $x^{(n)}=(x_1,\dots,x_n)$ in which each symbol $x$ occurs about $np(x)$ times, and let $\omega_n:=\bigotimes_{i=1}^n\big(\proj{x_i}\otimes\rho_{x_i}\big)$. After averaging over permutations, this source looks locally like $\vartheta^{\otimes k}$, so it lies in $\fS[\{\vartheta\}]$. But the key $g_u(x^{(n)})$ is a function of the public seed, so its distance from a uniform key is $1-2^{-\ell}\ge\frac12$ for every $\ell\ge1$. Hence $\Rs(\fS[\cK])=0$ for every closed $\cK\ne\emptyset$, although the i.i.d.\ rates $H(X|B)_\vartheta$ are in general positive. A random permutation does not help here: if it is part of the public seed, a permuted fixed string is again a fixed string, and if it is kept secret, it is private randomness.

On compound sources, a single two-universal family of hash functions suffices: the bounds on its error from the leftover hash lemma \cite[Cor.~5.6.1]{renner_security_2005} and the asymptotic equipartition property \cite[Cor.~3.3.7]{renner_security_2005} are uniform in $\vartheta$. So extraction is compound-tight, but neither de Finetti-tight nor source-tight.
% Details for the compound statement: let m be the minimum of H(X|B) over K, 0 < delta < m and l = floor(n(m-delta)). By Cor. 5.6.1 the error on theta^n is at most 2 eps + 2^{-(h-l)/2}, where h is the eps-smooth min-entropy of theta^n given B^n, which is at least the one relative to theta_B^n (Def. 3.2.2). By Cor. 3.3.7, h >= n(H(X|B)_theta - delta_n) with delta_n = (2 log d_X + 3) sqrt((log(1/eps)+1)/n). With eps = 2^{-sqrt n} the error is at most 2^{1-sqrt n} + 2^{-n(delta-delta_n)/2} for every theta in K.
% renner_security_2005: Cor. 5.6.1 (leftover hash lemma with smooth min-entropy; its distance is the trace norm without the factor 1/2, so it bounds the error used here), Def. 3.2.2 and Cor. 3.3.7 (AEP) checked in arXiv:quant-ph/0512258v2, the PDF in references-pdf. In Cor. 3.3.7 the correction is typeset as delta = (2H_max(rho_X)+3) sqrt(log(1/eps)/n + 1), which does not tend to 0; the end of the proof of Thm. 3.3.6 (the condition 2^{-n delta^2/(2 log(gamma+2)^2)} <= (eps/2)^2) gives (2H_max(rho_X)+3) sqrt((log(1/eps)+1)/n). H_max(rho_X) = log rank rho_X <= log d_X.

\subsection{Simple hypothesis testing: Stein's lemma}\label{sec:stein}

In quantum hypothesis testing, one is given $n$ systems that are either in the state $\rho^{\otimes n}$, the null hypothesis, or in the state $\sigma^{\otimes n}$, the alternative hypothesis, and has to decide which by a measurement. A test is an operator $0\le T_n\le\1$ on $\cH^{\otimes n}$; on a state $\xi$ it accepts the null hypothesis with probability $\Tr(T_n\xi)$. It can err in two ways: the type~I error $1-\Tr(T_n\rho^{\otimes n})$ is the probability of rejecting the null hypothesis when it holds, and the type~II error $\Tr(T_n\sigma^{\otimes n})$ that of accepting it when the alternative hypothesis holds. Stein's lemma says that the smallest type~II error of tests whose type~I error tends to $0$ decays exponentially, with exponent the relative entropy $D(\rho\|\sigma)$ \cite{hiai_proper_1991}, \cite[Thm.~2]{ogawa_strong_2000}; this is the i.i.d.\ rate of the task. Hayashi found a single measurement, weak Schur sampling jointly with the eigenvalue of $-\frac1n\log\sigma^{\otimes n}$, that attains the exponent $D(\rho\|\sigma)$ for every null hypothesis $\rho^{\otimes n}$ \cite[Thm.~3 and the discussion after it]{hayashi_optimal_2002}. The outcome of this measurement determines an empirical relative entropy, and the test of \zcref{thm:stein} below accepts the null hypothesis if this value is at least the desired rate $R$. We show that for every $r>R$ this test works on the whole de Finetti class of the states $\vartheta$ with $D(\vartheta\|\sigma)\ge r$, and that no larger class closed under permutations can be tested with every exponent below $r$.

In the language of \zcref{sec:protocols}, this is the following task.

\begin{definition}[Stein's lemma]\label{def:stein}
Let $\sigma\in\cD(\cH)$ with $\sigma>0$. \emph{Stein's lemma against $\sigma$} is the task (\zcref{def:task}) whose protocols on $n$ sites are the tests $0\le T\le\1$ on $\cH^{\otimes n}$ with $T\ne0$. The rate of $T$ is $-\frac1n\log\Tr(T\sigma^{\otimes n})$, and its success function is $\xi\mapsto\Tr(T\xi)$, which is linear.
\end{definition}

So a rate $R$ is universally achievable on a class $\cC$ of sources (\zcref{def:achieve}) if there are tests $T_n$, independent of the source, with $\Tr(T_n\sigma^{\otimes n})\le2^{-nR}$ for large $n$ and $\Tr(T_n\omega_n)\to1$ for every $\omega\in\cC$. For example, the optimal universal rate on the weakly almost i.i.d.\ sources along $\rho$ is $D(\rho\|\sigma)$ by \cite[Thm.~7]{datta_entropy_2026} and \cite[Thm.~2]{ogawa_strong_2000}.

\begin{theorem}[Universal Stein test]\label{thm:stein}
Let $\sigma\in\cD(\cH)$ with $\sigma>0$, $r\in\mathbb R$ and $R<r$. Let $Q_{n,e}$ be the spectral projectors of $\bar E_n=-\frac1n\log\sigma^{\otimes n}$, and let
\[
T_n:=\sum_{(\lambda,e):\,e-H(\lambda/n)\ge R}P_\lambda Q_{n,e},
\]
with $P_\lambda$ as in \zcref{sec:SW}. Then $T_n$ is a projector, and:
\begin{enumerate}[label=(\alph*)]
\item $\Tr(T_n\sigma^{\otimes n})\le N_n\,2^{-nR}\le(n+1)^{d(d+1)/2}\,2^{-nR}$, where $N_n:=\sum_{\lambda\in\Y_{n,d}}\dim U_\lambda$ with $U_\lambda$ as in \zcref{sec:SW};
\item $\Tr(T_n\omega_n)\to1$ for every source $\omega\in\fS[\cK_D^{\ge r}(\sigma)]$ (\zcref{def:Kdf,def:targets}).
\end{enumerate}
Consequently, the optimal universal rate $\Rs$ (\zcref{def:achieve}) of Stein's lemma against $\sigma$ (\zcref{def:stein}) satisfies $\Rs(\fS[\cK_D^{\ge r}(\sigma)])\ge r$, with tests depending only on $(\sigma,R)$, and $\Rs(\fS[\cK_D(\rho\|\sigma)])=D(\rho\|\sigma)$ for every $\rho\in\cD(\cH)$.
\end{theorem}

\begin{proof}
$P_\lambda$ and $Q_{n,e}$ commute by \zcref[noname]{SW1}, so $T_n$ is a projector.

(a) This is \zcref{lem:counting}(a) with $\tau=\sigma^{\otimes n}$ and $a=R$.

(b) $\Tr(T_n\omega_n)=\Prob[\hat D_n\ge R]\ge1-\Prob[\hat D_n<r-(r-R)]\to1$ by \zcref{cor:taskstats}(b).

For the consequence, given $R'<r$ choose $R\in(R',r)$; then (a) gives $\Tr(T_n\sigma^{\otimes n})\le2^{-nR'}$ for large $n$. The upper bound $\Rs(\fS[\cK_D(\rho\|\sigma)])\le D(\rho\|\sigma)$ follows from $\rho^{\otimes n}\in\fS[\cK_D(\rho\|\sigma)]$ and the converse to Stein's lemma \cite[Thm.~2]{ogawa_strong_2000}.
\end{proof}

\begin{remark}[Comparison with earlier results]
\zcref{thm:stein} shows that Hayashi's measurement stays optimal on the whole de Finetti class. Unlike the test of \cite[Thm.~7]{datta_entropy_2026}, it does not depend on $\rho$.

A different composite version of Stein's lemma is \cite[Thm.~1]{lami_universal_2026}. There, the null hypothesis consists of mixtures of $\vartheta^{\otimes n}$ with $\vartheta$ in a fixed set, and the alternative hypothesis may be any family satisfying the Brand\~ao--Plenio axioms, for example the separable states. The single alternative hypothesis $\sigma^{\otimes n}$ satisfies these axioms, and for it such mixtures form a small part of $\fS[\cK_D^{\ge r}(\sigma)]$. So \zcref{thm:stein} allows far more general null hypotheses, while \cite{lami_universal_2026} allows far more general alternative hypotheses. \zcref{thm:compositestein} below allows both.
\end{remark}

The converse is \zcref{lem:counting}(c) with $\tau=\sigma^{\otimes n}$: a test $T$ for which $\Tr(T\sigma^{\otimes n})$ is smaller than $2^{-na}$ by more than a polynomial factor cannot accept much of a permutation-invariant state on the part of $\cH^{\otimes n}$ where the empirical relative entropy $\hat D_n$ is at most $a$. In the terminology of \zcref{sec:stat}, this and \zcref{thm:stein} say the following.

\begin{corollary}[Stein's lemma is controlled by the empirical relative entropy]\label{cor:stein}
Let $\sigma\in\cD(\cH)$ with $\sigma>0$. Stein's lemma against $\sigma$ (\zcref{def:stein}) is controlled (\zcref{def:stat}) by the empirical relative entropy $\hat D_n$ of \eqref{eq:stats}, with symbol $D(\cdot\|\sigma)$ and $c=1$, and its success function is linear. Hence all conclusions of \zcref{thm:stat} hold, with $\cK^h_r=\cK_D^{\ge r}(\sigma)=\{\vartheta:D(\vartheta\|\sigma)\ge r\}$. In particular:
\begin{enumerate}[label=(\alph*)]
\item \emph{Maximality.} Let $\cC$ be a class of sources closed under permutations (\zcref{lem:basic}(d)). If every $R<r$ is universally achievable on $\cC$ (\zcref{def:achieve}), then $\cC\subseteq\fS[\cK_D^{\ge r}(\sigma)]$.
\item \emph{A single source.} The optimal rate for a permutation-invariant source $\omega$ as the null hypothesis, with tests that may depend on $\omega$, is the largest $r$ with $\omega\in\fS[\cK_D^{\ge r}(\sigma)]$.
\end{enumerate}
\end{corollary}

\begin{proof}
$(\hat D_n,D(\cdot\|\sigma))$ is a de Finetti statistic by \zcref{lem:schur}. \zcref[noname]{St1}: given $r,\delta$, let $T_n$ be the test of \zcref{thm:stein} with $R=r-\delta/2$, i.e.\ the projector of $\{\hat D_n\ge r-\delta/2\}$. By \zcref{thm:stein}(a), it has rate at least $r-\frac\delta2-\frac{d(d+1)}{2n}\log(n+1)\ge r-\delta$ for large $n$, and $1-\Tr(T_n\xi)=\Prob_\xi[\hat D_n<r-\delta/2]\le\Prob_\xi[\hat D_n<r]^{1/2}$. \zcref[noname]{St2}: let $\xi$ be permutation invariant and $\Tr(T\sigma^{\otimes n})\le2^{-nR}$. \zcref{lem:counting}(c) with $\tau=\sigma^{\otimes n}$, $X=T$ and $a=R-\delta$ gives $\Prob_\xi[\hat D_n<R-\delta]\le1-\Tr(T\xi)+2t$ with $t^2=(n+d)^{c_d}2^{n(R-\delta)}\Tr(T\sigma^{\otimes n})\le(n+d)^{c_d}2^{-n\delta}$, and $1-\Tr(T\xi)\le(1-\Tr(T\xi))^{1/2}$. Part (a) is \zcref{thm:stat}(e), where closure under permutations suffices because the success function is linear (\zcref{lem:linrobust}), and part (b) is \zcref{thm:stat}(d).
\end{proof}

Closure under permutations cannot be dropped in (a): for $\sigma$ diagonal in the computational basis, the fixed string $\omega_n=\proj{x^n}$ of \zcref{ex:string}, whose type tends to a probability vector $p$, is distinguished from $\sigma^{\otimes n}$ by the tests $T_n=\omega_n$ at every exponent below $D(\operatorname{diag}(p)\|\sigma)+H(p)$, but it lies in $\fS[\cK_D^{\ge r}(\sigma)]$ only for $r\le D(\operatorname{diag}(p)\|\sigma)$.

\begin{remark}[The alternative hypothesis must have full rank]\label{rem:fullrank}
Maximality, \zcref{cor:stein}(a), fails if $\sigma$ does not have full rank. Let $P\ne\1$ be the projector onto the support of $\sigma$, let $\ket1$ be a unit vector orthogonal to this support, and let $\cC$ consist of all permutations of the source $\omega_n:=\sigma^{\otimes(n-1)}\otimes\proj1$. The tests $T_n:=\1-P^{\otimes n}$ satisfy $\Tr(T_n\sigma^{\otimes n})=0$ and accept every source in $\cC$ with probability $1$, so every $R\in\mathbb R$ is universally achievable on $\cC$. But $\norm{\bom_{n,[k]}-\sigma^{\otimes k}}_1\le2k/n$, so the only asymptotic de Finetti measure of $\omega$ is the point mass at $\sigma$, and $D(\sigma\|\sigma)=0$. A single site decides the test here, whereas the de Finetti measures do not see changes on $o(n)$ sites. If $\sigma$ has full rank, changing one site changes $-\log\sigma^{\otimes n}$ only by a bounded amount. If all states of the source are supported on the support of $\sigma^{\otimes n}$, one can replace $\cH$ by the support of $\sigma$, on which $\sigma$ has full rank.

In the terms of \zcref{def:ce}, the task against such $\sigma$, with the hypothesis $\sigma>0$ dropped from \zcref{def:stein} (so the rate of a test may be $+\infty$), is still de Finetti-tight and compound-tight, with $\Rs(\fS[\cK])=\Rs(\fI[\cK])=\min_{\vartheta\in\cK}D(\vartheta\|\sigma)\in[0,+\infty]$ for every nonempty closed $\cK$, but it is not source-tight. Here $\Rs$ always refers to the task against $\sigma$.

\emph{Lower bound on $\Rs(\fS[\cK])$.} Let $\varepsilon>0$. The state $\sigma_\varepsilon:=(\sigma+\varepsilon\1)/(1+d\varepsilon)$ has full rank and $\sigma\le(1+d\varepsilon)\sigma_\varepsilon$, so every test has $\Tr(T\sigma^{\otimes n})\le(1+d\varepsilon)^n\Tr(T\sigma_\varepsilon^{\otimes n})$, and \zcref{cor:stein} for $\sigma_\varepsilon$ gives $\Rs(\fS[\cK])\ge\min_{\vartheta\in\cK}D(\vartheta\|\sigma_\varepsilon)-\log(1+d\varepsilon)=\min_{\vartheta\in\cK}\Tr\vartheta\big(\log\vartheta-\log(\sigma+\varepsilon\1)\big)$. As $\varepsilon\downarrow0$, these continuous functions $f_\varepsilon(\vartheta)$ increase pointwise to $D(\vartheta\|\sigma)$, so their minima over $\cK$ increase to $\min_{\vartheta\in\cK}D(\vartheta\|\sigma)$: for $R<\min_{\vartheta\in\cK}D(\vartheta\|\sigma)$, the compact sets $\{\vartheta\in\cK:f_\varepsilon(\vartheta)\le R\}$ decrease as $\varepsilon\downarrow0$ and have empty intersection, so one of them is empty.

\emph{Upper bound.} It suffices by \zcref{lem:compound}(b) to show $\Rid{\vartheta}\le D(\vartheta\|\sigma)$. This is trivial if $D(\vartheta\|\sigma)=+\infty$. Otherwise $\vartheta$ is supported on the support of $\sigma$, compressing a test to the support of $\sigma^{\otimes n}$ changes neither the value of its success function on $\vartheta^{\otimes n}$ nor its type~II error, and the converse of Stein's lemma \cite[Thm.~2]{ogawa_strong_2000} for $\sigma$ restricted to its support applies.

\emph{Source-tightness} fails for the source $\omega$ above: it has $\cK_\omega=\{\sigma\}$ and $\Rs(\fS[\{\sigma\}])=D(\sigma\|\sigma)=0$, whereas the tests $T_n$ also accept $\bom_n$ with probability $1$, so $\Rs(\{\bom\})=+\infty$. The i.i.d.\ rate $D(\cdot\|\sigma)$ is not upper semicontinuous either, so two hypotheses of \zcref{thm:largest}(a) fail.
\end{remark}

\subsection{Hypothesis testing with composite alternative hypotheses}\label{sec:composite}

In the generalised quantum Stein's lemma the alternative hypothesis is not a single state $\sigma^{\otimes n}$ but a set $\cF_n$ of states on $\cH^{\otimes n}$, for example the separable states of a bipartite system, and the test has to reject every state in $\cF_n$. Under axioms on the sets $\cF_n$ that go back to Brand\~ao and Plenio \cite{brandao_generalization_2010}, the optimal exponent for the null hypothesis $\rho^{\otimes n}$ is the regularised relative entropy $D^\infty(\rho\|\cF)$ defined below \cite[Thm.~1]{hayashi_generalized_2025}, \cite[Thm.~1]{lami_solution_2025}. We show that \zcref{thm:stein,cor:stein} extend to this setting, with $D(\vartheta\|\sigma)$ replaced by $D^\infty(\vartheta\|\cF)$.
% brandao_generalization_2010: the axioms are Properties 1-5 in Sec. II, both in arXiv:0904.0281v3 and in the published version (the PDF in references-pdf).
% lami_solution_2025: numbering checked in arXiv:2408.06410v3; the cited numbers are the same in the published version (the PDF in references-pdf).

The test of \zcref{thm:stein} is a function of the statistics $\Lambda_n$ and $\bar E_n=-\frac1n\log\sigma^{\otimes n}$, and against a set $\cF_n$ one first needs a state that takes the place of $\sigma^{\otimes n}$. If the sets $\cF_n$ are closed under permutation averaging (condition \zcref[noname]{F5} below), then for each $n$ there is a single permutation-invariant state $\sigma^*_n\in\cF_n$ that dominates the permutation average of every state in $\cF_n$ up to a polynomial factor (\zcref{prop:universal}). With $\bar E^*_n:=-\frac1n\log\sigma^*_n$ in place of $\bar E_n$, the test is that of \zcref{thm:stein}, and its type~II error is bounded by the same counting argument. The work lies in the type~I error. The law of $\bar E_n$ on every source follows the de Finetti measures because $\bar E_n$ is an average of single-site observables (\zcref{lem:schur}). The operator $\bar E^*_n$ is not of this form, and we control it in two steps. First, on i.i.d.\ states $\vartheta^{\otimes n}$ it concentrates at $S(\vartheta)+D^\infty(\vartheta\|\cF)$ (\zcref{prop:iidconc}). This step needs only \zcref[noname]{F5}, and it already gives the generalised Stein's lemma for the null hypotheses $\vartheta^{\otimes n}$ (\zcref{cor:gsl}). Second, the statement is transferred from i.i.d.\ states to all sources (\zcref{prop:transfer}). This step uses that replacing one site by a fixed state does not lead out of the alternative hypothesis (condition \zcref[noname]{F4} below), and a de Finetti theorem that holds on all $n$ sites, in the quantum Wasserstein distance of order $1$ (\zcref{lem:allsites}). After these two steps the empirical relative entropy $\hat D^*_n:=\bar E^*_n-H(\Lambda_n/n)$ is a de Finetti statistic (\zcref{lem:dstar}), Stein's lemma against $\cF$ is controlled by it, and \zcref{thm:stat} gives the results, including maximality (\zcref{thm:compositetest,cor:compositestat,thm:compositestein}).

\begin{definition}[Composite alternative hypotheses]\label{def:alternative}
An \emph{alternative hypothesis} is a family $\cF=(\cF_n)_{n\ge1}$ of sets $\cF_n\subseteq\cD(\cH^{\otimes n})$ such that:
\begin{enumerate}[label=(F\arabic*)]
\item\label{F1} each $\cF_n$ is convex and closed;
\item\label{F2} $\sigma_n\otimes\sigma_m\in\cF_{n+m}$ for all $\sigma_n\in\cF_n$ and $\sigma_m\in\cF_m$;
\item\label{F3} $\cF_1$ contains a state of full rank, which we denote by $\sfull$.
\end{enumerate}
We also use two stability conditions, which an alternative hypothesis may or may not satisfy:
\begin{enumerate}[label=(F\arabic*),resume]
\item\label{F4} the full-rank state $\sfull$ of \zcref[noname]{F3} can be chosen such that for all $n$, all $\sigma_n\in\cF_n$ and every site $i\in[n]$, the state obtained from $\sigma_n$ by discarding site $i$ and preparing $\sfull$ in its place lies in $\cF_n$;
\item\label{F5} $\Tw_n(\sigma_n)\in\cF_n$ for all $n$ and all $\sigma_n\in\cF_n$.
\end{enumerate}
For an alternative hypothesis $\cF$, a state $\rho_n$ on $\cH^{\otimes n}$, $\vartheta\in\cD(\cH)$ and $r\in\mathbb R$, put
\begin{gather*}
D(\rho_n\|\cF_n):=\min_{\sigma\in\cF_n}D(\rho_n\|\sigma),\qquad
D^\infty(\vartheta\|\cF):=\lim_{n\to\infty}\frac1nD(\vartheta^{\otimes n}\|\cF_n),\\
\cK_\cF^{\ge r}:=\{\vartheta\in\cD(\cH):D^\infty(\vartheta\|\cF)\ge r\}.
\end{gather*}
\emph{Stein's lemma against $\cF$} is the task (\zcref{def:task}) whose protocols on $n$ sites are the tests $0\le T\le\1$ on $\cH^{\otimes n}$ with $T\ne0$, with rate $-\frac1n\log\max_{\sigma\in\cF_n}\Tr(T\sigma)$ and linear success function $\xi\mapsto\Tr(T\xi)$.
\end{definition}

Conditions \zcref[noname]{F1}--\zcref[noname]{F3} are the hypotheses of the generalised Stein's lemma in \cite[Thm.~1]{hayashi_generalized_2025}. Conditions \zcref[noname]{F1}, \zcref[noname]{F2} and \zcref[noname]{F4} are those of \cite[Assumption~9]{girardi_generalised_2026}. The axioms of Brand\~ao and Plenio are \zcref[noname]{F1}--\zcref[noname]{F3} together with closure of the sets $\cF_n$ under permutations of the sites and under partial traces \cite[Sec.~1.2]{girardi_generalised_2026}. They imply \zcref[noname]{F4}, by tensoring with $\sfull$, tracing out site $i$ and permuting $\sfull$ into its place \cite[Sec.~1.2]{girardi_generalised_2026}, \cite[Eq.~(84)]{mazzola_robust_2026}, and they imply \zcref[noname]{F5} by convexity. Two examples satisfying all these axioms are the simple alternative hypothesis $\cF_n=\{\sigma^{\otimes n}\}$ with $\sigma>0$, and the separable states $\cF_n=\mathrm{SEP}(A^n{:}B^n)$ for $\cH=\cH_A\otimes\cH_B$ \cite[Example~4.1]{mazzola_robust_2026}. For the simple alternative hypothesis, $D^\infty(\vartheta\|\cF)=D(\vartheta\|\sigma)$ and $\cK_\cF^{\ge r}=\cK_D^{\ge r}(\sigma)$, and Stein's lemma against $\cF$ is Stein's lemma against $\sigma$ (\zcref{def:stein}).

\begin{lemma}[Regularised relative entropy]\label{lem:Dinf}
Let $\cF$ be an alternative hypothesis (\zcref{def:alternative}).
\begin{enumerate}[label=(\alph*)]
\item The minimum and the limit in the definitions of $D(\rho_n\|\cF_n)$ and $D^\infty(\vartheta\|\cF)$ exist, and $D^\infty(\vartheta\|\cF)=\inf_{\ell\ge1}\frac1\ell D(\vartheta^{\otimes\ell}\|\cF_\ell)<\infty$.
\item Let $r\in\mathbb R$. For every $\ell\ge1$ and every state $\sigma_\ell\in\cF_\ell$ of full rank, the set $\{\vartheta\in\cD(\cH):D(\vartheta^{\otimes\ell}\|\sigma_\ell)<\ell r\}$ is open and contained in $\{\vartheta:D^\infty(\vartheta\|\cF)<r\}$. Conversely, every $\vartheta_0$ with $D^\infty(\vartheta_0\|\cF)<r$ lies in such a set, for suitable $\ell$ and $\sigma_\ell$.
\item The function $\vartheta\mapsto D^\infty(\vartheta\|\cF)$ is upper semicontinuous, so $\cK_\cF^{\ge r}$ is closed for every $r$. If $\cF$ satisfies \zcref[noname]{F4}, this function is continuous \cite[Cor.~7]{girardi_generalised_2026}.
\end{enumerate}
\end{lemma}

\begin{proof}
(a) The minimum exists because $\cF_n$ is compact and the relative entropy is lower semicontinuous. Let $\sfull\in\cF_1$ have full rank and put $a_n:=D(\vartheta^{\otimes n}\|\cF_n)$. Then $a_n\le nD(\vartheta\|\sfull)<\infty$, since $\sfull^{\otimes n}\in\cF_n$ by \zcref[noname]{F2}. If $\sigma_n$ and $\sigma_m$ attain $a_n$ and $a_m$, then $\sigma_n\otimes\sigma_m\in\cF_{n+m}$ by \zcref[noname]{F2}, so $a_{n+m}\le a_n+a_m$ by additivity of the relative entropy. By Fekete's lemma, $a_n/n$ converges to its infimum.

(b) The map $\vartheta\mapsto D(\vartheta^{\otimes\ell}\|\sigma_\ell)$ is continuous because $\sigma_\ell$ has full rank, so the set is open. By (a), every $\vartheta$ in it has $D^\infty(\vartheta\|\cF)\le\frac1\ell D(\vartheta^{\otimes\ell}\|\sigma_\ell)<r$. Conversely, let $D^\infty(\vartheta_0\|\cF)<r$. By (a) there are $\ell$ and $\sigma^*\in\cF_\ell$ with $D(\vartheta_0^{\otimes\ell}\|\sigma^*)<\ell r$. For $t\in(0,1)$ the state $\sigma_\ell:=(1-t)\sigma^*+t\,\sfull^{\otimes\ell}$ lies in $\cF_\ell$ by \zcref[noname]{F1} and \zcref[noname]{F2}, and it has full rank. Since $\sigma_\ell\ge(1-t)\sigma^*$ and the logarithm is operator monotone, $D(\vartheta_0^{\otimes\ell}\|\sigma_\ell)\le D(\vartheta_0^{\otimes\ell}\|\sigma^*)-\log(1-t)$, which is below $\ell r$ for small $t$.

(c) By (b), every point of $\{\vartheta:D^\infty(\vartheta\|\cF)<r\}$ has an open neighbourhood inside this set. So the set is open for every $r$, which is upper semicontinuity.
\end{proof}

\paragraph{A universal state of the alternative hypothesis.} A single state of $\cF_n$ that dominates every state of $\cF_n$ does not exist in general, but after permutation averaging it exists up to a polynomial factor. The reason is that permutation-invariant operators form an algebra of polynomial dimension.

\begin{proposition}[A universal state of the alternative hypothesis]\label{prop:universal}
Let $\cF$ be an alternative hypothesis satisfying \zcref[noname]{F5} (\zcref{def:alternative}), and let $N_n:=\sum_{\lambda\in\Y_{n,d}}\dim U_\lambda$, with $U_\lambda$ as in \zcref{sec:SW}. Then $N_n\le(n+1)^{d(d+1)/2}$, and for every $n$ there is a permutation-invariant state $\sigma^*_n\in\cF_n$ of full rank such that
\[
\Tw_n(\sigma)\le N_n\,\sigma^*_n\qquad\text{for all }\sigma\in\cF_n ,
\]
where $\Tw_n$ is the permutation twirl. Consequently, for every $\vartheta\in\cD(\cH)$,
\[
D(\vartheta^{\otimes n}\|\cF_n)\le D(\vartheta^{\otimes n}\|\sigma^*_n)\le D(\vartheta^{\otimes n}\|\cF_n)+\log N_n .
\]
\end{proposition}

\begin{proof}
The bound on $N_n$ is part of \zcref{lem:counting}.

By \zcref[noname]{SW2}, every operator that commutes with all $W_\pi$ has the form $\bigoplus_\lambda M_\lambda\otimes\1_{V_\lambda}$. The map $\Phi:\bigoplus_\lambda M_\lambda\otimes\1_{V_\lambda}\mapsto\bigoplus_\lambda M_\lambda$ is a linear bijection from these operators onto the block-diagonal operators on $\mathcal U:=\bigoplus_\lambda U_\lambda$, a space of dimension $N_n$. It preserves positivity and the operator order in both directions. The permutation-invariant states of $\cF_n$ are the states $\Tw_n(\sigma)$, $\sigma\in\cF_n$, by \zcref[noname]{F5}. They form a convex compact set by \zcref[noname]{F1}, and so does its image $\mathcal C$ under $\Phi$. The set $\mathcal C$ contains a positive definite operator, namely $\Phi(\sfull^{\otimes n})$ for a full-rank $\sfull\in\cF_1$, which lies in $\cF_n$ by \zcref[noname]{F2} and \zcref[noname]{F3}.

The function $M\mapsto\log\det M$, with the determinant on $\mathcal U$, is upper semicontinuous on $\mathcal C$ and finite at $\Phi(\sfull^{\otimes n})$. It therefore attains its maximum on the compact set $\mathcal C$, at some positive definite $M^*$. Let $M\in\mathcal C$. By convexity $M^*+t(M-M^*)\in\mathcal C$ for $t\in[0,1]$, so the right derivative of $t\mapsto\log\det(M^*+t(M-M^*))$ at $t=0$ is not positive:
\[
\Tr\big((M^*)^{-1}(M-M^*)\big)\le0,\qquad\text{that is,}\qquad\Tr\big((M^*)^{-1/2}M(M^*)^{-1/2}\big)\le\Tr\1_{\mathcal U}=N_n .
\]
A positive operator with trace at most $N_n$ is at most $N_n\1$. Hence $M\le N_nM^*$ for all $M\in\mathcal C$. Put $\sigma^*_n:=\Phi^{-1}(M^*)$. It is a permutation-invariant state in $\cF_n$, of full rank because $M^*$ is positive definite, and applying $\Phi^{-1}$ gives $\Tw_n(\sigma)\le N_n\sigma^*_n$ for every $\sigma\in\cF_n$.

For the consequence, the first inequality holds because $\sigma^*_n\in\cF_n$. For the second, let $\sigma\in\cF_n$. Since $\Tw_n$ is a channel that leaves $\vartheta^{\otimes n}$ invariant, $D(\vartheta^{\otimes n}\|\Tw_n(\sigma))\le D(\vartheta^{\otimes n}\|\sigma)$ by data processing. The relative entropy $D(\rho\|\tau)$ is non-increasing in $\tau$ with respect to the operator order: for $\tau\le\tau'$, operator monotonicity of the logarithm gives $\log(\tau+\varepsilon\1)\le\log(\tau'+\varepsilon\1)$, and $\Tr\rho\log(\tau+\varepsilon\1)\to\Tr\rho\log\tau$ as $\varepsilon\to0$ (both sides may be $-\infty$). Applied to $\Tw_n(\sigma)\le N_n\sigma^*_n$ this gives $D(\vartheta^{\otimes n}\|\sigma^*_n)-\log N_n=D(\vartheta^{\otimes n}\|N_n\sigma^*_n)\le D(\vartheta^{\otimes n}\|\Tw_n(\sigma))\le D(\vartheta^{\otimes n}\|\sigma)$. Taking the minimum over $\sigma\in\cF_n$ gives the claim.
\end{proof}

So $\sigma^*_n$ is, up to $\log N_n=O(\log n)$, an optimal state of $\cF_n$ for every i.i.d.\ state at once. Since $\log\det$ is strictly concave, the maximiser in the proof is unique. The argument is the first-order optimality condition for D-optimal designs in statistics \cite[Eqs.~(4) and~(5)]{kiefer_equivalence_1960}, applied to a convex set of block-diagonal operators.
% kiefer_equivalence_1960 (published version, in references-pdf): the Theorem on p. 364 is the equivalence theorem; its proof on p. 365 starts from the first-order condition (4) for maximising log det and derives (5), i.e. Tr(M(xi)^{-1}M(xi')) <= k, which is the inequality used above.

\begin{definition}[Universal states and the empirical relative entropy against $\cF$]\label{def:Dstar}
Let $\cF$ be an alternative hypothesis satisfying \zcref[noname]{F5} (\zcref{def:alternative}), and let $N_n=\sum_{\lambda\in\Y_{n,d}}\dim U_\lambda$, with $U_\lambda$ as in \zcref{sec:SW}. \emph{Universal states} of $\cF$ are permutation-invariant states $\sigma^*_n\in\cF_n$ of full rank, one for each $n\ge1$, that have the \emph{domination property} $\Tw_n(\sigma)\le N_n\sigma^*_n$ for all $\sigma\in\cF_n$; they exist by \zcref{prop:universal}. For universal states $\sigma^*_n$ put
\[
\bar E^*_n:=-\tfrac1n\log\sigma^*_n ,
\]
and let $Q^*_{n,e}$ be the spectral projectors of $\bar E^*_n$. They are permutation invariant, so they commute with the $P_\lambda$ by \zcref[noname]{SW1}, and $\Lambda_n$ and $\bar E^*_n$ can be measured jointly. The \emph{empirical relative entropy against $\cF$} is
\[
\hat D^*_n:=\bar E^*_n-H(\Lambda_n/n),
\]
measured by the projectors $P_\lambda Q^*_{n,e}$ with outcome $e-H(\lambda/n)$.
\end{definition}

For the simple alternative hypothesis, $\sigma^*_n=\sigma^{\otimes n}$, and $\bar E^*_n$ and $\hat D^*_n$ are the operator $\bar E_n$ and the empirical relative entropy $\hat D_n$ of \eqref{eq:stats}. The law of $\hat D^*_n$ is the same under $\omega_n$ and $\bom_n$. We will use that $\bar E^*_n$ is bounded uniformly in $n$: with $q_{\min}$ the smallest eigenvalue of $\sfull$,
\begin{equation}\label{eq:Ebound}
0\le\bar E^*_n\le\Big(\log\frac1{q_{\min}}+\frac{\log N_n}n\Big)\1\le b_\cF\,\1,\qquad b_\cF:=\log\frac1{q_{\min}}+\frac{d(d+1)}2 .
\end{equation}
The lower bound holds because $\sigma^*_n\le\1$. For the upper bound, $\sfull^{\otimes n}$ lies in $\cF_n$ by \zcref[noname]{F2} and is permutation invariant, so $q_{\min}^n\1\le\sfull^{\otimes n}\le N_n\sigma^*_n$ by the domination property, and $\log N_n\le\frac{d(d+1)}2\log(n+1)\le\frac{d(d+1)}2\,n$.

Two bounds relate $\hat D^*_n$ to tests against $\cF$, as \zcref{lem:counting}(a) and (c) with $\tau=\sigma^{\otimes n}$ do for the simple alternative hypothesis. Both hold for every $n$, and they are the only properties of tests that the results on $\hat D^*_n$ below use.

\begin{lemma}[Tests and the empirical relative entropy against $\cF$]\label{lem:testbounds}
Let $\cF$ be an alternative hypothesis satisfying \zcref[noname]{F5} (\zcref{def:alternative}), with universal states $\sigma^*_n$, empirical relative entropy $\hat D^*_n$ against $\cF$ and $N_n=\sum_{\lambda\in\Y_{n,d}}\dim U_\lambda\le(n+1)^{d(d+1)/2}$ (\zcref{def:Dstar}). Let $R\in\mathbb R$.
\begin{enumerate}[label=(\alph*)]
\item \emph{Large values are rare under the alternative hypothesis.} The projector $T_n$ of the event $\{\hat D^*_n\ge R\}$ satisfies $\Tr(T_n\sigma)\le N_n^2\,2^{-nR}$ for every $\sigma\in\cF_n$.
\item \emph{A test of exponent $R$ rejects small values.} Let $0\le T\le\1$ be a test on $\cH^{\otimes n}$ with $\max_{\sigma\in\cF_n}\Tr(T\sigma)\le2^{-nR}$, and let $\delta>0$. Then every permutation-invariant state $\xi$ on $\cH^{\otimes n}$ satisfies
\[
\Prob_\xi\big[\hat D^*_n<R-\delta\big]\le1-\Tr(T\xi)+2\,(n+d)^{c_d/2}\,2^{-n\delta/2},\qquad c_d=\tfrac{(d-1)(d+2)}2 .
\]
\end{enumerate}
\end{lemma}

\begin{proof}
(a) The projector is $T_n=\sum_{(\lambda,e):\,e-H(\lambda/n)\ge R}P_\lambda Q^*_{n,e}$. It commutes with all $W_\pi$, so $\Tr(T_n\sigma)=\Tr(T_n\Tw_n(\sigma))\le N_n\Tr(T_n\sigma^*_n)$ for $\sigma\in\cF_n$, by the domination property. \zcref{lem:counting}(a) with $\tau=\sigma^*_n$ gives $\Tr(T_n\sigma^*_n)\le N_n2^{-nR}$.

(b) Since $\sigma^*_n\in\cF_n$, we have $\Tr(T\sigma^*_n)\le2^{-nR}$. The claim is \zcref{lem:counting}(c) with $\tau=\sigma^*_n$, $X=T$ and $a=R-\delta$, where $t^2=(n+d)^{c_d}\,2^{n(R-\delta)}\,\Tr(T\sigma^*_n)\le(n+d)^{c_d}\,2^{-n\delta}$.
\end{proof}

\paragraph{Concentration on i.i.d.\ states.} For a state $\sigma\in\cF_n$ of full rank, the expectation of $-\frac1n\log\sigma$ under $\vartheta^{\otimes n}$ is the cross entropy per site, $S(\vartheta)+\frac1nD(\vartheta^{\otimes n}\|\sigma)$. By \zcref{lem:Dinf}(a) it is at least
\begin{equation}\label{eq:Cinf}
C^\infty(\vartheta\|\cF):=S(\vartheta)+D^\infty(\vartheta\|\cF),
\end{equation}
which we call the \emph{regularised cross entropy}, and products of nearly optimal states on long blocks come arbitrarily close to it. We show that $\bar E^*_n$ concentrates at $C^\infty(\vartheta\|\cF)$ under $\vartheta^{\otimes n}$. The difficulty is that $\sigma^*_n$ is defined by an optimisation, so the fluctuations of $\bar E^*_n$ cannot be computed. But $\bar E^*_n$ is constrained from two sides. Its mean (under $\vartheta^{\otimes n}$) is at least $C^\infty(\vartheta\|\cF)$, because $\sigma^*_n\in\cF_n$. And every full-rank state $Z\in\cF_n$ gives an upper bound on $\bar E^*_n$ as an operator: by the domination property $\Tw_n(Z)\le N_n\sigma^*_n$, and taking logarithms turns this into $\bar E^*_n\le\Tw_n\big(-\frac1n\log Z\big)+\frac1n\log N_n$. If $Z$ is a product of nearly optimal states on blocks, then $-\frac1n\log Z$ is an average of independent block observables, which concentrates near $C^\infty(\vartheta\|\cF)$ by the law of large numbers. The following lemma shows that an observable squeezed in this way has to concentrate as well: the gap to the upper bound is a bounded positive operator with small mean, so its second moment is small too.

For a state $\rho$ and an operator $X$ on the same space we write $\norm X_{2,\rho}:=(\Tr\rho X^\dagger X)^{1/2}$. This is a seminorm, namely the Hilbert--Schmidt norm of $X\sqrt\rho$, and $\norm{XY}_{2,\rho}\le\norm X_\infty\norm Y_{2,\rho}$. For a Hermitian $X$ and $a\in\mathbb R$, $\norm{X-a\1}_{2,\rho}^2$ is the mean squared deviation from $a$ of the outcome of measuring $X$ in the state $\rho$.

\begin{lemma}[Squeezing]\label{lem:squeeze}
Let $\rho$ be a state, let $L$ and $U$ be Hermitian operators with $0\le L\le U\le b\,\1$ for a number $b>0$, and let $a\in\mathbb R$ with $\Tr(\rho L)\ge a$. Then, with $\norm X_{2,\rho}=(\Tr\rho X^\dagger X)^{1/2}$,
\[
\norm{L-a\1}_{2,\rho}\le\norm{U-a\1}_{2,\rho}+\sqrt{b\,\big(\Tr(\rho U)-a\big)} .
\]
\end{lemma}

\begin{proof}
By the triangle inequality, $\norm{L-a\1}_{2,\rho}\le\norm{U-a\1}_{2,\rho}+\norm{U-L}_{2,\rho}$. Since $0\le U-L\le b\,\1$, we have $(U-L)^2\le b\,(U-L)$, and therefore $\norm{U-L}_{2,\rho}^2=\Tr\rho(U-L)^2\le b\,\Tr\rho(U-L)\le b\,(\Tr(\rho U)-a)$.
\end{proof}

\begin{proposition}[Concentration on i.i.d.\ states]\label{prop:iidconc}
Let $\cF$ be an alternative hypothesis satisfying \zcref[noname]{F5} (\zcref{def:alternative}), with universal states $\sigma^*_n$, $\bar E^*_n=-\frac1n\log\sigma^*_n$ and empirical relative entropy $\hat D^*_n=\bar E^*_n-H(\Lambda_n/n)$ against $\cF$ (\zcref{def:Dstar}). Then for every $\vartheta\in\cD(\cH)$,
\begin{equation}\label{eq:iidconc}
\Tr\Big(\vartheta^{\otimes n}\,\big(\bar E^*_n-C^\infty(\vartheta\|\cF)\,\1\big)^2\Big)\xrightarrow[n\to\infty]{}0,\qquad\text{where }C^\infty(\vartheta\|\cF)=S(\vartheta)+D^\infty(\vartheta\|\cF).
\end{equation}
Consequently, under $\vartheta^{\otimes n}$, $\bar E^*_n\to S(\vartheta)+D^\infty(\vartheta\|\cF)$ and $\hat D^*_n\to D^\infty(\vartheta\|\cF)$ in probability. If the function $D^\infty(\cdot\|\cF)$ is continuous, in particular if $\cF$ satisfies \zcref[noname]{F4} (\zcref{lem:Dinf}(c)), then the convergence in \eqref{eq:iidconc} is uniform in $\vartheta\in\cD(\cH)$.
\end{proposition}

\begin{proof}
Fix $\vartheta$, and write $\rho_n:=\vartheta^{\otimes n}$, $a:=C^\infty(\vartheta\|\cF)$, $b_0:=\log(1/q_{\min})$ with $q_{\min}$ the smallest eigenvalue of $\sfull$, and $b:=b_\cF+1$ with $b_\cF$ as in \eqref{eq:Ebound}.

\emph{A product of block states.} Fix a block length $\ell\ge1$ and a state $\zeta\in\cF_\ell$ with $\zeta\ge\frac12\sfull^{\otimes\ell}$. The relative entropy per site against $\zeta$ exceeds the optimum $D^\infty(\vartheta\|\cF)$ by
\begin{equation}\label{eq:excess}
\gamma_\zeta(\vartheta):=\tfrac1\ell D(\vartheta^{\otimes\ell}\|\zeta)-D^\infty(\vartheta\|\cF),
\end{equation}
which we call the \emph{excess} of $\zeta$. It is nonnegative by \zcref{lem:Dinf}(a), and in Step~4 we choose $\ell$ and $\zeta$ such that it is small. Write $n=m\ell+s$ with $0\le s<\ell$, and put
\[
Z_n:=\zeta^{\otimes m}\otimes\sfull^{\otimes s},\qquad B_n:=-\tfrac1n\log Z_n=\frac1n\Big(\sum_{j=1}^mA_j+\sum_{i=m\ell+1}^nG_i\Big),
\]
where $A_j$ is the operator $-\log\zeta$ acting on the $j$-th block of $\ell$ sites and $G_i$ is $-\log\sfull$ acting on site $i$. The state $Z_n$ has full rank and lies in $\cF_n$ by \zcref[noname]{F2}. Since $\zeta\ge\frac12q_{\min}^\ell\1$ and $\sfull\ge q_{\min}\1$,
\begin{equation}\label{eq:blocknorms}
0\le-\log\zeta\le(1+\ell b_0)\1,\qquad0\le-\log\sfull\le b_0\1,\qquad\text{hence}\qquad0\le B_n\le\Big(\frac mn+b_0\Big)\1\le(1+b_0)\1 .
\end{equation}

\emph{Step 1: an upper bound on $\bar E^*_n$.} By the domination property, $\Tw_n(Z_n)\le N_n\sigma^*_n$. The logarithm is operator monotone, so $\log\Tw_n(Z_n)\le\log N_n+\log\sigma^*_n$. Moreover $-\log$ is operator convex, and $\Tw_n(Z_n)$ is a convex combination of the positive definite operators $W_\pi Z_nW_\pi^\dagger$, whose logarithms are $W_\pi(\log Z_n)W_\pi^\dagger$, so $-\log\Tw_n(Z_n)\le\Tw_n(-\log Z_n)$. Hence
\[
\bar E^*_n\le U_n:=\Tw_n(B_n)+\frac{\log N_n}n\,\1,\qquad\text{and}\qquad0\le\bar E^*_n\le U_n\le b\,\1
\]
by \eqref{eq:Ebound}, \eqref{eq:blocknorms} and $\frac1n\log N_n\le\frac{d(d+1)}2$.

\emph{Step 2: mean and fluctuations of $U_n$.} Since $\rho_n$ is permutation invariant, $\Tr(\rho_n\Tw_n(X))=\Tr(\rho_nX)$ for every operator $X$, and the twirl does not increase the seminorm: $\lVert W_\pi XW_\pi^\dagger\rVert_{2,\rho_n}=\lVert X\rVert_{2,\rho_n}$ for every $\pi$, so $\norm{\Tw_n(X)}_{2,\rho_n}\le\norm X_{2,\rho_n}$ by the triangle inequality. The mean of $-\log\zeta$ under $\vartheta^{\otimes\ell}$ is $\ell S(\vartheta)+D(\vartheta^{\otimes\ell}\|\zeta)=\ell\,(a+\gamma_\zeta(\vartheta))$ with the excess $\gamma_\zeta(\vartheta)$ of \eqref{eq:excess}, and the mean of $-\log\sfull$ under $\vartheta$ is at most $b_0$. Since $a+\gamma_\zeta(\vartheta)\ge0$, $m\ell\le n$ and $s<\ell$, this gives
\begin{equation}\label{eq:Umean}
\Tr(\rho_nU_n)=\Tr(\rho_nB_n)+\frac{\log N_n}n\le a+\gamma_\zeta(\vartheta)+\frac{\ell b_0+\log N_n}n .
\end{equation}
For the fluctuations, note that under $\rho_n=(\vartheta^{\otimes\ell})^{\otimes m}\otimes\vartheta^{\otimes s}$ the $m+s$ summands of $nB_n$ act on different tensor factors of a product state. They are therefore uncorrelated, and the variance of their sum is the sum of their variances, each of which is at most the square of the operator norm. By \eqref{eq:blocknorms},
\[
\norm{B_n-\Tr(\rho_nB_n)\1}_{2,\rho_n}^2\le\frac{m(1+\ell b_0)^2+s\,b_0^2}{n^2}\le\frac{\ell\,(1+b_0)^2}n ,
\]
using $1+\ell b_0\le\ell(1+b_0)$ and $m\ell^2+s\le\ell n$. Since $U_n-\Tr(\rho_nU_n)\1=\Tw_n\big(B_n-\Tr(\rho_nB_n)\1\big)$, we get
\begin{equation}\label{eq:Ufluct}
\norm{U_n-\Tr(\rho_nU_n)\1}_{2,\rho_n}\le(1+b_0)\sqrt{\ell/n} .
\end{equation}

\emph{Step 3: squeezing.} The mean of $\bar E^*_n$ is $\Tr(\rho_n\bar E^*_n)=S(\vartheta)+\frac1nD(\vartheta^{\otimes n}\|\sigma^*_n)\ge a$, because $\sigma^*_n\in\cF_n$ and by \zcref{lem:Dinf}(a). So \zcref{lem:squeeze} applies to $\rho_n$, $L=\bar E^*_n$, $U=U_n$, $a$ and $b$. Since $\Tr(\rho_nU_n)\ge\Tr(\rho_n\bar E^*_n)\ge a$, the triangle inequality gives $\norm{U_n-a\1}_{2,\rho_n}\le\norm{U_n-\Tr(\rho_nU_n)\1}_{2,\rho_n}+\Tr(\rho_nU_n)-a$. With \eqref{eq:Umean} and \eqref{eq:Ufluct} we obtain
\begin{equation}\label{eq:blockbound}
\norm{\bar E^*_n-a\1}_{2,\rho_n}\le\gamma_\zeta(\vartheta)+r_n+\sqrt{b\,\big(\gamma_\zeta(\vartheta)+r_n\big)},\qquad r_n:=\frac{\ell b_0+\log N_n}n+(1+b_0)\sqrt{\frac\ell n} .
\end{equation}
Here $\gamma_\zeta(\vartheta)$ is the excess \eqref{eq:excess}, $b$ depends only on $d$ and $q_{\min}$, and $r_n$ depends only on $n$, $\ell$, $d$ and $q_{\min}$, with $r_n\to0$ as $n\to\infty$ for fixed $\ell$.

\emph{Step 4: the choice of the block state.} Let $\varepsilon>0$. By \zcref{lem:Dinf}(a) there is $\ell\ge2/\varepsilon$ with $\frac1\ell D(\vartheta^{\otimes\ell}\|\cF_\ell)\le D^\infty(\vartheta\|\cF)+\frac\varepsilon2$. Let $\sigma\in\cF_\ell$ attain $D(\vartheta^{\otimes\ell}\|\cF_\ell)$, and put $\zeta:=\frac12(\sigma+\sfull^{\otimes\ell})$. It lies in $\cF_\ell$ by \zcref[noname]{F1} and \zcref[noname]{F2}, and $\zeta\ge\frac12\sfull^{\otimes\ell}$. Also $\zeta\ge\frac12\sigma$, and the relative entropy is non-increasing in its second argument with respect to the operator order (proof of \zcref{prop:universal}), so $D(\vartheta^{\otimes\ell}\|\zeta)\le D(\vartheta^{\otimes\ell}\|\frac12\sigma)=D(\vartheta^{\otimes\ell}\|\sigma)+1$. Hence the excess \eqref{eq:excess} satisfies $\gamma_\zeta(\vartheta)\le\frac\varepsilon2+\frac1\ell\le\varepsilon$, and \eqref{eq:blockbound} gives $\limsup_n\norm{\bar E^*_n-a\1}_{2,\rho_n}\le\varepsilon+\sqrt{b\varepsilon}$. Since $\varepsilon$ was arbitrary, this proves \eqref{eq:iidconc}.

\emph{Convergence in probability.} By Chebyshev's inequality, \eqref{eq:iidconc} implies that $\bar E^*_n\to a$ in probability under $\rho_n$. The Schur entropy $H(\Lambda_n/n)$, which is measured jointly with $\bar E^*_n$, tends to $S(\vartheta)$ in probability, because it is a de Finetti statistic with symbol $S$ (\zcref{lem:schur}). So $\hat D^*_n\to a-S(\vartheta)=D^\infty(\vartheta\|\cF)$ in probability.

\emph{Uniformity.} Suppose that $D^\infty(\cdot\|\cF)$ is continuous, and let $\varepsilon>0$. For a fixed pair $(\ell,\zeta)$ as above, the excess $\vartheta'\mapsto\gamma_\zeta(\vartheta')$ of \eqref{eq:excess} is continuous on $\cD(\cH)$, because $\zeta$ has full rank. So the sets $\{\vartheta':\gamma_\zeta(\vartheta')<2\varepsilon\}$ are open, and by Step~4 every state lies in one of them. By compactness, finitely many pairs $(\ell_1,\zeta_1),\dots,(\ell_J,\zeta_J)$ suffice to cover $\cD(\cH)$. The bound \eqref{eq:blockbound} holds for every state and every pair $(\ell,\zeta)$. Applying it to $\vartheta'$ and a pair $(\ell_j,\zeta_j)$ with $\gamma_{\zeta_j}(\vartheta')<2\varepsilon$ gives
\[
\sup_{\vartheta'\in\cD(\cH)}\norm{\bar E^*_n-C^\infty(\vartheta'\|\cF)\,\1}_{2,\vartheta'^{\otimes n}}\le2\varepsilon+\bar r_n+\sqrt{b\,(2\varepsilon+\bar r_n)},
\]
where $\bar r_n\to0$ is the largest of the numbers $r_n$ for the block lengths $\ell_1,\dots,\ell_J$.
\end{proof}

With \zcref{lem:testbounds}, the concentration on i.i.d.\ states already gives the generalised quantum Stein's lemma and its strong converse for alternative hypotheses that are closed under the permutation twirl.

\begin{corollary}[Generalised Stein's lemma for alternative hypotheses closed under the twirl]\label{cor:gsl}
Let $\cF$ be an alternative hypothesis satisfying \zcref[noname]{F5}, with regularised relative entropy $D^\infty(\cdot\|\cF)$ (\zcref{def:alternative}) and empirical relative entropy $\hat D^*_n$ against $\cF$ (\zcref{def:Dstar}), and let $\vartheta\in\cD(\cH)$.
\begin{enumerate}[label=(\alph*)]
\item \emph{Direct part.} For $R<D^\infty(\vartheta\|\cF)$, the projectors $T_n$ of the events $\{\hat D^*_n\ge R\}$ satisfy $\Tr(T_n\vartheta^{\otimes n})\to1$ and $\max_{\sigma\in\cF_n}\Tr(T_n\sigma)\le(n+1)^{d(d+1)}\,2^{-nR}$.
\item \emph{Strong converse.} If $R>D^\infty(\vartheta\|\cF)$ and tests $0\le T_n\le\1$ satisfy $\max_{\sigma\in\cF_n}\Tr(T_n\sigma)\le2^{-nR}$ for large $n$, then $\Tr(T_n\vartheta^{\otimes n})\to0$.
\end{enumerate}
So the optimal Stein exponent of the null hypothesis $\vartheta^{\otimes n}$ against $\cF$ is $D^\infty(\vartheta\|\cF)$, and it does not increase if the type~I error only has to stay below a fixed $\varepsilon\in(0,1)$.
\end{corollary}

\begin{proof}
By \zcref{prop:iidconc}, $\hat D^*_n\to D^\infty(\vartheta\|\cF)$ in probability under $\vartheta^{\otimes n}$. In (a) this gives $\Tr(T_n\vartheta^{\otimes n})=\Prob[\hat D^*_n\ge R]\to1$, and the bound on $\Tr(T_n\sigma)$ is \zcref{lem:testbounds}(a). In (b) let $\delta:=\frac12(R-D^\infty(\vartheta\|\cF))$. Then $\Prob[\hat D^*_n<R-\delta]\to1$, and \zcref{lem:testbounds}(b), applied to the permutation-invariant state $\vartheta^{\otimes n}$, bounds this probability by $1-\Tr(T_n\vartheta^{\otimes n})+o(1)$. For the last statement, (a) gives every exponent below $D^\infty(\vartheta\|\cF)$ with vanishing type~I error, since the polynomial factor is absorbed by a slightly smaller exponent, and by (b) the type~I error tends to $1$ at every exponent above $D^\infty(\vartheta\|\cF)$.
\end{proof}

The tests in (a) do not depend on $\vartheta$. The exponent is known for every alternative hypothesis in the sense of \zcref{def:alternative}, without \zcref[noname]{F5} \cite[Thm.~1]{hayashi_generalized_2025}. The proof above shares its starting point with the direct part there, which also compares with products of nearly optimal states on blocks, padded with $\sfull$ \cite[Methods, Eqs.~(15) and~(28)]{hayashi_generalized_2025}. There such a product is mixed with $\sfull^{\otimes n}$ and with a least favourable state of the alternative hypothesis, and pinching and the information-spectrum method show that the mixture has a smaller relative entropy rate than the sequence one started from, as long as that rate exceeds the Stein exponent \cite[Methods, Lemma~7]{hayashi_generalized_2025}. Under \zcref[noname]{F5}, the domination property of $\sigma^*_n$ takes the place of the mixture, and \zcref{lem:squeeze} takes the place of the improvement step.
% hayashi_generalized_2025: Eqs. (15), (28) and Lemma 7 are in the Methods section of the published version (the PDF in references-pdf); Lemma 7 there is Lemma 8 of the Supplementary Information.

\paragraph{From i.i.d.\ states to all sources.} For a general source we know $\bom_n$ only through its de Finetti measures, that is, through its marginals on $o(n)$ sites, while $\bar E^*_n$ acts on all $n$ sites. For the simple alternative hypothesis this is no obstacle: $\bar E_n=\frac1n\sum_iA^{(i)}$ with $A=-\log\sigma$ is an average of single-site observables, and every moment of such an average is, up to $O(1/n)$, an expectation on few sites (\zcref{lem:schur}). We replace this by a weaker property that $\bar E^*_n$ shares with such averages: no single site matters much. Dropping the term of site $i$ changes $\bar E_n$ by at most $\norm A_\infty/n$ in operator norm, and we will see that $\bar E^*_n$ is within $O(\log n/n)$ of an operator that ignores site $i$ (\zcref{lem:sitelog}). This is the insensitivity to single sites, made precise in \zcref{def:insensitive} below. An observable with this property cannot distinguish two states that are close in the Wasserstein distance $W_1$, by \eqref{eq:W1obs}, and in this distance $\bom_n$ is close to a mixture of i.i.d.\ states on all $n$ sites, by the de Finetti theorem of \zcref{lem:allsites}. So the i.i.d.\ statement of \zcref{prop:iidconc} can be transferred to every source once we know that $\bar E^*_n$ is insensitive to single sites.

\paragraph{Insensitivity and the Wasserstein distance.} We now make these two notions precise. The distance is the following.

\begin{definition}[{Quantum Wasserstein distance of order $1$ \cite[Defs.~6 and~7]{de_palma_quantum_2021}}]\label{def:W1}
For states $\rho,\rho'$ on $\cH^{\otimes n}$,
\[
\norm{\rho-\rho'}_{W_1}:=\frac12\min\Big\{\sum_{i=1}^n\norm{X^{(i)}}_1:\ \rho-\rho'=\sum_{i=1}^nX^{(i)},\ \Tr_iX^{(i)}=0\Big\},
\]
where the $X^{(i)}$ are Hermitian operators on $\cH^{\otimes n}$ and $\Tr_i$ is the partial trace over site $i$.
\end{definition}
% de_palma_quantum_2021: numbering checked in arXiv:2009.04469v3; the cited numbers are the same in the published version (the PDF in references-pdf).

Two states that differ only on one site have distance at most $1$, so $\frac1n\norm{\rho-\rho'}_{W_1}$ measures on what fraction of the sites the states differ. Observables for which no single site matters cannot detect differences that are small in $W_1$.

\begin{definition}[Insensitive to single sites]\label{def:insensitive}
Let $\delta\ge0$. An operator $Y$ on $\cH^{\otimes n}$ is \emph{$\delta$-insensitive to single sites} if for every site $i\in[n]$ there is an operator $G_i$ on $\cH^{\otimes n}$ that acts trivially on site $i$, i.e.\ is of the form $\1\otimes G_i'$ with $\1$ on site $i$ and $G_i'$ on the other $n-1$ sites, such that $\norm{Y-G_i}_\infty\le\delta$.
\end{definition}

For such $Y$ and all states $\rho,\rho'$ on $\cH^{\otimes n}$,
\begin{equation}\label{eq:W1obs}
\big|\Tr\big((\rho-\rho')\,Y\big)\big|\le2\delta\,\norm{\rho-\rho'}_{W_1} .
\end{equation}
Indeed, for a decomposition $\rho-\rho'=\sum_iX^{(i)}$ as in \zcref{def:W1} we have $\Tr(X^{(i)}G_i)=\Tr\big((\Tr_iX^{(i)})\,G_i'\big)=0$, so $\Tr((\rho-\rho')Y)=\sum_i\Tr\big(X^{(i)}(Y-G_i)\big)$, which is at most $\delta\sum_i\norm{X^{(i)}}_1$ in absolute value. This is the easy direction of the duality between $W_1$ and the quantum Lipschitz constant \cite[Def.~8 and Prop.~8]{de_palma_quantum_2021}. An average $\frac1n\sum_iA^{(i)}$ of single-site observables is $\frac1n\norm A_\infty$-insensitive to single sites.

The approximation of $\bom_n$ by a mixture of i.i.d.\ states in \zcref{lem:allsites} has $W_1$ error $O(n^{2/3}\sqrt{\log n})$; we derive it in \zcref{App:Proof:allsites} from the exponential de Finetti theorem. By \eqref{eq:W1obs}, insensitivity with $\delta=O(\log n/n)$ is therefore more than enough.

Condition \zcref[noname]{F4} is what makes $\bar E^*_n$ insensitive to single sites. It says that the alternative hypothesis does not care about any single site: replacing a site of $\sigma^*_n$ by $\sfull$ gives a state of $\cF_n$, which by the domination property is at most a polynomial multiple of $\sigma^*_n$. So $\sigma^*_n$ is, up to polynomial factors in both directions, an operator that ignores the site, and after taking the logarithm and dividing by $n$ these factors become $O(\log n/n)$.

\begin{lemma}[No single site matters for $\bar E^*_n$]\label{lem:sitelog}
Let $\cF$ be an alternative hypothesis satisfying the stability conditions \zcref[noname]{F4} and \zcref[noname]{F5} (\zcref{def:alternative}), with universal states $\sigma^*_n$ and $\bar E^*_n=-\frac1n\log\sigma^*_n$ (\zcref{def:Dstar}), and let $q_{\min}$ be the smallest eigenvalue of the state $\sfull$ of \zcref[noname]{F4}. Then for every $n$ and every site $i\in[n]$ there is a Hermitian operator $G_i$ on $\cH^{\otimes n}$ that acts trivially on site $i$, such that
\[
\norm{\bar E^*_n-G_i}_\infty\le\delta_n:=\frac1{2n}\log\frac{d\,n\,N_n}{q_{\min}},\qquad\text{where }N_n=\sum_{\lambda\in\Y_{n,d}}\dim U_\lambda\le(n+1)^{d(d+1)/2}
\]
with $U_\lambda$ as in \zcref{sec:SW}. So $\bar E^*_n$ is $\delta_n$-insensitive to single sites (\zcref{def:insensitive}), and $\delta_n=O(\log n/n)$.
\end{lemma}

\begin{proof}
Fix $n$ and $i$, and write $\sigma^*:=\sigma^*_n$. For a state $\sigma$ on $\cH^{\otimes n}$ and a site $j$ let $R_j(\sigma)$ be the state obtained from $\sigma$ by discarding site $j$ and preparing $\sfull$ in its place.

\emph{Replacing a site is dominated.} By \zcref[noname]{F4}, $R_i(\sigma^*)\in\cF_n$, so $\Tw_n(R_i(\sigma^*))\le N_n\sigma^*$ by the domination property. Since $W_\pi R_i(\sigma)W_\pi^\dagger=R_{\pi(i)}(W_\pi\sigma W_\pi^\dagger)$ and $\sigma^*$ is permutation invariant, $\Tw_n(R_i(\sigma^*))=\frac1n\sum_{j=1}^nR_j(\sigma^*)$. All terms of this sum are positive, so
\[
R_i(\sigma^*)\le n\,N_n\,\sigma^* .
\]

\emph{A two-sided bound.} Let $M:=\1\otimes\Tr_i\sigma^*$, with $\1$ on site $i$. This operator acts trivially on site $i$ and is positive definite. Since $\sfull\ge q_{\min}\1$, we have $R_i(\sigma^*)\ge q_{\min}M$. In the other direction, every state $\sigma$ on $\cH^{\otimes n}$ satisfies $\sigma\le d\,\1\otimes\Tr_i\sigma$: the average of $V\sigma V^\dagger$ over the $d^2$ Heisenberg--Weyl unitaries $V$ acting on site $i$ is $\frac1d\1\otimes\Tr_i\sigma$, all terms are positive, and the term with $V=\1$ is $\frac1{d^2}\sigma$. Together,
\[
\frac{q_{\min}}{n\,N_n}\,M\le\sigma^*\le d\,M .
\]

\emph{The logarithm.} The logarithm is operator monotone, so $\log M-\log\frac{n\,N_n}{q_{\min}}\le\log\sigma^*\le\log M+\log d$. Multiplying by $-\frac1n$, the operator $\bar E^*_n$ lies between $-\frac1n\log M-\frac1n\log d$ and $-\frac1n\log M+\frac1n\log\frac{n\,N_n}{q_{\min}}$. Let $G_i$ be the mean of these two bounds. It is a function of $M$, so it acts trivially on site $i$, and $\norm{\bar E^*_n-G_i}_\infty$ is at most half the difference of the two bounds, which is $\delta_n$.
\end{proof}

Averaged over the permutations of the sites, the replacement in this proof is the one-site case of the blurring channel of \cite[Eq.~(S22)]{grinko_sample_2026}. Blurring was introduced by Lami in his proof of the generalised quantum Stein's lemma \cite[Sec.~V.B]{lami_solution_2025}; both works use it to replace many sites at once.
% grinko_sample_2026: Eq. (S22) checked in arXiv:2607.24712v3 (the PDF in references-pdf).
% lami_solution_2025: Sec. V.B, Eq. (88) checked in arXiv:2408.06410v3; the numbers are the same in the published version (the PDF in references-pdf). His map adds fresh sites, permutes, and discards as many, so the number of replaced sites is random.

We can now transfer the i.i.d.\ statement to every source.

\begin{proposition}[The law of $(\Lambda_n/n,\bar E^*_n)$ follows the de Finetti measures]\label{prop:transfer}
Let $\cF$ be an alternative hypothesis satisfying the stability conditions \zcref[noname]{F4} and \zcref[noname]{F5} (\zcref{def:alternative}), with universal states $\sigma^*_n$ and $\bar E^*_n=-\frac1n\log\sigma^*_n$ (\zcref{def:Dstar}). Let $Z_n:=(\Lambda_n/n,\bar E^*_n)$ be the joint outcome of weak Schur sampling and of $\bar E^*_n$, with values in $\Omega:=\Simp_d\times[0,b_\cF]$ for the constant $b_\cF$ of \eqref{eq:Ebound}, and let
\[
z(\vartheta):=\big(\spec^\downarrow\vartheta,\ S(\vartheta)+D^\infty(\vartheta\|\cF)\big).
\]
Then $Z_n$ has the transfer property with symbol $z$ (\zcref{def:transfer}): for every source $\omega$, every de Finetti sequence $(\mu_n)$ for $\omega$ (\zcref{def:dFmeasures}) and every continuous $g:\Omega\to\mathbb R$,
\[
\E_{\omega_n}[g(Z_n)]-\int g(z(\vartheta))\,d\mu_n(\vartheta)\xrightarrow[n\to\infty]{}0 .
\]
\end{proposition}

\begin{proof}
The outcome $Z_n$ is measured by the projectors $P_\lambda Q^*_{n,e}$, which commute with all $W_\pi$, and it lies in $\Omega$ by \eqref{eq:Ebound}. The map $z$ is continuous, because $D^\infty(\cdot\|\cF)$ is continuous under \zcref[noname]{F4} (\zcref{lem:Dinf}(c)), and it takes values in $\Omega$, because $0\le S(\vartheta)+D^\infty(\vartheta\|\cF)\le S(\vartheta)+D(\vartheta\|\sfull)=-\Tr\vartheta\log\sfull\le\log(1/q_{\min})$ by \zcref{lem:Dinf}(a).

We first prove the claim for the functions $g(x,e)=p_\kappa(x)\,e^m$, where $m\ge0$ is an integer and $\kappa$ is a partition with all parts at least $2$, or empty, with $p_\kappa$ as in \zcref{lem:characters} and $p_\emptyset:=1$. As in the proof of \zcref{lem:schur}(a), the set $\cG$ of these functions contains $1$, is closed under products and separates the points of $\Omega$. Fix such a $g$ and put $k:=|\kappa|$. Then $g(Z_n)=p_\kappa(\Lambda_n/n)\,(\bar E^*_n)^m$, a product of two commuting Hermitian operators.

\emph{Step 1: $g(Z_n)$ is insensitive to single sites.} Let $n>k$ and fix a site $i$. By \zcref{lem:sitelog} there is $G_i$, acting trivially on site $i$, with $\norm{\bar E^*_n-G_i}_\infty\le\delta_n$. Writing $X^m-G^m=\sum_{j=0}^{m-1}X^j(X-G)G^{m-1-j}$ and using $\norm{\bar E^*_n}_\infty\le b_\cF$ and $\norm{G_i}_\infty\le b_\cF+\delta_n$,
\[
\norm{(\bar E^*_n)^m-G_i^m}_\infty\le m\,(b_\cF+\delta_n)^{m-1}\,\delta_n .
\]
For the other factor, let $\bar W_\kappa$ be the uniform average of $W_\pi$ over the conjugacy class of $c_\kappa$ in $S_n$, as in the proof of \zcref{lem:schur}(a), so that $\norm{p_\kappa(\Lambda_n/n)-\bar W_\kappa}_\infty\le C_{k,d}/n$ by \zcref{lem:characters}. Every permutation in this class moves exactly $k$ sites, so by symmetry a fraction $k/n$ of them moves site $i$. Let $\bar W^{(i)}_\kappa$ be the average of $W_\pi$ over the other permutations of the class. Each of these $W_\pi$ acts trivially on site $i$, and $\norm{\bar W_\kappa-\bar W^{(i)}_\kappa}_\infty\le2k/n$. Since $\norm{\bar W^{(i)}_\kappa}_\infty\le1$, the operator $\bar W^{(i)}_\kappa G_i^m$, which acts trivially on site $i$, satisfies
\[
\norm{g(Z_n)-\bar W^{(i)}_\kappa G_i^m}_\infty\le\delta_g(n):=\frac{(C_{k,d}+2k)\,b_\cF^m}n+m\,(b_\cF+\delta_n)^{m-1}\,\delta_n=O\Big(\frac{\log n}n\Big).
\]
So $g(Z_n)$ is $\delta_g(n)$-insensitive to single sites (\zcref{def:insensitive}).

\emph{Step 2: from $\bom_n$ to a mixture of i.i.d.\ states.} Since $g(Z_n)$ is permutation invariant, $\E_{\omega_n}[g(Z_n)]=\Tr(\bom_n\,g(Z_n))$. Let $\mu'_n$ be measures as in \eqref{eq:allsites} for $\xi=\bom_n$. By \eqref{eq:W1obs},
\[
\Big|\Tr\big(\bom_n\,g(Z_n)\big)-\int\Tr\big(\vartheta^{\otimes n}g(Z_n)\big)\,d\mu'_n(\vartheta)\Big|\le2\,\delta_g(n)\cdot8d\,n^{2/3}\sqrt{\ln n}=O\big(n^{-1/3}(\log n)^{3/2}\big).
\]

\emph{Step 3: i.i.d.\ states.} We show that $\varepsilon_g(n):=\sup_{\vartheta\in\cD(\cH)}\big|\Tr(\vartheta^{\otimes n}g(Z_n))-g(z(\vartheta))\big|\to0$. Fix $\vartheta$, write $\rho_n:=\vartheta^{\otimes n}$ and $a:=S(\vartheta)+D^\infty(\vartheta\|\cF)$, so that $g(z(\vartheta))=p_\kappa(\spec\vartheta)\,a^m$, and split
\[
\Tr\big(\rho_n\,g(Z_n)\big)-g(z(\vartheta))=\Tr\Big(\rho_n\,p_\kappa(\Lambda_n/n)\,\big((\bar E^*_n)^m-a^m\1\big)\Big)+a^m\,\Big(\Tr\big(\rho_n\,p_\kappa(\Lambda_n/n)\big)-p_\kappa(\spec\vartheta)\Big).
\]
For the first term we use the Cauchy--Schwarz inequality $|\Tr(\rho XY)|\le\norm{X^\dagger}_{2,\rho}\norm Y_{2,\rho}$, the bound $|p_\kappa|\le1$ on $\Simp_d$ and the factorisation $(\bar E^*_n)^m-a^m\1=\big(\sum_{j=0}^{m-1}a^{m-1-j}(\bar E^*_n)^j\big)(\bar E^*_n-a\1)$. They bound it by $m\,b_\cF^{m-1}\norm{\bar E^*_n-a\1}_{2,\rho_n}$, which tends to $0$ uniformly in $\vartheta$ by \zcref{prop:iidconc}; this is where the continuity of $D^\infty(\cdot\|\cF)$ is used a second time. The second term is at most $b_\cF^m\,c_{p_\kappa}(n)$ in absolute value, where $c_{p_\kappa}(n)\to0$ is the error in \zcref[noname]{L2} for the statistic $\Lambda_n/n$ and the function $p_\kappa$ (\zcref{lem:schur}(a) with $A=0$), since the corresponding operator has expectation $p_\kappa(\spec\vartheta)$ under $\vartheta^{\otimes k}$ by \zcref[noname]{L1}.

\emph{Step 4: conclusion.} Steps~2 and~3 give $\big|\E_{\omega_n}[g(Z_n)]-\int g(z(\vartheta))\,d\mu'_n(\vartheta)\big|\le16d\,n^{2/3}\sqrt{\ln n}\,\delta_g(n)+\varepsilon_g(n)\to0$. The measures $\mu'_n$ form a de Finetti sequence for $\omega$ by \zcref{lem:allsites}, and $g\circ z$ is continuous on $\cD(\cH)$, so $\int g\circ z\,d\mu'_n-\int g\circ z\,d\mu_n\to0$ by \zcref{lem:definetti}. This proves the claim for $g\in\cG$. Both terms of the claim are linear in $g$ and are expectations with respect to probability measures on $\Omega$, so the Stone--Weierstrass argument in the proof of \zcref{lem:localmoments}(a) extends it to every continuous $g$.
\end{proof}

\paragraph{The test and the exponent.} With \zcref{prop:transfer}, the statistic $\hat D^*_n$ fits the framework of \zcref{sec:dFstat,sec:stat}, and the results follow as for the simple alternative hypothesis.

\begin{lemma}[The empirical relative entropy against $\cF$ is a de Finetti statistic]\label{lem:dstar}
Let $\cF$ be an alternative hypothesis satisfying the stability conditions \zcref[noname]{F4} and \zcref[noname]{F5} (\zcref{def:alternative}), and let $\hat D^*_n$ be the empirical relative entropy against $\cF$ (\zcref{def:Dstar}). Then $(\hat D^*_n,D^\infty(\cdot\|\cF))$ is a de Finetti statistic (\zcref{def:dfstat}).
\end{lemma}

\begin{proof}
In the notation of \zcref{prop:transfer}, $\hat D^*_n=f(Z_n)$ for the continuous function $f(x,e):=e-H(x)$ on $\Omega$, and $f(z(\vartheta))=S(\vartheta)+D^\infty(\vartheta\|\cF)-H(\spec\vartheta)=D^\infty(\vartheta\|\cF)$. By \zcref{prop:transfer}, $Z_n$ has the transfer property with symbol $z$. So the claim is \zcref{lem:localmoments}(c).
\end{proof}

\begin{theorem}[A Hayashi-type test against composite alternative hypotheses]\label{thm:compositetest}
Let $\cF$ be an alternative hypothesis satisfying the stability conditions \zcref[noname]{F4} and \zcref[noname]{F5}, with $D^\infty(\cdot\|\cF)$ and $\cK_\cF^{\ge r}$ as in \zcref{def:alternative}. Let $\sigma^*_n$ be the state of \zcref{prop:universal}, or any other permutation-invariant full-rank $\sigma^*_n\in\cF_n$ with $\Tw_n(\sigma)\le N_n\sigma^*_n$ for all $\sigma\in\cF_n$, where $N_n=\sum_\lambda\dim U_\lambda$. Let $Q^*_{n,e}$ be the spectral projectors of $-\frac1n\log\sigma^*_n$, and $\hat D^*_n=-\frac1n\log\sigma^*_n-H(\Lambda_n/n)$ the empirical relative entropy against $\cF$, measured by the projectors $P_\lambda Q^*_{n,e}$ with outcome $e-H(\lambda/n)$. Let $r\in\mathbb R$, $R<r$, and
\[
T_n:=\sum_{(\lambda,e):\,e-H(\lambda/n)\ge R}P_\lambda Q^*_{n,e},
\]
the projector of the event $\{\hat D^*_n\ge R\}$. Then:
\begin{enumerate}[label=(\alph*)]
\item $\Tr(T_n\sigma)\le N_n^2\,2^{-nR}\le(n+1)^{d(d+1)}\,2^{-nR}$ for every $\sigma\in\cF_n$;
\item a source $\omega$ lies in $\fS[\cK_\cF^{\ge r}]$ if and only if $\Prob[\hat D^*_n<r-\delta]\to0$ for every $\delta>0$;
\item $\Tr(T_n\omega_n)\to1$ for every source $\omega\in\fS[\cK_\cF^{\ge r}]$.
\end{enumerate}
Consequently, for Stein's lemma against $\cF$ (\zcref{def:alternative}), every $R'<R$ is universally achievable on $\fS[\cK_\cF^{\ge r}]$ (\zcref{def:achieve}) by the tests $T_n$, which depend only on $(\sigma^*_n)_n$ and $R$.
\end{theorem}

\begin{proof}
$T_n$ is a projector because $P_\lambda$ and $Q^*_{n,e}$ commute. It is permutation invariant, since all $P_\lambda$ and $Q^*_{n,e}$ are.

(a) This is \zcref{lem:testbounds}(a), with $N_n\le(n+1)^{d(d+1)/2}$. It needs only \zcref[noname]{F5}.

(b) This is the membership property \zcref[noname]{dfM} of the de Finetti statistic $(\hat D^*_n,D^\infty(\cdot\|\cF))$ of \zcref{lem:dstar}, since $\cK_\cF^{\ge r}=\{\vartheta:D^\infty(\vartheta\|\cF)\ge r\}$.

(c) By (b), $1-\Tr(T_n\omega_n)=\Prob[\hat D^*_n<R]=\Prob[\hat D^*_n<r-(r-R)]\to0$.

For the consequence, given $R'<R$, (a) gives $\Tr(T_n\sigma)\le2^{-nR'}$ for all $\sigma\in\cF_n$ and large $n$.
\end{proof}

In the terminology of \zcref{sec:stat}:

\begin{corollary}[Stein's lemma against composite alternative hypotheses is controlled by $\hat D^*_n$]\label{cor:compositestat}
Let $\cF$ be an alternative hypothesis satisfying the stability conditions \zcref[noname]{F4} and \zcref[noname]{F5}. Stein's lemma against $\cF$ (\zcref{def:alternative}) is controlled by the empirical relative entropy $\hat D^*_n$ against $\cF$ (\zcref{def:Dstar,def:stat}), with symbol $D^\infty(\cdot\|\cF)$ and $c=1$, and its success function is linear. Hence all conclusions of \zcref{thm:stat} hold, with $\cK^h_r=\cK_\cF^{\ge r}=\{\vartheta:D^\infty(\vartheta\|\cF)\ge r\}$. In particular, for a permutation-invariant source $\omega$, i.e.\ $\omega_n=\bom_n$ for all $n$, the optimal rate of Stein's lemma against $\cF$, with tests that may depend on $\omega$, is
\[
r_\cF^*(\omega):=\max\{r:\omega\in\fS[\cK_\cF^{\ge r}]\}=\inf_{\nu\in\fM(\omega)}\ \min_{\vartheta\in\operatorname{supp}\nu}D^\infty(\vartheta\|\cF),
\]
where $\fM(\omega)$ is the set of asymptotic de Finetti measures of $\omega$; for a general source, every rate below $r_\cF^*(\omega)$ is still achievable.
\end{corollary}

\begin{proof}
$(\hat D^*_n,D^\infty(\cdot\|\cF))$ is a de Finetti statistic by \zcref{lem:dstar}. \zcref[noname]{St1}: given $r$ and $\delta$, the test $T_n$ of \zcref{thm:compositetest} with $R=r-\delta/2$ has rate at least $r-\frac\delta2-\frac2n\log N_n\ge r-\delta$ for large $n$, by \zcref{lem:testbounds}(a), and $1-\Tr(T_n\xi)=\Prob_\xi[\hat D^*_n<r-\delta/2]\le\Prob_\xi[\hat D^*_n<r]^{1/2}$. \zcref[noname]{St2} is \zcref{lem:testbounds}(b), with $\eta'_n=2(n+d)^{c_d/2}2^{-n\delta/2}$, because $1-\Tr(T\xi)\le(1-\Tr(T\xi))^{1/2}$. The statement about a single source is \zcref{thm:stat}(d), and for a general source every rate below $r_\cF^*(\omega)$ is achievable by \zcref{thm:stat}(a) at the level $r_\cF^*(\omega)$.
\end{proof}

\begin{theorem}[Universal Stein's lemma against composite alternative hypotheses]\label{thm:compositestein}
Let $\cF$ be an alternative hypothesis satisfying the stability conditions \zcref[noname]{F4} and \zcref[noname]{F5} (\zcref{def:alternative}), with regularised relative entropy $D^\infty(\cdot\|\cF)$, and let $\cK\subseteq\cD(\cH)$ be nonempty and closed. Then the optimal universal rate $\Rs$ (\zcref{def:achieve}) of Stein's lemma against $\cF$ on the de Finetti class $\fS[\cK]$ is
\[
\Rs(\fS[\cK])=\min_{\vartheta\in\cK}D^\infty(\vartheta\|\cF).
\]
In particular, $\Rs(\fS[\cK_\cF^{\ge r}])\ge r$ for the set $\cK_\cF^{\ge r}=\{\vartheta:D^\infty(\vartheta\|\cF)\ge r\}$ and every $r$, and $\fS[\cK_\cF^{\ge r}]$ is the largest class of sources with this property among all classes closed under permutations (\zcref{lem:basic}(d)): every such class $\cC$ with $\Rs(\cC)\ge r$ satisfies $\cC\subseteq\fS[\cK_\cF^{\ge r}]$.
\end{theorem}

\begin{proof}
By \zcref{cor:compositestat}, Stein's lemma against $\cF$ is a task controlled by the de Finetti statistic $\hat D^*_n$ with symbol $D^\infty(\cdot\|\cF)$. So the formula is \zcref{thm:stat}(b); the minimum exists because the symbol is continuous. The last statement is \zcref{thm:stat}(e), where closure under permutations suffices because the success function is linear (\zcref{lem:linrobust}).
\end{proof}

This rate is attained by the tests of \zcref{thm:compositetest}, which do not depend on the source.

\subsection{Hypothesis testing with composite null hypotheses}\label{sec:doubly}

In the previous subsection, the null hypothesis was a class of sources, and a test had to succeed on each source separately. In the doubly composite version of Stein's lemma, the null hypothesis is a family of sets $\cA_n$ of states as well, for example the separable states, and the type~I error is the worst case over $\cA_n$. If the type~I error has to vanish, the worst case over the sets is controlled by the individual sources $\omega$ with $\omega_n\in\cA_n$ for all $n$: choosing for each $n$ a state of $\cA_n$ on which the test does worst gives such a source. So the results above apply, once we know the asymptotic de Finetti measures of these sources. If $\cA$ itself satisfies \zcref[noname]{F1}--\zcref[noname]{F5}, its own empirical relative entropy locates them. For every $\delta>0$, a state of $\cA_n$ gives a value at least $\delta$ of this statistic only with exponentially small probability, so the asymptotic de Finetti measures live on the states $\vartheta$ with $D^\infty(\vartheta\|\cA)=0$. If $D^\infty(\cdot\|\cA)$ is faithful, as for the separable states, these are the states of $\cA_1$, and the exponent becomes a minimum over single-site states of the null hypothesis.

\begin{corollary}[Doubly composite Stein's lemma]\label{cor:doubly}
Let $\cF=(\cF_n)_n$ and $\cA=(\cA_n)_n$ be two families of sets $\cF_n,\cA_n\subseteq\cD(\cH^{\otimes n})$ that both satisfy \zcref[noname]{F1}--\zcref[noname]{F5} of \zcref{def:alternative}; $\cF$ is the alternative hypothesis and $\cA$ the null hypothesis. With the regularised relative entropy $D^\infty$ of \zcref{def:alternative}, put
\[
\cK^0_\cA:=\{\vartheta\in\cD(\cH):D^\infty(\vartheta\|\cA)=0\},\qquad e_0:=\min_{\vartheta\in\cK^0_\cA}D^\infty(\vartheta\|\cF),\qquad e_1:=\min_{\vartheta\in\cA_1}D^\infty(\vartheta\|\cF),
\]
and $D(\cA_n\|\cF_n):=\inf_{\rho\in\cA_n,\,\sigma\in\cF_n}D(\rho\|\sigma)$. Then $\cA_1\subseteq\cK^0_\cA$, so $e_0\le e_1$, and:
\begin{enumerate}[label=(\alph*)]
\item \emph{Achievability.} Let $R<e_0$, and let $T_n$ be the projector of the event $\{\hat D^*_n\ge R\}$, where $\hat D^*_n$ is the empirical relative entropy against $\cF$ (\zcref{def:Dstar}). Then $\min_{\rho\in\cA_n}\Tr(T_n\rho)\to1$ and $\max_{\sigma\in\cF_n}\Tr(T_n\sigma)\le(n+1)^{d(d+1)}\,2^{-nR}$. The tests depend on $\cF$ and $R$, not on $\cA$.
\item \emph{Strong converse.} If $R>e_1$ and tests $0\le T_n\le\1$ satisfy $\max_{\sigma\in\cF_n}\Tr(T_n\sigma)\le2^{-nR}$ for large $n$, then $\min_{\rho\in\cA_n}\Tr(T_n\rho)\to0$.
\item \emph{Relative entropy between the hypotheses.}
\[
e_0\le\liminf_{n\to\infty}\tfrac1nD(\cA_n\|\cF_n)\le\limsup_{n\to\infty}\tfrac1nD(\cA_n\|\cF_n)\le e_1 .
\]
\end{enumerate}
Consequently, let $R_{\mathrm{van}}$ be the supremum of the exponents $R$ for which there are tests with $\max_{\sigma\in\cF_n}\Tr(T_n\sigma)\le2^{-nR}$ for large $n$ and vanishing type~I error, $1-\min_{\rho\in\cA_n}\Tr(T_n\rho)\to0$. For $\varepsilon\in(0,1)$ let $R_\varepsilon$ be the same supremum when the type~I error only has to be at most $\varepsilon$ for large $n$. Then
\[
e_0\le R_{\mathrm{van}}\le R_\varepsilon\le e_1\qquad\text{for every }\varepsilon\in(0,1).
\]
If $D^\infty(\cdot\|\cA)$ is faithful, i.e.\ positive on every state outside $\cA_1$ (equivalently, $\cK^0_\cA=\cA_1$), then $e_0=e_1$, so $R_{\mathrm{van}}$, all $R_\varepsilon$ and $\lim_n\frac1nD(\cA_n\|\cF_n)$ are equal to $\min_{\vartheta\in\cA_1}D^\infty(\vartheta\|\cF)$.
\end{corollary}

\begin{proof}
\emph{Preliminaries.} The sets $\cA_n$ are compact by \zcref[noname]{F1}, so the minima over $\cA_n$ exist. For $\vartheta\in\cA_1$ we have $\vartheta^{\otimes n}\in\cA_n$ by \zcref[noname]{F2}, so $D(\vartheta^{\otimes n}\|\cA_n)=0$ for all $n$ and $\vartheta\in\cK^0_\cA$. The functions $D^\infty(\cdot\|\cA)$ and $D^\infty(\cdot\|\cF)$ are continuous by \zcref[noname]{F4} and \zcref{lem:Dinf}(c), so $\cK^0_\cA$ is closed, and $\cA_1$ is closed by \zcref[noname]{F1}. Both sets are nonempty by \zcref[noname]{F3}, so the minima $e_0$ and $e_1$ exist. Let $N_n=\sum_{\lambda\in\Y_{n,d}}\dim U_\lambda\le(n+1)^{d(d+1)/2}$ be as in \zcref{prop:universal}.

\emph{Step 1: sources in $\cA$ are $\cK^0_\cA$-de Finetti.} Let $\omega$ be a source with $\omega_n\in\cA_n$ for all $n$. We apply \zcref{prop:transfer,lem:testbounds} to $\cA$ in place of $\cF$, which is possible because $\cA$ satisfies \zcref[noname]{F1}--\zcref[noname]{F5}. Let $\hat D^*_{\cA,n}$ be the empirical relative entropy against $\cA$, and let $Y_n$ be the joint outcome of weak Schur sampling and of $-\frac1n\log\sigma^*_{\cA,n}$, for universal states $\sigma^*_{\cA,n}$ of $\cA$. By \zcref{prop:transfer}, $Y_n$ has the transfer property with symbol $z_\cA(\vartheta)=(\spec^\downarrow\vartheta,S(\vartheta)+D^\infty(\vartheta\|\cA))$. With the continuous function $f(x,e):=e-H(x)$ we have $f(Y_n)=\hat D^*_{\cA,n}$ and $f(z_\cA(\vartheta))=D^\infty(\vartheta\|\cA)$, which is nonnegative by \zcref{lem:Dinf}(a). So $\{\vartheta:f(z_\cA(\vartheta))\le0\}=\cK^0_\cA$, and by \zcref{lem:localmoments}(b) it suffices to show that $\Prob_{\omega_n}[\hat D^*_{\cA,n}>\delta]\to0$ for every $\delta>0$. Since $\omega_n\in\cA_n$, \zcref{lem:testbounds}(a) for $\cA$ with $R=\delta$ gives $\Prob_{\omega_n}[\hat D^*_{\cA,n}\ge\delta]\le N_n^2\,2^{-n\delta}\to0$. Hence $\omega\in\fS[\cK^0_\cA]$.

\emph{Step 2: proof of (a).} The bound on $\Tr(T_n\sigma)$ is \zcref{thm:compositetest}(a). For each $n$ choose $\omega_n\in\cA_n$ with $\Tr(T_n\omega_n)=\min_{\rho\in\cA_n}\Tr(T_n\rho)$. By Step~1, the source $\omega$ lies in $\fS[\cK^0_\cA]$. By the definition of $e_0$, $\cK^0_\cA\subseteq\cK_\cF^{\ge e_0}=\{\vartheta:D^\infty(\vartheta\|\cF)\ge e_0\}$, so $\omega\in\fS[\cK_\cF^{\ge e_0}]$ by \zcref{lem:basic}(a). Since $R<e_0$, \zcref{thm:compositetest}(c) with $r=e_0$ gives $\min_{\rho\in\cA_n}\Tr(T_n\rho)=\Tr(T_n\omega_n)\to1$.

\emph{Step 3: proof of (b).} Let $\vartheta\in\cA_1$ attain $e_1$. Then $\vartheta^{\otimes n}\in\cA_n$, and $\Tr(T_n\vartheta^{\otimes n})\to0$ by the strong converse of \zcref{cor:gsl}(b), applied to $\cF$. Hence $\min_{\rho\in\cA_n}\Tr(T_n\rho)\le\Tr(T_n\vartheta^{\otimes n})\to0$.

\emph{Step 4: proof of (c).} Upper bound: with $\vartheta$ as in Step~3, $\frac1nD(\cA_n\|\cF_n)\le\frac1nD(\vartheta^{\otimes n}\|\cF_n)\to D^\infty(\vartheta\|\cF)=e_1$. Lower bound: since $D(\cA_n\|\cF_n)\ge0$, there is nothing to show if $e_0=0$, so let $0<R<e_0$, let $T_n$ be the tests of (a), and $\varepsilon_n:=1-\min_{\rho\in\cA_n}\Tr(T_n\rho)\to0$. Let $\rho\in\cA_n$ and $\sigma\in\cF_n$, and put $p:=\Tr(T_n\rho)\ge1-\varepsilon_n$ and $q:=\Tr(T_n\sigma)\le N_n^2\,2^{-nR}$ (\zcref{lem:testbounds}(a)). The relative entropy does not increase under the measurement $\{T_n,\1-T_n\}$, so
\[
D(\rho\|\sigma)\ge p\log\frac pq+(1-p)\log\frac{1-p}{1-q}\ge p\log\frac1q-h_2(p)\ge(1-\varepsilon_n)\big(nR-2\log N_n\big)-1
\]
for large $n$. In the second step we dropped $(1-p)\log\frac1{1-q}\ge0$, and in the third we used $h_2(p)\le1$ and $\log\frac1q\ge nR-2\log N_n\ge0$; if $q=0$, then $D(\rho\|\sigma)=\infty$. Dividing by $n$ and taking the infimum over $\rho$ and $\sigma$ gives $\liminf_n\frac1nD(\cA_n\|\cF_n)\ge R$, for every $R<e_0$.

\emph{The exponents.} By (a), with $R'<R<e_0$ to absorb the polynomial factor, every exponent below $e_0$ is achievable with vanishing type~I error, so $e_0\le R_{\mathrm{van}}$. A type~I error that vanishes is at most $\varepsilon$ for large $n$, so the tests allowed for $R_{\mathrm{van}}$ are also allowed for $R_\varepsilon$, and $R_{\mathrm{van}}\le R_\varepsilon$. By (b), at every exponent above $e_1$ the type~I error tends to $1$, so it does not stay below any $\varepsilon<1$, and $R_\varepsilon\le e_1$. If $\cK^0_\cA=\cA_1$, then $e_0=e_1$ by definition, and the limit is (c).
\end{proof}

\paragraph{Faithfulness.} Faithfulness is a genuine condition. For the separable states of a bipartite system $\cH=\cH_A\otimes\cH_B$ it holds: $D^\infty(\vartheta\|\mathrm{SEP})>0$ for every entangled $\vartheta$ \cite{brandao_generalization_2010}. Lami, Berta and Regula give a classical family that satisfies the axioms of Brand\~ao and Plenio, hence \zcref[noname]{F1}--\zcref[noname]{F5}, but is not faithful \cite[Suppl.~Note~E.2]{lami_asymptotic_2024}.

\paragraph{A generalised quantum Sanov theorem.} For the simple alternative hypothesis $\cF_n=\{\sigma^{\otimes n}\}$ with $\sigma>0$ we have $D^\infty(\vartheta\|\cF)=D(\vartheta\|\sigma)$, and \zcref{cor:doubly} becomes a generalised quantum Sanov theorem: if $\cA$ satisfies the axioms of Brand\~ao and Plenio and $D^\infty(\cdot\|\cA)$ is faithful, then the exponent for testing $\cA_n$ against $\sigma^{\otimes n}$ is the single-letter quantity $\min_{\vartheta\in\cA_1}D(\vartheta\|\sigma)$, for every fixed type~I error. For the separable states this is \cite[Thm.~2 and Cor.~15]{lami_asymptotic_2024}. In general, \cite[Thm.~14]{lami_asymptotic_2024} proves it for every state $\sigma$ under an additional axiom on $\cA$ (Axiom~$6'$ there), a compatibility condition between $\cA$ and a tomographically complete family of measurements, which implies faithfulness by an argument of Piani, as they explain. With faithfulness alone (their Axiom~6) they prove it for families of probability distributions \cite[Thm.~8]{lami_asymptotic_2024}, and they remark that faithfulness does not seem to suffice in the quantum case. \zcref{cor:doubly} shows that it does suffice when $\sigma$ has full rank.

\paragraph{Other doubly composite results.} Both hypotheses are composite also in \cite[Thm.~32]{fang_generalized_2025}, where the authors make an additional assumption on the families, namely that their polar sets are closed under tensor products (condition (A.4) of their Assumption~24). Under this assumption they show that the Stein exponent is $\lim_n\frac1nD(\cA_n\|\cF_n)$ for every fixed type~I error, and additionally obtain explicit convergence guarantees for this limit \cite[Thm.~25]{fang_generalized_2025}. This assumption on the polar sets is a real restriction since for example it is not satisfied by the separable states \cite[Sec.~4]{fang_generalized_2025}. Where both results apply and $D^\infty(\cdot\|\cA)$ is faithful, \zcref{cor:doubly} shows that this limit is a minimum over single-site states of the null hypothesis. In \cite[Thm.~1]{lami_generalised_2025} the null hypothesis satisfies compatibility axioms (Axioms~Q.I--Q.IV there) that hold for the separable states, and the alternative hypothesis is composite i.i.d.\ or arbitrarily varying, i.e.\ it consists of the states $\sigma^{\otimes n}$, or $\sigma_1\otimes\dots\otimes\sigma_n$, with $\sigma,\sigma_i$ in a fixed closed set of single-site states. This includes the simple alternative hypothesis above, but not the separable states. Null hypotheses built from a fixed set $\cR_1$ of single-site states, against alternative hypotheses with stability conditions as in \zcref{def:alternative}, were treated in the following works: compound i.i.d.\ ones, mixtures of $\vartheta^{\otimes n}$ with $\vartheta\in\cR_1$, in \cite[Thm.~1]{lami_universal_2026} and \cite[Thm.~16]{girardi_generalised_2026}, and arbitrarily varying ones in \cite[Thm.~21]{girardi_generalised_2026}. Compound i.i.d.\ null hypotheses violate \zcref[noname]{F2} in general, so they are not covered by \zcref{cor:doubly}, but with vanishing type~I error they are covered by \zcref{thm:compositestein} and the reduction to sources described before \zcref{cor:doubly}: a source with $\omega_n$ in the convex hull of $\{\vartheta^{\otimes n}:\vartheta\in\cR_1\}$ lies in $\fS[\bar\cR_1]$, for the closure $\bar\cR_1$ of $\cR_1$.
% lami_asymptotic_2024: Thm. 2, Cor. 15 (every epsilon, for SEP), Thm. 14 (Axioms 1-5 and 6'), Thm. 8 (classical, Axioms 1-6), Axiom 6 (Suppl. Note B.1 and the main text after Thm. 2, where the remark that it does not seem to suffice quantumly is made) and the classical counterexample of Suppl. Note E.2 checked in arXiv:2408.07067v3 (the PDF in references-pdf).
% fang_generalized_2025: Thm. 25 (explicit bounds), Thm. 32, Assumption 24 with the polar condition (A.4), and the remark after Table 2 (Sec. 4) that the separable states do not satisfy (A.4), checked in arXiv:2411.04035v4; the numbers are the same in the published version (CMP 407, 208, 2026; the PDF in references-pdf).
% lami_generalised_2025: Thm. 1 and Axioms Q.I-Q.IV checked in arXiv:2510.06340v1 (the PDF in references-pdf).
% girardi_generalised_2026: Thm. 16 (compound i.i.d. null) and Thm. 21 (arbitrarily varying null, alternative satisfying their Assumption 9, i.e. F1, F2, F4, and closed under the permutation twirl) checked in arXiv:2609.17309 (the PDF in references-pdf).

\subsection{Resource distillation under resource non-generating maps}\label{sec:golden}

A resource theory singles out a set of \emph{free states}, which can be prepared at no cost, and a set of free operations, which cannot create a resource, i.e.\ map free states to free states; the states that are not free are the resources. Examples are entanglement, whose free states are the separable states, coherence, whose free states are the states that are diagonal in a fixed basis, and thermodynamics at a fixed temperature, whose only free state is the Gibbs state. A basic task is \emph{distillation}: to convert $n$ copies of a given state by free operations into a standard resource state that is as large as possible, for example into a maximally entangled state $\Phi_K$ with $K$ as large as possible. The largest choice of free operations consists of all maps that send free states to free states, the \emph{resource non-generating} maps; for entanglement, these are the non-entangling maps of Brand\~ao and Plenio \cite[Def.~II.1]{brandao_reversible_2010}.

Under resource non-generating maps, distillation is the operational twin of composite Stein's lemma, with the free states as the alternative hypothesis $\cF$. For entanglement, a non-entangling map, followed by the projection onto $\Phi_K$, is a test that accepts every separable state with probability at most $1/K$, because a separable state has overlap at most $1/K$ with $\Phi_K$. Conversely, a test with this property can often be turned into such a map: measure the test, and prepare $\Phi_K$ if it accepts and a suitable free state otherwise. For entanglement, this is the measure-and-prepare map of \cite[Eq.~(15)]{lami_universal_2026}; \zcref{def:MP,lem:MP} below extend it to other resource theories and give conditions under which it works. Under these conditions, distillation is essentially equivalent to hypothesis testing against the free states, and the statistic $\hat D^*_n$ controls it (\zcref{prop:golden}).

For entanglement and i.i.d.\ sources $\rho^{\otimes n}$, the optimal rate of distillation under non-entangling maps is the regularised relative entropy of entanglement $D^\infty(\rho\|\mathrm{SEP})$ \cite[Prop.~IV.4]{brandao_reversible_2010}, with $D^\infty$ as in \zcref{def:alternative}. For general resource theories, Brand\~ao and Gour showed that, under five postulates on the free states, the regularised relative entropy to the free states determines the optimal rates of all asymptotic conversions between i.i.d.\ sources, for maps that are only \emph{asymptotically} resource non-generating, i.e.\ may create an amount of resource that vanishes as $n\to\infty$ \cite[Thm.~1]{brandao_reversible_2015}. Both proofs rest on the generalised quantum Stein's lemma, which is now established \cite[Thm.~1]{hayashi_generalized_2025}, \cite[Thm.~1]{lami_solution_2025} (\zcref{sec:composite}). Exactly resource non-generating maps suffice whenever the measure-and-prepare construction above gives such maps; a one-shot version of it for general convex resource theories is in the proof of \cite[Thm.~1]{regula_benchmarking_2020}. For the golden units defined below, under the condition of \zcref{def:MP} and the stability conditions \zcref[noname]{F4} and \zcref[noname]{F5}, the i.i.d.\ rate is again $D^\infty(\vartheta\|\cF)$ (\zcref{prop:golden} and \zcref{thm:stat}(b)). We now make this precise for a class of target states that is modelled on the maximally entangled states $\Phi_K$ on $\mathbb C^K\otimes\mathbb C^K$. These come in every size $K$, and two properties connect them to the separable states: no separable state has overlap larger than $\frac1K$ with $\Phi_K$, and some separable state contains $\Phi_K$ with weight $\frac1K$. A golden unit is a family of states with the same two properties relative to the free states.
% brandao_reversible_2010: Def. II.1 and Prop. IV.4 (distillation under exactly non-entangling maps; the text before it says that no generation of entanglement is needed) checked in arXiv:0710.5827v3; the numbers are the same in the published version (the PDF in references-pdf). Prop. IV.4 uses their generalised Stein's lemma (Eq. (7) there).
% brandao_reversible_2015: Thm. 1 and Def. 1 (asymptotically resource non-generating maps, defined via the robustness) checked in arXiv:1502.03149v2; the numbers are the same in the published version (the PDF in references-pdf).
% regula_benchmarking_2020: Thm. 1 and the map Eq. (9) in its proof (exactly resource non-generating, under a condition on the standard robustness) checked in arXiv:1909.11677v3; the numbers are the same in the published version (the PDF in references-pdf).

\begin{definition}[Golden units and their distillation]\label{def:golden}
A \emph{golden unit} consists of, for each integer $K\ge1$, a finite-dimensional space $\cH'_K$, a closed convex set $\cF'_K$ of states on $\cH'_K$ (the free states of the output) and a pure state $\phi_K$ on $\cH'_K$, with $\cH'_1=\mathbb C$, such that:
\begin{enumerate}[label=(G\arabic*)]
\item\label{G1} $\bra{\phi_K}\tau\ket{\phi_K}\le1/K$ for every $\tau\in\cF'_K$;
\item\label{G2} there is $\sigma_K\in\cF'_K$ with $\phi_K\le K\sigma_K$.
\end{enumerate}
Let $\cF$ be an alternative hypothesis on $\cH$ (\zcref{def:alternative}). \emph{Distillation of the golden unit from $\cF$} is the task (\zcref{def:task}) whose protocols on $n$ sites are pairs $(K,\cN)$ of an integer $K\ge1$, the size of the unit, and a channel $\cN$ from $\cH^{\otimes n}$ to $\cH'_K$ that is \emph{resource non-generating}, $\cN(\cF_n)\subseteq\cF'_K$. The rate is $\frac1n\log K$ and the success function is $s(\xi):=\bra{\phi_K}\cN(\xi)\ket{\phi_K}$, which is linear.
\end{definition}

The success function is the fidelity with the target, so $s\to1$ is the usual error criterion. Condition \zcref[noname]{G1} says that free states are far from the unit, and \zcref[noname]{G2} that the unit is not too far from them: together they say that $\log K$ is both the max-relative entropy of $\phi_K$ with respect to $\cF'_K$ and minus the logarithm of its largest overlap with a free state (for a pure state the latter is never larger than the former). Pure states for which these two quantities agree are the \emph{golden states} of \cite[Thm.~4 and the text after it]{regula_benchmarking_2020}, where they are in addition required to maximise the max-relative entropy among all states of their dimension; we do not need this. Condition \zcref[noname]{G1} is what makes a distillation protocol a test against the free states, and \zcref[noname]{G2} is what lets a test be turned back into a protocol. For $K=1$ the output space $\cH'_1=\mathbb C$ is trivial, so there is always a protocol that distils nothing and succeeds with certainty.

Measuring a test and preparing $\phi_K$ whenever it accepts turns free states into resources, unless another state is sometimes prepared instead, such that the output is free for every free input. We ask as a property that this is possible.

\begin{definition}[Measure-and-prepare property]\label{def:MP}
An alternative hypothesis $\cF$ and a golden unit (\zcref{def:golden}) have the \emph{measure-and-prepare property} if for all $n$, all integers $K\ge2$, every $\varepsilon\in(0,1]$ and every operator $0\le T\le\1$ on $\cH^{\otimes n}$ with $\Tr(T\sigma)\le\varepsilon/K$ for all $\sigma\in\cF_n$, there is a completely positive map $\cN$ from $\cH^{\otimes n}$ to $\cH'_K$ such that $\cN(\sigma)$ is a non-negative multiple of a state in $\cF'_K$ for every $\sigma\in\cF_n$, and for every state $\xi$
\[
\bra{\phi_K}\cN(\xi)\ket{\phi_K}\ge\Tr(T\xi)\qquad\text{and}\qquad\Tr\cN(\xi)\le\Tr(T\xi)+\varepsilon .
\]
\end{definition}

The map $\cN$ does not have to preserve the trace: in the variable-rate protocols of \zcref{sec:report} it describes one of several outcomes, and the second inequality says that this outcome is at most slightly more likely than acceptance by the test (see the discussion after \zcref{lem:MP}).

\begin{lemma}[Three sufficient conditions]\label{lem:MP}
For $K\ge2$ let $\tau_K:=(K\sigma_K-\phi_K)/(K-1)$, which is a state by \zcref[noname]{G2}. The measure-and-prepare property holds in each of the following cases:
\begin{enumerate}[label=(\alph*)]
\item $\tau_K\in\cF'_K$ for every $K\ge2$;
\item each $\cF_n$ is the set of states fixed by a channel $\cE_n$ on $\cH^{\otimes n}$ that is idempotent, unital, and self-adjoint for the Hilbert--Schmidt inner product;
\item each $\cF_n$ consists of a single state.
\end{enumerate}
\end{lemma}

\begin{proof}
In each case we take $\cN(X):=\Tr(TX)\,\phi_K+\Tr(SX)\,\tau_K$ for an operator $0\le S\le\varepsilon\1$. Then the two inequalities of \zcref{def:MP} hold, and it remains to check that $\cN(\sigma)$ is a multiple of a free state for $\sigma\in\cF_n$. Put $a:=\Tr(T\sigma)\le\varepsilon/K$ and $b:=\Tr(S\sigma)$. Since $\phi_K+(K-1)\tau_K=K\sigma_K$,
\[
\cN(\sigma)=a\,\phi_K+b\,\tau_K=aK\,\sigma_K+\big(b-(K-1)a\big)\tau_K .
\]

(a) Take $S:=\varepsilon\1$. Then $b=\varepsilon\ge(K-1)a$, and $\sigma_K$ and $\tau_K$ are free, so $\cN(\sigma)$ is a multiple of a free state by convexity.

(b) Take $S:=(K-1)\cE_n(T)$. For a unit eigenvector $v$ of $\cE_n(T)$ for its largest eigenvalue, the state $\cE_n(\proj v)$ is free, so $\norm{\cE_n(T)}_\infty=\Tr(T\,\cE_n(\proj v))\le\varepsilon/K$ and $S\le\varepsilon\1$. Since $\cE_n(\sigma)=\sigma$, we have $b=(K-1)\Tr(T\,\cE_n(\sigma))=(K-1)a$, and $\cN(\sigma)=aK\sigma_K$.

(c) Let $\cF_n=\{\gamma_n\}$ and take $S:=(K-1)\Tr(T\gamma_n)\1\le\varepsilon\1$. Again $b=(K-1)a$.
\end{proof}

Case (a) covers entanglement, case (b) coherence, and case (c) thermodynamics (see the examples below). In all three cases the map prepares $\phi_K$ if the test accepts, and $\tau_K$ with an additional probability of at most $\varepsilon$, chosen such that the output on free states is a multiple of a free state. The channels $X\mapsto\Tr(TX)\,\phi_K+\Tr((\1-T)X)\,\tau$ in \cite[Eq.~(15)]{lami_universal_2026} (for entanglement, with $\tau=\tau_K$) and in the proof of \cite[Thm.~1]{regula_benchmarking_2020}, Eq.~(9) there, rest on the same idea, but prepare the second state whenever the test rejects. For protocols of fixed rate, channels of this form would be enough. We deviate from them because of the variable-rate protocols of \zcref{sec:report}. There, every outcome has its own test $T$ and its own map $\cN$, and on a state $\xi$ it occurs with probability $\Tr\cN(\xi)$. These probabilities have to add up to $1$. The acceptance probabilities $\Tr(T\xi)$ of the tests already do, so $\Tr\cN(\xi)$ must not be much larger than $\Tr(T\xi)$. If $\cN$ were a channel, it would be $1$ for every outcome.

\begin{proposition}[Distillation of golden units is controlled by $\hat D^*_n$]\label{prop:golden}
Let $\cF$ be an alternative hypothesis satisfying \zcref[noname]{F4} and \zcref[noname]{F5}, let $\hat D^*_n$ be its empirical relative entropy and $N_n$ as in \zcref{def:Dstar}, and consider distillation of a golden unit from $\cF$ (\zcref{def:golden}). Let $c_d=\frac{(d-1)(d+2)}2$.
\begin{enumerate}[label=(\alph*)]
\item \emph{Converse.} For every $n$, every protocol $(K,\cN)$ with $\frac1n\log K\ge R$, every permutation-invariant state $\xi$ on $\cH^{\otimes n}$ and every $\delta>0$,
\[
\Prob_\xi[\hat D^*_n<R-\delta]\le1-s_{(K,\cN)}(\xi)+2(n+d)^{c_d/2}\,2^{-n\delta/2}.
\]
\item \emph{Achievability.} Suppose the measure-and-prepare property holds (\zcref{def:MP}), and let $r>0$. Then for all large $n$ there are protocols $(K_n,\cN_n)$ with $\frac1n\log K_n\ge r-\frac1n\log(2nN_n^2)$ such that for every state $\xi$
\[
1-s_{(K_n,\cN_n)}(\xi)\le\Prob_\xi[\hat D^*_n<r]+\tfrac1n .
\]
\end{enumerate}
Consequently, under the measure-and-prepare property, distillation of the golden unit is controlled (\zcref{def:stat}) by the statistic $\hat D^*_n$ of \zcref{lem:dstar} with symbol $D^\infty(\cdot\|\cF)$ and $c=1$, its success function is linear, and all conclusions of \zcref{thm:stat} hold.
\end{proposition}

\begin{proof}
(a) Let $X:=\cN^*(\phi_K)$, so that $0\le X\le\1$ and $s(\xi)=\Tr(X\xi)$. For $\sigma\in\cF_n$ the state $\cN(\sigma)$ is free, so $\Tr(X\sigma)\le\frac1K\le2^{-nR}$ by \zcref[noname]{G1}. So $X$ is a test with $\max_{\sigma\in\cF_n}\Tr(X\sigma)\le2^{-nR}$, and the claim is \zcref{lem:testbounds}(b).

(b) Let $K:=K_n:=\lfloor2^{nr}/(nN_n^2)\rfloor$, which is at least $2$ for large $n$, and let $T_n$ be the projector of the event $\{\hat D^*_n\ge r\}$. By \zcref{lem:testbounds}(a), $\Tr(T_n\sigma)\le N_n^2\,2^{-nr}\le\frac1{nK}$ for every $\sigma\in\cF_n$. Let $\cN$ be the map of \zcref{def:MP} for $T_n$ and $\varepsilon=\frac1n$, and put $q:=(1+\frac1n)^{-1}$. Then $q\Tr\cN(\xi)\le1$ for every state $\xi$, so $\cN_n(X):=q\,\cN(X)+(\Tr X-q\Tr\cN(X))\,\sigma_K$ is a channel. It is resource non-generating by convexity, and $s(\xi)\ge q\Tr(T_n\xi)\ge\Prob_\xi[\hat D^*_n\ge r]-\frac1n$.

$(\hat D^*_n,D^\infty(\cdot\|\cF))$ is a de Finetti statistic by \zcref{lem:dstar}. \zcref[noname]{St2} is (a), with $1-s\le(1-s)^{1/2}$. For \zcref[noname]{St1} at a level $r$ and loss $\delta>0$: if $r\le\delta$, the trivial protocol $K=1$ has rate $0\ge r-\delta$ and its success function is constantly $1$; if $r>\delta$, (b) gives, for large $n$, rate at least $r-\delta$ and failure at most $\Prob_\xi[\hat D^*_n<r]+\frac1n$.
\end{proof}

So for every $r$ the de Finetti class $\fS[\cK_\cF^{\ge r}]$ is the largest class of sources achievable at rate $r$ among all classes closed under permutations, for every rate below $r$ one measure-and-prepare protocol serves the whole class, and a permutation-invariant source has optimal rate $r^*_\cF(\omega)$ of \zcref{cor:compositestat}. For entanglement under non-entangling operations, universal distillation from i.i.d.\ sources at the rate $D^\infty(\cdot\|\mathrm{SEP})$ was obtained in \cite[Eq.~(19)]{lami_universal_2026}, under the hypotheses of \cite[Thm.~2]{lami_universal_2026}. The proof also shows that distillation and Stein's lemma against $\cF$ are interconvertible protocol by protocol, so these conclusions could be read off from \zcref{thm:compositestein,cor:compositestat} as well; what the statistic adds is one explicit protocol for all de Finetti classes.

\paragraph{Entanglement under non-entangling maps.} Let $\cH=\cH_A\otimes\cH_B$ and let $\cF_n$ be the separable states of $A^n{:}B^n$, an alternative hypothesis satisfying \zcref[noname]{F4} and \zcref[noname]{F5}. The golden unit is $\Phi_K$ on $\mathbb C^K\otimes\mathbb C^K$, with the separable states as $\cF'_K$; the resource non-generating maps are the separability-preserving (also called non-entangling) maps. For unit vectors $a,b\in\mathbb C^K$, $|\langle\Phi_K|a\otimes b\rangle|^2=\frac1K|\sum_ia_ib_i|^2\le\frac1K$ by the Cauchy--Schwarz inequality, which gives \zcref[noname]{G1}. Let $\rho_p:=p\Phi_K+(1-p)(\1-\Phi_K)/(K^2-1)$. The twirl over $U\otimes\bar U$ maps every state $X$ to $\rho_p$ with $p=\bra{\Phi_K}X\ket{\Phi_K}$ and preserves separability; applied to the product states $\ket{00}$ and $\ket{01}$ it shows that $\rho_{1/K}$ and $\rho_0$ are separable. Since $K\rho_{1/K}=\frac K{K+1}\Phi_K+\frac1{K+1}\1\ge\Phi_K$, \zcref[noname]{G2} holds with $\sigma_K=\rho_{1/K}$, and $\tau_K=\rho_0$ is separable, so \zcref{lem:MP}(a) applies. The rate is the regularised relative entropy of entanglement $D^\infty(\cdot\|\mathrm{SEP})$. Under two-way LOCC, by contrast, the i.i.d.\ rate is the distillable entanglement $E_D$, and we know of no statistic that controls the task.

\paragraph{Coherence under maximally incoherent operations.} Fix an orthonormal basis $\{\ket i\}$ of $\cH$, let $\Delta$ be the dephasing in it, and let $\cF_n$ be the incoherent states, i.e.\ the states fixed by $\Delta^{\otimes n}$, an alternative hypothesis satisfying \zcref[noname]{F4} and \zcref[noname]{F5} with $\sfull=\1/d$. The resource non-generating maps here are called maximally incoherent operations, and the golden unit is the pure state $\psi_K$ of the vector $\ket{\psi_K}=K^{-1/2}\sum_{i=1}^K\ket i$. We also write the incoherent states of $\mathbb C^K$ as $\cF'_K$. Every incoherent $\tau$ has $\bra{\psi_K}\tau\ket{\psi_K}=\frac1K$, and $\proj{\psi_K}\le K\cdot\frac{\1}K$, so \zcref[noname]{G1} and \zcref[noname]{G2} hold with $\sigma_K=\1/K$. The channel $\Delta^{\otimes n}$ is idempotent, unital and self-adjoint, so \zcref{lem:MP}(b) applies. Since $\log\sigma$ is diagonal for incoherent $\sigma$, $D(\rho\|\sigma)=D(\rho\|\Delta^{\otimes n}(\rho))+D(\Delta^{\otimes n}(\rho)\|\sigma)$, so the rate is the relative entropy of coherence $D^\infty(\vartheta\|\cF)=S(\Delta(\vartheta))-S(\vartheta)$. This is the known i.i.d.\ rate of coherence distillation under maximally incoherent operations \cite[Thm.~3 and p.~5]{regula_one-shot_2018}.

Here the universal state is explicit: with $\Pi_t$ the projector onto the basis strings of type $t$ and $\mathcal T_n$ the set of types, the state $\sigma^\circ_n:=\frac1{|\mathcal T_n|}\sum_{t\in\mathcal T_n}\Pi_t/\Tr\Pi_t$ is incoherent, permutation invariant and of full rank, and $\Tw_n(\sigma)\le|\mathcal T_n|\sigma^\circ_n\le N_n\sigma^\circ_n$ for incoherent $\sigma$. The first inequality holds because the twirl of a diagonal state is a mixture of the states $\Pi_t/\Tr\Pi_t$. For the second, each type $t$ is a weight of the irreducible representation $U_\lambda$ for the diagram $\lambda$ obtained by sorting $nt$, so $|\mathcal T_n|\le\sum_\lambda\dim U_\lambda=N_n$. These are universal states in the sense of \zcref{def:Dstar}, and with them $\hat D^*_n=H(\mathbf t_n)-H(\Lambda_n/n)+O(\frac{\log n}n)$, where $\mathbf t_n$ is the type of the basis string, measured jointly with $\Lambda_n$: the universal protocol compares the entropy of the type in the incoherent basis with the Schur entropy.

The channel $\cN_n$ in the proof of \zcref{prop:golden}(b), constructed from the map $\cN$ of \zcref{lem:MP}(b), even commutes with the dephasing, because $\Delta\circ\cN_n$ and $\cN_n\circ\Delta^{\otimes n}$ both equal $X\mapsto\Tr(X)\,\1/K$. For the first, note that $\psi_K$, $\tau_K=(\1-\psi_K)/(K-1)$ and $\sigma_K=\1/K$ all have the diagonal $\1/K$. For the second, $\cN(\Delta^{\otimes n}(X))=\Tr(\Delta^{\otimes n}(T)X)\,(\psi_K+(K-1)\tau_K)$ is a multiple of $\psi_K+(K-1)\tau_K=\1$. Channels that commute with the dephasing are called \emph{dephasing-covariant incoherent operations} \cite[p.~2]{regula_one-shot_2018}. They map incoherent states to incoherent states, so the converse bound of \zcref{prop:golden}(a) holds for them, and the conclusions of \zcref{prop:golden} remain true if only these operations are allowed. (This concerns protocols of fixed rate; the variable-rate protocols of \zcref{sec:report} are not dephasing-covariant in general.)
% regula_one-shot_2018: p. 2 (definition of DIO) and p. 5 (the rate C_r under MIO and DIO, stated just before the conclusions as a consequence of Thm. 3) checked in the published version, the PDF in references-pdf, which has no numbered sections.

\paragraph{Work extraction under Gibbs-preserving maps.} Let $\gamma>0$ be a Gibbs state and $\cF_n=\{\gamma^{\otimes n}\}$. The resource non-generating maps are the Gibbs-preserving maps, and a golden unit is $\phi_K=\proj0$ on $\mathbb C^K$ with $\cF'_K=\{\1/K\}$, which satisfies \zcref[noname]{G1} and \zcref[noname]{G2} with equality. \zcref{lem:MP}(c) applies, $\sigma^*_n=\gamma^{\otimes n}$, $\hat D^*_n$ is the empirical relative entropy of \zcref{thm:stein} with $\sigma=\gamma$, and the rate $D(\vartheta\|\gamma)$ is the free energy difference in units of $k_BT\ln2$: a distilled unit $\proj0$ on $\mathbb C^K$ is a pure state of a system with trivial Hamiltonian, from which work $k_BT\ln K$ can be drawn. For i.i.d.\ sources this task is the distillation of bits of asymmetric distinguishability from the pair $(\vartheta,\gamma)$, whose optimal rate is $D(\vartheta\|\gamma)$ \cite[Eqs.~(43), (54) and (56)]{wang_resource_2019}. Here the statistic has local moments (\zcref{lem:schur}), so the transfer argument of \zcref{sec:composite} is not needed. For $\gamma=\1/d$ the Gibbs-preserving maps are the channels that send $\1/d^n$ to $\1/K$, and the rate $\log d-S(\vartheta)$ is that of purity distillation (\zcref{sec:purity}).
% wang_resource_2019: Eqs. (43) (one-shot distillation with N(sigma) = pi_M exactly and normalised trace distance), (54) and (56) checked in arXiv:1905.11629v3; the numbers are the same in the published version (the PDF in references-pdf).

\section{Sufficient conditions for membership in a de Finetti class}\label{sec:channels}

Membership in a de Finetti class $\fS[\cK]$ is a statement about the asymptotic de Finetti measures of a source, which may be hard to compute. For the tasks of \zcref{sec:tasks}, \zcref{cor:taskstats} reduces it to the behaviour of a statistic, which is a concrete but unfamiliar measurement. In this section we give sufficient conditions in terms of more familiar objects: the almost i.i.d.\ property of the source after a fixed channel has been applied to every site (\emph{certifying channels}), and the concentration of a single one-site observable (\emph{$K$-typicality}). For compression, for example, it suffices that the source, dephased in an eigenbasis of $\rho$, is weakly almost i.i.d.\ along $\rho$. These conditions are convenient, but they certify in general only part of the class $\fS[\cK]$; this is illustrated in the examples in \zcref{sec:examples} at the end.

\subsection{Certifying channels}\label{sec:certifying}

Suppose that applying a fixed channel $\Phi$ to every site of a source $\omega$ gives a source that is, after averaging over permutations, weakly almost i.i.d.\ along a state $\rho$. If $\omega$ is made of the single-site states $\vartheta$, in the sense of its de Finetti measures, then the new source is made of the states $\Phi(\vartheta)$, so $\Phi(\vartheta)=\rho$ for all of them. Hence, if every state that $\Phi$ maps to $\rho$ lies in $\cK$, then $\omega\in\fS[\cK]$, and we do not have to compute the de Finetti measures of $\omega$.

\begin{definition}[$\Phi$-weakly almost i.i.d.\ sources]\label{def:phiuw}
Let $\Phi$ be a channel on $\cH$ and $\rho\in\cD(\cH)$. Given a source $\omega$, it is \emph{$\Phi$-weakly almost i.i.d.\ along $\rho$} if $(\Tw_n(\Phi^{\otimes n}(\omega_n)))_n$ is weakly almost i.i.d.\ along $\rho$ (\zcref{def:waiid}). By \zcref{lem:twosite}, it suffices to check this on $k=2$ sites, i.e.\ that $\norm{\Phi^{\otimes2}(\bom_{n,[2]})-\rho^{\otimes2}}_1\to0$.
\end{definition}

The definition includes the permutation average: for $\Phi=\mathrm{id}$, it gives the \emph{permuted} weakly almost i.i.d.\ sources of \zcref{def:waiid}(b), not the smaller class of \zcref{def:waiid}(a).

\begin{lemma}[$\Phi$-weakly almost i.i.d.\ sources form a de Finetti class]\label{lem:phiuw}
Given a source $\omega$, a channel $\Phi$ and $\rho\in\cD(\cH)$: $\omega$ is $\Phi$-weakly almost i.i.d.\ along $\rho$ iff $\omega\in\fS[\Phi^{-1}(\rho)]$, where $\Phi^{-1}(\rho):=\{\vartheta\in\cD(\cH):\Phi(\vartheta)=\rho\}$.
\end{lemma}

\begin{proof}
The permutation-averaged source of $\Phi(\omega):=(\Phi^{\otimes n}(\omega_n))_n$ is $(\Tw_n(\Phi^{\otimes n}(\omega_n)))_n$. By \zcref{def:phiuw} and \zcref{lem:basic}(b), $\omega$ is $\Phi$-weakly almost i.i.d.\ along $\rho$ iff $\Phi(\omega)\in\fS[\{\rho\}]$, which by \zcref{lem:pushforward}(c) holds iff $\omega\in\fS[\Phi^{-1}(\rho)]$.
\end{proof}

We use this for the sets $\cK$ that belong to our tasks.

\begin{definition}[Certifying channels]\label{def:certifying}
Let $\cK$ be one of the sets $\cK_S(\rho)$, $\cK_D(\rho\|\sigma)$, $\cK_{A|B}(\rho)$ of \zcref{def:targets}. A channel $\Phi$ is \emph{certifying} for $\cK$ along $\rho$ if $\Phi^{-1}(\rho)\subseteq\cK$.
\end{definition}

By \zcref{lem:basic,lem:phiuw}, $\Phi$ is certifying iff every $\Phi$-weakly almost i.i.d.\ source along $\rho$ lies in $\fS[\cK]$: ``only if'' is \zcref{lem:basic}(a), and ``if'' uses the i.i.d.\ sources $\vartheta^{\otimes n}$ with $\vartheta\in\Phi^{-1}(\rho)$. For a certifying $\Phi$, \zcref{thm:stein}, \zcref{cor:compression} and \zcref{thm:merging} therefore apply to all $\Phi$-weakly almost i.i.d.\ sources.

Data processing for the relative entropy gives simple sufficient conditions.

\begin{proposition}[Data-processing conditions]\label{prop:sufficient}
Let $\Phi$ be a channel and $\rho$ a state.
\begin{enumerate}[label=(\alph*)]
\item If $\Phi$ is unital, it is certifying for $\cK_S(\rho)$.
\item If $\sigma>0$ and $\Phi(\sigma)=\sigma$, it is certifying for $\cK_D(\rho\|\sigma)$.
\item If $\cH=\cH_A\otimes\cH_B$ and $\Phi$ maps $\{\1_A\otimes\vartheta_B:\vartheta_B\in\cD(\cH_B)\}$ into itself, it is certifying for $\cK_{A|B}(\rho)$.
\end{enumerate}
\end{proposition}

\begin{proof}
Let $\vartheta\in\Phi^{-1}(\rho)$. (a) $S(\vartheta)=-D(\vartheta\|\1)\le-D(\Phi(\vartheta)\|\Phi(\1))=S(\rho)$. (b) $D(\vartheta\|\sigma)\ge D(\Phi(\vartheta)\|\Phi(\sigma))=D(\rho\|\sigma)$. (c) Use $S(A|B)_\vartheta=\max_{\vartheta'_B}\big[-D(\vartheta\|\1\otimes\vartheta'_B)\big]$, which holds because $-D(\vartheta\|\1\otimes\vartheta'_B)=S(A|B)_\vartheta-D(\vartheta_B\|\vartheta'_B)$, and $D(\vartheta\|\1\otimes\vartheta'_B)\ge D(\rho\|\Phi(\1\otimes\vartheta'_B))$, where the last operator is again of the form $\1\otimes\vartheta''_B$.
\end{proof}

\begin{remark}[Unital channels and majorisation]
By (a), every unital channel certifies compression, whether or not it fixes $\rho$. By Uhlmann's theorem \cite[Thm.~2-2]{alberti_stochasticity_1982}, a unital $\Phi$ with $\Phi(\vartheta)=\rho$ exists iff $\rho\prec\vartheta$. So the union of the sets $\Phi^{-1}(\rho)$ over unital $\Phi$ is $\{\vartheta:\rho\prec\vartheta\}$. For $d\ge3$ it can be strictly smaller than $\cK_S(\rho)$: spectra $(\frac12,\frac12,0)$ for $\vartheta$ and $(0.6,0.2,0.2)$ for $\rho$ give $S(\vartheta)=1\le S(\rho)\approx1.371$, but $\rho\not\prec\vartheta$.
\end{remark}

\subsection{Dephasing and types}\label{sec:dephasing}

The standard example of a unital channel is the dephasing in an eigenbasis of $\rho$, which is thus certifying for compression. For this channel, the condition of \zcref{def:phiuw} is strong typicality with respect to $\rho$: if every site is measured in the eigenbasis, the type of the outcomes converges to the spectrum of $\rho$. The following proposition shows this, with explicit bounds for finite $n$.

\begin{proposition}[Dephasing]\label{prop:dephasing}
Let $\rho=\sum_{x=1}^dp_x\proj x$, and let $\Delta$ be the dephasing in this basis. Given a source $\omega$, let $\hat t_n$ be the type of the outcome of $\{\proj x\}^{\otimes n}$ on $\omega_n$, and let $\tau_n:=\Tw_n(\Delta^{\otimes n}(\omega_n))$. For $n\ge k$ and $\delta>0$,
\begin{align*}
\norm{\tau_{n,[k]}-\rho^{\otimes k}}_1&\le\frac{k(k-1)}n+k\delta+2k\,\Prob\big[\norm{\hat t_n-p}_1>\delta\big],\\
\Prob\Big[\max_x|\hat t_n(x)-p_x|>\delta\Big]&\le\frac d{\delta^2}\Big(\frac1n+3\norm{\tau_{n,[2]}-\rho^{\otimes2}}_1\Big).
\end{align*}
In particular, $\omega$ is $\Delta$-weakly almost i.i.d.\ along $\rho$ iff $\hat t_n\to p$ in probability.
\end{proposition}

\begin{proof}
$\tau_n$ is diagonal in the product basis, with diagonal $q_n$ equal to the symmetrisation of $w_n(x^n):=\bra{x^n}\omega_n\ket{x^n}$. Permutations preserve type classes, so the type has the same law $\theta_n$ under $q_n$ and $w_n$. Since $q_n$ is constant on type classes, $q_n=\sum_t\theta_n(t)u_t$ with $u_t$ uniform on the type class of $t$. Trace distances between operators diagonal in the same basis are $\ell_1$ distances, so $\norm{\tau_{n,[k]}-\rho^{\otimes k}}_1=\norm{q_n^{(k)}-p^{\otimes k}}_1$, where $q^{(k)}$ is the marginal on $k$ coordinates.

\emph{First bound.} $u_t^{(k)}$ is the law of $k$ draws without replacement from an urn of composition $nt$. Coupling it with draws with replacement, which disagree only if two draws hit the same ball, gives $\norm{u_t^{(k)}-t^{\otimes k}}_1\le2\binom k2/n$. Telescoping gives $\norm{t^{\otimes k}-p^{\otimes k}}_1\le k\norm{t-p}_1$. Averaging over $\theta_n$ and using $\norm{t-p}_1\le2$ yields the first bound.

\emph{Second bound.} Put $a:=\norm{q^{(2)}_n-p^{\otimes2}}_1\ge\norm{q^{(1)}_n-p}_1$. Under $q_n$, exchangeability gives $\E\hat t(x)=q^{(1)}(x)$ and $\E\hat t(x)^2=\frac1nq^{(1)}(x)+(1-\frac1n)q^{(2)}(x,x)$. Hence $\E(\hat t(x)-p_x)^2\le\frac1n+3a$. Apply Chebyshev's inequality and a union bound over $x$.
\end{proof}

The qualitative equivalence also follows from \zcref{lem:phiuw} and \zcref{lem:localmoments}(b), \zcref{lem:schur}(a) with $A=\proj x$, since $\Delta^{-1}(\rho)=\bigcap_x\{\bra x\vartheta\ket x=p_x\}$ and $\fS[\bigcap_x\cK_x]=\bigcap_x\fS[\cK_x]$ for closed sets $\cK_x$ by \zcref{lem:basic}(e).

\begin{remark}[Degenerate $\rho$]\label{rem:blocktwirl}
For degenerate $\rho$ with eigenprojectors $R_j$, the coarser block twirl $\Delta_{\mathrm{bl}}(X):=\sum_j\Tr(R_jX)R_j/\Tr R_j$ fixes $\rho$, and the same proof applied to eigenvalue labels shows: $\omega$ is $\Delta_{\mathrm{bl}}$-weakly almost i.i.d.\ iff the label type converges to $(\Tr\rho R_j)_j$. Let $\cP_\rho(X):=\sum_jR_jXR_j$ be the pinching, and let $\Delta$ be the dephasing in an eigenbasis of $\rho$. Because $\Delta=\Delta\circ\cP_\rho$ and $\Delta_{\mathrm{bl}}=\Delta_{\mathrm{bl}}\circ\Delta$, we get $\cP_\rho^{-1}(\rho)\subseteq\Delta^{-1}(\rho)\subseteq\Delta_{\mathrm{bl}}^{-1}(\rho)$: the coarser the channel, the larger the class it certifies. All three channels are unital, so they certify compression by \zcref{prop:sufficient}(a).
\end{remark}

\subsection{Tangent observables and $K$-typicality}\label{sec:ktyp}

If strong typicality is sufficient for compression, what about weak typicality, i.e.\ the concentration of $-\frac1n\log\rho^{\otimes n}$ at $S(\rho)$? This operator is the average over all sites of the one-site observable $K=-\log\rho$. The other tasks have similar observables. We define the condition through de Finetti classes; \zcref{cor:ktyp} below translates it into the concentration of the average of $K$.

\begin{definition}[Tangent observables, $K$-typical and $K$-subtypical sources]\label{def:ktyp}
Let $\rho>0$, and in the respective cases $\sigma>0$ or $\rho=\rho_{AB}>0$. The \emph{tangent observables} of the three tasks are
\[
K_S:=-\log\rho,\qquad K_D:=\log\rho-\log\sigma,\qquad K_{A|B}:=-\log\rho_{AB}+\1_A\otimes\log\rho_B .
\]
For each, $c_K:=\Tr(\rho K)$ equals $S(\rho)$, $D(\rho\|\sigma)$ or $S(A|B)_\rho$, the optimal i.i.d.\ cost of compression or state merging, or the Stein exponent, at $\rho$. We write $\cK$ for the corresponding set $\cK_S(\rho)$, $\cK_D(\rho\|\sigma)$ or $\cK_{A|B}(\rho)$ of \zcref{def:targets}, whose de Finetti class is the largest achievable class of sources at the value of $\rho$ (\zcref{thm:stat}(e)). The \emph{typical hyperplane} is $\cL_K:=\{\vartheta\in\cD(\cH):\Tr(\vartheta K)=c_K\}$. The \emph{subtypical half-space} $\cL^\pm_K$ is $\{\Tr(\vartheta K)\le c_K\}$ for $K_S$ and $K_{A|B}$, and $\{\Tr(\vartheta K)\ge c_K\}$ for $K_D$; the superscript $\pm$ stands for this choice of side. A source is \emph{$K$-typical} if it lies in $\fS[\cL_K]$, and \emph{$K$-subtypical} if it lies in $\fS[\cL^\pm_K]$.
\end{definition}

The name reflects that $K$ is the gradient of the entropic quantity at $\rho$: for traceless Hermitian $C$, the derivative of $S$, $D(\cdot\|\sigma)$ or $S(A|B)$ at $\rho$ in the direction $C$ is $\Tr(CK)$ (see the proof of \zcref{prop:slice}). So $\cL_K$ is the tangent hyperplane at $\rho$ of the boundary of $\cK$, and \zcref{lem:supporting} below says that the closed half-space on one side of it is contained in $\cK$. So $K$-typical and $K$-subtypical sources lie in $\fS[\cK]$.

\begin{lemma}[Supporting inequalities]\label{lem:supporting}
In the setting of \zcref{def:ktyp}, for every state $\vartheta$,
\[
S(\vartheta)=\Tr(\vartheta K_S)-D(\vartheta\|\rho),\qquad D(\vartheta\|\sigma)=\Tr(\vartheta K_D)+D(\vartheta\|\rho),
\]
\[
S(A|B)_\vartheta=\Tr(\vartheta K_{A|B})-D(\vartheta\|\rho)+D(\vartheta_B\|\rho_B).
\]
Hence $\cL_K\subseteq\cL_K^\pm\subseteq\cK$ for each tangent observable $K$.
\end{lemma}

\begin{proof}
Expand the relative entropies. For the last inclusion use data processing, $D(\vartheta_B\|\rho_B)\le D(\vartheta\|\rho)$.
\end{proof}

\begin{corollary}[Measurement form]\label{cor:ktyp}
Given a source $\omega$ and a tangent observable $K$ (\zcref{def:ktyp}), let $\bar K_n:=\frac1n\sum_iK^{(i)}$, where $K^{(i)}$ is $K$ acting on site $i$, and for a Hermitian $X$ write $\{X>\delta\}$ for its spectral projector onto $(\delta,\infty)$. Then $\omega$ is $K$-typical iff $\Tr\big[\omega_n\{|\bar K_n-c_K|>\delta\}\big]\to0$ for every $\delta>0$. It is $K$-subtypical iff the same holds with $\{\bar K_n-c_K>\delta\}$ ($K_S$, $K_{A|B}$) or $\{c_K-\bar K_n>\delta\}$ ($K_D$) in place of $\{|\bar K_n-c_K|>\delta\}$. For $K_S$, $\bar K_n=-\frac1n\log\rho^{\otimes n}$, so $K_S$-typicality is weak typicality with respect to $\rho$.
\end{corollary}

\begin{proof}
\zcref{lem:localmoments}(b) with \zcref{lem:schur}(a) for $A=K$, applied to functions $f(x,e)$ that do not depend on $x$.
\end{proof}

In the terminology of \zcref{sec:dFstat}, the $K$-subtypical sources are thus the sources that are subtypical for the one-site statistic: at level $c_K$ for $\bar K_n$ in the case of $K_D$, and at level $-c_K$ for $-\bar K_n$ in the cases of $K_S$ and $K_{A|B}$, where the rate is minus the cost. By \zcref{lem:supporting} they are also subtypical at the same level for the statistic of the task, but in general not conversely (\zcref{ex:plus}).

\begin{remark}[Relation to {\cite[Lemma~3]{datta_entropy_2026}}]
The projector of \cite[Lemma~3]{datta_entropy_2026} is built from the regularised state $(1-q)\rho+q\1/d$ with $q\in(0,1)$, so that singular $\rho$ are covered. For $\rho>0$ one can set $q=0$, and it becomes $\{\bar K_{S,n}\le S(\rho)+\delta\}$. By \zcref{cor:ktyp}, the sources it captures for every $\delta>0$ are exactly the $K_S$-subtypical ones. These form a subclass of $\fS[\cK_S(\rho)]$ by \zcref{lem:supporting}, containing all weakly almost i.i.d.\ sources. The Schur projector of \zcref{cor:compression} is needed beyond it (\zcref{ex:plus}).
\end{remark}

\subsection{Certifying channels that fix $\rho$}\label{sec:fixrho}

Channels that fix $\rho$ are natural candidates for certifying channels, because they leave the i.i.d.\ source of $\rho$ unchanged. Such a channel $\Phi$ is certifying if and only if every $\Phi$-weakly almost i.i.d.\ source along $\rho$ is $K$-typical. The reason is that $\Phi^{-1}(\rho)$ is an affine slice of $\cD(\cH)$ through $\rho$, which can only stay inside $\cK$ if it is tangent to $\cK$ at $\rho$.

\begin{proposition}[Largest slice through $\rho$]\label{prop:slice}
In the setting of \zcref{def:ktyp}, let $\cV\ni\rho$ be an affine subspace of $\{Y\in\Herm(\cH):\Tr Y=1\}$ with $\cV\cap\cD(\cH)\subseteq\cK$. Then $\cV\cap\cD(\cH)\subseteq\cL_K$.
\end{proposition}

\begin{proof}
Let $\rho+C\in\cV$, so $C$ is traceless Hermitian and $\rho+tC\in\cV$ for all $t\in\mathbb R$. The rate $r(\rho+tC)$, i.e.\ $S$, $D(\cdot\|\sigma)$ or $S(A|B)$, is differentiable at $t=0$ with derivative $\Tr(CK)$. This uses $\frac{d}{dt}S(\rho+tC)|_0=-\Tr(C\log\rho)$, together with the same formula for $\rho_B$ in the state merging case. If $\Tr(CK)\ne0$, then for small $t$ of the appropriate sign, $\rho+tC$ is a state in $\cV$ (as $\rho>0$) that violates the defining inequality of $\cK$, a contradiction. Hence $\Tr(CK)=0$ for every such $C$, i.e.\ $\cV\cap\cD(\cH)\subseteq\cL_K$.
\end{proof}

\begin{theorem}[Certifying criterion]\label{thm:criterion}
In the setting of \zcref{def:ktyp}, let $\Phi$ be a channel with $\Phi(\rho)=\rho$, and let $\Phi^*$ be its Hilbert--Schmidt adjoint. The following are equivalent:
\begin{enumerate}[label=(\roman*)]
\item $\Phi$ is certifying for $\cK$ along $\rho$;
\item $\Phi^{-1}(\rho)\subseteq\cL_K$;
\item $K\in\Phi^*(\Herm(\cH))$.
\end{enumerate}
In particular, $\fS[\Phi^{-1}(\rho)]\subseteq\fS[\cL_K]$ for every certifying $\Phi$ with $\Phi(\rho)=\rho$.
\end{theorem}

\begin{proof}
Let $\ker\Phi$ denote the kernel of $\Phi$ restricted to $\Herm(\cH)$; its elements are traceless because $\Phi$ is trace-preserving. For a state $Y$, $\Phi(Y)=\rho$ iff $Y-\rho\in\ker\Phi$, so $\Phi^{-1}(\rho)=(\rho+\ker\Phi)\cap\cD(\cH)$. (i)$\Rightarrow$(ii) is \zcref{prop:slice} with $\cV=\rho+\ker\Phi$. (ii)$\Rightarrow$(i) holds because $\cL_K\subseteq\cK$ (\zcref{lem:supporting}). For (ii)$\Leftrightarrow$(iii): since $\rho>0$, for every $X\in\ker\Phi$ the operator $\rho+tX$ is a state for small $|t|$. Hence (ii) holds iff $\Tr(XK)=0$ for all $X\in\ker\Phi$, i.e.\ iff $K\in(\ker\Phi)^\perp$. The orthogonal complement is taken in $\Herm(\cH)$, where $\Phi$ acts as a real-linear map with adjoint $\Phi^*$, so $(\ker\Phi)^\perp=\Phi^*(\Herm(\cH))$. The last claim follows from (ii) and \zcref{lem:basic}(a).
\end{proof}

The following lemma on unital channels is used in the proof of \zcref{cor:condexp}(b).

\begin{lemma}[Fixed points of unital channels]\label{lem:fixed}
Let $\Phi(Y)=\sum_jA_jYA_j^\dagger$ be a unital channel and $X$ Hermitian with $\Phi(X)=X$. Then $[A_j,X]=0$ for all $j$.
\end{lemma}

\begin{proof}
Using $\sum_jA_jA_j^\dagger=\1=\sum_jA_j^\dagger A_j$,
\[
\sum_j[A_j,X][A_j,X]^\dagger=\Phi(X^2)-\Phi(X)X-X\Phi(X)+X^2=\Phi(X^2)-X^2 .
\]
This is positive and has trace $0$, so every commutator vanishes.
\end{proof}

A channel that fixes $\rho$ need not be certifying; \zcref{ex:merging,ex:stein} show this for dephasing in the cases of state merging and Stein's lemma. Each entropic quantity is a relative entropy against a fixed operator: $S(\vartheta)=-D(\vartheta\|\1)$, $D(\vartheta\|\sigma)$, and $S(A|B)_\vartheta=\max_{\vartheta_B'}[-D(\vartheta\|\1_A\otimes\vartheta'_B)]$, where the maximum is attained at $\vartheta'_B=\vartheta_B$, so at $\vartheta=\rho$ the operator is $\1_A\otimes\rho_B$. For compression and Stein's lemma, data processing shows that a channel fixing $\rho$ and this operator maps no state outside $\cK$ to $\rho$ (\zcref{prop:sufficient}). For unital channels this extends to state merging, and the best such channels are conditional expectations (\zcref{cor:condexp} below).

\begin{definition}[Conditional expectations and relative-entropy operators]\label{def:condexp}
For a unital $*$-subalgebra $\cA\subseteq L(\cH)$, the \emph{conditional expectation} $E_\cA$ is the Hilbert--Schmidt orthogonal projection onto $\cA$. In the setting of \zcref{def:ktyp}, the \emph{relative-entropy operators} of the three tasks are $\Gamma_S:=\1$, $\Gamma_D:=\sigma$ and $\Gamma_{A|B}:=\1_A\otimes\rho_B$.
\end{definition}

The map $E_\cA$ is the Haar average of $X\mapsto UXU^\dagger$ over the unitaries $U$ of the commutant $\cA'$. Indeed, this average is idempotent and self-adjoint for the Hilbert--Schmidt inner product, so it is an orthogonal projection, and its range consists of the operators that commute with all unitaries of $\cA'$, hence with $\cA'$, which they span; by the double commutant theorem this is $\cA''=\cA$. So $E_\cA$ is a unital channel, $E_\cA^*=E_\cA$, and it fixes exactly $\cA$. Examples are $\cA=L(\cH)$ (identity), the commutant $\{\rho\}'$ (pinching), the diagonal algebra of an eigenbasis of $\rho$ (dephasing), and $\alg(\rho)=\operatorname{span}\{R_j\}$ (block twirl $\Delta_{\mathrm{bl}}$ of \zcref{rem:blocktwirl}).

\begin{corollary}[Conditional expectations]\label{cor:condexp}
In the setting of \zcref{def:ktyp}, let $\Gamma$ be the task's relative-entropy operator and $E_\cA$ the conditional expectation onto a unital $*$-subalgebra $\cA$ (\zcref{def:condexp}).
\begin{enumerate}[label=(\alph*)]
\item Let $\cA\ni\rho$. Then $E_\cA$ is certifying iff $\Gamma\in\cA$. In particular, $E_\cA$ always certifies compression.
\item Let $\Phi$ be a unital channel with $\Phi(\rho)=\rho$ and $\Phi(\Gamma)=\Gamma$, and let $\cA:=\alg(\rho,\Gamma)$ be the unital $*$-algebra generated by $\rho$ and $\Gamma$. Then $\Phi^{-1}(\rho)\subseteq E_\cA^{-1}(\rho)$, and $\Phi$ is certifying.
\end{enumerate}
\end{corollary}

\begin{proof}
(a) $E_\cA(\rho)=\rho$, and $E_\cA^*(\Herm(\cH))=\cA\cap\Herm(\cH)$. By \zcref{thm:criterion}, $E_\cA$ is certifying iff $K\in\cA$. Since $\cA$ is closed under functional calculus, $\log\rho\in\cA$, so $K_S\in\cA$ always. Moreover $K_D\in\cA$ iff $\log\sigma\in\cA$ iff $\sigma\in\cA$, and $K_{A|B}\in\cA$ iff $\1\otimes\log\rho_B\in\cA$ iff $\1\otimes\rho_B\in\cA$.

(b) Let $\{A_j\}$ be Kraus operators of $\Phi$. By \zcref{lem:fixed} they commute with $\rho$ and $\Gamma$. Since $\rho$ and $\Gamma$ are Hermitian, $\cA$ consists of polynomials in $\rho$ and $\Gamma$, so the $A_j$ commute with $\cA$. Hence $\Phi^*(A)=\sum_jA_j^\dagger AA_j=A$ for $A\in\cA$. For $\vartheta\in\Phi^{-1}(\rho)$ and $A\in\cA$, $\Tr(A\vartheta)=\Tr(\Phi^*(A)\vartheta)=\Tr(A\rho)$, so $E_\cA(\vartheta)=E_\cA(\rho)=\rho$. Since $\Gamma\in\cA$, $E_\cA$ is certifying by (a), and so is $\Phi$.
\end{proof}

So among unital channels fixing $\rho$ and the relative-entropy operator, $E_{\alg(\rho,\Gamma)}$ certifies the largest class:
\[
\Delta_{\mathrm{bl}}=E_{\alg(\rho)}\ \text{(compression)},\qquad E_{\alg(\rho,\sigma)}\ \text{(Stein)},\qquad E_{\alg(\rho_{AB},\1_A\otimes\rho_B)}\ \text{(state merging)}.
\]
Dephasing in an eigenbasis of $\rho$ is certifying iff $\Gamma$ is diagonal in that basis. If $\alg(\rho,\Gamma)=L(\cH)$, every such channel has $\Phi^{-1}(\rho)=\{\rho\}$, and the certified class is $\fS[\{\rho\}]$.

\subsection{Classes certified by channels are affine}\label{sec:affine}

If $\Phi$ does not have to fix $\rho$, then $\Phi^{-1}(\rho)$ is still an affine slice of $\cD(\cH)$, but it need not contain $\rho$. For $\rho>0$, this is the only restriction. Affine hulls and orthogonal complements below are taken in $\Herm(\cH)$.

\begin{proposition}[Sources reached by certifying channels]\label{prop:affine}
Let $\rho>0$, $\cK\subseteq\cD(\cH)$ and $\emptyset\ne\Sigma\subseteq\cD(\cH)$.
\begin{enumerate}[label=(\alph*)]
\item There is a channel $\Phi$ with $\Phi(\Sigma)=\{\rho\}$ and $\Phi^{-1}(\rho)\subseteq\cK$ iff $\aff(\Sigma)\cap\cD(\cH)\subseteq\cK$. In that case $\Phi$ can be chosen with $\Phi^{-1}(\rho)=\aff(\Sigma)\cap\cD(\cH)$.
\item There is a channel $\Phi$ with $\Phi(\Sigma)=\{\rho\}$, $\Phi(\rho)=\rho$ and $\Phi^{-1}(\rho)\subseteq\cK$ iff $\aff(\Sigma\cup\{\rho\})\cap\cD(\cH)\subseteq\cK$. In that case $\Phi$ can be chosen with $\Phi^{-1}(\rho)=\aff(\Sigma\cup\{\rho\})\cap\cD(\cH)$.
\end{enumerate}
Consequently, given a source $\omega$ with de Finetti components $\cK_\omega$ (\zcref{def:components}), there is a channel $\Phi$ certifying for $\cK$ along $\rho$ for which $\omega$ is $\Phi$-weakly almost i.i.d.\ iff $\aff(\cK_\omega)\cap\cD(\cH)\subseteq\cK$. We then say that a certifying channel \emph{reaches} $\omega$.
\end{proposition}

\begin{proof}
``Only if'': $\Phi$ is linear and trace-preserving, so it maps every affine combination of points of $\Sigma$ that is a state to $\rho$.

``If'' in (a): fix $c_0\in\Sigma$ and let $\cV_0$ be the direction space of $\aff(\Sigma)$, a space of traceless Hermitian operators. Its complement $\cV_0^\perp$ contains $\1$. Choose a basis $\1,H_1,\dots,H_m$ of $\cV_0^\perp$ with $\norm{H_j}_\infty\le1$. If $m=0$ put $M_0:=\1$; otherwise put $M_j:=\frac1{2m}(\1+H_j)$ and $M_0:=\1-\sum_jM_j\ge0$. Then $\{M_j\}$ is a POVM spanning $\cV_0^\perp$.

With linearly independent states $\tau_0,\dots,\tau_m$ (possible since $m+1\le d^2$), $\Psi(X):=\sum_j\Tr(M_jX)\tau_j$ has kernel $\cV_0$ in $\Herm(\cH)$. Set $\Phi(X):=\epsilon\Psi(X)+\Tr(X)\big(\rho-\epsilon\Psi(c_0)\big)$, which is a channel for small $\epsilon>0$ because $\rho>0$. For a state $Y$, $\Phi(Y)=\rho$ iff $Y-c_0\in \cV_0$ iff $Y\in\aff(\Sigma)$. For (b), use $c_0:=\rho$ and $\Sigma\cup\{\rho\}$.

For the consequence: by \zcref{lem:phiuw}, $\omega$ is $\Phi$-weakly almost i.i.d.\ iff $\cK_\omega\subseteq\Phi^{-1}(\rho)$, since $\Phi^{-1}(\rho)$ is closed. Combine with (a) for $\Sigma=\cK_\omega$.
\end{proof}

The sets $\cK$ are not convex, so the condition $\aff(\cK_\omega)\cap\cD(\cH)\subseteq\cK$ can fail for sources $\omega\in\fS[\cK]$ (\zcref{ex:gibbs,ex:mixture01}).

For the slice $\cL_K$, the proposition gives a channel that attains the bound of \zcref{thm:criterion}. So $K$-typicality is itself the almost i.i.d.\ property after a fixed channel.

\begin{corollary}[The $K$-measurement channel]\label{cor:Kchannel}
In the setting of \zcref{def:ktyp}, there is a channel $\Phi_K$ with $\Phi_K(\rho)=\rho$ and $\Phi_K^{-1}(\rho)=\cL_K$. Hence the $K$-typical sources are exactly the $\Phi_K$-weakly almost i.i.d.\ sources, and $\fS[\cL_K]$ is the largest class of the form $\fS[\Phi^{-1}(\rho)]$ with $\Phi$ certifying and $\Phi(\rho)=\rho$.
\end{corollary}

\begin{proof}
Since $\rho>0$, $\cL_K$ contains a neighbourhood of $\rho$ in the hyperplane $\{Y\in\Herm(\cH):\Tr Y=1,\ \Tr(YK)=c_K\}$, so $\aff(\cL_K)$ is that hyperplane and $\aff(\cL_K)\cap\cD(\cH)=\cL_K\subseteq\cK$ (\zcref{lem:supporting}). \zcref{prop:affine}(b) with $\Sigma=\cL_K\ni\rho$ gives $\Phi_K$. If $K\notin\mathbb R\1$, then $\cV_0^\perp=\operatorname{span}\{\1,K\}$ and $\Phi_K$ is built from the two-outcome measurement of $K$. If $K\in\mathbb R\1$, then $\Phi_K(X)=\Tr(X)\rho$. Maximality is \zcref{thm:criterion}.
\end{proof}

\subsection{Examples}\label{sec:examples}

In summary, for each task the classes of this section form a chain:
\[
\fS[\{\rho\}]\subseteq\fS[\Phi^{-1}(\rho)]\subseteq\fS[\cL_K]\subseteq\fS[\cL^\pm_K]\subseteq\fS[\cK],
\]
for every certifying channel $\Phi$ that fixes $\rho$ (\zcref{thm:criterion,lem:supporting}). The examples show that the inclusions can be strict and where each condition fails. \zcref{ex:qubit} draws the sets in the Bloch ball. \zcref{ex:dicke,ex:qutrit} separate the first three classes. \zcref{ex:gibbs,ex:plus,ex:mixture01} give sources in $\fS[\cK]$ that are not $K$-typical, or not reached by any certifying channel. \zcref{ex:merging,ex:stein} show that dephasing in an eigenbasis of $\rho$ is not certifying for state merging and Stein's lemma. \zcref{ex:string} is used in \zcref{sec:tasks}.

\begin{figure}[t]
\centering
\begin{tikzpicture}[scale=2.3]
\fill[teal!15,even odd rule] (0,0) circle (1) (0,0) circle (0.8);
\fill[orange!35] (-0.6,0.8) arc[start angle=126.87,end angle=53.13,radius=1] -- cycle;
\draw (0,0) circle (1);
\draw[dashed] (0,0) circle (0.8);
\draw[densely dotted] (-1.15,0) -- (1.15,0) node[below right] {$x$};
\draw[densely dotted] (0,-1.15) -- (0,1.15) node[above] {$z$};
\draw[very thick,violet] (-0.6,0.8) -- (0.6,0.8);
\fill[violet] (0,0.8) circle (0.035);
\node[violet] at (0.12,0.68) {$\rho$};
\fill (1,0) circle (0.03) node[above right] {$\ket+$};
\fill (0,1) circle (0.03) node[above left] {$\ket0$};
\fill (0,-1) circle (0.03) node[below left] {$\ket1$};
\end{tikzpicture}
\caption{Bloch-ball slice for $\rho=\operatorname{diag}(0.9,0.1)$, $r_\rho=0.8$. Shaded shell: $\cK_S(\rho)$. Orange cap: $\cL^\pm_{K_S}$ ($K_S$-subtypical). Violet chord: $\cL_{K_S}=\Delta^{-1}(\rho)$ ($K_S$-typical). Point: $\{\rho\}$ (permuted weakly almost i.i.d.).}
\label{fig:bloch}
\end{figure}
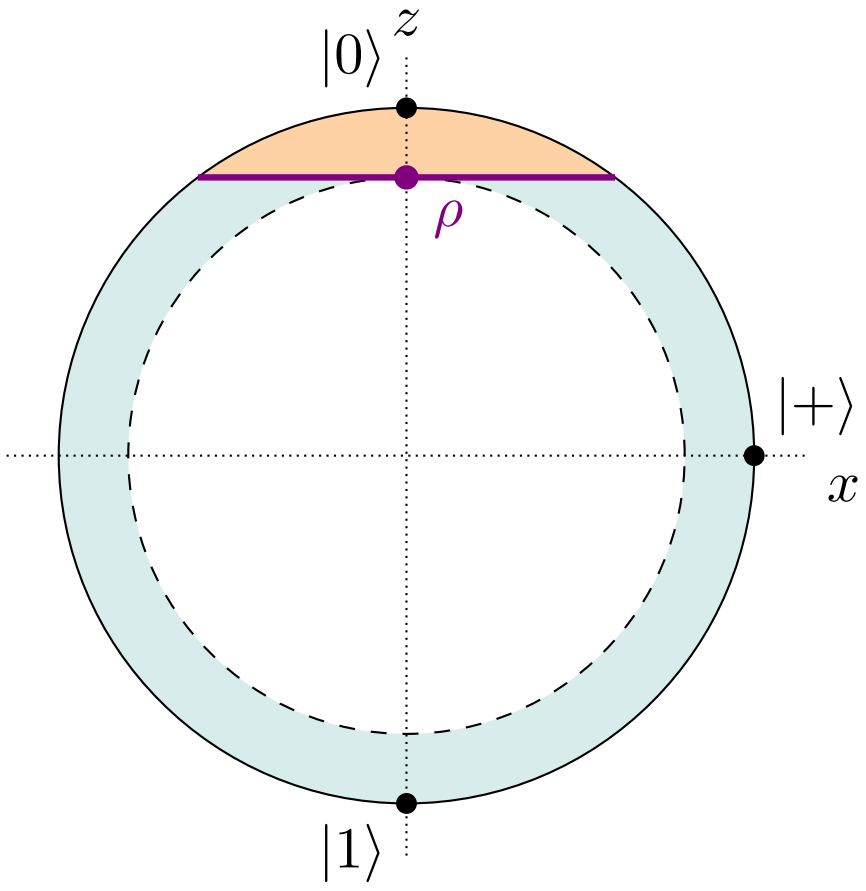

\begin{example}[Qubits]\label{ex:qubit}
Let $\rho=\operatorname{diag}(p,1-p)$ with $\frac12<p<1$, and let $r_\rho:=2p-1$ be its Bloch radius. For $d=2$, $\Lambda_n=(\frac n2+J,\frac n2-J)$, where $J\in\{\frac n2,\frac n2-1,\dots\}$ is the total-spin quantum number. So weak Schur sampling measures the total spin, and $\hat S_n=h_2(\frac12+J/n)$. Since $S(\vartheta)=h_2(\frac{1+|\vec\vartheta|}2)$, the set $\cK_S(\rho)$ is the shell $|\vec\vartheta|\ge r_\rho$. By \zcref{cor:taskstats}(a), $\omega\in\fS[\cK_S(\rho)]$ iff $\Prob[2J/n<r_\rho-\delta]\to0$ for every $\delta>0$.

$\Tr(\vartheta K_S)$ is affine and strictly decreasing in the $z$-coordinate. Hence $\cL_{K_S}$ is the disc $z=r_\rho$, which equals $\Delta^{-1}(\rho)$, and $\cL^\pm_{K_S}$ is the cap $z\ge r_\rho$. So for qubit compression, dephasing is already an optimal certifying channel fixing $\rho$ (\zcref{cor:Kchannel}). \zcref{fig:bloch} shows the slice $y=0$.
\end{example}

\begin{example}[Dicke states]\label{ex:dicke}
Let $\rho=\operatorname{diag}(p,1-p)$ with $0<p<1$, and let $\ket{D_{n,k}}$ be the uniform superposition of the binary strings of length $n$ with $k$ zeros, where $k=k_n$ satisfies $k/n\to p$.
\begin{itemize}
\item \emph{Dephasing-weakly almost i.i.d.} Dephasing gives the uniform mixture on a type class, which is weakly almost i.i.d.\ along $\rho$ \cite[Example~3]{datta_entropy_2026}. So the source is $\Delta$-weakly almost i.i.d.
\item \emph{Not permuted weakly almost i.i.d.} $\bra{01}D_{n,k,[2]}\ket{10}=\frac{k(n-k)}{n(n-1)}\to p(1-p)$, so $\norm{D_{n,k,[2]}-\rho^{\otimes2}}_1\to2p(1-p)$. Since $D_{n,k}$ is permutation invariant, it is not weakly almost i.i.d.\ either.
\item \emph{Asymptotic de Finetti measure.} $\fM$ consists of the uniform measure on the latitude circle of the pure states $\ket{\psi_\varphi}:=\sqrt p\ket0+e^{i\varphi}\sqrt{1-p}\ket1$, which lies in $\cL_{K_S}$. Indeed, grouping the strings by their first $k'$ symbols gives the Schmidt decomposition $\ket{D_{n,k}}=\sum_jh_j^{1/2}\ket{D_{k',j}}\ket{D_{n-k',k-j}}$, where $h_j$ is the hypergeometric probability of $j$ zeros among $k'$ draws without replacement from $k$ zeros and $n-k$ ones. So the $k'$-site marginal is $\sum_jh_j\proj{D_{k',j}}$. Averaging $\psi_\varphi^{\otimes k'}$ over $\varphi$ removes the coherences between different numbers of zeros, so $\frac1{2\pi}\int\psi_\varphi^{\otimes k'}d\varphi=\sum_jb_j\proj{D_{k',j}}$ with the binomial probabilities $b_j=\binom{k'}jp^j(1-p)^{k'-j}$. The hypergeometric law tends to the binomial one in $\ell_1$ as $n\to\infty$, so these measures form a de Finetti sequence (\zcref{def:dFmeasures}), and $\fM$ consists of this measure alone by \zcref{lem:definetti}.
\item \emph{$K_S$-typical, exactly.} $-\frac1n\log\rho^{\otimes n}$ is constant on the type class, so $\ket{D_{n,k}}$ is an eigenvector with eigenvalue $\frac kn(-\log p)+(1-\frac kn)(-\log(1-p))\to S(\rho)$.
\item \emph{Rate.} $J=n/2$, and the source lies in the symmetric subspace, which has dimension $n+1$. Its compression rate is $0$.
\end{itemize}
\end{example}

\begin{example}[$K$-typical but not dephasing-weakly almost i.i.d.]\label{ex:qutrit}
Let $\rho=\operatorname{diag}(0.5,0.3,0.2)$, so $S(\rho)\approx1.4855$. The probability vector $t^*\approx(0.4123,0.4983,0.0895)$ satisfies $\langle t^*,-\log p\rangle=S(\rho)$ with $p=(0.5,0.3,0.2)$. Take Dicke-type states, i.e.\ uniform superpositions over type classes $t_n\to t^*$. They are $K_S$-typical, since $-\frac1n\log\rho^{\otimes n}=\langle t_n,-\log p\rangle$ on these states and this tends to $S(\rho)$, but not $\Delta$-weakly almost i.i.d., since the type tends to $t^*\ne p$ (\zcref{prop:dephasing}). So $\fS[\Delta^{-1}(\rho)]\subsetneq\fS[\cL_{K_S}]$. Here dephasing is the best unital certifying channel that fixes $\rho$ (\zcref{cor:condexp}), but the channel $\Phi_{K_S}$ of \zcref{cor:Kchannel}, which is not unital, certifies more.
\end{example}

\begin{example}[Colder Gibbs states and mixtures]\label{ex:gibbs}
Let $\rho>0$ be not maximally mixed, and $\sigma_\alpha:=\rho^\alpha/\Tr\rho^\alpha$ with $\alpha>1$. Then $\Tr(\sigma_\alpha K_S)<S(\rho)$, so $\sigma_\alpha^{\otimes n}$ is $K_S$-subtypical but not $K_S$-typical. The mixture $\omega_n=\frac12\rho^{\otimes n}+\frac12\sigma_\alpha^{\otimes n}$ has $\fM(\omega)=\{\frac12\delta_\rho+\frac12\delta_{\sigma_\alpha}\}$; it lies in $\fS[\cK_S(\rho)]$, and its optimal compression rate is $S(\rho)$ by \zcref{cor:comp}(b). Along $\rho+t(\rho-\sigma_\alpha)$ the entropy has derivative $S(\rho)-\Tr(\sigma_\alpha K_S)>0$ at $t=0$, so $\aff\{\rho,\sigma_\alpha\}$ leaves $\cK_S(\rho)$. By \zcref{prop:affine}, no certifying channel reaches $\omega$.
\end{example}

\begin{example}[A pure product source]\label{ex:plus}
Let $\rho=\operatorname{diag}(0.9,0.1)$ and $\omega_n=\proj+^{\otimes n}$. Then $\bra+K_S\ket+\approx1.737>S(\rho)\approx0.469$, so $\omega$ is not $K_S$-subtypical. The projector of \cite[Lemma~3]{datta_entropy_2026} captures vanishing weight for every $q\in(0,1)$ once $\delta$ is small enough, because $\bra+A_q\ket+>\Tr(\rho A_q)$ for $A_q:=-\log((1-q)\rho+q\1/2)$. The source is pure with $J=n/2$, so it lies in $\fS[\cK_S(\rho)]$ and is captured by the Schur projector of \zcref{cor:compression}. A certifying channel reaching it exists by \zcref{prop:affine}(a), since $\cK_\omega$ is a point. By \zcref{thm:criterion}, no such channel fixes $\rho$.
\end{example}

\begin{example}[A mixture of two pure product sources]\label{ex:mixture01}
Let $\rho=\operatorname{diag}(0.9,0.1)$ and $\omega_n=\frac12(\proj0^{\otimes n}+\proj1^{\otimes n})$. Both de Finetti components are pure, so $\omega\in\fS[\cK_S(\rho)]$. But $\aff\{\proj0,\proj1\}\ni\1/2$ and $S(\1/2)=1>S(\rho)$, so no certifying channel reaches $\omega$.
\end{example}

\begin{example}[State merging: dephasing is not certifying]\label{ex:merging}
Let $\ket{e_1}=\sqrt{0.1}\ket{00}+\sqrt{0.9}\ket{11}$ and $\ket{e_2}=\sqrt{0.9}\ket{00}-\sqrt{0.1}\ket{11}$. For $\epsilon:=0.01$ let
\[
\rho_{AB}:=(1-\epsilon)\big(0.1\proj{e_1}+0.9\proj{e_2}\big)+\epsilon\,\1/4>0,\qquad \vartheta:=(1-\epsilon)\proj{00}+\epsilon\,\1/4 .
\]
Dephasing $\Delta$ in the eigenbasis $\{\ket{e_1},\ket{e_2},\ket{01},\ket{10}\}$ of $\rho_{AB}$ gives $\Delta(\vartheta)=\rho_{AB}$, so the separable source $\vartheta^{\otimes n}$ is $\Delta$-weakly almost i.i.d. But $S(A|B)_\rho\approx-0.164<0.030\approx S(A|B)_\vartheta$, so the source is not in $\fS[\cK_{A|B}(\rho)]$. Universal state merging at any cost below $0$ would generate net entanglement from a separable source. Consistently with \zcref{cor:condexp}, $\1_A\otimes\rho_B$ is not diagonal in this basis: $\bra{e_1}\1\otimes\rho_B\ket{e_2}\approx0.190$.
\end{example}

\begin{example}[Stein: dephasing is not certifying]\label{ex:stein}
Let $\rho=\operatorname{diag}(0.7,0.3)$, $\ket\psi=\sqrt{0.7}\ket0+\sqrt{0.3}\ket1$ and $\sigma=0.9\proj\psi+0.05\cdot\1$. Then $\Delta(\proj\psi)=\rho$, so $\psi^{\otimes n}$ is $\Delta$-weakly almost i.i.d. But $D(\psi\|\sigma)\approx0.074<D(\rho\|\sigma)\approx0.977$ bits, so by the converse to Stein's lemma the optimal universal rate of Stein's lemma against $\sigma$ on the class of $\Delta$-weakly almost i.i.d.\ sources is at most $0.074$.
\end{example}

\begin{example}[The examples of {\cite{datta_entropy_2026}}]
Haar-random pure states, even-parity states and fixed-composition states \cite[Examples~1--3]{datta_entropy_2026} are weakly almost i.i.d.\ along their reference states $\rho$, hence lie in $\fS[\{\rho\}]$, the smallest class of the chain above, for all three tasks. Haar-random pure states along $\1/d$ show that membership in $\fS[\cK_S(\rho)]$ bounds the entropy of a source only from above: they are globally pure, and $S(\1/d)=\log d$ makes $\cK_S$ the whole state space.
\end{example}

\begin{example}[A fixed string]\label{ex:string}
Let $x^n$ be a fixed string whose type tends to a probability vector $p$ that is not a point mass, and $\omega_n:=\proj{x^n}$. Its twirl is the uniform mixture on a type class, so by the first bound of \zcref{prop:dephasing} it is permuted weakly almost i.i.d.\ along $\operatorname{diag}(p)$. It is not weakly almost i.i.d., since all its marginals are pure. This single source is compressible at rate $0$, but lies in $\fS[\cK_S^{\le s}]$ only for $s\ge H(p)$; so closure under permutations is needed in \zcref{cor:comp}(a).

For state merging, the permutations of a fixed string show that closure under permutations is not enough in \zcref{cor:merge}(a); see the discussion after \zcref{cor:merge}.
\end{example}

\section{Protocols whose rate depends on the source}\label{sec:ratefree}

All protocols so far are built for a fixed rate $R$ and serve the sources of one class $\fS[\cK]$, where $\cK$ depends on $R$. For example, the compression code of \zcref{cor:compression} is built for a given entropy $s$, and it uses about $ns$ qubits on every source, also on an i.i.d.\ source $\rho^{\otimes n}$ with $S(\rho)<s$. For i.i.d.\ sources one can do better: a single code first measures the spectrum of $\rho$ with low precision, which hardly disturbs $\rho^{\otimes n}$, then chooses the length of its message, and compresses every $\rho^{\otimes n}$ to about $nS(\rho)$ qubits \cite[Thm.~1]{hayashi_quantum_2002} (see also \zcref{thm:coarsecode}). The natural non-i.i.d.\ version asks for a single protocol that achieves, on every source $\omega$, the optimal rate of the smallest de Finetti class that contains $\omega$. For a task controlled by a statistic this is the de Finetti level $r^*(\omega)$ of \zcref{thm:stat}(d).

Whether this is possible for a general task depends on the success function and on the information available to the party who has to fix the rate. A variable-rate protocol must measure something that determines its rate, and then announce the rate. If the success function asks the protocol to preserve the state together with its purification, as for compression and state merging, this measurement does damage in general. In \zcref{sec:decoherence} we make this precise and show that no optimal variable-rate protocol exists for these tasks; a protocol that succeeds on a mixture of two i.i.d.\ sources cannot exceed the smaller of their two rates on either of them. For compression this obstruction can be avoided by restricting to sources whose de Finetti measure only contains states with equal entropy, so that the measurement can be performed without disturbing the state.

If the success function is linear in the state, the measurement costs nothing, but the party that announces the rate must be able to perform such a measurement. In \zcref{sec:onesided} we show that this fails for classical compression with quantum side information, because the compressing party cannot estimate the correlations with Bob's system by a measurement on its own system alone. 

In the tasks where neither of these obstructions exists, variable-rate protocols exist and they achieve the rate of the smallest de Finetti class that contains each source. This applies to: Stein's lemma, also against composite alternative hypotheses, purity distillation and the distillation of golden units in the three cases of \zcref{lem:MP}, which include coherence distillation under maximally incoherent operations. For these tasks it actually suffices to measure the statistic and report its value, which then determines the rate (\zcref{sec:report}).

\subsection{Variable-rate protocols}\label{sec:vrdef}

A variable-rate protocol measures the source and lets the outcome determine its rate. We first describe this for compression. A \emph{variable-length code} on $n$ sites consists of completely positive maps $\Enc_j:L(\cH^{\otimes n})\to L(\mathbb C^{M_j})$, $j\in J$, with a finite set $J$, whose sum is trace preserving, and channels $\Dec_j:L(\mathbb C^{M_j})\to L(\cH^{\otimes n})$. The encoder obtains an outcome $j$, for example a rough value of the entropy, and sends it along with the $M_j$-dimensional system, so the length of the message is $\ell_j:=\log M_j+\log|J|$. The success function is the entanglement fidelity (\zcref{def:codes}) of the channel $\sum_j\Dec_j\circ\Enc_j$, i.e.\ with Kraus operators $K_{jk}$ of $\Dec_j\circ\Enc_j$,
\[
s(\xi)=\sum_j\sum_k|\Tr(K_{jk}\xi)|^2 .
\]
For $|J|=1$ these are the codes of \zcref{def:codes}; in general they are those of \cite[Sec.~III]{hayashi_quantum_2002}, with the entanglement fidelity as criterion. Three features matter in the following:
% Checked in arXiv:quant-ph/0202001v5, Sec. III: encoder = measurement followed by an outcome-dependent encoding, coding length log|Omega| + log dim H_omega; their error criterion is the Bures distance, not the entanglement fidelity.
\begin{itemize}
\item \emph{The rate is random.} On a state $\xi$, the outcome $j$ occurs with probability $\Tr\Enc_j(\xi)$, so the rate $-\ell_j/n$ is a random variable whose law depends affinely on $\xi$.
\item \emph{Every outcome contributes separately to the success function}, and by the Cauchy--Schwarz inequality the contribution of $j$ is at most the probability of $j$. So a code cannot gain by announcing a high rate on outcomes where it then fails.
\item \emph{The contributions are not linear in $\xi$.} They are sums of squares $|\Tr(K_{jk}\xi)|^2$, because the entanglement fidelity asks the code to preserve the coherence with a reference system. Measuring the rate can destroy this coherence, and this is why no variable-length code adapts to every source (\zcref{sec:decoherence}). For purity distillation (\zcref{def:purity}), in contrast, the contributions are linear in $\xi$: if the outcome $j$ should produce $m_j$ pure sites, it contributes the probability that $j$ occurs and that the first $m_j$ sites are then all found in the state $\ket0$. Here measuring the rate does no harm, and there are protocols that adapt to every source (\zcref{sec:report}).
\end{itemize}
The following definition captures these features for a general task.

\begin{definition}[Variable-rate protocols]\label{def:vrate}
Fix a site space $\cH$.
\begin{enumerate}[label=(\alph*)]
\item A \emph{variable-rate protocol} $P$ on $n$ sites assigns to every state $\xi$ on $\cH^{\otimes n}$ a \emph{random rate} $r_P(\xi)$, with values in a finite set that does not depend on $\xi$ and with a law that depends affinely on $\xi$, and a \emph{success function} $s_P(\xi)\in[0,1]$. It is a \emph{fixed-rate protocol} if $r_P(\xi)$ is a constant $r_P$; these are the protocols of \zcref{def:task}. A \emph{task with variable-rate protocols} on $\cH$ assigns to every $n$ a set $\cP_n$ of variable-rate protocols on $n$ sites; its fixed-rate protocols form a task in the sense of \zcref{def:task}.
\item The success function $s_P$ is \emph{labelled} if $s_P=\sum_ks_k$ for finitely many functions $s_k\ge0$ on states, with \emph{labels} $r_k$ among the values of the rate, such that for every $R\in\mathbb R$ and every state $\xi$
\[
s_{P,\ge R}(\xi):=\sum_{k:r_k\ge R}s_k(\xi)\le\Prob\big[r_P(\xi)\ge R\big],\qquad s_{P,<R}(\xi):=\sum_{k:r_k<R}s_k(\xi)\le\Prob\big[r_P(\xi)<R\big].
\]
It is \emph{linear} if every $s_k$ is linear in $\xi$, and \emph{coherent} if $s_k(\xi)=|\Tr(K_k\xi)|^2$ for operators $K_k$ on $\cH^{\otimes n}$ with $\sum_{k:r_k=r}K_k^\dagger K_k\le\Pi_r$ for every value $r$ of the rate, where $\Prob[r_P(\xi)=r]=\Tr(\Pi_r\xi)$.
\item A sequence of variable-rate protocols $P_n$ is \emph{uniformly successful} if $\sup_\xi(1-s_{P_n}(\xi))\to0$, the supremum being over all states on $\cH^{\otimes n}$. Equivalently, $s_{P_n}(\omega_n)\to1$ for every source $\omega$.
\end{enumerate}
\end{definition}

An affine map from states to probability distributions on a finite set is given by a POVM, which is why the operators $\Pi_r\ge0$ with $\sum_r\Pi_r=\1$ in (b) exist. For coherent success functions, the inequalities in (b) follow from the normalisation of the $K_k$: by the Cauchy--Schwarz inequality, $|\Tr(K\xi)|^2\le\Tr(K^\dagger K\xi)$, so $s_{P,\ge R}(\xi)\le\sum_{r\ge R}\Tr(\Pi_r\xi)$, and likewise for $s_{P,<R}$. Since $\Prob[r_P(\xi)\ge R]=1-\Prob[r_P(\xi)<R]\le1-s_{P,<R}(\xi)$, every labelled success function satisfies
\begin{equation}\label{eq:highrate}
\Prob\big[r_P(\xi)\ge R\big]\le s_{P,\ge R}(\xi)+1-s_P(\xi):
\end{equation}
a protocol that nearly succeeds on $\xi$ announces a rate of at least $R$ only about as often as its branches of rate at least $R$ succeed.

Compression and state merging both fit this definition, with $J$ a finite set of outcomes that every party learns. The variable-rate versions of the other tasks are defined where we need them.
\begin{itemize}
\item \emph{Variable-length codes}, as defined above. The success function is labelled by the rate $-\ell_j/n$ of $j$, and it is coherent, because $\sum_kK_{jk}^\dagger K_{jk}=\Enc_j^*(\Dec_j^*(\1))=\Enc_j^*(\1)$, which is the POVM element of the outcome $j$.
\item \emph{Variable-cost state merging.} In the setting of \zcref{def:merging}, a one-way LOCC instrument $\{\cM_j\}_{j\in J}$, supplied with $\Phi_{N_0}$, where $\cM_j$ has target $\Phi_{N_1^{(j)}}$ on $A_1^{(j)}B_1^{(j)}$, cost $\log N_0-\log N_1^{(j)}$ and rate $-\frac1n(\log N_0-\log N_1^{(j)})$. For a state $\xi$ with purification $\psi_\xi$ on $A^nB^nZ$, put $\phi_\xi:=\psi_\xi\otimes\Phi_{N_0}$ and $t_{\xi,j}:=\hat\psi_\xi\otimes\Phi_{N_1^{(j)}}$. For $|J|=1$ these are the state merging protocols of \zcref{def:merging}. As there, the natural error is the trace distance to the target, now averaged over the outcomes,
\[
\varepsilon(\xi):=\sum_j\frac12\norm{(\cM_j\otimes\mathrm{id}_Z)(\proj{\phi_\xi})-\Tr\big(\cM_j(\xi\otimes\Phi_{N_0})\big)\proj{t_{\xi,j}}}_1 .
\]
However, $1-\varepsilon$ is in general not a sum of squares $|\Tr(K\xi)|^2$, i.e.\ not coherent, and the proof of \zcref{lem:decoherence} below uses this form. We therefore take as success function the overlap with the target,
\[
s(\xi):=\sum_j\bra{t_{\xi,j}}(\cM_j\otimes\mathrm{id}_Z)(\proj{\phi_\xi})\ket{t_{\xi,j}} .
\]
Since the targets are pure, the Fuchs--van de Graaf inequalities give $1-s\le\varepsilon\le(1-s)^{1/2}$. So $s\to1$ iff $\varepsilon\to0$, and our results hold for both criteria.

To see that $s$ is coherent, let $K_{jk}$ be Kraus operators of $\cM_j$, let $V$ relabel $A^n$ as Bob's $\hat A^n$, and let $\tilde K_{jk}:=(V^\dagger\otimes\bra{\Phi_{N_1^{(j)}}})K_{jk}(\1\otimes\ket{\Phi_{N_0}})$, an operator on $A^nB^n$. Then $\bra{t_{\xi,j}}K_{jk}\otimes\1_Z\ket{\phi_\xi}=\bra{\psi_\xi}\tilde K_{jk}\otimes\1_Z\ket{\psi_\xi}=\Tr(\tilde K_{jk}\xi)$, so $s(\xi)=\sum_{j,k}|\Tr(\tilde K_{jk}\xi)|^2$, labelled by the rate of $j$, and $\sum_k\tilde K_{jk}^\dagger\tilde K_{jk}\le(\1\otimes\bra{\Phi_{N_0}})\cM_j^*(\1)(\1\otimes\ket{\Phi_{N_0}})$, the POVM element of $j$.
\end{itemize}

Entanglement distillation with a variable yield \cite[Def.~2]{takagi_universal_2026} also fits \zcref{def:vrate}, with a linear success function: if the outcome $j$ should produce the maximally entangled state $\Phi_{L_j}$, it contributes the overlap of its output with $\Phi_{L_j}$. Such protocols achieve the distillable entanglement $E_D(\rho)$ on every i.i.d.\ source $\rho^{\otimes n}$ \cite[Thm.~3]{tirone_universal_2026}, \cite[Thm.~4]{takagi_universal_2026}. We do not treat this task here.

The question of this section is whether a task has protocols of the following kind.

\begin{definition}[Adaptive rates]\label{def:adaptive}
Consider a task with variable-rate protocols on $\cH$ (\zcref{def:vrate}), and let $\Rs(\fS[\cK])$ be the optimal universal rate of its fixed-rate protocols on the de Finetti class of $\cK$ (\zcref{def:achieve,def:Kdf}). For $\delta\ge0$, variable-rate protocols $P_n\in\cP_n$, defined for all large $n$, are \emph{adaptive up to $\delta$} if they are uniformly successful (\zcref{def:vrate}) and, for every nonempty closed $\cK\subseteq\cD(\cH)$, every source $\omega\in\fS[\cK]$ and every $\delta'>\delta$,
\[
\Prob\big[r_{P_n}(\omega_n)\ge\Rs(\fS[\cK])-\delta'\big]\to1 .
\]
They are \emph{adaptive} if they are adaptive up to $0$, i.e.\ if this holds for every $\delta'>0$. The task \emph{admits adaptive rates} if for every $\delta>0$ there are protocols that are adaptive up to $\delta$, in particular if there are adaptive protocols.
\end{definition}

The protocols do not depend on $\cK$, so for a given source the condition is strongest for the smallest closed $\cK$ with $\omega\in\fS[\cK]$. On an i.i.d.\ source $\vartheta^{\otimes n}$ it asks for the rate $\Rs(\fS[\{\vartheta\}])$, which is the i.i.d.\ rate $\Rid\vartheta$ for all tasks considered below. For tasks on cq states, as in \zcref{sec:cqsw}, all states and sources are cq, also in the supremum in \zcref{def:vrate}(c), and $\cD(\cH)$ is replaced by $\cD_{\mathrm{cq}}$. A protocol may have a constant rate and still several outcomes. In each of our tasks it can be replaced by a fixed-rate protocol as defined in the earlier sections, with at least the same rate and a success function that is at least as large on every state: forget the outcome or, for codes, combine the messages as in the proof of \zcref{cor:nogocm}. So $\Rs$ has the same meaning as before.

\subsection{Measuring the rate decoheres}\label{sec:decoherence}

Let $\xi=\sum_ip_i\xi_i$, and let $\psi_i$ purify $\xi_i$. Then $\sum_i\sqrt{p_i}\,\psi_i\otimes\ket i$ purifies $\xi$, and its reference holds the label $i$ coherently. A coherent success function judges the protocol by its overlap with this vector, so it asks the protocol to leave the label coherent. A variable-rate protocol announces its rate. If the law of the rate depends on $i$, the announcement carries information about $i$, and the protocol loses the coherence by which it is judged. The following lemma makes this quantitative. It needs no property of the task beyond coherence of the success function.

\begin{lemma}[Rate decoherence]\label{lem:decoherence}
Let $P$ be a variable-rate protocol on $n$ sites with a coherent success function (\zcref{def:vrate}), let $\xi=\sum_{i=1}^mp_i\xi_i$ be a convex decomposition of a state on $\cH^{\otimes n}$, let $R\in\mathbb R$, and put $a_i:=\Prob[r_P(\xi_i)\ge R]$. Then
\[
s_P(\xi)\le\Big(\sum_ip_i\sqrt{a_i}\Big)^2+\Big(\sum_ip_i\sqrt{1-a_i}\Big)^2,\qquad\text{hence}\qquad1-s_P(\xi)\ge\sum_ip_ia_i^2-\Big(\sum_ip_ia_i\Big)^2,
\]
the variance of $a_i$ under $i\sim p$. In particular, for two components with weights $p_1=p$ and $p_2=1-p$, $1-s_P(\xi)\ge p(1-p)(a_1-a_2)^2$.
\end{lemma}

\begin{proof}
Write $s_P(\xi)=\norm{v(\xi)}^2$ with the vector $v(\xi):=(\Tr(K_k\xi))_k$, which depends linearly on $\xi$. Split $v=v^\ge+v^<$, where $v^\ge$ keeps the entries with labels $r_k\ge R$ and $v^<$ those with $r_k<R$, and all other entries are set to $0$. Both parts are linear in $\xi$, and they are orthogonal because every index $k$ has only one label. So $s_P(\xi)=\norm{\sum_ip_iv^\ge(\xi_i)}^2+\norm{\sum_ip_iv^<(\xi_i)}^2$. By \zcref{def:vrate}(b), $\norm{v^\ge(\xi_i)}^2=s_{P,\ge R}(\xi_i)\le a_i$ and $\norm{v^<(\xi_i)}^2=s_{P,<R}(\xi_i)\le1-a_i$, and the triangle inequality gives the first bound. For the second, let $u_i:=(\sqrt{a_i},\sqrt{1-a_i})\in\mathbb R^2$, a unit vector. The first bound says $s_P(\xi)\le\norm{\sum_ip_iu_i}^2$, and
\[
1-\Big\|\sum_ip_iu_i\Big\|^2=\sum_{i,j}p_ip_j\big(1-\langle u_i,u_j\rangle\big)=\frac12\sum_{i,j}p_ip_j\norm{u_i-u_j}^2 .
\]
Since $a_i-a_j=u_{i,1}^2-u_{j,1}^2=-(u_{i,2}^2-u_{j,2}^2)$, the Cauchy--Schwarz inequality gives $|a_i-a_j|=\frac12\sum_{l=1,2}|u_{i,l}-u_{j,l}|\,(u_{i,l}+u_{j,l})\le\frac12\norm{u_i-u_j}\norm{u_i+u_j}\le\norm{u_i-u_j}$. Hence $1-s_P(\xi)\ge\frac12\sum_{i,j}p_ip_j(a_i-a_j)^2$, which is the variance.
\end{proof}

For a linear success function nothing of this kind holds: there $s_P(\xi)=\sum_ip_is_P(\xi_i)$, so a protocol that succeeds on every component succeeds on the mixture, whatever it does with the rate. For a coherent success function the lemma says that a protocol which succeeds on a mixture must have nearly the same law of the rate on all components. To turn this into a statement about rates, we need a converse that bounds the rate on a single component. The weakest one we can use is the following.

\begin{definition}[Variable rate does not help an i.i.d.\ source]\label{def:vc}
A task with variable-rate protocols satisfies \emph{\textup{(VC)}} if for every $\vartheta\in\cD(\cH)$, every $R>\Rid{\vartheta}$ and every sequence of variable-rate protocols $P_n\in\cP_n$ with $s_{P_n}(\vartheta^{\otimes n})\to1$, we have $\Prob[r_{P_n}(\vartheta^{\otimes n})\ge R]\to0$. Here $\Rid{\vartheta}$ is the i.i.d.\ rate of the fixed-rate protocols (\zcref{def:achieve}).
\end{definition}

A fixed-rate protocol is the special case in which the rate is a constant $r_{P_n}$. The probability in (VC) is then $0$ or $1$, so for these protocols (VC) says that $r_{P_n}<R$ for all large $n$ if they succeed on $\vartheta^{\otimes n}$. This is slightly more than the definition of the i.i.d.\ rate, which only says that $r_{P_n}<R$ for infinitely many $n$: it does not exclude that successful protocols have rate at least $R$ along a subsequence of $n$. For general variable-rate protocols, (VC) says that a rate of at least $R$ occurs only with vanishing probability: on a single i.i.d.\ source, a variable rate cannot beat the best fixed rate.

\begin{theorem}[Success on a mixture limits every component to the worst rate]\label{thm:nogo}
Consider a task with variable-rate protocols whose success functions are coherent (\zcref{def:vrate}). The following are equivalent:
\begin{enumerate}[label=(\alph*)]
\item the task satisfies \textup{(VC)} (\zcref{def:vc});
\item for all $\vartheta_1,\vartheta_2\in\cD(\cH)$, $p\in(0,1)$ and $R>\Rid{\vartheta_2}$, every sequence of variable-rate protocols $P_n$ with $s_{P_n}(p\vartheta_1^{\otimes n}+(1-p)\vartheta_2^{\otimes n})\to1$ satisfies $\Prob[r_{P_n}(\vartheta_1^{\otimes n})\ge R]\to0$.
\end{enumerate}
If they hold, then for all $\vartheta_1,\dots,\vartheta_m\in\cD(\cH)$, weights $p_i>0$ and $R>\min_i\Rid{\vartheta_i}$, every sequence of variable-rate protocols $P_n$ with $s_{P_n}(\sum_ip_i\vartheta_i^{\otimes n})\to1$ satisfies
\begin{equation}\label{eq:nogo}
\Prob\big[r_{P_n}(\vartheta_i^{\otimes n})\ge R\big]\to0\qquad\text{for every }i .
\end{equation}
\end{theorem}

\begin{proof}
(b)$\Rightarrow$(a): take $\vartheta_1=\vartheta_2=\vartheta$.

(a)$\Rightarrow$(b) is the case $m=2$ of \eqref{eq:nogo}, which we prove from (a). The square root of a coherent success function is convex, since $s_P^{1/2}=\norm{v(\cdot)}$ is the norm of a vector that depends linearly on the state. So $p_j\big(1-s_{P_n}(\vartheta_j^{\otimes n})^{1/2}\big)\le1-s_{P_n}(\xi_n)^{1/2}\to0$ for the mixture $\xi_n:=\sum_ip_i\vartheta_i^{\otimes n}$ and every $j$: the protocols succeed on every component. Choose $j$ with $\Rid{\vartheta_j}<R$. By (VC), $a_{j,n}:=\Prob[r_{P_n}(\vartheta_j^{\otimes n})\ge R]\to0$. For every $i$, the variance in \zcref{lem:decoherence} is $\frac12\sum_{l,l'}p_lp_{l'}(a_{l,n}-a_{l',n})^2\ge p_ip_j(a_{i,n}-a_{j,n})^2$, so $p_ip_j(a_{i,n}-a_{j,n})^2\le1-s_{P_n}(\xi_n)\to0$, and hence $a_{i,n}\to0$.
\end{proof}

So for a coherent task with (VC), a protocol that succeeds on $\frac12(\vartheta_1^{\otimes n}+\vartheta_2^{\otimes n})$ achieves on $\vartheta_1^{\otimes n}$ no rate above $\min\{\Rid{\vartheta_1},\Rid{\vartheta_2}\}$, although $\vartheta_1^{\otimes n}$ alone can be served at $\Rid{\vartheta_1}$. If the task is controlled by a statistic with symbol $h$, then $\min_ih(\vartheta_i)$ is the optimal rate of the mixture $\sum_ip_i\vartheta_i^{\otimes n}$ as a single source (\zcref{thm:stat}(d)). But then no protocol achieves on every source the optimal rate of the smallest de Finetti class containing it: it would have to reach rate about $h(\vartheta_1)$ on $\vartheta_1^{\otimes n}$ and also succeed on $\frac12(\vartheta_1^{\otimes n}+\vartheta_2^{\otimes n})$, which (b) excludes when $h(\vartheta_2)<h(\vartheta_1)$.

It remains to establish (VC) for certain tasks. For a task controlled by a statistic, (VC) needs a converse for the high-rate branches of a variable-rate protocol. The converse \zcref[noname]{St2} is a statement about fixed-rate protocols, and with a constant $c>1$ it only says that a protocol of too high a rate cannot succeed, not that it fails with probability close to $1$. We therefore make two further assumptions, which hold in our examples. The first is that \zcref[noname]{St2} holds with $c=1$. This is a strong converse: if $h(\vartheta)<R$, then the success functions of protocols of rate at least $R$ tend to $0$ on $\vartheta^{\otimes n}$, since $Y_n$ concentrates at $h(\vartheta)$. The second assumption lets us replace the high-rate branches of a variable-rate protocol by a fixed-rate protocol.

\begin{definition}[Truncation property]\label{def:truncation}
A task with variable-rate protocols on $\cH$ with labelled success functions (\zcref{def:vrate}) has the \emph{truncation property} if for every $n$, every variable-rate $P\in\cP_n$ and every $R\in\mathbb R$ such that at least one label of $P$ is at least $R$, there is a fixed-rate $Q\in\cP_n$ with $r_Q\ge R$ and $s_Q(\xi)\ge s_{P,\ge R}(\xi)$ for every state $\xi$. Here $s_{P,\ge R}$ is the part of the success function with labels at least $R$, as in \zcref{def:vrate}(b).
\end{definition}

Truncation holds when a variable-rate protocol is a measurement followed by fixed-rate protocols, and fixed-rate protocols of rate at least $R$ can be combined under classical control into one of rate at least $R$: keep the branches of rate at least $R$, combine them, and let the other branches fail.

\begin{proposition}[A sufficient condition for \textup{(VC)}]\label{prop:vcsufficient}
Consider a task with variable-rate protocols with labelled success functions (\zcref{def:vrate}), whose fixed-rate protocols are controlled by a de Finetti statistic $(Y_n,h)$ (\zcref{def:dfstat,def:stat}). Suppose that the converse \zcref[noname]{St2} holds with the constant $c=1$ (the constant in \zcref[noname]{St1} may be larger), and that the task has the truncation property (\zcref{def:truncation}). Then for every $R\in\mathbb R$ and $\delta>0$ there are numbers $\epsilon_n\to0$ such that every variable-rate $P\in\cP_n$ and every permutation-invariant state $\xi$ satisfy
\begin{equation}\label{eq:Co}
s_{P,\ge R}(\xi)\le2\,\Prob_\xi\big[Y_n\ge R-\delta\big]+\epsilon_n .
\end{equation}
Consequently, the task satisfies \textup{(VC)}. If the success functions are coherent, the conclusions of \zcref{thm:nogo} hold.
\end{proposition}

\begin{proof}
If no label of $P$ is at least $R$, then $s_{P,\ge R}=0$. Otherwise let $Q$ be the fixed-rate protocol of the truncation property, with $r_Q\ge R$ and $s_Q\ge s_{P,\ge R}$. Put $g:=\Prob_\xi[Y_n\ge R-\delta]$. \zcref[noname]{St2} with $c=1$ says $(1-s_Q(\xi))^{1/2}\ge\max\{0,1-g-\eta'_n\}$, so $1-s_Q(\xi)\ge(\max\{0,1-g-\eta'_n\})^2\ge1-2(g+\eta'_n)$, i.e.\ $s_{P,\ge R}(\xi)\le s_Q(\xi)\le2g+2\eta'_n$. So \eqref{eq:Co} holds with $\epsilon_n:=2\eta'_n$.

For (VC), let $R>\Rid{\vartheta}=h(\vartheta)$ (\zcref{thm:stat}(b)), put $\delta:=(R-h(\vartheta))/2$, and let $s_{P_n}(\vartheta^{\otimes n})\to1$. By \eqref{eq:highrate} and \eqref{eq:Co},
\[
\Prob\big[r_{P_n}(\vartheta^{\otimes n})\ge R\big]\le1-s_{P_n}(\vartheta^{\otimes n})+2\,\Prob_{\vartheta^{\otimes n}}\big[Y_n\ge h(\vartheta)+\delta\big]+\epsilon_n\to0,
\]
by the concentration property \zcref[noname]{dfC} of the statistic.
\end{proof}

\zcref[noname]{St2} holds with $c=1$ in all our examples. For Stein's lemma, compression and purity distillation, the proofs in \zcref{sec:tasks} even bound $\Prob_\xi[Y_n<R-\delta]$ by $1-s_P(\xi)$ plus a term that tends to $0$, without the square root; the constant $c=2$ in \zcref{cor:comp} only comes from \zcref[noname]{St1}.

\begin{corollary}[Compression and state merging of mixtures]\label{cor:nogocm}
Variable-length codes and variable-cost state merging protocols (\zcref{sec:vrdef}) satisfy the hypotheses of \zcref{prop:vcsufficient}, with the Schur entropy and the empirical conditional entropy of \eqref{eq:stats} as statistics, $-\hat S_n$ and $-\hat S_n(A|B)$. Consequently, for states $\vartheta_1,\dots,\vartheta_m$ and weights $p_i>0$:
\begin{enumerate}[label=(\alph*)]
\item every sequence of variable-length codes whose entanglement fidelity on $\sum_ip_i\vartheta_i^{\otimes n}$ tends to $1$ satisfies $\Prob[\ell<nb]\to0$ on every $\vartheta_i^{\otimes n}$ and for every $b<\max_kS(\vartheta_k)$, where $\ell$ is the length of the message;
\item every sequence of variable-cost state merging protocols whose error on $\sum_ip_i\vartheta_i^{\otimes n}$ tends to $0$ satisfies $\Prob[\mathrm{cost}<nb]\to0$ on every $\vartheta_i^{\otimes n}$ and for every $b<\max_kS(A|B)_{\vartheta_k}$.
\end{enumerate}
\end{corollary}

\begin{proof}
Both success functions are coherent (\zcref{sec:vrdef}), and the fixed-rate protocols are controlled by the respective statistics: for codes this is \zcref{cor:comp}, and for state merging with the overlap success function $s$ it is \zcref{cor:merge}, since $s\to1$ iff $\varepsilon_\cM\to0$ and \zcref[noname]{St1} is unchanged up to the constant. So $\Rid{\vartheta}=-S(\vartheta)$ and $\Rid{\vartheta}=-S(A|B)_\vartheta$ by \zcref{thm:stat}(b).

The fixed-rate protocols are those whose rate does not depend on the outcome. A variable-length code of constant length is a code of size $M|J|$ in the sense of \zcref{def:codes}, by the direct-sum construction below with $J_R=J$, and a variable-cost state merging protocol of constant cost becomes a state merging protocol (\zcref{def:merging}) with the same overlap success function once $j$ is forgotten. So the results of \zcref{sec:tasks} apply to them.

\emph{\zcref[noname]{St2} with $c=1$.} For codes of rate at least $R$, the proof of \zcref{cor:comp} gives $\Prob_\xi[-\hat S_n<R-\delta]\le1-s(\xi)+2t\le(1-s(\xi))^{1/2}+2t$ on permutation-invariant $\xi$, with $t^2=(n+d)^{c_d}2^{-n\delta}$. For state merging protocols of cost at most $-nR$, \zcref{lem:mergeconv} gives $\Prob_\xi[\hat S_n(A|B)\ge-R+\delta]\le\varepsilon_\cM(\xi)+2t'_n\le(1-s(\xi))^{1/2}+2t'_n$.

\emph{Truncation for codes.} Let $J_R:=\{j:-\ell_j/n\ge R\}\ne\emptyset$. Every $j\in J_R$ has $M_j\le2^{-nR}/|J|$, so $M:=\sum_{j\in J_R}M_j\le2^{-nR}$. Write $\mathbb C^M=\bigoplus_{j\in J_R}\mathbb C^{M_j}$ with projectors $E_j$ onto the summands, fix a state $\tau$ on $\mathbb C^M$, and let
\[
\Enc(X):=\sum_{j\in J_R}\Enc_j(X)+\Tr\Big(\sum_{j\notin J_R}\Enc_j(X)\Big)\,\tau,\qquad\Dec(Y):=\sum_{j\in J_R}\Dec_j(E_jYE_j),
\]
with $\Enc_j(X)$ placed in the $j$-th summand. Both maps are channels, so $(\Enc,\Dec)$ is a code of rate $-\frac1n\log M\ge R$. The channel $\Dec\circ\Enc$ is $\sum_{j\in J_R}\Dec_j\circ\Enc_j$ plus a completely positive map, and the entanglement fidelity is linear in the channel and non-negative on completely positive maps, so $F_e(\xi,\Dec\circ\Enc)\ge\sum_{j\in J_R}\sum_k|\Tr(K_{jk}\xi)|^2=s_{P,\ge R}(\xi)$.

\emph{Truncation for state merging.} Let $J_R$ be the set of outcomes of cost at most $-nR$, and $N_1:=\min_{j\in J_R}N_1^{(j)}$. On an outcome $j\in J_R$, convert $\Phi_{N_1^{(j)}}$ on $A_1^{(j)}B_1^{(j)}$ into $\Phi_{N_1}$ on $A_1B_1$ by a one-way LOCC channel $\Gamma_j$. For instance, with $L:=N_1^{(j)}$, $L':=N_1$, indices taken modulo $L$ and $S_k:=\{k,k+1,\dots,k+L'-1\}$, Alice applies the instrument with Kraus operators $L'^{-1/2}\sum_{i\in S_k}\ket{i-k}\bra i$, $k=0,\dots,L-1$, which is complete because every $i$ lies in exactly $L'$ of the sets $S_k$, and Bob, told $k$, maps $\ket i\mapsto\ket{i-k}$ for $i\in S_k$ and outputs a fixed state on inputs orthogonal to these vectors. Every outcome $k$ occurs with probability $1/L$ and leaves $\Phi_{L'}$. On the other outcomes, replace $A_1^{(j)}B_1^{(j)}$ by a fixed state on $A_1B_1$. Then forget $j$. The result is a fixed-cost state merging protocol of cost $\log N_0-\log N_1\le-nR$. Since $\Gamma_j(\Phi_{N_1^{(j)}})=\Phi_{N_1}$, the operator $G_j:=\Gamma_j^*(\Phi_{N_1})$ satisfies $0\le G_j\le\1$ and $\bra{\Phi_{N_1^{(j)}}}G_j\ket{\Phi_{N_1^{(j)}}}=1$, so $G_j\ge\Phi_{N_1^{(j)}}$. Hence the overlap of branch $j\in J_R$ with the new target $\hat\psi_\xi\otimes\Phi_{N_1}$ is at least its overlap with $t_{\xi,j}$, and the success function of the new protocol is at least $s_{P,\ge R}(\xi)$.

The statements (a) and (b) are \eqref{eq:nogo}, with the rate $R$ equal to minus the level, which exceeds $\min_k\Rid{\vartheta_k}$. For state merging we also use that the success function tends to $1$ iff the error tends to $0$.
\end{proof}

For compression, \zcref{cor:nogocm}(a) says that a variable-length code which reliably compresses $\frac12(\vartheta_1^{\otimes n}+\vartheta_2^{\otimes n})$, with $S(\vartheta_1)<S(\vartheta_2)$, uses at least about $nS(\vartheta_2)$ qubits also for compressing $\vartheta_1^{\otimes n}$ alone. For the mixture this cost is optimal (\zcref{thm:stat}(d)), but for $\vartheta_1^{\otimes n}$ it is not: a code that only has to compress i.i.d.\ sources needs only about $nS(\vartheta_1)$ qubits there. The first bound of \zcref{lem:decoherence} shows what happens to a code that compresses each component reliably and adapts its length: if it uses fewer than $n(S(\vartheta_2)-\delta)$ qubits on $\vartheta_1^{\otimes n}$ and more on $\vartheta_2^{\otimes n}$, each with probability tending to $1$, then $a_1\to1$ and $a_2\to0$ for the rate $R=-(S(\vartheta_2)-\delta)$, and its entanglement fidelity on the mixture is at most $\frac14+\frac14=\frac12$ in the limit. The code that first measures which component is present and then compresses it reaches this value asymptotically.

By \zcref{cor:nogocm}, compression and state merging do not admit adaptive rates, as soon as $d\ge2$ and $d_A\ge2$, respectively.

\subsection{Rates that the announcing party cannot see}\label{sec:onesided}

For linear success functions the obstruction of \zcref{sec:decoherence} disappears, but there is a second one. In a one-way protocol, the rate is part of Alice's message, so its law depends only on her marginal. If we replace Bob's systems by systems that are independent of hers, she cannot notice it, and she announces the same rate as before. But now little or nothing can be achieved. So a protocol that succeeds on every source must, with probability tending to $1$, announce at most the rate that is possible without any correlation with Bob. We show this for classical compression with quantum side information.

\emph{Variable-length cq Slepian--Wolf coding} is as in \zcref{def:cqsw}, but with a finite set of messages $m$ that have lengths $\ell(m)\ge0$ with $\sum_m2^{-\ell(m)}\le1$, as for a prefix-free code. The rate is $-\ell(m)/n$, and the success function is linear and labelled by $m$. If all lengths are equal to $\ell$, there are at most $2^\ell$ messages.

\begin{proposition}[The announced length on an uncorrelated state]\label{prop:onesided}
Let $P$ be a variable-length cq Slepian--Wolf protocol on $n$ sites (\zcref{sec:onesided}), with success function $s_P$ (\zcref{def:vrate}). Let $\xi$ be a cq state on $n$ sites, $p$ the distribution of Alice's string $x$ in $\xi$, and $\beta$ a state on $\cH_B^{\otimes n}$. Then for all $a,a'\ge0$ the length $\ell$ of the message on $\xi$ satisfies
\[
\Prob[\ell\le a]\le1-s_P(\xi_{X^n}\otimes\beta)+2^{a-a'}+\Prob_{x\sim p}\big[p(x)>2^{-a'}\big].
\]
\end{proposition}

\begin{proof}
The length is a function of Alice's message, so its law is the same on $\xi$ and on $\xi':=\xi_{X^n}\otimes\beta$. Let $s_{\le a}$ be the part of the success function that comes from messages with $\ell(m)\le a$. By \eqref{eq:highrate} with $R=-a/n$, $\Prob[\ell\le a]\le s_{\le a}(\xi')+1-s_P(\xi')$. There are at most $2^a$ messages with $\ell(m)\le a$, because $\sum_m2^{-\ell(m)}\le1$. In
\[
s_{\le a}(\xi')=\sum_xp(x)\sum_{m:\ell(m)\le a}P(m|x)\Tr(D^m_x\beta),
\]
the strings with $p(x)>2^{-a'}$ contribute at most $\Prob_{x\sim p}[p(x)>2^{-a'}]$, and the others at most $2^{-a'}\sum_{m:\ell(m)\le a}\sum_x\Tr(D^m_x\beta)\le2^{a-a'}$.
\end{proof}

\begin{corollary}[No adaptive rates for cq Slepian--Wolf coding]\label{cor:onesided}
Let $P_n$ be variable-length cq Slepian--Wolf protocols (\zcref{sec:onesided}) that are uniformly successful (\zcref{def:vrate}). For every cq state $\vartheta$ and every $\delta>0$, the length of the message on $\vartheta^{\otimes n}$ is at least $n(S(\vartheta_X)-\delta)$ with probability tending to $1$, where $S(\vartheta_X)$ is the entropy of Alice's letter. If $d_X,d_B\ge2$, variable-length cq Slepian--Wolf coding does not admit adaptive rates (\zcref{def:adaptive}).
\end{corollary}

\begin{proof}
Let $a:=n(S(\vartheta_X)-\delta)$ and $a':=n(S(\vartheta_X)-\frac\delta2)$; if $a<0$ there is nothing to prove. Apply \zcref{prop:onesided} to $\xi=\vartheta^{\otimes n}$ and any $\beta$. The first term of the bound tends to $0$ because the protocols are uniformly successful, and the second is $2^{-n\delta/2}$. The third tends to $0$ by the law of large numbers: $\Prob_{x\sim p}[-\frac1n\log p(x)<S(\vartheta_X)-\frac\delta2]\to0$ for the product distribution $p$ of the string.

It remains to give a state for which protocols that are adaptive up to $\frac12$ would have to do better. The state $\vartheta:=\frac12\sum_{x\in\{0,1\}}\proj x\otimes\proj x$ has $H(X|B)_\vartheta=0$, so the optimal cost on $\fS[\{\vartheta\}]$ is $0$ by \zcref{cor:cqsw}, but $S(\vartheta_X)=1$.
\end{proof}

So in Slepian--Wolf coding of an i.i.d.\ source, one-way protocols that have to succeed on every source send a message at least as long as if Bob had no side information. Cq Slepian--Wolf coding is controlled by a statistic, hence de Finetti-tight and compound-tight, and its success function is linear; the example shows that all this together does not imply adaptive rates. \zcref{cor:onesided} is about protocols that succeed on \emph{every} source. On a smaller class of sources, Alice's marginal may say more. But the class of all i.i.d.\ sources is still too large, as we show next.

\subsection{Sources with a single rate}\label{sec:singlerate}

The two obstructions are of different kinds. That of \zcref{sec:decoherence} needs a mixture of components with different rates, while that of \zcref{sec:onesided} compares two sources that may both be i.i.d. To separate them, we ask for protocols that only have to succeed on sources all of whose components have the same rate.

\begin{definition}[Single-rate sources]\label{def:singlerate}
Consider a task with variable-rate protocols on $\cH$ (\zcref{def:vrate}), with i.i.d.\ rate $\Rid{\vartheta}$ and optimal universal rates $\Rs$ of its fixed-rate protocols (\zcref{def:achieve}). A source $\omega$ is a \emph{single-rate source} for the task if, for every asymptotic de Finetti measure $\nu\in\fM(\omega)$, the function $\vartheta\mapsto\Rid{\vartheta}$ is $\nu$-almost surely constant; the constant may depend on $\nu$. The task \emph{admits adaptive rates on single-rate sources} if for every $\delta>0$ there are variable-rate protocols $P_n$, defined for all large $n$, such that for every single-rate source $\omega$ we have $s_{P_n}(\omega_n)\to1$ and
\[
\Prob\big[r_{P_n}(\omega_n)\ge\Rs(\fS[\cK])-\delta'\big]\to1\qquad\text{for every closed }\cK\text{ with }\omega\in\fS[\cK]\text{ and every }\delta'>\delta .
\]
\end{definition}

This is \zcref{def:adaptive} with the single-rate sources in place of all sources. Every source in $\fS[\{\rho\}]$ for a state $\rho$ is a single-rate source, in particular every i.i.d.\ source. For compression, where the rate is $-S(\vartheta)$, further examples are the mixtures of i.i.d.\ states over a set of states with equal entropy, such as a unitary orbit.

\paragraph{Compression.} On single-rate sources the obstruction of \zcref{sec:decoherence} disappears. The code of \zcref{cor:compression} projects onto the Schur blocks with $H(\lambda/n)\le s+\delta$. If $s$ is not given, the natural code measures the Schur entropy and uses the blocks that it finds. An exact measurement would do damage even on i.i.d.\ sources, on which the Schur entropy fluctuates. So the code measures only in which interval of width $\delta$ it lies, and a random position of the intervals ensures that no value is systematically close to a boundary. For i.i.d.\ sources, such a code is due to Hayashi and Matsumoto \cite[Thm.~1 and Sec.~IV]{hayashi_quantum_2002}, with windows for the normalised Young diagram instead of its entropy, and with the average Bures distance as criterion. Windows for the entropy do not disturb the coherence between components that have the same entropy but different spectra.
% Checked in arXiv:quant-ph/0202001v5: Thm. 1 (universal variable-length code for every family of i.i.d. ensembles, error tends to 0, Eq. (8) for the length), Sec. IV (randomly placed windows for the Young index, for d=2 intervals for the larger eigenvalue); their error criterion is the average Bures distance for an ensemble, not the entanglement fidelity.

\begin{theorem}[Schur code with a coarse header]\label{thm:coarsecode}
Let $\delta>0$ and $n\ge1$, put $m:=\lceil\log d/\delta\rceil+1$ and $U_n:=\{0,\frac\delta n,\frac{2\delta}n,\dots,\frac{(n-1)\delta}n\}$, and for $u\in U_n$ and $i\in\{0,\dots,m\}$ let
\[
\Pi^u_i:=\sum_{\lambda\in\Y_{n,d}:\ u+(i-1)\delta\,\le\,H(\lambda/n)\,<\,u+i\delta}P_\lambda ,
\]
with the projectors $P_\lambda$ of weak Schur sampling (\zcref{sec:SW}). For each $u$ these are orthogonal projectors with $\sum_i\Pi^u_i=\1$. Consider the variable-length code (\zcref{sec:vrdef}) whose encoder draws $u$ uniformly from $U_n$, measures $\{\Pi^u_i\}_i$, and sends $(u,i)$ together with the post-measurement state on $\Ran\Pi^u_i$, and whose decoder embeds $\Ran\Pi^u_i$ into $\cH^{\otimes n}$. For every state $\xi$ on $\cH^{\otimes n}$:
\begin{enumerate}[label=(\alph*)]
\item the length $\ell$ of the message satisfies $\ell\le n(\hat S_n+\delta)+\frac{d(d+1)}2\log(n+1)+\log(n(m+1))$, where $\hat S_n=H(\Lambda_n/n)$ is the Schur entropy, measured jointly with $(u,i)$;
\item the entanglement fidelity $F_e$ of the code on $\xi$ satisfies $\big|1-F_e-\E\min\{1,\frac1\delta|X-X'|\}\big|\le\frac1n$, where $X$ and $X'$ are independent random variables with the law of $\hat S_n$ under $\xi$.
\end{enumerate}
Consequently, for every source $\omega$, the entanglement fidelity of these codes on $\omega_n$ tends to $1$ iff $\omega$ is a single-rate source for compression, i.e.\ iff the entropy $S$ is $\nu$-almost surely constant for every $\nu\in\fM(\omega)$. In particular, compression admits adaptive rates on single-rate sources (\zcref{def:singlerate}).
\end{theorem}

\begin{proof}
The intervals $[u+(i-1)\delta,u+i\delta)$ with $0\le i\le m$ cover $[0,\log d]$, because $u<\delta$ and $m\delta\ge\log d+\delta$. The outcomes of the code are the pairs $(u,i)$ with $\Pi^u_i\ne0$, at most $n(m+1)$ in number, with $\Enc_{(u,i)}(X)=\frac1n\Pi^u_iX\Pi^u_i$.

(a) The projector $\Pi^u_i$ is below that of the event $\{-\hat S_n\ge-(u+i\delta)\}$, so $\Tr\Pi^u_i\le(n+1)^{d(d+1)/2}\,2^{n(u+i\delta)}$ by \zcref{lem:counting}(a) with $\tau=\1$. Every $P_\lambda$ lies below exactly one $\Pi^u_i$, so $\Lambda_n$ can be measured jointly with $(u,i)$, and on the outcome $(u,i)$ we have $\hat S_n\ge u+(i-1)\delta$. Since $\ell=\log\Tr\Pi^u_i+\log|J|$ with $|J|\le n(m+1)$, this gives the claim.

(b) The code implements the channel $\frac1n\sum_u\cN^u$ with the pinchings $\cN^u(X):=\sum_i\Pi^u_iX\Pi^u_i$. For a fixed state, the entanglement fidelity is linear in the channel (\zcref{def:codes}), so the fidelity of the code is the average over $u$ of the fidelities of the channels $\cN^u$. The fidelity of $\cN^u$ on $\xi$ is $\sum_i(\Tr\Pi^u_i\xi)^2$, the probability that $X$ and $X'$ lie in the same interval for the position $u$. Fix two values $x\le x'$ of $\hat S_n$. If $x'-x\ge\delta$, they lie in different intervals for every $u$. Otherwise they lie in different intervals iff some point of $u+\delta\mathbb Z$ lies in $(x,x']$. The points of $\frac\delta n\mathbb Z$ in $(x,x']$ belong to different $u\in U_n$, because $x'-x<\delta$, and their number differs from $\frac n\delta(x'-x)$ by at most $1$. So the fraction of positions $u$ that separate $x$ and $x'$ differs from $\min\{1,\frac1\delta|x-x'|\}$ by at most $\frac1n$. Average over $X$ and $X'$.

\emph{Consequences.} Let $(\mu_n)$ be a de Finetti sequence for $\omega$, let $\kappa_n$ be the law of $\hat S_n$ under $\omega_n$, and $\kappa'_n:=S_*\mu_n$ the law of $S(\vartheta)$ for $\vartheta\sim\mu_n$, both on $[0,\log d]$. By \zcref{lem:localmoments}(a) and \zcref{lem:schur}(a), $\int g\,d\kappa_n-\int g\,d\kappa'_n\to0$ for every continuous $g$. Hence $\iint c\,d\kappa_nd\kappa_n-\iint c\,d\kappa'_nd\kappa'_n\to0$ for $c(x,x')=g(x)g'(x')$ with continuous $g,g'$, and by the Stone--Weierstrass theorem for every continuous $c$ on $[0,\log d]^2$. For $c(x,x')=\min\{1,\frac1\delta|x-x'|\}$, (b) gives
\[
1-F_e(\omega_n)-\iint\min\Big\{1,\frac{|S(\vartheta)-S(\vartheta')|}\delta\Big\}\,d\mu_n(\vartheta)\,d\mu_n(\vartheta')\ \to\ 0,
\]
where $F_e(\omega_n)$ is the entanglement fidelity of the code on $\omega_n$. If $\mu_{n_j}\to\nu$ weakly, then also $\mu_{n_j}\otimes\mu_{n_j}\to\nu\otimes\nu$, and since the integrand is continuous, the double integral converges along $n_j$ to the one for $\nu$, which is $0$ iff $S$ is $\nu$-almost surely constant. So if $F_e(\omega_n)\to1$, then $\omega$ is a single-rate source. Conversely, if $\omega$ is a single-rate source, every subsequence has a further subsequence along which $\mu_n$ converges weakly and hence $F_e(\omega_n)\to1$, so $F_e(\omega_n)\to1$.

By \zcref{cor:comp} the i.i.d.\ rate is $-S$, so the single-rate sources are those of the equivalence, and the codes succeed on them. Let $\omega\in\fS[\cK]$ for a nonempty closed $\cK$, and $s:=\max_{\vartheta\in\cK}S(\vartheta)$, so that $\Rs(\fS[\cK])=-s$ by \zcref{thm:stat}(b). For every $\eta>0$, $\Prob[\hat S_n>s+\eta]\to0$ by \zcref{cor:taskstats}(a), so by (a) the rate $-\ell/n$ is at least $-s-\delta-2\eta$ with probability tending to $1$. Since $\eta$ is arbitrary, the conditions of \zcref{def:singlerate} hold for $\delta$.
\end{proof}

So the only thing that the code destroys is the coherence between components of different entropy. A code that preserves it on a mixture of finitely many i.i.d.\ states $\vartheta_k^{\otimes n}$ needs about $n\max_kS(\vartheta_k)$ qubits also for compressing each $\vartheta_k^{\otimes n}$ alone, i.e.\ it does not adapt (\zcref{cor:nogocm}(a)).

\paragraph{The other tasks.} For cq Slepian--Wolf coding, where the announcing party cannot see the rate (\zcref{sec:onesided}), it does not help to restrict the class of sources in this way. The same holds for state merging, which is subject to both obstructions.

\begin{corollary}[Tasks without adaptive rates on i.i.d.\ sources]\label{cor:singleno}
The following tasks, with the variable-rate protocols of \zcref{sec:vrdef,sec:decoherence,sec:onesided}, do not admit adaptive rates on single-rate sources (\zcref{def:singlerate}): state merging if $d_A,d_B\ge2$, and cq Slepian--Wolf coding if $d_X,d_B\ge2$. In each case there are two states $\vartheta_1,\vartheta_2$ such that, for every $\delta<\frac12$, no variable-rate protocols satisfy the conditions of \zcref{def:singlerate} for both i.i.d.\ sources $(\vartheta_1^{\otimes n})_n$ and $(\vartheta_2^{\otimes n})_n$.
\end{corollary}

\begin{proof}
I.i.d.\ sources are single-rate sources, so it suffices to give the two states. Let $\delta<\frac12$, suppose that $P_n$ satisfy the conditions for both i.i.d.\ sources, and let $\delta'\in(\delta,\frac12)$. In particular $s_{P_n}(\vartheta_i^{\otimes n})\to1$ for $i=1,2$.

\emph{cq Slepian--Wolf coding.} Let $\vartheta_1:=\frac12\sum_{x\in\{0,1\}}\proj x\otimes\proj x$ and $\vartheta_2:=\frac12\sum_{x\in\{0,1\}}\proj x\otimes\proj0$. On both sources Alice's string is uniformly distributed on $\{0,1\}^n$, so \zcref{prop:onesided} with $a=\frac n2$ and $a'=n$ shows that the length of the message on $\vartheta_1^{\otimes n}$ exceeds $\frac n2$ with probability tending to $1$. But $\Rs(\fS[\{\vartheta_1\}])=-H(X|B)_{\vartheta_1}=0$, so by \zcref{def:singlerate} the length would have to be at most $\delta'n<\frac n2$ with probability tending to $1$.

\emph{State merging.} Let $\Phi_2$ be a maximally entangled state of two qubits in $\cH_A\otimes\cH_B$, and let $\vartheta_1:=\Phi_2$ and $\vartheta_2:=(\Phi_2)_A\otimes(\Phi_2)_B$, so that $S(A|B)_{\vartheta_1}=-1$ and $S(A|B)_{\vartheta_2}=1$. The protocols are one-way, so the cost is a function of Alice's message, and its law is the same on $\vartheta_1^{\otimes n}$ and $\vartheta_2^{\otimes n}$. The success function tends to $1$ iff the error tends to $0$ (\zcref{sec:vrdef}), so by \zcref{cor:nogocm}(b) for the single state $\vartheta_2$ the cost is at least $\frac n2$ with probability tending to $1$. But $\Rs(\fS[\{\vartheta_1\}])=1$ by \zcref{cor:merge}, i.e.\ the optimal cost per site is $-1$, so by \zcref{def:singlerate} the cost would have to be at most $-(1-\delta')n<0$ with probability tending to $1$.
\end{proof}

For state merging this relies on one-way communication. In the example, neither party can tell the two states apart alone, but Bob could do so if Alice sent him a few of her sites, and he could then tell her the result. We do not study protocols in which Bob may reply.

\subsection{Reporting the statistic}\label{sec:report}

We turn to positive results. For a task controlled by a statistic (\zcref{def:stat}) there is an obvious variable-rate protocol: measure the statistic and take its value as the rate. This works if the measurement is allowed, and if it does not destroy what the success function asks for. We show that it works for three tasks, with the following variable-rate protocols.
\begin{itemize}
\item \emph{Variable-rate tests} against an alternative hypothesis $\cF$ (\zcref{def:alternative}). Such a test consists of operators $T_j\ge0$, $j\in J$, on $\cH^{\otimes n}$ with $\sum_jT_j\le\1$, and numbers $r_j$ with
\begin{equation}\label{eq:pvalue}
\max_{\sigma\in\cF_n}\ \sum_{j:r_j\ge R}\Tr(T_j\sigma)\le2^{-nR}\qquad\text{for every }R\in\mathbb R .
\end{equation}
On the outcome $j$ the test rejects the alternative hypothesis and reports the exponent $r_j$. With the remaining probability $1-\sum_j\Tr(T_j\xi)$ it accepts the alternative hypothesis. As in \zcref{sec:stein}, the success function is the probability of accepting the null hypothesis, i.e.\ $\xi\mapsto\sum_j\Tr(T_j\xi)$. Since \zcref{def:vrate} asks for a rate on every outcome, we set it to $\min_jr_j$ if the test accepts the alternative hypothesis. This is only a convention and not a reported exponent; it ensures that a test with $|J|=1$ has the constant rate $r_1$, i.e.\ is a fixed-rate protocol. Condition \eqref{eq:pvalue} says that the report can be trusted at every level: if the alternative hypothesis is true, an exponent of at least $R$ is reported with probability at most $2^{-nR}$. In the language of statistics, $\min\{1,2^{-nr_j}\}$ on the outcome $j$, and $1$ if the test accepts the alternative hypothesis, is a $p$-value. The case $\sum_jT_j=\1$, in which the test never accepts the alternative hypothesis, is allowed: a reported exponent $r_j\le0$ carries no evidence against the alternative hypothesis, and all information is in the rate. To decide between the two hypotheses, one can then fix a threshold $R>0$ and reject the alternative hypothesis iff $r_j\ge R$; by \eqref{eq:pvalue}, the type~II error is at most $2^{-nR}$. For $|J|=1$ these are the tests of \zcref{sec:composite} with a rate $r_1$ that is at most their exponent.
\item \emph{Variable-rate purity distillation.} A protocol consists of completely positive maps $\cN_j$, $j\in J$, on $\cH^{\otimes n}$ whose sum is trace preserving and unital, and integers $0\le m_j\le n$. The rate is $\frac{m_j}n\log d$, and the success function is $\xi\mapsto\sum_j\Tr[(\proj0^{\otimes m_j}\otimes\1)\cN_j(\xi)]$. For $|J|=1$ this is \zcref{def:purity}.
\item \emph{Variable-rate distillation of a golden unit} from $\cF$ (\zcref{def:golden}). A protocol consists of completely positive maps $\cN_j$, $j\in J$, from $\cH^{\otimes n}$ to $\cH'_{K_j}$ with integers $K_j\ge1$, whose sum is trace preserving, such that for every $\sigma\in\cF_n$ and every $j$ the operator $\cN_j(\sigma)$ is a non-negative multiple of a state in $\cF'_{K_j}$: no outcome turns a free state into a resource. The rate is $\frac1n\log K_j$, and the success function is $\xi\mapsto\sum_j\bra{\phi_{K_j}}\cN_j(\xi)\ket{\phi_{K_j}}$. For $|J|=1$ this is \zcref{def:golden}.
\end{itemize}
All three success functions are linear and labelled by $j$.

\begin{theorem}[Reporting the statistic]\label{thm:report}
Let $\cF$ be an alternative hypothesis on $\cH$ that satisfies \zcref[noname]{F4} and \zcref[noname]{F5} (\zcref{def:alternative}). With the variable-rate protocols defined at the beginning of \zcref{sec:report}, there are adaptive protocols (\zcref{def:adaptive}) for each of the following tasks:
\begin{enumerate}[label=(\alph*)]
\item Stein's lemma against $\cF$, in particular against a single state $\sigma>0$, i.e.\ for $\cF_n=\{\sigma^{\otimes n}\}$;
\item purity distillation;
\item distillation of a golden unit from $\cF$, if the measure-and-prepare property holds (\zcref{def:MP}).
\end{enumerate}
They measure the statistic that controls the task, i.e.\ the empirical relative entropy $\hat D^*_n$ against $\cF$ (\zcref{def:Dstar}) in (a) and (c), and $\log d-\hat S_n$ with the Schur entropy $\hat S_n$ of \eqref{eq:stats} in (b). In (a) and (b), their success function is $1$ on every state.
\end{theorem}

\begin{proof}
Let $Y_n$ be the statistic and $h$ its symbol. The tasks are controlled by $(Y_n,h)$ by \zcref{cor:compositestat,prop:purity,prop:golden}. We construct uniformly successful protocols $P_n$ whose rate is almost as large as $Y_n$: there are $\varepsilon_n\to0$ such that for every state $\xi$ and every $x\in\mathbb R$
\begin{equation}\label{eq:reports}
\Prob\big[r_{P_n}(\xi)\ge x-\varepsilon_n\big]\ge\big(1-\tfrac1n\big)\Prob_\xi\big[Y_n\ge x\big].
\end{equation}
Such protocols are adaptive. Indeed, let $\cK$ be nonempty and closed, $\omega\in\fS[\cK]$ and $r:=\Rs(\fS[\cK])$. Then $r=\min_{\vartheta\in\cK}h(\vartheta)$ by \zcref{thm:stat}(b), so $\omega\in\fS[\{h\ge r\}]$, and $\Prob_{\omega_n}[Y_n\ge r-\delta']\to1$ for every $\delta'>0$ by \zcref[noname]{dfM}. By \eqref{eq:reports}, $\Prob[r_{P_n}(\omega_n)\ge r-2\delta']\to1$.

Let $T_y$ be the projector of the outcome $y$ of $Y_n$, so that $\sum_yT_y=\1$, and let $N_n$ be as in \zcref{lem:counting}, so that $\frac1n\log N_n\to0$.

(a) Take the operators $T_y$ with the reported exponents $r_y:=y-\frac2n\log N_n$. The success function is $1$, and \eqref{eq:reports} holds with $\varepsilon_n=\frac2n\log N_n$. Condition \eqref{eq:pvalue} holds because $\sum_{y:r_y\ge R}T_y$ is the projector of the event $\{\hat D^*_n\ge R+\frac2n\log N_n\}$, whose probability is at most $2^{-nR}$ in every $\sigma\in\cF_n$ by \zcref{lem:testbounds}(a).

(b) We may assume $d\ge2$. On the outcome $y$ we want to produce $m_y:=\max\{0,\lfloor(ny-\log N_n)/\log d\rfloor\}$ pure sites. This rate satisfies \eqref{eq:reports} with $\varepsilon_n=\frac1n(\log N_n+\log d)$. We claim that there is a unitary $U$ on $\cH^{\otimes n}$ that maps $\Ran T_y$ into $\cV_y:=\ket0^{\otimes m_y}\otimes\cH^{\otimes(n-m_y)}$ for every $y$. Given $U$, take $\cN_y(X):=UT_yXT_yU^\dagger$. The sum of these maps is trace preserving and unital, and the success function is $\sum_y\Tr(T_y\xi)=1$. To construct $U$, choose the images of the spaces $\Ran T_y$ one after the other, in the order of decreasing $y$ and orthogonal to each other. The spaces $\cV_y$ grow as $y$ decreases, so the images chosen before that of $\Ran T_y$ lie in $\cV_y$, and there is enough room in $\cV_y$ because
\[
\sum_{y'\ge y}\Tr T_{y'}\le\min\{d^n,N_n\,2^{n(\log d-y)}\}\le d^{\,n-m_y}=\dim\cV_y
\]
by \zcref{lem:counting}(a) with $\tau=\1$.

(c) The maps of \zcref{def:MP} turn an outcome $y$ into a golden unit whose size $K_y$ is limited by the probability of $y$ on free states. Let $K_y:=\max\{1,\lfloor2^{ny}/(nN_n^3)\rfloor\}$, so that $\frac1n\log K_y\ge y-\varepsilon_n$ with $\varepsilon_n:=\frac1n\log(2nN_n^3)\to0$. For every $y$ with $K_y\ge2$, \zcref{lem:testbounds}(a) gives $\Tr(T_y\sigma)\le N_n^2\,2^{-ny}\le\frac1{nN_nK_y}$ for all $\sigma\in\cF_n$. Let $\cN_y$ be the map of \zcref{def:MP} for $T_y$, $K_y$ and $\varepsilon=\frac1{nN_n}$. By \zcref[noname]{SW2}, $\sigma^*_n$ has at most $\dim U_\lambda$ different eigenvalues on $\Ran P_\lambda$, so there are at most $N_n$ outcomes $y$, and
\[
\sum_{y:K_y\ge2}\Tr\cN_y(\xi)\le\sum_{y:K_y\ge2}\Tr(T_y\xi)+\tfrac1n\le1+\tfrac1n
\]
for every state $\xi$. The protocol consists of the maps $q\,\cN_y$ with $q:=(1+\frac1n)^{-1}$, for $K_y\ge2$, and of one further outcome with $K=1$ and the remaining probability, on which the output is trivial. No outcome turns a free state into a resource. The further outcome always counts as a success, so the success function is at least $1-q\sum_{y:K_y\ge2}(\Tr\cN_y(\xi)-\Tr(T_y\xi))\ge1-\frac1n$. For \eqref{eq:reports}, let $x\in\mathbb R$. If $K_y\ge2$ for all outcomes $y\ge x$, then each of them occurs with probability at least $q\Tr(T_y\xi)\ge(1-\frac1n)\Tr(T_y\xi)$ and has rate at least $x-\varepsilon_n$. Otherwise some $y\ge x$ has $K_y=1$, so $x-\varepsilon_n\le y-\varepsilon_n\le0$, and every rate is at least $x-\varepsilon_n$.
\end{proof}

Purity distillation and compression have the same statistic and the same largest achievable classes of sources. But purity distillation admits adaptive rates, even with a success function that is $1$ on every state, while for compression no protocol adapts to every source (\zcref{cor:nogocm}). The difference is that the success function of purity distillation does not ask what happened to the coherence between the Schur blocks.

On permutation-invariant states, these protocols cannot be improved. Let $P$ be any variable-rate test against $\cF$ or any variable-rate purity-distillation protocol, let $Y_n$ be $\hat D^*_n$ or $\log d-\hat S_n$, respectively, and let $R\in\mathbb R$ and $\delta>0$. The branches of rate at least $R$ can be combined into one fixed-rate protocol of rate at least $R$ whose success function is at least $s_{P,\ge R}$: the test $\sum_{j:r_j\ge R}T_j$, or the unital channel $\sum_j\cN_j$ with the smallest $m_j$ that has $\frac{m_j}n\log d\ge R$. The converses in the proofs of \zcref{cor:compositestat} and \zcref{prop:purity} and \eqref{eq:highrate} therefore give, for every permutation-invariant state $\xi$,
\[
\Prob\big[r_P(\xi)\ge R\big]\le\Prob_\xi\big[Y_n\ge R-\delta\big]+1-s_P(\xi)+2(n+d)^{c_d/2}\,2^{-n\delta/2},\qquad c_d=\tfrac{(d-1)(d+2)}2 .
\]
So a successful protocol reports large rates at most about as often as the statistic is large. The same bound with $Y_n=\hat D^*_n$ holds for the distillation of golden units, because such a protocol is also a variable-rate test: for $T_j:=\cN_j^*(\phi_{K_j})$ and $r_j:=\frac1n\log K_j$, \zcref[noname]{G1} gives $\sum_{j:r_j\ge R}\Tr(T_j\sigma)\le\sum_{j:r_j\ge R}\frac1{K_j}\Tr\cN_j(\sigma)\le2^{-nR}$ for every $\sigma\in\cF_n$. The outcome $j$ has the same rate and contributes the same term $\Tr(T_j\xi)$ to the success function in both, so $s_{P,\ge R}$ is the same for the test and for the distillation protocol $P$, and the bound follows with \eqref{eq:highrate} for $P$.

\section{Open questions}\label{sec:open}
We list some questions that remain or that we deliberately excluded from the scope of this paper.

\begin{itemize}
\item \emph{Variable rates and weak converse.} For coherent tasks, \zcref{thm:nogo} excludes that a variable rate beats the worst component of a mixture with any fixed probability. It needs \textup{(VC)} (\zcref{def:vc}), which we derived from a strong converse and truncation (\zcref{prop:vcsufficient}). Is there a natural coherent task with only a weak converse, for which a variable rate helps in this sense?
\item \emph{Explicit tests for composite alternative hypotheses.} The test of \zcref{thm:compositetest} is a Hayashi-type test against the states $\sigma^*_n$ of \zcref{prop:universal}, which are defined by an optimisation. Do they have a closed form, for example for the separable states? 
\item \emph{Error exponents and second-order rates.} The error bound in \zcref{thm:merging} consists of an exponentially small term, whose exponent we did not optimise, and a term for the weight of the source outside the good Schur blocks. On a de Finetti class this weight can tend to $0$ arbitrarily slowly, so exponentially small errors and second-order rates are not universal among de Finetti classes and need quantitative hypotheses on the convergence of the de Finetti measures. Are there natural hypotheses that suffice for this, and what are the optimal exponents and second-order rates under them? For i.i.d.\ sources, explicit error exponents for universal distillation are in \cite[Thm.~3]{rizzo_universal_2026}, and second-order rates, which are optimal for maximally correlated states, in \cite[Thm.~4]{rizzo_universal_2026}.
\item \emph{State merging under weaker symmetry.} Are the classes of \zcref{cor:merge} also the largest among the classes closed under permutations and local unitaries $(U_A\otimes U_B)^{\otimes n}$, rather than under permutation twirling?
\item \emph{Dynamic tasks.} We considered only sources of states. Channel coding and channel discrimination have sources of channels, and adaptive strategies can use the channel in an order of their choice. The corresponding theory requires slightly more care since for channels the de Finetti measures depend on the choice of input state on the systems that are traced out. We leave this to a follow-up paper that is in preparation.
\end{itemize}

\section*{Acknowledgements}
The core ideas of this paper were found in conversations with Claude Fable 5.2 and Opus 5.5. The human influence in working out the conceptual ideas of the general theory in these discussions was considerable. Based on these discussions, a first draft of this paper was written by Claude Fable 5.2, which was then reworked and improved by the authors. The authors would like to thank Nilanjana Datta for helpful discussions. Bjarne Bergh is supported by the UK Engineering and Physical Sciences Research Council (EPSRC) under grant reference EP/Y028732/1. The authors would also like to thank the Isaac Newton Institute for Mathematical Sciences, Cambridge, for support and hospitality during the programme Mathematics of Many-body Entanglement where work on this paper was undertaken. Nicholas Laracuente was supported by Engineering and Physical Sciences Research Council grant no.~EP/Z000580/1 and by the Simons Foundation, Award SFI-MPS-T-Institutes-00006117.

\appendix

\section{Proofs for de Finetti classes}\label{App:Proof:dFclasses}

This appendix contains the proof of \zcref{lem:convhull}, which characterises de Finetti classes through marginals, and two further lemmas on de Finetti measures: how they change when a channel is applied to every site, and why two sites suffice to recognise a point mass.

\begin{proof}[Proof of \zcref{lem:convhull}]
The set $\{\vartheta^{\otimes k}:\vartheta\in\cK\}$ is compact, as the continuous image of the compact set $\cK$, so its convex hull is compact by Carath\'eodory's theorem, and the minimum exists. Let $(\mu_n)$ be a de Finetti sequence for $\omega$ (\zcref{def:dFmeasures}), with errors $\varepsilon_k(n)\to0$.

($\Rightarrow$) Suppose that for some $k$ the minimum is at least $c>0$ along a subsequence. Pass to a further subsequence $(n_j)$ with $\mu_{n_j}\to\nu$ weakly, so that $\nu\in\fM(\omega)$ and $\nu(\cK)=1$. Since $\vartheta\mapsto\vartheta^{\otimes k}$ is continuous, $\tau_j:=\int\vartheta^{\otimes k}d\mu_{n_j}(\vartheta)$ converges to $\tau:=\int\vartheta^{\otimes k}d\nu(\vartheta)$. The state $\tau$ lies in $\operatorname{conv}\cK^{(k)}$: otherwise, since this set is compact and convex, there would be a Hermitian $Y$ with $\Tr(\tau Y)>\max_{\vartheta\in\cK}\Tr(\vartheta^{\otimes k}Y)$, while integrating this maximum against $\nu$, which is supported on $\cK$, gives $\Tr(\tau Y)\le\max_{\vartheta\in\cK}\Tr(\vartheta^{\otimes k}Y)$. Hence the minimum is at most $\norm{\bom_{n_j,[k]}-\tau}_1\le\varepsilon_k(n_j)+\norm{\tau_j-\tau}_1\to0$, a contradiction.

($\Leftarrow$) Let $\delta_k(n)$ be the minimum in the claim. The partial trace over the last $k-k'$ sites maps $\bom_{n,[k]}$ to $\bom_{n,[k']}$ and $\operatorname{conv}\cK^{(k)}$ into $\operatorname{conv}\cK^{(k')}$, and it does not increase the trace norm, so $\delta_{k'}(n)\le\delta_k(n)$ for $k'\le k$. Since $\delta_k(n)\to0$ for every $k$, there are integers $k_n\le n$ with $k_n\to\infty$ and $\delta_{k_n}(n)\to0$. (Choose $N_1<N_2<\dots$ with $\delta_m(n)\le\frac1m$ for $n\ge N_m$, and let $k_n$ be the largest $m\le n$ with $N_m\le n$, or $k_n:=1$ if there is none.) A minimiser for $k_n$ is a finite convex combination $\sum_it_{i}\vartheta_{i}^{\otimes k_n}$ with $\vartheta_i\in\cK$; let $\tilde\mu_n:=\sum_it_i\delta_{\vartheta_i}$, a probability measure with $\tilde\mu_n(\cK)=1$. For $k\le k_n$, taking the partial trace as above gives $\norm{\bom_{n,[k]}-\int\vartheta^{\otimes k}d\tilde\mu_n(\vartheta)}_1\le\delta_{k_n}(n)$. So, for every $k$, the errors of $(\tilde\mu_n)$ tend to $0$, i.e.\ $(\tilde\mu_n)$ is a de Finetti sequence for $\omega$. By \zcref{lem:definetti}, $\fM(\omega)$ is the set of its weak limit points. If $\tilde\mu_{n_j}\to\nu$ weakly, then $\nu(\cK)\ge\limsup_j\tilde\mu_{n_j}(\cK)=1$ by the portmanteau theorem, because $\cK$ is closed. Hence $\omega\in\fS[\cK]$.
\end{proof}

\begin{lemma}[Applying a channel to every site]\label{lem:pushforward}
Let $T$ be a channel from $\cH$ to a finite-dimensional space $\cH'$, let $\omega$ be a source on $\cH$, and let $T(\omega):=(T^{\otimes n}(\omega_n))_n$, a source on $\cH'$. For a measure $\mu$ on $\cD(\cH)$ let $T_*\mu$ be its image under $\vartheta\mapsto T(\vartheta)$.
\begin{enumerate}[label=(\alph*)]
\item If $(\mu_n)$ is a de Finetti sequence for $\omega$ with errors $\varepsilon_k(n)$ (\zcref{def:dFmeasures}), then $(T_*\mu_n)$ is a de Finetti sequence for $T(\omega)$, with errors at most $\varepsilon_k(n)$.
\item The asymptotic de Finetti measures of $T(\omega)$ are the images of those of $\omega$, i.e.\ $\fM(T(\omega))=\{T_*\nu:\nu\in\fM(\omega)\}$.
\item For closed $\cK'\subseteq\cD(\cH')$, $T(\omega)\in\fS[\cK']$ iff $\omega\in\fS[T^{-1}(\cK')]$, where $T^{-1}(\cK'):=\{\vartheta\in\cD(\cH):T(\vartheta)\in\cK'\}$.
\end{enumerate}
\end{lemma}

\begin{proof}
(a) Permuting the sites before or after applying $T$ to every site gives the same result, so the permutation average of $T^{\otimes n}(\omega_n)$ is $T^{\otimes n}(\bom_n)$. Since $T$ is trace preserving, the marginal of this state on $k$ sites is $T^{\otimes k}(\bom_{n,[k]})$. The map $T^{\otimes k}$ does not increase the trace norm, so
\[
\norm{T^{\otimes k}(\bom_{n,[k]})-\textstyle\int T(\vartheta)^{\otimes k}\,d\mu_n(\vartheta)}_1\le\norm{\bom_{n,[k]}-\textstyle\int\vartheta^{\otimes k}\,d\mu_n(\vartheta)}_1=\varepsilon_k(n)\to0 ,
\]
and $\int T(\vartheta)^{\otimes k}d\mu_n(\vartheta)=\int\vartheta'^{\otimes k}\,d(T_*\mu_n)(\vartheta')$.

(b) Let $(\mu_n)$ be a de Finetti sequence for $\omega$. By (a), $\fM(T(\omega))$ is the set of weak limit points of $(T_*\mu_n)$. Since $T$ is continuous, $\mu_{n_j}\to\nu$ implies $T_*\mu_{n_j}\to T_*\nu$, so $T_*\nu\in\fM(T(\omega))$ for every $\nu\in\fM(\omega)$. Conversely, let $T_*\mu_{n_j}\to\nu'$ weakly. By compactness of $\cD(\cH)$ we may pass to a further subsequence with $\mu_{n_j}\to\nu\in\fM(\omega)$. Then $T_*\mu_{n_j}\to T_*\nu$, so $\nu'=T_*\nu$.

(c) The set $T^{-1}(\cK')$ is closed because $T$ is continuous. By (b), $T(\omega)\in\fS[\cK']$ iff $T_*\nu(\cK')=\nu(T^{-1}(\cK'))=1$ for every $\nu\in\fM(\omega)$, i.e.\ iff $\omega\in\fS[T^{-1}(\cK')]$.
\end{proof}

\begin{lemma}[Two-site criterion]\label{lem:twosite}
Given a source $\omega$ and $\rho\in\cD(\cH)$, let $a_n:=\norm{\bom_{n,[2]}-\rho^{\otimes2}}_1$. For a de Finetti sequence $(\mu_n)$ for $\omega$ whose errors $\varepsilon_k(n)$ (\zcref{def:dFmeasures}) satisfy \eqref{eq:dF},
\[
\int\norm{\vartheta-\rho}_2^2\,d\mu_n(\vartheta)\le3\big(a_n+\varepsilon_2(n)\big)\le3a_n+\frac{24d^2}n ,
\]
where $\norm X_2:=(\Tr X^\dagger X)^{1/2}$ is the Hilbert--Schmidt norm.
Consequently, $\omega$ is permuted weakly almost i.i.d.\ along $\rho$ (\zcref{def:waiid}(b)) iff $a_n\to0$.
\end{lemma}

\begin{proof}
Put $\Delta_2:=\int\vartheta^{\otimes2}d\mu_n-\rho^{\otimes2}$ and $\Delta_1:=\int\vartheta\,d\mu_n-\rho=\Tr_2\Delta_2$, so $\norm{\Delta_1}_1\le\norm{\Delta_2}_1\le a_n+\varepsilon_2(n)$. Expanding gives $\int(\vartheta-\rho)^{\otimes2}d\mu_n=\Delta_2-\Delta_1\otimes\rho-\rho\otimes\Delta_1$. Let $F$ be the swap of the two factors. Then $\Tr(F\,Z\otimes Z)=\Tr Z^2=\norm Z_2^2$ for Hermitian $Z$, $\norm F_\infty=1$ and $|\Tr(F\,\Delta_1\otimes\rho)|=|\Tr(\Delta_1\rho)|\le\norm{\Delta_1}_1$. Hence
\[
\int\norm{\vartheta-\rho}_2^2\,d\mu_n=\Tr\big(F(\Delta_2-\Delta_1\otimes\rho-\rho\otimes\Delta_1)\big)\le\norm{\Delta_2}_1+2\norm{\Delta_1}_1 ,
\]
and $\varepsilon_2(n)\le8d^2/n$ by \eqref{eq:dF}. If $a_n\to0$, then $\mu_n(\{\norm{\vartheta-\rho}_2>\eta\})\to0$ for every $\eta>0$, so $\mu_n\to\delta_\rho$ weakly and \zcref{lem:basic}(b) applies. The converse is the case $k=2$ of the definition.
\end{proof}

\section{A de Finetti theorem on all sites, in Wasserstein distance}\label{App:Proof:allsites}

The de Finetti theorem behind \zcref{lem:definetti} approximates $\bom_n$ by a mixture of i.i.d.\ states on $o(n)$ sites, in trace norm. For composite alternative hypotheses we need an approximation on all $n$ sites (\zcref{prop:transfer}), and there no such approximation exists in trace norm. For example, let $d=2$ and $n$ be even, and let $\xi$ be the uniform mixture of the strings with $n/2$ zeros, the permutation average of the fixed string of \zcref{sec:dF}. The projector onto the strings with exactly $n/2$ zeros accepts $\xi$ with certainty and every i.i.d.\ state with probability $O(n^{-1/2})$, so $\xi$ is almost perfectly distinguishable from every mixture of i.i.d.\ states. In $W_1$, however, $\xi$ is close to $(\1/2)^{\otimes n}$, the uniform mixture of all strings: a uniformly random string becomes a uniformly random balanced one after changing $O(\sqrt n)$ of its letters on average, and for diagonal states $W_1$ is the classical Wasserstein distance with respect to the Hamming distance \cite[Prop.~6]{de_palma_quantum_2021}. This state is also the example of \cite[Sec.~3.3.2, Eq.~(55)]{girardi_new_2026}. The lemma below shows that this is the general picture. It follows from two known results: the exponential de Finetti theorem, which approximates the marginal of a permutation-invariant state on all but a few sites by a mixture of almost i.i.d.\ states, and the fact that almost i.i.d.\ states are close to i.i.d.\ states in $W_1$.
% girardi_new_2026: Def. 1, Eq. (34), Sec. 3.3.2 with Eq. (55), and Cor. 18 checked in arXiv:2605.15114v2 (the PDF in references-pdf).

We use four properties of the Wasserstein distance of \zcref{def:W1}. First, $\norm{\rho-\rho'}_{W_1}\le\frac n2\norm{\rho-\rho'}_1\le n$, with equality in the first inequality for $n=1$ \cite[Prop.~2]{de_palma_quantum_2021}. Second, $W_1$ is additive under tensor products \cite[Prop.~4]{de_palma_quantum_2021}:
\begin{equation}\label{eq:W1tensor}
\norm{\rho\otimes\alpha-\rho'\otimes\alpha'}_{W_1}=\norm{\rho-\rho'}_{W_1}+\norm{\alpha-\alpha'}_{W_1},\qquad\text{so}\qquad\frac1n\norm{\vartheta^{\otimes n}-\vartheta'^{\otimes n}}_{W_1}=\frac12\norm{\vartheta-\vartheta'}_1 .
\end{equation}
Third, two states that have the same marginal on all but $k$ sites are close \cite[Prop.~5]{de_palma_quantum_2021}:
\begin{equation}\label{eq:W1sites}
\norm{\rho-\rho'}_{W_1}\le2k\qquad\text{if }\rho_{[n]\setminus I}=\rho'_{[n]\setminus I}\text{ for a set }I\subseteq[n]\text{ of }k\text{ sites}.
\end{equation}
Fourth, $W_1$ controls the marginals on few sites on average: for $k\le n$ and $I$ uniformly distributed over the subsets of $[n]$ with $k$ elements,
\begin{equation}\label{eq:W1marg}
\E_I\norm{\rho_I-\rho'_I}_1\le\frac{2k}n\norm{\rho-\rho'}_{W_1} .
\end{equation}
The reason is that for a decomposition as in \zcref{def:W1}, the marginal of $X^{(i)}$ on $I$ vanishes unless $i\in I$, which has probability $k/n$; for $\rho'=\vartheta^{\otimes n}$ this is \cite[Eq.~(34)]{girardi_new_2026}.

We also need the almost i.i.d.\ states of Mazzola, Sutter and Renner \cite[Def.~2.1]{mazzola_almost-iid_2026}. Let $m\ge1$ and $0\le r\le m$ be integers and $\vartheta\in\cD(\cH)$. A state $\zeta$ on $\cH^{\otimes m}$ is \emph{$r$-almost i.i.d.\ along $\vartheta$} if there are a finite-dimensional Hilbert space $\cH'$, a purification $\ket\theta\in\cH\otimes\cH'$ of $\vartheta$ and an extension $\hat\zeta$ of $\zeta$ to $(\cH\otimes\cH')^{\otimes m}$ that is invariant under permutations of the $m$ sites $\cH\otimes\cH'$ and supported on the span of the vectors $W_\pi\big(\ket\theta^{\otimes(m-r)}\otimes\ket\chi\big)$ with $\pi\in S_m$ and $\ket\chi\in(\cH\otimes\cH')^{\otimes r}$; the same definition is \cite[Def.~2.1]{mazzola_robust_2026}, \cite[Def.~1]{girardi_new_2026} and \cite[Def.~1]{ye_quantum_2026}. So the support of $\hat\zeta$ is spanned by vectors that are in the state $\theta$ on all but $r$ sites, and which sites deviate may differ from vector to vector.
% mazzola_robust_2026: Def. 2.1 and Lemma 2.3 checked in arXiv:2605.16500v1 (the PDF in references-pdf).
% mazzola_almost-iid_2026: Def. 2.1 checked in arXiv:2603.15792v1 (the PDF in references-pdf).
% ye_quantum_2026: Def. 1 and Thm. 1 checked in arXiv:2609.40343v1 (the PDF in references-pdf).

\begin{lemma}[A de Finetti theorem on all sites, in Wasserstein distance]\label{lem:allsites}
Let $\xi$ be a permutation-invariant state on $\cH^{\otimes n}$, where $d=\dim\cH$, and let $\norm\cdot_{W_1}$ be the Wasserstein distance of \zcref{def:W1}. Then there is a Borel probability measure $\mu$ on $\cD(\cH)$ with
\begin{equation}\label{eq:allsites}
\norm{\xi-\int\vartheta^{\otimes n}\,d\mu(\vartheta)}_{W_1}\le8d\,n^{2/3}\sqrt{\ln n} .
\end{equation}
If $\omega$ is a source and the measures $\mu'_n$ satisfy \eqref{eq:allsites} for $\xi=\bom_n$, then $(\mu'_n)_n$ is a de Finetti sequence for $\omega$ (\zcref{def:dFmeasures}).
\end{lemma}

We have not tried to optimise the bound; \zcref{prop:transfer} needs only that it is $o(n/\log n)$.

\begin{proof}
For $n=1$ take $\mu:=\delta_\xi$. Let $n\ge2$. If $n^{1/3}\le8d\sqrt{\ln n}$, then \eqref{eq:allsites} holds for every $\mu$, because $W_1$ distances on $n$ sites are at most $n$ (first property). So assume $n^{1/3}>8d\sqrt{\ln n}$, i.e.\ $n^{2/3}>64d^2\ln n$. Then $n\ge3$, because $2^{1/3}<8\sqrt{\ln2}$, so $\ln n\ge1$ and $n^{1/3}>8$. Put
\[
k:=\lceil n^{2/3}\rceil,\qquad r:=\Big\lceil\frac{d^2\,n\ln n}k\Big\rceil,\qquad m:=n-k .
\]
Then $k\le n^{2/3}+1<\frac n8+1$, so $m>\frac{7n}8-1$, and $r\le d^2n^{1/3}\ln n+1<\frac n{64}+1$, so $1\le r\le m$.

\emph{Exponential de Finetti.} By \cite[Thm.~1]{ye_quantum_2026}, applied to $\xi$ and its marginal on $m$ sites (with $m$ in the role of their $k$), there are a probability measure $\mu$ on $\cD(\cH)$ and states $\zeta_\vartheta$ on $\cH^{\otimes m}$, each $r$-almost i.i.d.\ along $\vartheta$, such that
\[
(1-\varepsilon)\,\xi_{[m]}\le\int\zeta_\vartheta\,d\mu(\vartheta),\qquad\varepsilon\le(k+1)^{d^2-1}e^{-k(r+1)/n},
\]
where $\xi_{[m]}$ is the marginal of $\xi$ on the first $m$ sites. This is an operator-inequality form of Renner's exponential de Finetti theorem \cite[Thm.~4.3.2]{renner_security_2005}. Since $k(r+1)/n\ge d^2\ln n$ and $k+1\le n$, we have $\varepsilon\le n^{d^2-1}n^{-d^2}=1/n$. The operator $\Delta:=\int\zeta_\vartheta\,d\mu(\vartheta)-(1-\varepsilon)\xi_{[m]}$ is positive and has trace $\varepsilon$, and $\xi_{[m]}-\int\zeta_\vartheta\,d\mu(\vartheta)=\varepsilon\,\xi_{[m]}-\Delta$, so
\[
\Big\lVert\xi_{[m]}-\int\zeta_\vartheta\,d\mu(\vartheta)\Big\rVert_1\le\varepsilon\norm{\xi_{[m]}}_1+\Tr\Delta=2\varepsilon .
\]
% renner_security_2005: Thm. 4.3.2 (pure symmetric states; general permutation-invariant states via Lemma 4.2.2) checked in arXiv:quant-ph/0512258v2 (the PDF in references-pdf).

\emph{Almost i.i.d.\ states are close to i.i.d.\ states.} By \cite[Lemma~2.3]{mazzola_robust_2026}, an $r$-almost i.i.d.\ state along $\vartheta$ on $m$ sites is close to $\vartheta^{\otimes m}$:
\[
\norm{\zeta_\vartheta-\vartheta^{\otimes m}}_{W_1}\le2\sqrt{rm} .
\]
That almost i.i.d.\ states are close to i.i.d.\ states in $W_1$ was first shown in \cite[Cor.~18]{girardi_new_2026}, with a bound that depends on the dimension; \cite[Lemma~2.3]{mazzola_robust_2026} is a variant without this dependence. The idea is to replace the sites by $\vartheta$ one at a time. In the support of the extension, site $i$ deviates from $\theta$ with some weight $w_i$, these weights add up to at most $r$, and replacing site $i$ costs $O(\sqrt{w_i})$ in trace norm; by the Cauchy--Schwarz inequality these costs add up to $O(\sqrt{rm})$.

\emph{All $n$ sites.} Fix a state $\tau_0\in\cD(\cH)$. By the triangle inequality, $\big\lVert\xi-\int\vartheta^{\otimes n}d\mu(\vartheta)\big\rVert_{W_1}$ is at most
\[
\norm{\xi-\xi_{[m]}\otimes\tau_0^{\otimes k}}_{W_1}+\Big\lVert\Big(\xi_{[m]}-\int\zeta_\vartheta\,d\mu(\vartheta)\Big)\otimes\tau_0^{\otimes k}\Big\rVert_{W_1}+\Big\lVert\int\big(\zeta_\vartheta\otimes\tau_0^{\otimes k}-\vartheta^{\otimes n}\big)\,d\mu(\vartheta)\Big\rVert_{W_1} .
\]
The first term is at most $2k$ by \eqref{eq:W1sites}, since both states have the marginal $\xi_{[m]}$ on the first $m$ sites. The second term equals $\norm{\xi_{[m]}-\int\zeta_\vartheta\,d\mu(\vartheta)}_{W_1}$ by \eqref{eq:W1tensor}, and by the first property this is at most $\frac m2\cdot2\varepsilon\le1$. In the third term, \eqref{eq:W1tensor} gives $\norm{\zeta_\vartheta\otimes\tau_0^{\otimes k}-\vartheta^{\otimes m}\otimes\vartheta^{\otimes k}}_{W_1}\le2\sqrt{rm}+\frac k2\norm{\tau_0-\vartheta}_1\le2\sqrt{rm}+k$ for every $\vartheta$, and since $\norm\cdot_{W_1}$ is a norm, the same bound holds for the average over $\mu$. Altogether, using $k\le n^{2/3}+1$, $r\le d^2n^{1/3}\ln n+1$ and $m\le n$,
\[
\Big\lVert\xi-\int\vartheta^{\otimes n}\,d\mu(\vartheta)\Big\rVert_{W_1}\le3k+1+2\sqrt{rm}\le3n^{2/3}+4+2d\,n^{2/3}\sqrt{\ln n}+2\sqrt n\le(6+2d)\,n^{2/3}\sqrt{\ln n} ,
\]
where the last step uses $4\le n^{2/3}$, $\sqrt n\le n^{2/3}$ and $\ln n\ge1$. Since $d\ge1$, this is at most $8d\,n^{2/3}\sqrt{\ln n}$.

\emph{De Finetti sequences.} Let $\omega$ be a source, let $\mu'_n$ satisfy \eqref{eq:allsites} for $\xi=\bom_n$, and let $j\ge1$. The states $\bom_n$ and $\int\vartheta^{\otimes n}d\mu'_n(\vartheta)$ are permutation invariant, so each has the same marginal on every set of $j$ sites, and \eqref{eq:W1marg} gives $\big\lVert\bom_{n,[j]}-\int\vartheta^{\otimes j}d\mu'_n(\vartheta)\big\rVert_1\le\frac{2j}n\cdot8d\,n^{2/3}\sqrt{\ln n}\to0$.
\end{proof}

\printbibliography

\end{document}